\documentclass[12pt]{article}
\pdfoutput=1

\usepackage{amsmath, amssymb, amscd, amsthm, amsfonts,upgreek,bm}
\usepackage{bbold}
\usepackage[normalem]{ulem}
\usepackage{physics}
\usepackage{tensor}
\usepackage{booktabs}
\usepackage{graphicx}

\usepackage{putex}
\usepackage{comment}
\usepackage{amsmath,amssymb,amsfonts}
\usepackage{setspace}
\usepackage{psfrag}
\usepackage{footmisc}
\usepackage{url}
\usepackage{mathtools}
\usepackage{color}
\usepackage[dvipsnames]{xcolor}
\usepackage{enumitem}

\usepackage{tikz}
    \usepackage{amssymb,amsfonts,amsmath}
    \usepackage{tkz-euclide}
        \usetikzlibrary{arrows,calc,patterns}
\usepackage{pgfplots}

\definecolor{darkblue}{rgb}{0.1,0.1,.7}
\definecolor{purple}{rgb}{0.6,0,0.6}
\definecolor{orange}{rgb}{0.9,0.6,0}

\definecolor{pathone}{HTML}{1f77b4}
\definecolor{pathtwo}{HTML}{ff7f0e}
\definecolor{paththree}{HTML}{2ca02c}
\definecolor{pathfour}{HTML}{d62728}
\definecolor{pathfive}{HTML}{9467bd}
\definecolor{pathsix}{HTML}{8c564b}
\definecolor{pathseven}{HTML}{e377c2}
\definecolor{patheight}{HTML}{7f7f7f}
\definecolor{pathnine}{HTML}{bcbd22}
\usepackage[colorlinks, linkcolor=darkblue, citecolor=darkblue, urlcolor=darkblue, linktocpage]{hyperref} 
\usepackage[square, comma, compress,numbers]{natbib}
\usepackage[]{amsmath}
\usepackage[]{graphicx}
\usepackage[]{latexsym}
\usepackage[utf8]{inputenc}
\usepackage{geometry}
\usepackage{amscd}
\usepackage[all,cmtip]{xy}
\usepackage{mathrsfs}
\usepackage{enumitem}
\usepackage{float}

\usepackage[margin=10pt,font=small,labelfont=bf]{caption}
\usepackage{dsdshorthand}
\newtheorem*{theorem*}{Theorem}
\usepackage{changepage}
\usepackage{setspace}
\usepackage{xcolor}
\usepackage{listings}

\definecolor{codebackground}{RGB}{242,246,250}
\definecolor{codeframe}{RGB}{180,190,200}
\definecolor{codekeyword}{RGB}{20,70,150}
\definecolor{codecomment}{RGB}{40,120,70}
\definecolor{codestring}{RGB}{160,60,40}
\definecolor{codeidentifier}{RGB}{25,25,25}

\lstdefinestyle{compactcode}{
  basicstyle=\ttfamily\small,
  identifierstyle=\color{codeidentifier},
  keywordstyle=\bfseries\color{codekeyword},
  commentstyle=\itshape\color{codecomment},
  stringstyle=\color{codestring},
  backgroundcolor=\color{codebackground},
  frame=single,
  rulecolor=\color{codeframe},
  framerule=0.4pt,
  framesep=5pt,
  columns=fullflexible,
  keepspaces=true,
  showstringspaces=false,
  breaklines=true,
  breakatwhitespace=false,
  aboveskip=10pt,
  belowskip=0pt,
  literate=
    {?}{{$\otimes$}}1
}

\usepackage{tikz}
\usepackage{subcaption}

\usepackage[titles]{tocloft}
\usetikzlibrary{arrows,positioning,arrows.meta}

\usepackage[export]{adjustbox}

\numberwithin{equation}{section}

\numberwithin{equation}{section}

\newcommand\wt{\mathrm{wt}}

\begin{document}

\thispagestyle{plain}
\begin{flushright}
CALT-TH 2026-037
\end{flushright}
\begin{center}
\vspace*{1cm}
\vspace*{1cm}
\LARGE

\textbf{
Bootstrapping BFSS at finite and infinite $N$
}
\vspace*{1cm}
\normalsize

\vspace{0.4cm}

\textbf{Kabir Bajaj${}^{1}$, Vasiliy Dommes${}^{2}$, Henry W. Lin${}^{1}$, David Simmons-Duffin${}^{2}$,\\ Zechuan Zheng${}^{3}$}
\,\vspace{0.5cm}\\
{${}^1$ Joseph Henry Laboratories and Leinweber Forum for Theoretical Physics,\\
    Princeton University, Princeton, NJ 08544, USA}
\,\vspace{0.5cm}\\
{${}^2$ Walter Burke Institute for Theoretical Physics, Caltech, Pasadena, CA 91125, USA}
\,\vspace{0.5cm}\\
{${}^3$ Perimeter Institute for Theoretical Physics, Waterloo, ON N2L 2Y5, Canada}

\vspace{0.9cm}
\end{center} 
\noindent\textbf{Abstract}
We develop the quantum matrix bootstrap for the BFSS matrix model with gauge group SU($N$). 
We study the ground state of the model at both finite and infinite $N$.  For $N=2$ and $N=3$ we find an island in the allowed region of simple correlation functions.  At higher levels in the bootstrap, these islands shrink rapidly, giving precise determinations of expectation values of multi-trace operators.  At infinite $N$, we find a peninsula up to level 13 and argue that the peninsula persists at arbitrary level due to the Coulomb branch of the model.  To achieve bounds at these levels, we find it essential to systematize the necessary group theory.  At infinite $N$ we also study the adjoint gaps as a function of SO(9) angular momentum.  We find a class of spinning string solutions in the Type IIA background that carry large angular momentum; these solutions give predictions for the adjoint gap for large SO(9) irreps.  Along the way, we study the ground state of other models with less supersymmetry.  In some cases, the bootstrap constraints are strong enough to rule out the existence of a normalizable bound state with $E=0$.

\newpage
\tableofcontents

\newpage

\section{Introduction}

\begingroup

\endgroup

\begingroup
The low-energy dynamics of $N$ D0-branes is described by a U($N$)-invariant matrix quantum mechanics, commonly known as the BFSS model.
It is a quantum mechanical system with 16 supercharges, obtained by dimensional reduction of ten-dimensional super Yang--Mills theory, or equivalently four-dimensional $\mathcal{N}=4$ super Yang--Mills theory~\cite{Claudson:1985groundstates,deWit:1988wri}.
Banks, Fischler, Shenker and Susskind (BFSS)~\cite{Banks:1996vh} conjectured that an appropriate large $N$ limit of this model directly gives the nonperturbative scattering matrix of M-theory in eleven-dimensional asymptotically flat space. For recent reviews see~\cite{Yin:StringBook,MaldacenaStrings,Lin:2025iir}.
More directly relevant for this work is the 't Hooft limit of the same model, where we take $N\to\oo$ holding $\lambda=g_{\rm YM}^2 N$ fixed. Itzhaki, Maldacena, Sonnenschein and Yankielowicz (IMSY)~\cite{Itzhaki:1998dd} argued that at strong coupling the model is dual to Type IIA string theory in the near-horizon geometry of $N$ D0-branes.%

In this paper we study the ground state of BFSS matrix quantum mechanics at both finite and infinite $N$. After removing the trivial $U(1)$ center of mass, the remaining SU($N$) theory is expected to have a unique normalizable ground state of zero energy~\cite{Yi:1997eg,Sethi:1997redux,Moore:1998et,Sethi:2000zf}, and a proof was recently given in~\cite{OpenAIMath:2026bfssunique}. This is precisely the bound state that describes a single supergraviton in the BFSS conjecture. Since the D0-branes can separate at arbitrarily small cost in energy, the bound state sits at the bottom of a continuum~\cite{deWit:1988xki}.
Its wavefunction has power law tails along the flat directions~\cite{Frohlich:1999zf,Hoppe:2000tj,Hasler:2002wt,Lin:2014wka}. For $N=2$, the ground state wavefunction, including the normalization of its power law tail, has recently been computed using variational methods~\cite{Michel:2026uce,Bajaj:2026sba,Sanjurjo:2026axn}.

Our goal is to compute equal time correlation functions in this state. A particularly simple example is $\<\tr X^2\>$, which measures the size of the bound state. Throughout this paper, when we work at infinite $N$ we will assume large $N$ factorization.

\paragraph{The matrix bootstrap.}
An early example of a bootstrap bound in BFSS is Polchinski's lower bound on $\<\tr X^2\>$~\cite{Polchinski:1999br,Lin:2023owt}. More generally, the idea of the matrix bootstrap~\cite{Anderson:2016rcw,Lin:2020mme,Han:2020bkb,Kazakov:2021lel} is to constrain the correlators directly, without solving for the wavefunction (see also~\cite{Handy:1985,Berenstein:2021dyf} for ordinary quantum mechanics). In BFSS we can use the fact that the ground state is annihilated by all 16 supercharges, together with positivity~\cite{Lin:2023owt,LinZheng1}
\be
    \<\{Q_\a,\cO^\a\}\>=0,\qquad
    \<\tr(\cO^\dagger\cO)\>\geq 0.
\ee
Here $\cO^\a$ is a gauge invariant fermionic operator that transforms in the spinor of SO(9) and $\cO$ is a matrix valued operator built out of $X,P,\psi$. One should block-diagonalize the positivity constraints by considering operators $\cO$ that transform in an irrep of SO(9), the $R$-symmetry of the BFSS model.
By considering increasingly complicated operators we can systematically improve the bounds. At finite $N$ we treat expectation values of products of traces as additional unknowns, subject to trace relations~\cite{Kazakov:2024ool}. At infinite $N$ we instead use large $N$ factorization, at the expense of making the bootstrap equations nonlinear. One then performs non-linear relaxation~\cite{Kazakov:2021lel,LinZheng1} to reduce to a semi-definite program.

\begin{figure}[htbp]
\centering
\input{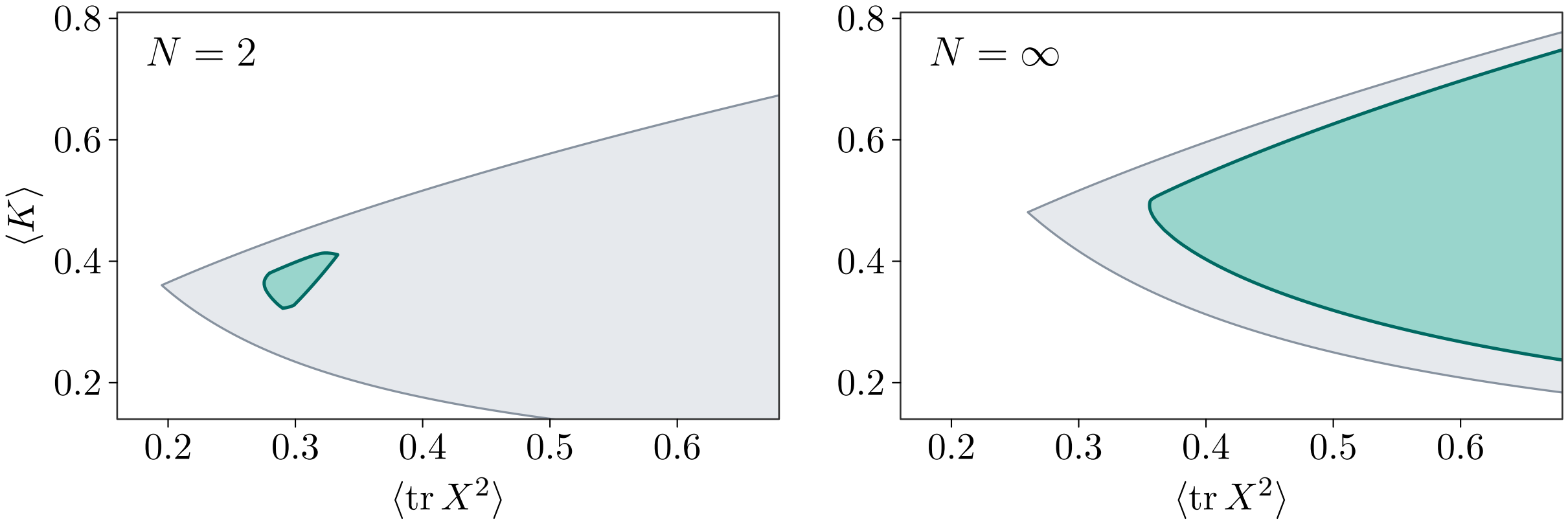}
\caption{Bootstrap bounds on the size of the wavefunction $\<\tr X^2\>$ and kinetic energy $\<K\>$. The gray region allowed at level 5 shrinks to the \textcolor[HTML]{006962}{teal region} at level 9. For $N=2$ we find an \textcolor[HTML]{006962}{island} and for $N=\oo$ a \textcolor[HTML]{006962}{peninsula}.}
\label{fig:introregions}
\end{figure}

\paragraph{Summary of results.}
In section~\ref{sec:groupth} we develop efficient methods for constructing
$\SO(9)$ invariant tensors. In section~\ref{sec:infiniteN} we use these
methods and facial reduction to extend the infinite-$N$ bootstrap
of~\cite{LinZheng1} from level 9 to level 13. We prove an unconditional lower bound on the kinetic energy in the ground state $\<K\>$. 

In section~\ref{finiteNbfss} we find islands for SU(2) and SU(3) starting at levels
9 and 10, respectively\footnote{An island for SU(3) at level 10 was also recently reported in~\cite{Luo:2026zfg}.}. Figure~\ref{fig:introregions} illustrates a qualitative difference between the bootstrap at finite and infinite $N$. At level 9, the allowed region in the $(\<\tr X^2\>,\<K\>)$ plane is an island for $N=2$ and a peninsula for $N=\oo$. We will argue that at infinite $N$ the peninsula remains open at any finite bootstrap level. For SU(2), we present a bootstrap argument that shows there is at most one normalizable zero-energy state.

For SU(4) the region is still a peninsula at level 11.
In section~\ref{sec:less-susy} we study SU(2) models with fewer supercharges; these models can be obtained by dimensionally reducing other supersymmetric Yang Mills theories.
For the $\mathcal{N} = 8$ model the level 6 equations alone rule out a normalizable
zero-energy state. For the $\mathcal{N} = 4$ model, we find numerically that the
allowed region is empty at level 8.

In section~\ref{sec:adjoint} we study the SU($N$) adjoint sector of the model. We bound the adjoint gap from above for
several $\SO(9)$ representations, including the vector odd under charge
conjugation. In section~\ref{sec:spinningstrings} we construct spinning strings in the D0-brane
geometry~\cite{Maldacena:2018vsr} and compute their binding energies for
representations with one or two long rows. Interestingly, at large angular momentum, the tip of the spinning string lives in the region where the bulk geometry is weakly curved and therefore one can trust the string solution.

In appendices~\ref{app:repth} and~\ref{app:unfusing} we give our group theory
conventions and prove the rule for selecting admissible weight paths.
In appendix~\ref{app:fermionbound} we derive a bound on fermion bilinears.
In appendix~\ref{app:minimacorrelators} we tabulate correlators at the minima
of higher moments. In appendix~\ref{app:tail} we derive the behavior of zero-energy states of the SU(2) models at large separation. In appendix~\ref{app:o2} we bootstrap the model with two
supercharges at infinite $N$ through level 13.
In appendices~\ref{app:sparserref} and~\ref{app:sdpb} we describe our
improvements to {\tt sparseRREF} and {\tt SDPB} \cite{Borwein:1981a,SparseRREF,Simmons-Duffin:2015qma,Landry:2019qug}, including GPU acceleration.
In appendix~\ref{app:morespinning} we extend the string analysis to representations with three
or four rows and discuss the Maldacena--Wilson line. In appendix~\ref{app:peninsula} we construct solutions of the planar bootstrap constraints at arbitrarily large $\<\tr X^2\>$ using the Coulomb branch of the model. This proves that the peninsula remains open at
every finite level, leaving the limit $\ell\to\oo$ at fixed $\<\tr X^2\>$ undecided.

We provide the code and numerical data in a \href{https://github.com/davidsd/bfss-bootstrap}{GitHub repository}
and interactive versions of several figures on a \href{https://davidsd.github.io/bfss-bootstrap/}{companion website}.

\endgroup

\section{$\SO(9)$ group theory for BFSS}
\label{sec:groupth}

In this section, we describe an approach to representation theory for the $R$-symmetry group $G=\SO(9)$ (more precisely $G=\mathrm{Spin}(9)$) that allows us to easily manipulate operators in the BFSS theory at arbitrary level.

Although we focus on $\SO(9)$, our main construction is quite general. Its ingredients --- intertwiners between Verma modules, and the fusion and exchange operators that relate them --- exist for any simple Lie algebra $\mathfrak{g}$, and all of the operations we describe (swapping indices, contracting indices, acting with simple invariant tensors like $\G$-matrices, and taking inner products) are determined by the fusion operator, which can be computed using the ABRR equation for any $\mathfrak{g}$. The construction is simplest when operators are built from letters that transform in representations whose weight spaces are one-dimensional, like the vector and spinor representations of $\SO(2n+1)$. Other examples include minuscule representations of any $\mathfrak{g}$ (such as the fundamental representation of SU($n$), and the vector and spinor representations of $\SO(2n)$) and symmetric powers of the fundamental representation of SU($n$). In this case, tensor products with the elementary letters are multiplicity-free, and operators are labeled by chains of weight vectors, as we describe below.\footnote{For more general representations, we expect that a similar construction works, with weight vectors replaced by vectors in appropriate subspaces of weight spaces, though we have not worked out the details.} Thus, the methods of this section should be applicable to other matrix models and gauge theories with different global symmetry groups and matter content.

The routines described in this section are implemented in Haskell in the {\tt infinite-n/bfss} directory of the code repository accompanying this paper.

\subsection{Comb channel blocks}

Operators in the BFSS theory are built from the letters $X^I$ and $P^I$ transforming in the vector representation $\Box$ of $G$, and $\psi_\a$ transforming in the spinor representation $S$ of $G$. In practice, we use $\cP^I=-iP^I$ instead of $P^I$ to avoid factors of $i$ in various operator relations. For example, the canonical commutation relation becomes $[X,\cP]=1$. Thus, the set of possible letters is $\{X,\cP,\psi\}$. Following \cite{LinZheng1}, we assign each letter a ``level'' $\ell(X)=1$, $\ell(\cP)=2$, $\ell(\psi)=3/2$, and we define the level of an operator by adding up the levels of its constituent letters.

Consider building an operator from letters $L_1,\dots,L_k$ in representations $W_1^*,\dots,W_k^*$ of $G$, where each $W_i$ is either the vector or spinor representation, and $W_i^*$ denotes the dual of $W_i$. The choice to call the representations $W_i^*$ instead of $W_i$ is a convention that will be useful in a moment. For $G=\SO(9)$, it actually doesn't matter because all finite dimensional representations are isomorphic to their duals.

 To build an operator in an irrep $V^*$ of $G$, we should contract the letters with an invariant tensor $T$ carrying an index for $V^*$ and indices for the representations $W_1,\dots,W_k$:
\be
\cO_a &= T{}^{i_1\cdots i_k}{}_a L_{1,i_1} \cdots L_{k,i_k}.
\ee
(For now, we ignore color indices.)
The tensor $T$ can be thought of as an ``$\SO(9)$ block" for the representations $W_1,\dots,W_k,V^*$. To do calculations involving such operators, we would like to be able to manipulate $\SO(9)$ blocks in a few ways. 
\begin{itemize}
\item To compute SUSY transformations, we need to act on indices with $\G$-matrices $\G^{I}_{\a\b}$.
\item To understand cyclicity constraints, we need to understand how blocks behave under permuting indices.
\item To compute matrices of inner products, we need to contract blocks together, forming a block for a larger collection of representations.
\end{itemize}

We will see that all of these operations can be implemented efficiently in the so-called ``comb-channel" basis. Comb channel blocks are constructed by contracting a chain of three-point tensors $\Phi_1,\dots,\Phi_k$ to create a single spine with legs carrying indices for the representations $W_i$:
\be
\label{eq:combchannelblock}
T{}^{i_1 \cdots i_k}{}_{a_k} &= 
(\Phi_1)^{a_0 i_1}{}_{a_1} (\Phi_2)^{a_1 i_2}{}_{a_2} \cdots (\Phi_k)^{a_{k-1} i_k}{}_{a_k},
\ee
where $a_{0}$ is an index for the trivial representation, and $a_k$ is an index for $V$. If we act by $\G$-matrices or permute indices, a few simple moves involving nearby three-point tensors will allow us to re-express the result in the comb-channel basis. Comb channel blocks can also be joined end-to-end to compute inner products.

\subsection{Admissible weight paths}

Before developing these methods, it will be helpful to rephrase the discussion in slightly more abstract language. Most of our discussion will apply to the case where the Lie algebra of $G$ has type $B_n$ for any $n$. We will eventually be interested in $n=4$, corresponding to $\SO(9)$. Our conventions for $B_4$ representation theory are described in appendix~\ref{app:repth}.

The tensor $T{}^{i_1\cdots i_k}{}_a$ can be thought of as the components of a $G$-invariant linear map
\be
T:V &\to W_1\otimes \cdots \otimes W_k,\nn\\
T:e_a &\mto T{}^{i_1\cdots i_k}{}_a e_{i_1} \otimes \cdots \otimes e_{i_k},
\ee
where $e_a$ is a basis for $V$ and the $e_{i_j}$ are bases for the $W_j$. The dimension of the space of such maps is the multiplicity of $V$ in the tensor product $W_1\otimes \cdots \otimes W_k$. It turns out to be easy to compute this multiplicity, and this will lead us naturally to the comb channel basis.

The idea is to build up the product $W_1\otimes \cdots \otimes W_k$ by tensoring with the $W_j$'s one at a time. The spinor and vector representations of $G$ both have the important property that their tensor product with an arbitrary finite dimensional irrep is multiplicity-free. Let $V_\lambda$ denote the finite dimensional irrep with highest weight $\l$. The tensor product with the spinor representation $S$ is given by\footnote{Recall that a weight is ``dominant'' if it is a nonnegative linear combination of fundamental weights. Dominant weights are in one-to-one correspondence with finite-dimensional irreps of $G$.}
\be
\label{eq:peirirule}
S \otimes V_\l &= \bigoplus_{\substack{\nu\in \mathrm{wts}(S) \\ \textrm{s.t. }\l+\nu\textrm{ is dominant}}} V_{\l+\nu}.
\ee
The spinor is a so-called {\it minuscule} representation, and (\ref{eq:peirirule}) is an instance of the ``Pieri rule for minuscule weights.'' The vector representation is {\it quasi-minuscule}, and its tensor product rule is slightly more complicated, but still multiplicity-free:
\be
\label{eq:peirirulevector}
\Box \otimes V_\l &= \bigoplus_{\substack{\nu\in \mathrm{wts}(\Box) \\ \textrm{s.t. }\l+\nu\textrm{ is dominant} \\ \textrm{ and }\nu\neq 0 \textrm{ or }\l_n \neq 0}} V_{\l+\nu}.
\ee
Here, $\l_n$ denotes the last component of $\l$, equal to the length of the $n$-th row of the Young diagram for $V_{\l}$.\footnote{As an example, consider the case $n=1$, corresponding to $\SO(3)$. We can parametrize $\l$ by the spin of the representation $\l=j$, which is either an integer or half integer. We have $\Box=V_1$, with $\mathrm{wts}(V_1)=\{-1,0,1\}$ and $S=V_{1/2}$ with  $\mathrm{wts}(V_{1/2})=\{-1/2,1/2\}$. The rule (\ref{eq:peirirulevector}) predicts:
\be
V_1 \otimes V_0 &= V_1 \nn\\
V_1 \otimes V_{1/2} &= V_{3/2} \oplus V_{1/2} \nn\\
V_1 \otimes V_{j} &= V_{j+1} \oplus V_{j} \oplus V_{j-1} \qquad j \geq 1.
\ee
In the first line, we used the rule $\nu\neq 0$ or $\l_n\neq 0$ to exclude the term $V_0$. These results are consistent with the usual addition rule for angular momenta.}

Given these rules, we can build up the tensor product $W_1\otimes \cdots \otimes W_k$ in steps:
\be
W_1 &= \bigoplus_{\nu_1} V_{\nu_1} && \textrm{s.t. } \{0,\nu_1\} \textrm{ is admissible} \\
W_1\otimes W_2 &= \bigoplus_{\nu_1,\nu_2} V_{\nu_1+\nu_2} && \textrm{s.t. } \{0,\nu_1,\nu_1+\nu_2\} \textrm{ is admissible} \\
W_1\otimes W_2 \otimes W_3 &= \bigoplus_{\nu_1,\nu_2,\nu_3} V_{\nu_1+\nu_2+\nu_3} && \textrm{s.t. } \{0,\nu_1,\nu_1+\nu_2,\nu_1+\nu_2+\nu_3\} \textrm{ is admissible}
\ee
where each $\nu_i$ is a weight of $W_i$. We call a path $\{\l_0,\l_1,\l_2,\dots\}$ in the weight lattice ``admissible'' if all of its elements $\l_i$ are dominant weights, and if $\l_i=\l_{i+1}$ implies $(\l_i)_n\neq 0$. (The latter requirement comes from the condition ``$\nu\neq 0$ or $\l_n\neq 0$'' in the tensor product rule (\ref{eq:peirirulevector}).) In general, the multiplicity of $V_\l$ in the tensor product $W_1\otimes \cdots \otimes W_k$ is equal to the number of admissible paths $\{0,\nu_1,\nu_1+\nu_2,\dots, \nu_1+\dots+\nu_k\}$ that start at 0 and end at $\lambda = \nu_1 + \cdots + \nu_k$.

To describe admissible paths more explicitly, let us set some conventions. We use the conventions
described in appendix~\ref{app:repth}, where the Cartan generators are $H=(iE_{1,2}, i E_{3,4}, \dots, i E_{2n-1,2n})$, where $E_{i,j}$ is an elementary
skew-symmetric matrix generating rotations in the $i$-$j$ plane. The eigenvalues
of $H$ take the form $\l=(\l_1,\dots,\l_n)$. The weight $\l$ is dominant if
it satisfies the inequalities $\l_1\geq \l_2 \geq \cdots \geq \l_n \geq 0$. It
is integral if the components $\lambda_i$ are either all integers
(corresponding to bosonic representations) or all half-integers (corresponding
to fermionic representations). When $\l$ is an integral dominant weight, the
components $(\l_1,\dots,\l_n)$ correspond to the lengths of the rows of the
Young diagram for the  highest-weight representation $V_\l$.

\begin{figure}[t]
\centering
\begin{tikzpicture}[x=2.3cm,y=2.3cm]

\fill[gray!12] (0,0) -- (3.6,0) -- (3.6,3.6) -- cycle;
\draw[gray!50,thick] (0,0) -- (3.6,3.6);

\draw[-{Latex[length=2.5mm]}] (-0.25,0) -- (3.5,0) node[right] {$\l_1$};
\draw[-{Latex[length=2.5mm]}] (0,-0.25) -- (0,3.5) node[above] {$\l_2$};
\foreach \x/\lab in {0.5/{\tfrac12},1/1,1.5/{\tfrac32},2/2,2.5/{\tfrac52},3/3}{
  \draw (\x,0.03) -- (\x,-0.03) node[below=1pt,font=\scriptsize] {$\lab$};
}
\foreach \y/\lab in {0.5/{\tfrac12},1/1,1.5/{\tfrac32},2/2,2.5/{\tfrac52},3/3}{
  \draw (0.03,\y) -- (-0.03,\y) node[left=1pt,font=\scriptsize] {$\lab$};
}

\draw[pathone,line width=1.3pt,-{Latex[length=2.3mm]}] (0.00000,0.00000) .. controls (0.38941,-0.05607) and (0.55607,0.11059) .. (0.50000,0.50000);
\draw[pathtwo,line width=1.3pt,-{Latex[length=2.3mm]}] (0.00000,0.00000) .. controls (0.33991,-0.00657) and (0.50657,0.16009) .. (0.50000,0.50000);
\draw[paththree,line width=1.3pt,-{Latex[length=2.3mm]}] (0.00000,0.00000) .. controls (0.29041,0.04292) and (0.45708,0.20959) .. (0.50000,0.50000);
\draw[pathfour,line width=1.3pt,-{Latex[length=2.3mm]}] (0.00000,0.00000) .. controls (0.24091,0.09242) and (0.40758,0.25909) .. (0.50000,0.50000);
\draw[pathsix,line width=1.3pt,-{Latex[length=2.3mm]}] (0.00000,0.00000) .. controls (0.14192,0.19142) and (0.30858,0.35808) .. (0.50000,0.50000);
\draw[pathseven,line width=1.3pt,-{Latex[length=2.3mm]}] (0.00000,0.00000) .. controls (0.09242,0.24091) and (0.25909,0.40758) .. (0.50000,0.50000);
\draw[patheight,line width=1.3pt,-{Latex[length=2.3mm]}] (0.00000,0.00000) .. controls (0.04292,0.29041) and (0.20959,0.45708) .. (0.50000,0.50000);
\draw[pathnine,line width=1.3pt,-{Latex[length=2.3mm]}] (0.00000,0.00000) .. controls (-0.00657,0.33991) and (0.16009,0.50657) .. (0.50000,0.50000);
\draw[pathnine,line width=1.3pt,-{Latex[length=2.3mm]}] (0.50000,0.50000) .. controls (0.11059,0.55607) and (-0.05607,0.38941) .. (0.00000,0.00000);
\draw[pathnine,line width=1.3pt,-{Latex[length=2.3mm]}] (0.00000,0.00000) -- (1.00000,0.00000);
\draw[pathsix,line width=1.3pt,-{Latex[length=2.3mm]}] (0.50000,0.50000) .. controls (0.61717,0.28384) and (0.78384,0.11717) .. (1.00000,0.00000);
\draw[pathseven,line width=1.3pt,-{Latex[length=2.3mm]}] (0.50000,0.50000) .. controls (0.66667,0.33333) and (0.83333,0.16667) .. (1.00000,0.00000);
\draw[patheight,line width=1.3pt,-{Latex[length=2.3mm]}] (0.50000,0.50000) .. controls (0.71616,0.38283) and (0.88283,0.21616) .. (1.00000,0.00000);
\draw[pathone,line width=1.3pt,-{Latex[length=2.3mm]}] (0.50000,0.50000) .. controls (0.76566,0.56767) and (0.93233,0.73434) .. (1.00000,1.00000);
\draw[pathtwo,line width=1.3pt,-{Latex[length=2.3mm]}] (0.50000,0.50000) .. controls (0.71616,0.61717) and (0.88283,0.78384) .. (1.00000,1.00000);
\draw[paththree,line width=1.3pt,-{Latex[length=2.3mm]}] (0.50000,0.50000) .. controls (0.66667,0.66667) and (0.83333,0.83333) .. (1.00000,1.00000);
\draw[pathfour,line width=1.3pt,-{Latex[length=2.3mm]}] (0.50000,0.50000) .. controls (0.61717,0.71616) and (0.78384,0.88283) .. (1.00000,1.00000);
\draw[pathfive,line width=1.3pt,-{Latex[length=2.3mm]}] (0.50000,0.50000) .. controls (0.56767,0.76566) and (0.73434,0.93233) .. (1.00000,1.00000);
\draw[pathfour,line width=1.3pt,-{Latex[length=2.3mm]}] (1.00000,1.00000) .. controls (1.03500,0.66667) and (1.03500,0.33333) .. (1.00000,0.00000);
\draw[patheight,line width=1.3pt,-{Latex[length=2.3mm]}] (1.00000,0.00000) .. controls (0.96500,0.33333) and (0.96500,0.66667) .. (1.00000,1.00000);
\draw[pathfour,line width=1.3pt,-{Latex[length=2.3mm]}] (1.00000,0.00000) .. controls (1.33333,-0.10500) and (1.66667,-0.10500) .. (2.00000,0.00000);
\draw[pathsix,line width=1.3pt,-{Latex[length=2.3mm]}] (1.00000,0.00000) .. controls (1.33333,-0.03500) and (1.66667,-0.03500) .. (2.00000,0.00000);
\draw[pathseven,line width=1.3pt,-{Latex[length=2.3mm]}] (1.00000,0.00000) .. controls (1.33333,0.03500) and (1.66667,0.03500) .. (2.00000,0.00000);
\draw[pathnine,line width=1.3pt,-{Latex[length=2.3mm]}] (1.00000,0.00000) .. controls (1.33333,0.10500) and (1.66667,0.10500) .. (2.00000,0.00000);
\draw[pathone,line width=1.3pt,-{Latex[length=2.3mm]}] (1.00000,1.00000) .. controls (1.33333,0.86000) and (1.66667,0.86000) .. (2.00000,1.00000);
\draw[pathtwo,line width=1.3pt,-{Latex[length=2.3mm]}] (1.00000,1.00000) .. controls (1.33333,0.93000) and (1.66667,0.93000) .. (2.00000,1.00000);
\draw[paththree,line width=1.3pt,-{Latex[length=2.3mm]}] (1.00000,1.00000) .. controls (1.33333,1.00000) and (1.66667,1.00000) .. (2.00000,1.00000);
\draw[pathfive,line width=1.3pt,-{Latex[length=2.3mm]}] (1.00000,1.00000) .. controls (1.33333,1.07000) and (1.66667,1.07000) .. (2.00000,1.00000);
\draw[patheight,line width=1.3pt,-{Latex[length=2.3mm]}] (1.00000,1.00000) .. controls (1.33333,1.14000) and (1.66667,1.14000) .. (2.00000,1.00000);
\draw[pathtwo,line width=1.3pt,-{Latex[length=2.3mm]}] (2.00000,1.00000) .. controls (2.03500,0.66667) and (2.03500,0.33333) .. (2.00000,0.00000);
\draw[pathseven,line width=1.3pt,-{Latex[length=2.3mm]}] (2.00000,0.00000) .. controls (1.96500,0.33333) and (1.96500,0.66667) .. (2.00000,1.00000);
\draw[pathtwo,line width=1.3pt,-{Latex[length=2.3mm]}] (2.00000,0.00000) .. controls (2.21616,0.11717) and (2.38283,0.28384) .. (2.50000,0.50000);
\draw[pathfour,line width=1.3pt,-{Latex[length=2.3mm]}] (2.00000,0.00000) .. controls (2.16667,0.16667) and (2.33333,0.33333) .. (2.50000,0.50000);
\draw[pathnine,line width=1.3pt,-{Latex[length=2.3mm]}] (2.00000,0.00000) .. controls (2.11717,0.21616) and (2.28384,0.38283) .. (2.50000,0.50000);
\draw[pathsix,line width=1.3pt,-{Latex[length=2.3mm]}] (2.00000,0.00000) -- (3.00000,0.00000);
\draw[paththree,line width=1.3pt,-{Latex[length=2.3mm]}] (2.00000,1.00000) .. controls (2.09242,0.75909) and (2.25909,0.59242) .. (2.50000,0.50000);
\draw[pathfive,line width=1.3pt,-{Latex[length=2.3mm]}] (2.00000,1.00000) .. controls (2.14192,0.80858) and (2.30858,0.64192) .. (2.50000,0.50000);
\draw[pathseven,line width=1.3pt,-{Latex[length=2.3mm]}] (2.00000,1.00000) .. controls (2.19142,0.85808) and (2.35808,0.69142) .. (2.50000,0.50000);
\draw[patheight,line width=1.3pt,-{Latex[length=2.3mm]}] (2.00000,1.00000) .. controls (2.24091,0.90758) and (2.40758,0.74091) .. (2.50000,0.50000);
\draw[pathone,line width=1.3pt,-{Latex[length=2.3mm]}] (2.00000,1.00000) -- (3.00000,1.00000);
\draw[pathsix,line width=1.3pt,-{Latex[length=2.3mm]}] (3.00000,0.00000) -- (2.50000,0.50000);
\draw[pathone,line width=1.3pt,-{Latex[length=2.3mm]}] (3.00000,1.00000) -- (2.50000,0.50000);
\draw[pathfive,line width=1.3pt,-{Latex[length=2.3mm]}] (1.00000,1.00000) .. controls (0.76000,1.40000) and (1.24000,1.40000) .. (1.00000,1.00000);
\draw[paththree,line width=1.3pt,-{Latex[length=2.3mm]}] (2.00000,1.00000) .. controls (1.76000,1.40000) and (2.24000,1.40000) .. (2.00000,1.00000);

\foreach \i in {0,...,3}{
  \foreach \j in {0,...,3}{
    \fill[black] (\i,\j) circle (0.035);
  }
}
\foreach \i in {0,...,3}{
  \foreach \j in {0,...,3}{
    \fill[black] (\i+0.5,\j+0.5) circle (0.035);
  }
}

\node[below left=1pt,font=\small] at (0,0) {$0$};

\end{tikzpicture}
\caption{\label{fig:weightpath-example}
The 9 admissible weight paths from $0$ to $(\tfrac52,\tfrac12)$ for the sequence
$W_1\otimes\cdots\otimes W_5=S\otimes S \otimes \Box\otimes \Box \otimes S$,
plotted in the $(\l_1,\l_2)$ weight lattice. The shaded region is the dominant
Weyl chamber $\l_1\geq \l_2\geq 0$. Where several paths traverse the same
segment of the lattice, the curves are fanned out slightly to distinguish them.
The small loops at $(1,1)$ and $(2,1)$ indicate steps with $\nu=0$. Recall that $\nu=0$ loops can only occur at locations where $\l_2$ is nonzero. Figure
created with Claude Opus 5.}
\end{figure}
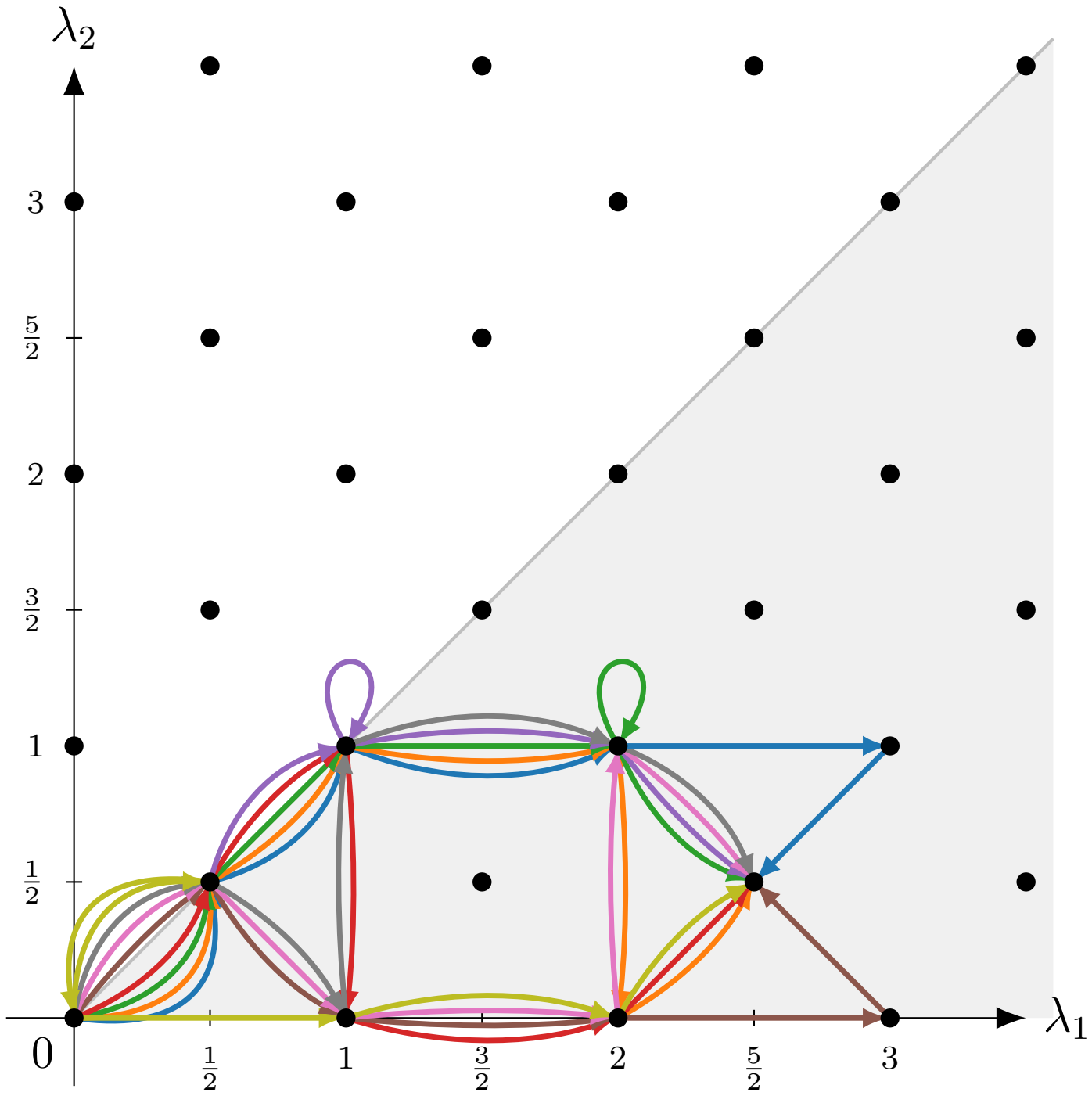

As a concrete example of admissible paths, consider the case $n=2$ (corresponding to the group $\SO(5)$) and consider the tensor product $W_1\otimes\cdots\otimes W_5 = S\otimes S \otimes
\Box\otimes \Box \otimes S$. In figure~\ref{fig:weightpath-example}, we show all
admissible paths between the trivial representation and the representation
$(\tfrac{5}{2},\tfrac{1}{2})$ for this sequence of $W_i$'s. There are 9 admissible paths,
matching the multiplicity of $V_{(5/2,1/2)}$ in $S\otimes S \otimes \Box\otimes
\Box \otimes S$.

Admissible paths don't just give a counting of multiplicities --- they also determine an explicit map $V_\l\to W_1\otimes \cdots \otimes W_k$, up to scale. The idea is as follows. Fix an admissible path $\{0,\nu_1,\nu_1+\nu_2,\dots, \nu_1+\dots+\nu_k\}$. For each $j=1,\dots,k$, let $\Phi_j$ be a nontrivial $G$-homomorphism taking
\be
\Phi_j : V_{\nu_1+\dots+\nu_j} &\to V_{\nu_1+\dots+\nu_{j-1}} \otimes W_j,
\ee
which we will call an ``intertwiner.''
Because the tensor product on the right hand side is multiplicity-free, $\Phi_j$ is unique up to scale. We can build up the desired map from successive compositions of intertwiners:
\be
\Phi_k : V_\l &\to V_{\l-\nu_k} \otimes W_k \nn\\
(\Phi_{k-1}\otimes 1)\Phi_k : V_\l &\to V_{\l-\nu_k-\nu_{k-1}} \otimes W_{k-1} \otimes W_k \nn\\
\vdots & \nn\\
(\Phi_1 \otimes 1 \otimes \cdots \otimes 1) \cdots (\Phi_{k-1} \otimes 1) \Phi_k : V_\l &\to V_0 \otimes W_1 \otimes \cdots \otimes W_k,
\ee
where $V_0=\C$ is the trivial representation.

These compositions are precisely comb channel blocks. Specifically, if each $\Phi_j$ corresponds to a tensor
\be
\Phi_j(e_{a_j}) &= (\Phi_{j}){}^{a_{j-1}i_j}{}_{a_j} e_{a_{j-1}} \otimes e_{i_j},
\ee
then their composition is
\be
(\Phi_1 \otimes 1 \otimes \cdots \otimes 1) \cdots (\Phi_{k-1} \otimes 1) \Phi_k(e_{a_k})
&=(\Phi_1)^{a_0 i_1}{}_{a_1} (\Phi_2)^{a_1 i_2}{}_{a_2} \cdots (\Phi_k)^{a_{k-1} i_k}{}_{a_k} e_{a_0} \otimes e_{i_1} \otimes \cdots \otimes e_{i_k},
\ee
whose coefficients are precisely the comb channel block (\ref{eq:combchannelblock}). Our observations about tensor product multiplicities imply that each three-point tensor $\Phi_j$ exists and is unique up to scale, as long as $\{0,\nu_1,\nu_1+\nu_2,\dots, \nu_1+\dots+\nu_k\}$ is an admissible path.

\subsection{Explicit intertwiners}

When we build invariant tensors from intertwiners $\Phi_j$ in this way, most questions about invariant tensors become questions about the ``algebra" of intertwiners. It turns out that one can compute this algebra in a simple way for generic $\l$, and later specialize $\l$ as needed. The construction and properties of intertwiners with generic $\l$ are described in \cite{etingof2000lecturesdynamicalyangbaxterequations}.\footnote{Weight shifting operators \cite{Karateev:2017jgd} are equivalent to intertwiners from \cite{etingof2000lecturesdynamicalyangbaxterequations}, expressed as differential operators. The construction in this section grew from thinking about creating $\SO(9)$ blocks using weight-shifting operators.} Let us review that discussion.

Since we take $\l$ to be generic, the appropriate setting is to consider the Verma module $M_\l$ with highest weight $\l$. Recall that a Verma module is constructed by starting with a highest weight vector $x_\l$ with weight $\l$ and acting with arbitrary combinations of ``lowering operators" $e_{-\a}$, where $\a$ are positive roots. The highest weight vector is killed by all raising operators $e_\a$. We sometimes refer to $x_\l$ as the ``primary'' state, and $e_{-\a_1} \cdots e_{-\a_k} x_\l$ as descendants.  When $\l$ is a dominant integral weight, the finite dimensional representation $V_\l$ is obtained by quotienting $M_\l$ by its maximal submodule.

Let $W$ be a finite-dimensional representation. A weight vector $w \in W$ is a simultaneous eigenvector of the Cartan subalgebra $\mathfrak{h}$, whose weight we denote $\wt(w)$. Given a weight vector $w\in W$, we can construct an intertwiner 
\be
\Phi^w_\l : M_\l \to M_{\l-\mathrm{wt}(w)} \otimes W
\ee
as follows. Any such intertwiner is determined by the image of $x_\l$, since the images of other states can be obtained by acting with lowering operators. The image of $x_\l$ must be primary, since $x_\l$ is primary. We claim there is a unique primary state of the form
\be
\label{eq:ourprimarystate}
x_{\l-\mathrm{wt}(w)} \otimes w + \sum (\textrm{lowering operators}) x_{\l-\mathrm{wt}(w)} \otimes (\textrm{raising operators}) w.
\ee
To determine it, we impose that the ansatz (\ref{eq:ourprimarystate}) must be killed by $e_\a\otimes 1 + 1\otimes e_{\a}$ for all positive roots $\a$. This gives equations for coefficients in the sum that determine them uniquely as rational functions of the components of $\l$. Note that the sum is finite because a sufficiently large number of raising operators acting on $w$ gives 0, since $w$ lives in a finite-dimensional representation. The intertwiner $\Phi^w_\l$ is defined to map $x_\l$ to the primary (\ref{eq:ourprimarystate}).

It is helpful to think of an intertwiner as an operator that maps between ``states'' in Verma modules. Given an intertwiner $\Phi:M_\l\to M_\mu\otimes W$, we define its ``expectation value'' $\<\Phi\>\in W$ as the coefficient of the primary state $x_\mu$ in $\Phi(x_\l)$:
\be
\label{eq:expectationvaluedef}
\Phi(x_\l) &= x_\mu\otimes \<\Phi\> + (\textrm{descendants of $x_\mu$}).
\ee
We also write this as $\<\Phi\>=\<\mu|\Phi|\l\>$, where $|\l\>=x_\l$ and $\<\mu|$ is the dual vector that returns the coefficient of $x_\mu$. Comparing with (\ref{eq:ourprimarystate}), we have $\<\Phi_\l^w\>=w$. The uniqueness of the primary state (\ref{eq:ourprimarystate}) implies that, for generic $\l$, an intertwiner is completely determined by its expectation value: $\Phi=\Phi_\l^{\<\Phi\>}$. (Here, we extend the definition of $\Phi^w_\l$ by linearity to the case where $w$ is a linear combination of weight vectors with the same weight.)

As an example, the intertwiners for the vector representation of $B_1=\SO(3)$ are given by
\be
\Phi_\l^{v_1}(x_\l) &= x_{\l-1} \otimes v_1, \\
\Phi_\l^{v_0}(x_\l) &= x_\l \otimes v_0 - \frac{1}{2\l} e_{-1} x_\l \otimes v_1, \label{eq:e0intertwiner} \\
\Phi_\l^{v_{\bar 1}}(x_\l) &= x_{\l+1}\otimes v_{\bar 1} +\frac{1}{\l+1} e_{-1} x_{\l+1} \otimes v_{0} -\frac{1}{2(\l+1)(2\l+1)}e_{-1}^2 x_{\l+1} \otimes v_1.
\ee
Here, $v_1,v_0,v_{\bar{1}}$ are weight vectors with weights $1,0,-1$, respectively, and $e_{-1}$ is the lowering operator in the Lie algebra (with weight $-1$). Each expression satisfies 
\be
(e_{1} \otimes 1 + 1\otimes e_{1})\Phi_\l^{w}(x_\l) = 0,
\ee
as can be checked by explicit calculation.

Given an intertwiner for Verma modules $M_\l$, we can try to obtain an intertwiner for finite dimensional modules $V_\mu$ in a simple way. Again, it suffices to specify the image of the highest weight state in $V_\mu$. We take it to be (\ref{eq:ourprimarystate}), where we set $\l=\mu$ and ``reinterpret'' the expression inside $V_{\mu-\mathrm{wt}(w)}\otimes W$. In other words, we quotient out by terms of the form $y \otimes v$ where $y$ lies in the maximal submodule of $M_{\mu-\mathrm{wt} (w)}$. The resulting expression will still be primary, and thus determines a $G$-invariant map $V_\mu \to V_{\mu-\mathrm{wt}(w)} \otimes W$. A subtlety that could arise is that $\Phi_\l^w(x_\l)$ could have a pole when $\l=\mu$. When this happens, the desired intertwiner between finite dimensional modules does not exist. As an example, consider the intertwiner $\Phi^{v_0}_\l$ in (\ref{eq:e0intertwiner}). If we set $\l$ to a nonzero dominant weight $\mu\neq 0$, we obtain a well-defined map $V_\mu \to  V_\mu \otimes \Box$. However, if we try to set $\l=0$, we encounter a pole, so we do not obtain a map $V_0 \to V_0 \otimes \Box$. This is consistent with the condition ``$\nu\neq 0$ or $\l_n\neq 0$'' in the tensor product rule (\ref{eq:peirirulevector}). We see that poles in intertwiners are associated with failures of admissibility. We will return to this observation in appendix~\ref{app:unfusing}.

We can now be more concrete about the ``admissible path'' basis of tensors discussed in the previous section. For each admissible path $\{0,\nu_1,\dots,\nu_1+\dots+\nu_k\}$, we choose weight vectors $w_i \in W_i$ with weights $\mathrm{wt}(w_i)=\nu_i$. This choice is unique up to scale because each weight space in the vector and spinor representations is one-dimensional. We call the collection $w_1,\dots,w_k$ an ``admissible chain."  Then we set $\Phi_i=\Phi_{\nu_1+\dots+\nu_i}^{w_i}$, reinterpreted as acting on the finite-dimensional module $V_{\nu_1+\dots+\nu_i}$. In the language of \cite{Karateev:2017jgd}, we are writing the comb channel block as a composition of weight-shifting operators associated to the representations $W_1,\dots,W_k$.

\begin{figure}
\centering
\begin{tikzpicture}[
  >=Latex,
  thick,
  main/.style={-Latex},
  vtx/.style={
    circle,
    draw,
    minimum size=8mm,
    inner sep=1pt,
    font=\scriptsize
    },
  lab/.style={font=\small},
  ext/.style={-Latex}
]

\coordinate (R) at (0,0);

\def\dx{2.2}  %
\node[vtx] (wk)  at (-1*\dx,0) {$w_k$};
\node[vtx] (wk1) at (-2*\dx,0) {$w_{k-1}$};
\node        (dots) at (-3*\dx,0) {$\cdots$};
\node[vtx] (w2)  at (-4*\dx,0) {$w_2$};
\node[vtx] (w1)  at (-5*\dx,0) {$w_1$};

\draw[main] (R) -- (wk.east) node[midway,below,lab] {$\lambda$};

\draw[main] (wk.west)  -- (wk1.east) node[midway,below,lab] {$\lambda-\nu_k$};
\draw[main] (wk1.west) -- (dots.east);
\draw[main] (dots.west) -- (w2.east) node[midway,below,lab] {$\nu_1+\nu_2$};
\draw[main] (w2.west)  -- (w1.east);
\draw[main] (w2.west) -- (w1.east) node[midway,below,lab] {$\nu_1$};

\draw[ext] (wk.north)  -- ++(0,1.4) node[above,lab] {$k$};
\draw[ext] (wk1.north) -- ++(0,1.4) node[above,lab] {$k-1$};
\draw[ext] (w2.north)  -- ++(0,1.4) node[above,lab] {$2$};
\draw[ext] (w1.north)  -- ++(0,1.4) node[above,lab] {$1$};

\end{tikzpicture}
\caption{\label{fig:weightpath}Graphical notation for a comb channel block $[w_1,\dots,w_k]$. We draw an arrow incoming from the right with label $\l=\nu_1+\dots+\nu_k$ representing the ``incoming'' representation $V_\l$. Circular nodes with labels $w_i$ and outgoing arrows represent the intertwiners $\Phi^{w_i}_{\nu_1+\dots+\nu_i}$. We have omitted an outgoing arrow on the left corresponding to the trivial representation.}
\end{figure}
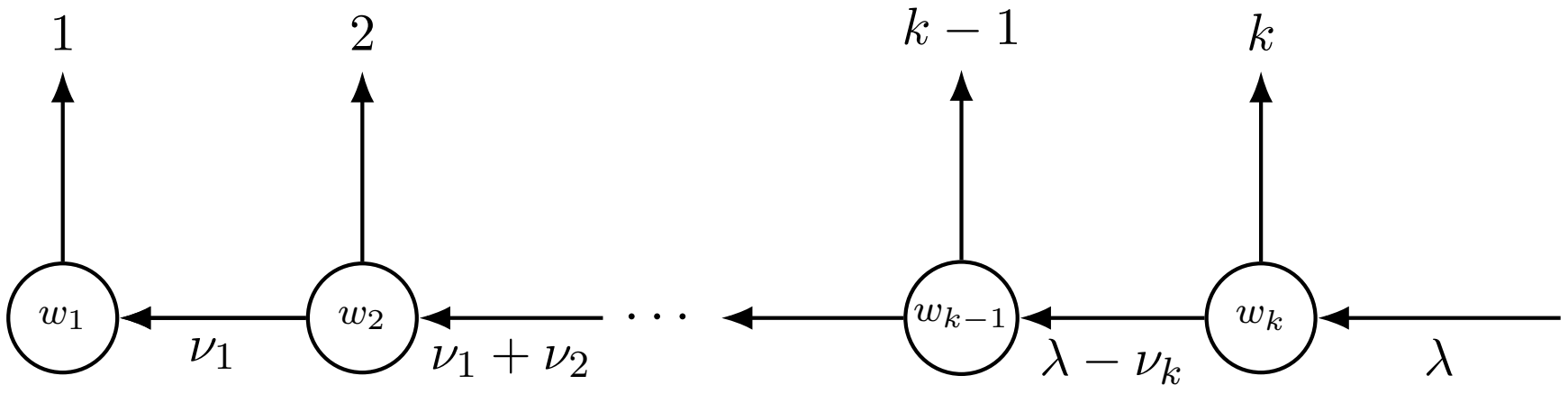

In more detail, let us denote a composition of intertwiners acting on $M_\l$ by
\be
\Phi^{w_1,\dots,w_k}_\l &\equiv (\Phi^{w_1}_{\l-\wt(w_2)-\dots-\wt(w_k)} \otimes 1 \cdots \otimes 1) \cdots (\Phi^{w_{k-1}}_{\l-\wt(w_k)} \otimes 1) \Phi^{w_k}_\l  \nn\\
\Phi^{w_1,\dots,w_k}_\l &: M_\l \to M_{\l-\wt(w_1)-\dots -\wt(w_k)} \otimes W_1 \otimes \cdots \otimes W_k.
\ee
The comb channel block $[w_1,\dots,w_k]$ corresponding to an admissible chain is given by setting $\l=\nu_1+\dots+\nu_k$ where $\nu_i=\wt(w_i)$ and ``reinterpreting''  $\Phi^{w_1,\dots,w_k}_{\nu_1+\dots+\nu_k}$ as a map between finite dimensional representations:
\be
[w_1,\dots,w_k] &\equiv \Phi^{w_1,\dots,w_k}_{\nu_1+\dots+\nu_k} \ :\   V_{\nu_1+\dots+\nu_k} \ \to\  W_1 \otimes \cdots \otimes W_k.
\ee
As long as the chain is admissible, we won't encounter poles at $\l=\nu_1+\dots+\nu_k$, and the resulting map will be well-defined (see appendix~\ref{app:unfusing}). The components of $[w_1,\dots,w_k]$ are given by
\be
[w_1,\dots,w_k]^{i_1\cdots i_k}{}_a &= (\Phi_1)^{a_0 i_1}{}_{a_1} (\Phi_2)^{a_1 i_2}{}_{a_2} \cdots (\Phi_k)^{a_{k-1} i_k}{}_{a},
\ee
where $\Phi_j=\Phi_{\nu_1+\dots+\nu_j}^{w_j}$. We give a graphical representation of $[w_1,\dots,w_k]$ in figure~\ref{fig:weightpath}. 

An important special case occurs when the weights of an admissible chain sum to zero: $\nu_1+\dots+\nu_k=0$. In this case, $[w_1,\dots,w_k]$ is an invariant tensor in $W_1\otimes \cdots \otimes W_k$, and when writing its components $[w_1,\dots,w_k]^{i_1\cdots i_k}$ we can omit the index $a$ for $V_0$.

\subsubsection{Operators and notation}

With this technology, a color adjoint operator $\cO$ in the $R$-symmetry representation $V_\l^*$ is specified by a string of letters $S=L_1\cdots L_k$ in representations $W_1^*,\dots,W_k^*$, and an admissible chain $c=[w_1,\dots,w_k]$. Explicitly, we define the operator by
\be
(S^c)_a = ((L_1\cdots L_k)^{[w_1,\dots, w_k]})_a &\equiv [w_1,\dots,w_k]^{i_1\cdots i_k}{}_a L_{1i_1} \cdots L_{k i_k},
\ee
where $\l=\wt(w_1)+\dots \wt (w_k)$. We can also think of $S^c$ as a composition of maps
\be
S^c = (L_1\cdots L_k)^{[w_1,\dots, w_k]} &= (1\otimes L_1)\Phi_{\nu_1}^{w_1} \cdots (1\otimes L_k) \Phi_{\nu_1+\dots+\nu_k}^{w_k},
\ee
where $L_j = L_{j i_j} e^{i_j}$, with $e^{i_j}$ a basis for $W_j^*$.

For brevity, we often replace weight vectors by their labels. For example, in the conventions described in appendix~\ref{app:repth}, the vector representation of $\SO(9)$ has weight vectors $v_0,v_1,v_{\bar 1}, \dots, v_4,v_{\bar 4}$. We write simply $X^{[j]}$ instead of $X^{[v_j]}$. Similarly, the spinor representation has weight vectors $s_1,\dots,s_{16}$, and we write $\psi^{[j]}$ instead of $\psi^{[s_j]}$.

\subsection{Fusion and the algebra of intertwiners}

Let $W,V$ be finite-dimensional representations (not necessarily spinors or vectors) with weight vectors $w,v$, and consider the composition of their corresponding intertwiners:
\be
\Phi^{w,v}_\l &: M_\l \xrightarrow{\Phi_\l^v} M_{\l-\mathrm{wt}(v)}\otimes V \xrightarrow{\Phi_{\l-\mathrm{wt}(v)}^w\otimes 1} M_{\l-\mathrm{wt}(w)-\mathrm{wt}(v)} \otimes W \otimes V.
\ee
The composition $\Phi_\l^{w,v}$ is an intertwiner for $W\otimes V$, and thus we must be able to write it in the form $\Phi_{\l}^u$, where $u$ is a weight vector of $W\otimes V$ with weight $\mathrm{wt}(u)=\mathrm{wt}(w)+\mathrm{wt}(v)$. As explained above, $u$ is given by the expectation value $u=\<\Phi_\l^{w,v}\>$. The assignment $(w,v)\mto u$ is bilinear, and is called the {\it fusion} operator 
\be
\label{eq:fusionasexpectationvalue}
J_{WV}(\l)&: W\otimes V \to W\otimes V,\nn\\
J_{WV}(\l)(w\otimes v) &\equiv \<\Phi_\l^{w,v}\>.
\ee
In other words, we have
\be
\Phi^{w,v}_\l &= (\Phi_{\l-\mathrm{wt}(v)}^w \otimes 1) \Phi_\l^v = \Phi^{J_{WV}(\l)(w\otimes v)}_\l.
\ee
The fusion operator is actually $\mathfrak{h}$-linear, which means it is block diagonal in the weight spaces of $W\otimes V$.

The fusion operator can be computed efficiently as a function of $\l$ using the Arnaudon-Buffenoir-Ragoucy-Roche (ABRR) equation \cite{Arnaudon:1997hm}, described in  \cite{etingof2000lecturesdynamicalyangbaxterequations}, which is essentially a form of Casimir equation. We review this equation and its solution in section~\ref{sec:abrr} below. Practically, computing the fusion operator is much simpler than computing the intertwiners $\Phi_\l^v$ directly, or composing them. For example, one of the intertwiners for the spinor representation of $\SO(9)$ has about 500 terms. Composing two of these gives hundreds of thousands of terms. On the other hand, the corresponding fusion matrix has only a few entries and is determined easily from the ABRR equation.

As a concrete example, consider the case $n=4$ and $W=V=S$ (the spinor representation), and consider the weight $(1,1,0,0)$ that appears in the tensor product $S\otimes S$. The corresponding weight space has basis $\{s_{14}\otimes s_{10},s_{10} \otimes s_{14}, s_6 \otimes s_2, s_2 \otimes s_6\}$, where the $s_j$ are defined in appendix~\ref{app:repth}. The corresponding block of the fusion matrix is 
\be
J_{SS}(\l) &= \begin{pmatrix}
 1 & 0 & -\frac{1}{2 \lambda _4+1} & 0 \\
 -\frac{1}{\lambda _3-\lambda _4+1} & 1 & \frac{2 \lambda _4+3}{\left(2 \lambda _3+3\right) \left(2 \lambda _4+1\right)} & 0 \\
 0 & 0 & 1 & 0 \\
 \frac{\lambda _3-\lambda _4+2}{\left(2 \lambda _3+3\right) \left(\lambda _3-\lambda _4+1\right)} & -\frac{1}{2 \lambda _4+1} & -\frac{4 \lambda _4 \lambda _3+3 \lambda _3+7 \lambda _4+6}{\left(2 \lambda _3+3\right) \left(\lambda _3+\lambda _4+2\right) \left(2 \lambda _4+1\right)} & 1 \\
\end{pmatrix},
\ee
where $\l=(\l_1,\l_2,\l_3,\l_4)$.

\subsubsection{Review: the ABRR equation}
\label{sec:abrr}

Let us briefly review the ABRR equation and its solution. We normalize the invariant bilinear form on $\mathfrak{g}$ so that the Cartan generators $H=(H_1,\dots,H_n)$ of appendix~\ref{app:repth} are orthonormal, and we normalize root vectors so that $(e_\a,e_{-\a})=1$, which implies $[e_\a,e_{-\a}]=\a\.H$. The quadratic Casimir is
\be
\label{eq:casimirdef}
\mathrm{Cas} &= H\.H + \sum_{\a>0} (e_\a e_{-\a} + e_{-\a}e_\a) = H\.H + 2\rho\.H + 2\sum_{\a>0} e_{-\a} e_\a,
\ee
where the sums run over positive roots, and $\rho=\frac 1 2 \sum_{\a>0}\a$. From the second expression, we see that $\mathrm{Cas}$ acts on the Verma module $M_\l$ with eigenvalue $c(\l)=\l\.(\l+2\rho)$. Acting on a tensor product, we have
\be
\label{eq:casimircoproduct}
\De(\mathrm{Cas}) &= \mathrm{Cas}\otimes 1 + 1\otimes \mathrm{Cas} + 2 H\.\otimes H + 2\sum_{\a>0} (e_\a \otimes e_{-\a} + e_{-\a}\otimes e_\a),
\ee
where $H\.\otimes H=\sum_i H_i\otimes H_i$.

The ABRR equation states that the fusion operator satisfies
\be
\label{eq:abrr}
\left[J_{WV}(\l), 1\otimes \theta(\l)\right] &= \p{\sum_{\a>0} e_{-\a}\otimes e_\a} J_{WV}(\l),
\qquad
\theta(\l) \equiv (\l+\rho)\.H - \frac 1 2 H\.H,
\ee
where both sides are operators on $W\otimes V$. Note that $\theta(\l)$ is diagonal in a basis of weight vectors: acting on a vector with weight $\nu$, it has eigenvalue $\theta_\l(\nu)=(\l+\rho)\.\nu-\frac 1 2 \nu\.\nu$.

The ABRR equation (\ref{eq:abrr}) is a kind of Casimir equation. To derive it, recall from (\ref{eq:fusionasexpectationvalue}) that the fusion operator is the expectation value of a product of intertwiners:
\be
J_{WV}(\l)(w\otimes v) &= \<\Phi_\l^{w,v}\> = \<\mu|(\Phi^w_{\l-\wt(v)}\otimes 1)\Phi^v_\l |\l\>,\qquad \mu=\l-\wt(w)-\wt(v).
\ee
This is analogous to a four-point function, where the states exchanged between the two intertwiners live in the module $M_{\l-\wt(v)}$. As usual, we obtain a Casimir equation by inserting the Casimir between the two operators and evaluating the result in two ways. On one hand, the Casimir acts on the exchanged states with eigenvalue $c(\l-\wt(v))$, giving
\be
\label{eq:casimirone}
\<\mu|(\Phi^w_{\l-\wt(v)}\otimes 1)(\mathrm{Cas}\otimes 1)\Phi^v_\l |\l\> &= c(\l-\wt(v))\, J_{WV}(\l)(w\otimes v).
\ee
On the other hand, we can move the Casimir to the left using the intertwining property $\Phi^w\,\mathrm{Cas} = \De(\mathrm{Cas})\Phi^w$, together with (\ref{eq:casimircoproduct}). The result is a sum of terms acting on $M_\mu\otimes W$, which we evaluate as follows. The Casimir on $M_\mu$ gives $c(\mu)$. The Cartan generators acting on $\<\mu|$ give $\<\mu|H=\mu\<\mu|$. Lowering operators annihilate $\<\mu|$, since a descendant of $x_\mu$ created by a lowering operator has no overlap with the primary: $\<\mu|e_{-\a}=0$. Finally, raising operators acting on $\<\mu|$ can be moved to the right through both intertwiners, using the fact that $e_\a$ annihilates $|\l\>$:
\be
\<\mu|(e_\a\otimes 1\otimes 1)\Phi^{w,v}_\l|\l\> &= -(e_\a\otimes 1 + 1\otimes e_\a)\<\mu|\Phi^{w,v}_\l|\l\>.
\ee
Putting everything together, and using the second expression in (\ref{eq:casimirdef}) for the Casimir on $W$, we find
\be
\label{eq:casimirtwo}
&\<\mu|(\Phi^w_{\l-\wt(v)}\otimes 1)(\mathrm{Cas}\otimes 1)\Phi^v_\l |\l\> \nn\\
&= \p{c(\mu) + (H\.H+2\rho\.H + 2\mu\.H)\otimes 1 - 2\sum_{\a>0} e_{-\a}\otimes e_\a}J_{WV}(\l)(w\otimes v)\nn\\
&= \p{1\otimes c(\l-H) - 2\sum_{\a>0} e_{-\a}\otimes e_\a}J_{WV}(\l)(w\otimes v).
\ee
In the last line, we used that $\mu=\l-H\otimes 1-1\otimes H$ when acting on $J_{WV}(\l)(w\otimes v)$, since the fusion operator preserves the total weight. Equating (\ref{eq:casimirone}) and (\ref{eq:casimirtwo}), and noting that $c(\l-\wt(v))J_{WV}(\l)(w\otimes v) = J_{WV}(\l)(1\otimes c(\l-H))(w\otimes v)$, we obtain
\be
[J_{WV}(\l),1\otimes c(\l-H)] &= -2\p{\sum_{\a>0} e_{-\a}\otimes e_\a} J_{WV}(\l).
\ee
This is equivalent to (\ref{eq:abrr}), since $c(\l-H)=c(\l)-2\theta(\l)$.

The ABRR equation can be solved explicitly as follows. It follows from the form of the primary state (\ref{eq:ourprimarystate}) that the fusion operator is ``unitriangular'': $J_{WV}(\l)(w\otimes v)$ is equal to $w\otimes v$, plus terms $w'\otimes v'$ where $\wt(v')-\wt(v)=\wt(w)-\wt(w')$ is a nonzero sum of positive roots. The operator
\be
\cX &\equiv \sum_{\a>0} e_{-\a}\otimes e_\a
\ee
is strictly triangular in the same sense, and in particular it is nilpotent. Let us choose a basis of weight vectors $t_a=w_a\otimes v_a$ for $W\otimes V$, and write $J_{WV}(\l)t_b = \sum_a J_{ab}\, t_a$. Taking matrix elements of (\ref{eq:abrr}), we find
\be
\label{eq:abrrcomponents}
\p{\theta_\l(\wt(v_b))-\theta_\l(\wt(v_a))} J_{ab} &= (\cX J)_{ab}.
\ee
For $a\neq b$, we can solve for $J_{ab}$ by dividing by the prefactor on the left-hand side, which is nonzero for generic $\l$. Explicitly, if $\wt(v_a)=\wt(v_b)+\b$, the prefactor is $-(\l+\rho)\.\b + \wt(v_b)\.\b+\frac 1 2\b\.\b$, which is an affine-linear function of $\l$. Let us define a linear map $\cD_\l$ on matrices that performs this division for strictly triangular entries, and sets the other entries to zero:
\be
\cD_\l(A)_{ab} &\equiv \begin{cases}
\displaystyle\frac{A_{ab}}{\theta_\l(\wt(v_b))-\theta_\l(\wt(v_a))} & \textrm{if $\wt(v_a)-\wt(v_b)$ is a nonzero sum of positive roots,}\\
0 & \textrm{otherwise}.
\end{cases}
\ee
Then (\ref{eq:abrrcomponents}), together with the condition $J_{aa}=1$, is equivalent to
\be
\label{eq:abrrrecursion}
J_{WV}(\l) &= 1 + \cD_\l(\cX J_{WV}(\l)).
\ee
We can solve (\ref{eq:abrrrecursion}) by iteration, starting with $J^{(0)}=1$ and setting $J^{(k+1)}=1+\cD_\l(\cX J^{(k)})$. Because $\cX$ is nilpotent, this procedure terminates after a finite number of steps, yielding
\be
\label{eq:abrrsolution}
J_{WV}(\l) &= 1 + \cD_\l(\cX) + \cD_\l(\cX \cD_\l(\cX)) + \cD_\l(\cX\cD_\l(\cX\cD_\l(\cX))) + \dots.
\ee
Each term has entries that are higher in the triangular ordering than the previous one, so the number of nonzero terms in (\ref{eq:abrrsolution}) is bounded by the length of the longest chain of weights in $W\otimes V$. Since the fusion operator preserves weights, we can furthermore solve (\ref{eq:abrrrecursion}) independently in each weight space of $W\otimes V$. Note that the entries of $J_{WV}(\l)$ are manifestly rational functions of $\l$, whose denominators are products of affine-linear functions of $\l$.

In applications, we also need the inverse fusion operator $J_{WV}(\l)^{-1}$ (for example to compute the exchange operator below). Although we could obtain it by inverting (\ref{eq:abrrsolution}), it is more efficient to solve for it directly. Multiplying (\ref{eq:abrr}) on the left and right by $J_{WV}(\l)^{-1}$, we find that the inverse satisfies a similar equation, where $\cX$ acts on the right:
\be
[J_{WV}(\l)^{-1},1\otimes \theta(\l)] &= -J_{WV}(\l)^{-1} \cX.
\ee
Because $J_{WV}(\l)^{-1}$ is also unitriangular, we can solve this equation in the same way, by iterating
\be
J_{WV}(\l)^{-1} &= 1 - \cD_\l(J_{WV}(\l)^{-1}\cX).
\ee

\subsubsection{Swapping indices}

The fusion matrix tells us essentially everything we need to know about the ``algebra'' of intertwiners. For example, an important operation is exchanging tensor factors, e.g. $P:W\otimes V \to V\otimes W$, where $P:x\otimes y\mto y\otimes x$. This operation is trivial after fusion because it simply acts on the weight vectors in the superscript:
\be
(1\otimes P)\Phi^{w,v}_\l &= (1\otimes P) \Phi^{J_{WV}(\l)(w\otimes v)}_\l = \Phi_\l^{P J_{WV}(\l)(w\otimes v)}.
\ee
To rewrite this result in terms of a composition $\Phi^{v,w}_\l$, we just need to ``un-fuse" with the inverse fusion matrix $J_{VW}(\l)^{-1}$. In more detail, let us define the ``exchange operator'' $R_{VW}(\l)$ by\footnote{Our definition is slightly different from \cite{etingof2000lecturesdynamicalyangbaxterequations}, which defines $R$ as a map from $V\otimes W\to V\otimes W$, as opposed to a map from $W\otimes V\to V\otimes W$.}
\be
R_{VW}(\l) \equiv J_{VW}(\l)^{-1} P J_{WV}(\l) \ :\ W\otimes V \to V \otimes W.
\ee
Let $e_a, f_b$ be weight bases for $V,W$ respectively. We can express the action of $R_{VW}(\l)$ in this basis:
\be
R_{VW}(\l)(w\otimes v) &= \sum_{a,b} R_{VW}(\l)(w\otimes v)_{ab} \,e_a \otimes f_b.
\ee
Putting everything together, we find
\be
(1\otimes P) \Phi_\l^{w,v} &= \sum_{a,b} R_{VW}(\l)(w\otimes v)_{ab}  \Phi_\l^{e_a,f_b}.
\ee
Note that $R_{VW}(\l)$ is $\mathfrak{h}$-linear like $J_{WV}(\l)$ and $J_{VW}(\l)$, so it is block-diagonal in the weight spaces of $W\otimes V$ and $V\otimes W$. This is necessary for consistency of the above equation, since we must have $\l-\mathrm{wt}(w)-\mathrm{wt}(v) = \l-\mathrm{wt}(e_a)-\mathrm{wt}(f_b)$. %

Concretely, the exchange operator allows us to swap adjacent indices in a comb channel block:
\be
\label{eq:swapindices}
&[u_1,\dots,w,v,\dots,u_k]^{i_1\cdots i_j i_{j+1} \cdots i_k}{}_c  \nn\\
&= R_{VW}(\l)(w \otimes v)_{ab}|_{\l=\wt(u_1) + \cdots +\wt(w)+\wt(v)} [u_1,\cdots,e_a,f_b,\cdots,u_k]^{i_1\cdots i_{j+1} i_j \cdots i_k}{}_c.
\ee
There is an important subtlety in applying (\ref{eq:swapindices}), and more generally whenever we ``un-fuse'' using an inverse fusion matrix. The exchange operator $R_{VW}(\l)$ is computed for generic $\l$, where the sum over $a,b$ runs over all pairs of weight vectors with the appropriate total weight. However, when we specialize $\l$ to a dominant integral weight in order to obtain a relation between comb channel blocks for finite-dimensional representations, some of the pairs $(e_a,f_b)$ do not correspond to admissible chains, and their coefficients can even have poles. The correct prescription is to discard all terms where the chain $[u_1,\dots,e_a,f_b,\dots,u_k]$ is not admissible, and evaluate the coefficients of the remaining terms at the desired value of $\l$. Note that it is not correct to simply evaluate all the coefficients and keep those that are finite: the coefficient of an inadmissible chain can be finite and nonzero. We explain and prove this prescription in appendix~\ref{app:unfusing}.

By repeatedly applying (\ref{eq:swapindices}), we can perform arbitrary index permutations, re-expressing the result back in the basis of comb channel blocks.

As an example, consider the space of $\SO(9)$ invariants built from four vectors. This space is spanned by three admissible chains $[1,\bar 1,1,\bar 1], [1,2,\bar 2, \bar 1], [1,1,\bar 1, \bar 1]$, where we use the shorthand where a weight vector is denoted by its label $v_i\to i$. By summing the first two weights in each chain, we see that these correspond respectively to exchanges of the singlet, rank-2 antisymmetric, and rank-2 symmetric representations in the intermediate channel. Starting, for example, with the singlet exchange block $[1,\bar 1, 1,\bar 1]$, we can repeatedly apply (\ref{eq:swapindices}) to swap the first index to the end:
\be
[1,\bar 1,1,\bar 1]^{ijkl} &= [1,\bar 1,1,\bar 1]^{jikl} \nn\\
&= \frac{1}{9} [1,\bar 1,1,\bar 1]^{jkil} + [1,1,\bar 1,\bar 1]^{jkil} - \frac 1 2 [1,2,\bar 2, \bar 1]^{jkil} \nn\\
&= \frac{1}{9} [1,\bar 1,1,\bar 1]^{jkli} + [1,1,\bar 1,\bar 1]^{jkli} + \frac 1 2 [1,2,\bar 2, \bar 1]^{jkli}.
\ee 
As an application, this implies the cyclicity relation
\be
\tr (XXXX)^{[1,\bar 1,1,\bar 1]} &= \frac 1 9 \tr(XXXX)^{[1,\bar 1,1,\bar 1]} + \tr(XXXX)^{[1, 1,\bar 1,\bar 1]} + \frac 1 2 \tr(XXXX)^{[1,2,\bar 2,\bar 1]}.
\ee

\subsubsection{Acting with $\G$ matrices}

Another important operation is acting on comb channel blocks with external tensors, for example $\G$ matrices. We can think of $\G^I{}^{\a}{}_{\b}$ as a map
\be
\G : S &\to \Box \otimes S.
\ee
Acting on an external leg associated with an intertwiner $\Phi_\l^s$ (where $s\in S$ is a weight vector of the spinor representation) is the same as acting on the weight vector $s$ itself. This gives $\Phi_\l^{\G(s)}$, which is an intertwiner for $\Box \otimes S$. Acting with the inverse fusion matrix then turns this into a product of intertwiners for $\Box$ and $S$, giving back a comb channel block, where the original spinor site has been replaced by a pair of vector and spinor sites. In detail, let
\be
J_{\Box S}(\l)^{-1}(\G(s)) &= M(\l)(s)_{ab} v_a \otimes s_b.
\ee
Then we have
\be
\Phi_\l^{\G(s)} &= M(\l)(s)_{ab} \Phi^{v_a,s_b}_\l.
\ee
Applying this result to a comb channel block, we find
\be
\G^{I \a}{}_\b[u_1,\dots,s,\dots,u_k]^{i_1\cdots \b \cdots i_k} &= M(\l)(s)_{ab}|_{\l=\wt(u_1)+\cdots + \wt(s)} [u_1,\dots,v_a,s_b,\dots,u_k]^{i_1\cdots I \a \cdots i_k}.
\ee

As in the case of swapping indices, when we specialize $\l$ to a dominant integral weight, we must discard terms on the right-hand side that do not correspond to admissible chains, see appendix~\ref{app:unfusing}. We can act with $\G$ on a vector index in a similar way, obtaining a linear combination of comb channel blocks where the vector index has been replaced by a pair of spinor indices.

\subsubsection{Contracting indices}

Another important operation is that of contracting indices of comb channel blocks using a $G$-invariant bilinear form $B:W\otimes W\to \C$. By permuting indices, we can assume that the contracted indices are adjacent. We can then apply fusion to obtain an intertwiner associated with $W\otimes W$, and act with $B$ on the corresponding weight vectors to obtain an intertwiner associated to the trivial representation $\C$:
\be
(1\otimes B) \Phi_\l^{w_1,w_2} &= (1\otimes B) \Phi_\l^{J_{WW}(\l)(w_1\otimes w_2)} = \Phi_\l^{B J_{WW}(\l) (w_1\otimes w_2)}.
\ee
The right-hand side is simply multiplication by the scalar $B J_{WW}(\l) (w_1\otimes w_2)\in \C$. Applying this result inside a comb channel block, we find
\be
\label{eq:contraction}
B_{ij} [u_1,\dots,w_1,w_2,\dots,u_k]^{i_1\cdots ij\cdots i_k} &= B J_{WW}(\l)(w_1\otimes w_2)|_{\l=\wt(u_1)+\dots+\wt(w_1)+\wt(w_2)} [u_1,\dots,u_k]^{i_1\cdots i_k},
\ee
where $B_{ij}=B(e_i,e_j)$ is the matrix of inner products associated to $B$. Note in particular, that the right-hand side vanishes unless $\wt(w_1)+\wt(w_2)=0$, since $B J_{WW}(\l)(w_1\otimes w_2)$ is an element of the trivial representation with weight $\wt(w_1)+\wt(w_2)$.

\subsubsection{Inner products}

For bootstrap applications, we would like to study operator inner products $\<\tr(\cO_{2b}\cO_{1}^{a\dag} )\>$. If $\cO_1,\cO_2$ transform in different irreps of $\SO(9)$, this inner product vanishes. Assuming instead that $\cO_1,\cO_2$ transform in the same irrep $V_\l$, the $R$-symmetry structure of this inner product is fixed to be proportional to the identity matrix $\de^a_b$. Thus, without loss of generality, we can contract with $\de^b_a$ and study expectation values of the $R$-symmetry singlets
\be
\label{eq:contractedoperator}
\tr(\cO_{2a}\cO_1^{a\dag} ).
\ee

Hermitian conjugation acts in a natural way on admissible chains. Note that both the vector and spinor representations of $G=\SO(9)$ are real. Thus, they each admit an anti-linear $G$-invariant involution, which we denote by $v\mto \bar v$. Hermitian conjugation acts on $c=[w_1,\dots,w_k]$ by reversing the list of weight vectors, and acting on each with this anti-linear involution:
\be
\bar c = [\bar w_k, \dots, \bar w_1].
\ee
Note that the conjugation map $w\to \bar w$ reverses the weight of a weight vector. Thus, $\bar c$ is in general {\it not\/} an admissible chain by itself.

Suppose that $\cO_1=S_1^{c_1}$, where $S_1$ is a string of letters and $c_1$ is an admissible chain of weight vectors. Similarly, suppose $\cO_2=S_2^{c_2}$. Then we have
\be
\label{eq:howtotakeanorm}
(S_2^{c_2})_a (S_1^{c_1})^{a\dag} = (-1)^{p_1} (S_2 \bar S_1)^{c_2 \bar c_1}
\ee
where $\bar S_1$ denotes the reverse of $S_1$, and $p_1$ is the number of $\cP$ letters inside $S_1$.  Note that $c_2 \bar c_1$ is an admissible chain from the trivial representation to itself --- i.e.\ an invariant tensor. Thus, the comb channel basis makes it trivial to pair blocks to obtain invariant tensors.

As an example, consider the operator $X^{[1]}$, in the vector representation of $G$. Its inner product with itself is obtained by concatenating the chain $[1]$ with its conjugate $[\bar 1]$:
\be
X^{[1]}\.(X^{[1]})^\dag = (XX)^{[1\bar 1]}.
\ee
Note that $[1,\bar 1]$ is an admissible chain from the trivial representation to itself.

Let us write this operator in more conventional notation. It is instructive to compose the corresponding intertwiners using the fusion matrix, first with generic $\l$:
\be
\Phi^{v_1,v_{\bar 1}}_\l &= \Phi^{v_1}_{\l - \wt(v_{\bar 1})} \Phi^{v_{\bar 1}}_\l = \Phi_\l^{J_{\Box \Box}(\l)(v_1\otimes v_{\bar 1})},
\ee
where
\be
J_{\Box \Box}(\l)(v_1\otimes v_{\bar 1}) &= v_1\otimes v_{\bar 1} + \frac{1}{1+\l_1-\l_2}v_2\otimes v_{\bar 2} +
\frac{(\lambda_1-\lambda_2+2)}{(\lambda_1-\lambda_2+1) (\lambda_1-\lambda_3+2)} v_3 \otimes v_{\bar 3} + \dots.
\ee
Setting $\l=0$, we find that $[1,\bar 1]$ is the tensor
\be
\label{eq:theonebaronetensor}
[1,\bar 1] = J_{\Box \Box}(0)(v_1\otimes v_{\bar 1}) &= \sum_{i=1}^4 (v_i\otimes v_{\bar \imath} + v_{\bar \imath} \otimes v_i) + 2 v_0 \otimes v_0 \quad\in\quad \Box \otimes \Box.
\ee
In retrospect, we could have anticipated this answer without any calculation, since (\ref{eq:theonebaronetensor}) is the unique invariant tensor in $\Box \otimes \Box$ containing the term $v_1 \otimes v_{\bar 1}$, whose coefficient is fixed by the triangular structure of the fusion matrix \cite{etingof2000lecturesdynamicalyangbaxterequations}. In our conventions, (\ref{eq:theonebaronetensor}) is equal to twice the metric on $\Box$. Thus, we find $(XX)^{[1\bar 1]} = 2 X^I X_I$.

\section{Infinite $N$ BFSS}
\label{sec:infiniteN}

\subsection{Setting up the bootstrap}
\label{sec:settingup}

Let us describe how to set up the infinite-$N$ BFSS ground state bootstrap using the group theory technology described in the previous section. Following \cite{LinZheng1}, we use the normalized trace $\tr=\frac 1 N\mathrm{Tr}$ and rescaled operators $X\to \frac{1}{\sqrt N} X, \cP\to \frac{1}{\sqrt N} \cP, \psi\to \frac{1}{\sqrt N} \psi$. To set up the bootstrap problem, we must combine several ingredients, described in the following subsections.

\subsubsection{Hermiticity/time reversal}

The anti-unitary time reversal operator $\mathcal{T}$ fixes $X$ and $\psi$ and sends $P\to -P$ and $i\to -i$.
Thus $\cP=-iP$ is $\mathcal{T}$-even but anti-Hermitian. For a $\mathcal{T}$-invariant state, such as the ground state, we obtain~\cite{LinZheng1}
\be
\label{eq:hermiticitytimereversal}
\<\tr (S^c)\> &= (-1)^p \<\tr(\bar S)^{\bar c}\>,
\ee
where $\bar S$ is the reverse of the string $S$, $\bar c$ is the conjugate of the chain $c$, and $p$ is the number of $\cP$ letters inside $S$.
For example,
\be
 \<\tr(X\psi\psi)^{[w_1,w_2,w_3]}\>
 &= \<\tr(\psi\psi X)^{[\bar w_3,\bar w_2,\bar w_1]}\>.
\ee
Geometrically, the conjugate chain corresponds to traversing
the same path in representation space backwards, in this case
\be
 \mathbf{1}\to\mathbf{9}\to\mathbf{16}\to\mathbf{1}
 \qquad\longrightarrow\qquad
 \mathbf{1}\to\mathbf{16}\to\mathbf{9}\to\mathbf{1}.
\ee

\subsubsection{Cyclicity}

Starting with an operator $\tr S^c = \tr(L_1\cdots L_k)^{[w_1,\dots,w_k]}$, we can compute a cyclicity condition by commuting the letter $L_1$ from the beginning to the end of the string. To do so, we repeatedly apply the exchange operator (\ref{eq:swapindices}) to permute the first index of the block $[w_1,\dots,w_k]^{i_1\dots i_k}$ to the end. We obtain double-trace contributions whenever $L_1$ does not (anti-)commute with a letter $L_j$. These double-trace contributions are proportional to the block obtained by contracting the index of $L_1$ with the index of $L_j$, which can be computed using (\ref{eq:contraction}).

As an example, consider operators built from the string $\psi\psi\psi\psi$. The space of $\SO(9)$ invariants is spanned by the 5 blocks $[6,1,6,1]$, $[6,16,11,1]$, $[6,2,5,1]$, $[6,14,9,1]$, and $[6,6,1,1]$, where $s_j$ are weight vectors for the spinor representation, described in appendix~\ref{app:repth}, and we have used the shorthand $s_j\to j$. Applying the above procedure, we find, for example
\be
\label{eq:cyclicityexample}
\<\operatorname{tr}(\psi\psi\psi\psi)^{[6,1,6,1]}\> &=
-\frac{1}{16}\<\operatorname{tr}(\psi\psi\psi\psi)^{[6,1,6,1]}\>
+\frac{1}{4}\<\operatorname{tr}(\psi\psi\psi\psi)^{[6,2,5,1]}\>
-\<\operatorname{tr}(\psi\psi\psi\psi)^{[6,6,1,1]}\>
\nn\\
&\quad
+\frac{1}{2}\<\operatorname{tr}(\psi\psi\psi\psi)^{[6,14,9,1]}\>
-\frac{1}{8}\<\operatorname{tr}(\psi\psi\psi\psi)^{[6,16,11,1]}\>
+17\<\operatorname{tr}(\psi\psi)^{[6,1]}\>,
\ee
where the last term is a ``double-trace" term involving the identity operator $\tr(1)$ times $\operatorname{tr}(\psi\psi)^{[6,1]}$, which we have simplified using $\tr(1)=1$.

\subsubsection{Charge conjugation}

The BFSS Hamiltonian is invariant under a unitary charge conjugation symmetry $\mathsf{C}$ that sends each adjoint letter to minus its transpose in color space:\footnote{In string theory language, $\mathsf{C}$ is the product of worldsheet orientation reversal and inversion of the nine coordinates transverse to the D0-branes. Reversing the orientation of an open string exchanges its two endpoints, giving the transpose in color space. Inverting the D0-brane positions gives the minus sign in $X_{ab}\to -X_{ba}$. } Here we keep it as a global symmetry. We choose the sign of the transformation of $\psi$ in (\ref{eq:chargeconjugationdef}) so that $\mathsf{C}$ commutes with the supercharges. Composing with fermion parity $(-1)^F$ reverses this sign and leaves the action on bosonic operators unchanged.
\be
\label{eq:chargeconjugationdef}
\mathsf{C}:\qquad X_{ab}\to -X_{ba},\qquad \cP_{ab}\to -\cP_{ba},\qquad \psi_{ab}\to -\psi_{ba}.
\ee
This transformation preserves the canonical (anti-)commutation relations, commutes with $\SO(9)$ and with the supercharges $Q_\a$, and sends the gauge generator $C_{ab}$ to $-C_{ba}$. We assume that the ground state is invariant under $\mathsf{C}$, so that $\<\mathsf{C}\cO\mathsf{C}^{-1}\>=\<\cO\>$ for any operator $\cO$.\footnote{Imposing $\mathsf{C}$ cannot improve bounds on
$\mathsf{C}$-even observables in a convex bootstrap problem.
Indeed, we can average any feasible solution with its charge
conjugate, obtaining a $\mathsf{C}$-invariant solution with the
same values of all $\mathsf{C}$-even observables. Similar symmetrization arguments have appeared in the conformal bootstrap~\cite{Poland:2011ey, Kravchuk:2021akc}.
At infinite $N$, there is a subtlety since averaging can spoil
large-$N$ factorization. However, the argument still applies
to the SDP at fixed $\mathsf{C}$-even scan parameters. We have
checked numerically at levels 7 and 9 that the bounds on
$\<K\>$ are unchanged upon imposing $\mathsf{C}$.}
Charge conjugation was not taken into account in the previous bootstrap analysis of \cite{LinZheng1}. It simplifies both the construction and the solution of the bootstrap SDP.

Acting on a single-trace operator built from $k$ letters, $\mathsf{C}$ gives
\be
\label{eq:chargeconjugationontrace}
\mathsf{C}\,\mathrm{Tr}(L_1L_2\cdots L_k)\,\mathsf{C}^{-1} &= (-1)^k (L_1)_{a_2 a_1} (L_2)_{a_3 a_2}\cdots (L_k)_{a_1 a_k},
\ee
where we have suppressed $\SO(9)$ indices. The right-hand side is {\it almost\/} $(-1)^k\mathrm{Tr}(L_k\cdots L_1)$: the color indices are contracted in the reverse order, but the letters are still multiplied in their original order as quantum operators. By contrast, the combination of Hermitian conjugation and time reversal in (\ref{eq:hermiticitytimereversal}) reverses both the order of color contractions and the order of operator multiplication. Composing the two, we find
\be
\label{eq:reverseoperatorordering}
\<\tr S^c\> &= (-1)^{k+p}\<(\tr S^c)^{\mathrm{rev}}\>,
\ee
where $(\tr S^c)^\mathrm{rev}$ denotes $\tr S^c$ with all color and $\SO(9)$ indices contracted in the same way, but with the letters multiplied in the opposite order as operators, $(L_k)_{a_ka_1}\cdots (L_2)_{a_2a_3}(L_1)_{a_1a_2}$.

We can restore the original operator ordering by (anti-)commuting letters past each other. This gives a sign $(-1)^{f(f-1)/2}$, where $f$ is the number of $\psi$'s in $S$, plus ``contraction'' terms arising from the commutators $[X,\cP]$ and anti-commutators $\{\psi,\psi\}$. These terms are similar to the double-trace terms in cyclicity relations: when we exchange non-commuting letters $L_i$ and $L_j$, we obtain a product of two traces, one containing the letters strictly between $L_i$ and $L_j$, and the other containing the remaining letters, with the $\SO(9)$ indices of $L_i$ and $L_j$ contracted. We compute the resulting blocks using the exchange operator (\ref{eq:swapindices}) and the contraction formula (\ref{eq:contraction}), just as for cyclicity. Each contraction lowers the level by $3$. For an $\SO(9)$-singlet operator, $f$ is even and $(-1)^{k+p+f/2}=(-1)^\ell$, where $\ell$ is the level of $S$. Thus, (\ref{eq:reverseoperatorordering}) becomes
\be
\label{eq:chargeconjugationrelation}
\<\tr S^c\> &= (-1)^\ell \<\tr S^c\> + (\textrm{multi-traces with total level $\leq \ell-3$}).
\ee

The relation (\ref{eq:chargeconjugationrelation}) has very different consequences depending on the parity of $\ell$. When $\ell$ is odd, it determines $\<\tr S^c\>$ completely in terms of lower-level data. The simplest example is at level 3, where it reads $2\<\tr X^I \cP^I\> = \<\tr [X^I,\cP^I]\>=9$. Thus, after imposing charge conjugation, {\it there are no independent single-trace expectation values at odd levels}. When $\ell$ is even, the single-trace terms in (\ref{eq:chargeconjugationrelation}) cancel, leaving a relation among lower-level expectation values.

Charge conjugation also acts on the matrix-valued (color adjoint) operators $\cO_{ab}$ that we use to build matrices of inner products. We define
\be
\label{eq:chargeconjugationopen}
(\cC\cO)_{ab} &\equiv \mathsf{C}\,\cO_{ba}\,\mathsf{C}^{-1},
\ee
where the transpose on the right-hand side exchanges the two open color indices. For a word made entirely of $X$'s, the matrix entries commute at equal times, so
\be
 \cC(X^{I_1}\cdots X^{I_k})&=(-1)^k X^{I_k}\cdots X^{I_1}.\nn
\ee
More generally, restoring the operator ordering as above, we find that $\cC(S^c)$ is a linear combination of operators built from the reversed string $\bar S$ (obtained by using (\ref{eq:swapindices}) to reverse the indices of the block $c$), plus lower-level terms where a shorter matrix-valued operator is multiplied by a single trace. In the large-$N$ limit, these single-trace factors can be replaced by their expectation values. Thus, $\cC$ acts as a linear involution on the space of matrix-valued operators in a given $\SO(9)$ irrep up to a given level. Because $\mathsf{C}$ is unitary and preserves the ground state, inner products are invariant under $\cC$:
\be
\<\tr(\cO_2\cO_1^\dag)\> &= \<\tr((\cC\cO_2)(\cC\cO_1)^\dag)\>.
\ee
Consequently, the $\cC$-even combinations $\cO+\cC\cO$ are orthogonal to the $\cC$-odd combinations $\cO-\cC\cO$.

\subsubsection{Gauge invariance}

Gauge invariance implies $\<\tr \cO C\>=0$, where $C$ is the gauge generator. The gauge generator in our notation is
\be
C &= \frac 1 2 (X\cP)^{[1,\bar 1]} - \frac 1 2 (\cP X)^{[1,\bar 1]} - (\psi\psi)^{[6,1]} - 1
\ee
The product $\cO C$ is easily obtained by appending chains:
\be
(L_1\cdots L_k)^{[w_1,\dots,w_k]} C &= \frac 1 2 (L_1\cdots L_k X\cP)^{[w_1,\dots,w_k,1,\bar 1]}  - \frac 1 2 (L_1\cdots L_k \cP X)^{[w_1,\dots,w_k,1,\bar 1]}\nn\\
&\quad - (L_1\cdots L_k\psi\psi)^{[w_1,\dots,w_k,6,1]} - (L_1\cdots L_k)^{[w_1,\dots,w_k]}.
\ee

\subsubsection{SUSY}

Supersymmetry implies $\<\{Q_\a, \cO^\a\}\>=0$, where $\cO^\a$ is any single trace operator transforming in the spinor representation of $\SO(9)$. Such an operator can be obtained by contracting a string of letters with an admissible chain that contains an extra site for the spinor representation:
\be
\cO^\a &= [s,w_1,\dots,w_k]^{\a i_1\dots i_k} L_{1i_1}\cdots L_{ki_k},
\ee
where $s$ is a spinor weight vector, and the $w_j$ are weight vectors for the representations $W_j$ associated with the letters $L_j$ as usual. More abstractly, we can write this as a composition of intertwiners
\be
\label{eq:oascomposition}
\cO^\a &= ((1\otimes e^\a)\Phi^s_{\wt(s)})((1\otimes L_1)\Phi^{w_1}_{\wt(s)+\wt(w_1)}) \cdots ((1\otimes L_k)\Phi^{w_k}_{\wt(s)+\dots+\wt (w_k)}),
\ee
where $s$ is a weight vector for the spinor representation, and $e^\a$ is a dual basis vector for the spinor representation. We can adapt our operator notation $S^c$ to this case by expanding the set of allowed letters to include $e^\a$:
\be
\cO^\a &= (e^\a L_1 \cdots L_k)^{[s,w_1,\dots,w_k]}.
\ee

The (anti-)commutator of $Q_\a$ with the letters $L_j$ involves $\G$ matrices and other letters. We can use fusion/un-fusion to re-express the resulting $Q_\a$ action in terms of a composition of intertwiners, symbolically as a function of $\l$. For example, we find
\be
\label{eq:qcommx}
&[Q_\a, (1\otimes X)\Phi^{1}_\l]
\nn\\
 &= 
\frac{-2 \lambda_4 - 2 \lambda_4^2 - 4 \lambda_3 \lambda_4 - 2 \lambda_3 \lambda_4^2 - 2 \lambda_3^2 \lambda_4}{(1/2 + \lambda_4)(3/2 + \lambda_3)(2 + \lambda_3 + \lambda_4)}
(1\otimes e_{\a} \otimes \psi) \Phi_{\l}^{s_2,s_{12}} \nn\\
&\quad
+ \frac{-8 \lambda_3 \lambda_4 - 4 \lambda_3 \lambda_4^2 + 8 \lambda_2 \lambda_4 + 4 \lambda_2 \lambda_4^2 - 8 \lambda_2 \lambda_3 \lambda_4 - 2 \lambda_2 \lambda_3 \lambda_4^2 + 8 \lambda_2^2 \lambda_4 + 2 \lambda_2^2 \lambda_4^2 - 2 \lambda_2^2 \lambda_3 \lambda_4 + 2 \lambda_2^3 \lambda_4}{(1/2 + \lambda_4) (1 + \lambda_2 - \lambda_3) (5/2 + \lambda_2) (3 + \lambda_2 + \lambda_4)}
\nn\\
&\quad\quad \x(1 \otimes e_\a \otimes \psi) \Phi_\l^{s_4,s_{10}}
\nn\\
&\quad + \textrm{six more terms}.
\ee
To compute $\{Q_\a, \cO^\a\}$, we can use (\ref{eq:qcommx}) and analogous formulas for each term $(1\otimes L_j)\Phi^{w_j}_\l$, substituting $\l=\wt(s)+\dots+\wt(w_j)$ and splicing the resulting expression into the chain. For example, consider an operator of the form $(e^\a S X S')^{c[1]c'}$, where $S,S'$ are strings and $c,c'$ are chains, and juxtaposition of chains means concatenation. The contribution of $[Q_\a,X]$ is obtained by splicing in (\ref{eq:qcommx}), giving
\be
\# (e^\a S e_\a \psi S')^{c[2,12]c'} + \# (e^\a S e_\a \psi S')^{c[4,10]c'} + \textrm{six more terms},
\ee
where the coefficients $\#$ are obtained by evaluating at the appropriate value of $\l$, and we discard terms that do not correspond to admissible chains (see appendix~\ref{app:unfusing}). We can then use the exchange operator (\ref{eq:swapindices}) to permute the $\a$ indices so that they are adjacent and use (\ref{eq:contraction}) to contract them.
For example, taking $\cO^\a=\tr(e^\a \cP \psi)^{[6,0,1]}$
in $\<\{Q_\a,\cO^\a\}\>=0$ gives
\be
\<\tr(\cP\cP)^{[1,\bar 1]}\>
&= \<\tr(X\psi\psi)^{[1,11,1]}\> - \<\tr(\psi X \psi)^{[6,0,1]}\>.
\ee

\subsubsection{Putting everything together}

 With these operations in hand, setting up the bootstrap for the BFSS ground state proceeds as described in \cite{LinZheng1}, with new simplifications coming from charge conjugation. Let us give a brief summary. Thinking of (\ref{eq:hermiticitytimereversal}) as a $\Z_2$ operation, we choose the representative $S^c$ of each $\Z_2$ equivalence class whose string and chain pair $(S,c)$ is first lexicographically. We solve cyclicity conditions by writing down all cyclicity equations analogous to (\ref{eq:cyclicityexample}) and solving them with the exact linear solver {\tt sparseRREF} \cite{SparseRREF}. Note that cyclicity equations separate into blocks, where each block is associated with an orbit of a string of letters under reversal and cyclic permutations. The blocks are independent and can be solved in parallel. The cyclicity equations at level $\ell$ include double-trace terms with level $\ell-3$. We simplify these terms by plugging in the ``kinematic'' solution from level $\ell-3$, by which we mean the solution of the cyclicity relations together with the charge conjugation relations discussed below.\footnote{We apologize for this somewhat imprecise terminology. ``Kinematic'' usually refers to constraints that follow from symmetries, and supersymmetry and gauge invariance are symmetries as well. Here, we use ``kinematic'' as a shorthand for relations that only relate operators in a single orbit of strings (up to lower-level terms), and can thus be solved orbit-by-orbit, as opposed to the SUSY and gauge equations, which couple different orbits.} Note that this potentially generates higher multi-traces. For example, at level $\ell$, we could obtain terms of the form $(\tr X^2)^{\lfloor\frac{\ell+3}{5}\rfloor}$.

 The charge conjugation relations (\ref{eq:chargeconjugationrelation}) have the same structure as cyclicity relations: their level-$\ell$ terms involve a single orbit of strings, and their remaining terms have level $\ell-3$ and lower. Thus, we solve them together with the cyclicity relations, orbit-by-orbit. Charge conjugation leads to several simplifications in which equations we must compute and solve:
 \begin{itemize}
 \item We only impose (\ref{eq:chargeconjugationrelation}) at odd levels. At even levels, the level-$\ell$ terms in (\ref{eq:chargeconjugationrelation}) cancel, and we have checked through level 10 that the remaining relation among lower-level expectation values is automatically satisfied after imposing cyclicity and plugging in the solutions at lower levels.
 \item At odd levels, it suffices to impose (\ref{eq:chargeconjugationrelation}) for operators built from a single representative string $S$ in each orbit (and for one representative of each $\Z_2$ equivalence class under (\ref{eq:hermiticitytimereversal})). The reason is that $\mathsf{C}$ is an automorphism of the operator algebra, so we can apply it to both sides of a cyclicity relation. This shows that the charge conjugation relation for a cyclically rotated operator is a consequence of the relation for the original operator, together with cyclicity relations in the same orbit and relations at lower levels. Computing (\ref{eq:chargeconjugationrelation}) requires reversing the order of all the letters in an operator (as opposed to moving a single letter, in the case of cyclicity), so it is by far the most expensive relation to compute, and this observation leads to significant savings. For example, at level 11 it reduces the number of charge conjugation relations that we must compute from 188287 to 22177. Note that we must still impose all cyclicity relations at odd levels --- they are not implied by charge conjugation.
 \end{itemize}
 The result is the kinematic solution at level $\ell$.

 Then, at level $\ell$, we enumerate SUSY equations $\<\{Q_\a, \cO^\a\}\>=0$ and gauge invariance equations $\<\cO C\>=0$ such that $\{Q_\a, \cO^\a\}$ and $\cO C$ are level $\ell$ operators. We plug in the kinematic solution at level-$\ell$. The resulting equations contain multi-traces at levels $\ell-3$ and lower, and we canonicalize these by plugging in the SUSY/gauge solutions at level $\ell-3$. We then solve the resulting SUSY/gauge equations at level $\ell$ with {\tt sparseRREF}. In this way, we work our way up from level $0$ to the desired level for bootstrap applications.

Here, charge conjugation leads to another important simplification: we only need to solve SUSY and gauge equations at even levels. To see why, recall that the charge conjugation relations determine all single-trace expectation values at odd level $\ell$ in terms of lower-level data. Thus, after plugging in the kinematic solution, a SUSY or gauge equation at odd level becomes a relation among expectation values at levels $\ell-3$ and lower. We claim that this relation is already implied by the SUSY/gauge equations at lower levels. Let $\tau$ denote the linear anti-automorphism of the operator algebra obtained by composing $\mathsf{C}$ with Hermitian conjugation and time-reversal, which reverses the order of operator multiplication as in (\ref{eq:reverseoperatorordering}). Because $\tau$ maps $Q_\a$ to itself up to a sign, it maps the SUSY equation for $\cO^\a$ to the SUSY equation for $\tau(\cO^\a)$. Restoring the operator ordering in $\tau(\cO^\a)$, we obtain $\pm \cO^\a$ plus terms where a lower-level single-trace operator with a spinor index is multiplied by another trace. Thus, the level-$\ell$ SUSY equation for $\cO^\a$ is equal to $(-1)^\ell$ times itself, plus (using large-$N$ factorization) lower-level SUSY equations multiplied by single-trace expectation values. When $\ell$ is odd, this determines the equation in terms of equations that have already been imposed. A similar argument applies to the gauge equations, since $\tau$ maps the gauge generator to itself up to a sign. We have verified explicitly that the SUSY and gauge equations at levels $3,5,7,9,$ and $11$ are automatically satisfied after imposing the kinematic solution and the SUSY/gauge solutions at lower levels. The SUSY/gauge equations are the largest linear system that we must solve, so this is a significant simplification. For example, to set up the bootstrap at level $13$, the last SUSY/gauge system we must solve is at level $12$.

In summary, independent single-trace expectation values only arise at even levels, and SUSY/gauge equations only need to be solved at even levels. At odd levels, we must only solve the kinematic relations, which decompose into independent blocks.

 By solving the cyclicity, charge conjugation, gauge, and SUSY equations, we obtain a set of replacement rules that reduce a single-trace expectation value $\<\tr(S^c)\>$ to a linear combination of independent single-trace expectation values, and multi-trace expectation values involving lower-level operators. To formulate a bootstrap SDP, we form matrices of norms $\<\tr(\cO_2 \cO_1^\dag)\>$ using (\ref{eq:howtotakeanorm}), and then substitute our replacement rules into the resulting expressions.\footnote{We perform all of these steps, as well as the facial reduction described in section~\ref{sec:facialreduction}, in exact rational arithmetic, converting to floating point numbers only when we solve the final SDP with {\tt SDPB}.}

Finally, we use charge conjugation to block-diagonalize the matrices of norms. For each $\SO(9)$ irrep, instead of the basis of operators $S^c$, we use a basis of $\cC$-even and $\cC$-odd combinations $S^c\pm \cC(S^c)$, with $\cC$ defined in (\ref{eq:chargeconjugationopen}). Since the two sectors are orthogonal, each positivity matrix splits into two blocks of roughly half the size.\footnote{The lower-level terms in $\cC(S^c)$ have coefficients that are single-trace expectation values. For the operators needed up to level 13, these coefficients are either constants or multiples of $\<\tr X^2\>$, which we scan over, so the entries of the matrices of norms remain linear in the remaining variables. At level 14 and higher, expectation values like $\<\tr X^4\>$ and $\<K\>$ can appear, and one would need to treat them using scanning or relaxation, similarly to other multi-trace terms.} The overall effect of charge conjugation on the size of the bootstrap SDP is summarized in table~\ref{tab:chargeconjugationsizes}. For example, at level 11, the number of independent variables decreases from 2158 to 485, and the size of the largest positivity matrix decreases from 246 to 123. Since the cost of solving an SDP grows rapidly with the number of variables and the sizes of the blocks, these reductions are essential for reaching higher levels.

\begin{table}
\centering
\begin{tabular}{c|ccc|ccc}
\toprule
 & \multicolumn{3}{c|}{without $\mathsf{C}$} & \multicolumn{3}{c}{with $\mathsf{C}$} \\
level & variables & blocks & largest block & variables & blocks & largest block \\
\midrule
7 & 15 & 9 & 9 & 9 & 14 & 5 \\
9 & 145 & 20 & 46 & 50 & 36 & 23 \\
11 & 2158 & 32 & 246 & 485 & 64 & 123 \\
13 & --- & --- & --- & 8293 & 99 & 648 \\
\bottomrule
\end{tabular}
\caption{\label{tab:chargeconjugationsizes}Sizes of the bootstrap SDP with and without imposing charge conjugation symmetry $\mathsf{C}$, at different levels, before facial reduction. ``Variables'' is the number of independent terms that appear in the positivity matrices after solving all linear relations (independent single-trace expectation values, together with a small number of terms built from the operators we scan over), ``blocks'' is the number of positivity matrices, and ``largest block'' is the number of rows of the largest positivity matrix. We did not construct the level 13 SDP without charge conjugation.}
\end{table}

\subsection{Facial reduction}
\label{sec:facialreduction}

The SDPs produced by the procedure above have a special structure that makes them difficult for interior point solvers like {\tt SDPB} \cite{Simmons-Duffin:2015qma,Landry:2019qug}. In this section, we describe the problem, and how we remove it using {\it facial reduction\/} \cite{Borwein:1981a,Borwein:1981b,Permenter_2017,Drusvyatskiy:2017,Reehorst:2026xnt}. We perform facial reduction in exact rational arithmetic, so that it does not introduce any numerical error.

\subsubsection{Recession directions}

After solving the linear relations of section~\ref{sec:settingup}, the bootstrap constraints take the form
\be
\label{eq:sdpform}
M(x) &\equiv F_0 + \sum_i x_i F_i \succeq 0,
\ee
where the $x_i$ are the remaining independent expectation values, and $F_0,F_i$ are block-diagonal symmetric matrices, with one block for each $\SO(9)$ irrep and charge conjugation sector. The entries of $F_0,F_i$ are rational numbers, and they depend polynomially on the expectation values that we scan over. For concreteness, we focus on the case where we scan over $t=\<\tr X^2\>$ and compute upper and lower bounds on $\<K\>$, which is one of the variables $x_i$.\footnote{Double-trace terms that are treated using relaxation contribute additional variables and an additional positivity block to (\ref{eq:sdpform}), without changing its form.}

We say that a nonzero vector $d$ is a {\it recession direction} if it does not change the objective (i.e.\ its component along $\<K\>$ vanishes), and
\be
\label{eq:recessiondirection}
D(d) &\equiv \sum_i d_i F_i \succeq 0.
\ee
Given a feasible point $x$, the shifted point $x+s d$ is feasible with the same objective for all $s\geq 0$. Thus, the feasible region is unbounded in the direction $d$. Physically, recession directions arise because some expectation values (typically of high-level operators) are constrained by positivity only from one side at a given level, so the bootstrap constraints allow them to be arbitrarily large.

Recession directions are harmless in principle, but problematic in practice. As $s\to \oo$, positivity of $M(x+sd)$ becomes trivially satisfied on the image of $D(d)$, so the corresponding conditions cannot play any role in a bound. More precisely, a bound on $\<K\>$ is certified by a positive semidefinite matrix $\Lambda$ satisfying linear conditions of the form $\Tr(\Lambda F_i)=c_i$, where $c$ is the objective vector. Contracting with a recession direction, we find $\Tr(\Lambda D(d))=c\.d=0$, and since both $\Lambda$ and $D(d)$ are positive semidefinite, this implies $\Lambda D(d)=0$. Thus, every certificate $\Lambda$ is singular: it is supported on the kernel of $D(d)$. In other words, the problem of finding $\Lambda$ has no strictly feasible point. Interior point methods rely on the existence of strictly feasible points, and when they are absent, the solver is forced to approach a singular solution through a sequence of increasingly ill-conditioned matrices, while some variables $x_i$ run off to infinity. In practice, this manifests as very small step lengths, a large number of iterations, and the need for very high precision arithmetic.

\subsubsection{Reduction steps}

The solution is to remove the positivity conditions that cannot participate in a bound. Our algorithm repeatedly applies three types of reduction steps:
\begin{itemize}
\item {\bf Common kernels}: Suppose a vector $v$ satisfies $F_0 v=0$ and $F_i v = 0$ for all $i$. Then $v$ is in the kernel of $M(x)$ for all $x$, which means that the corresponding combination of operators has zero norm as a consequence of the linear relations we have imposed. (For example, gauge invariance implies that certain combinations of matrix-valued operators involving the gauge generator are null.) We restrict all blocks to a complement of the space of such $v$. It is important that $v$ be annihilated by every matrix, including $F_0$: a null vector of a generic combination of the $F_i$ is not necessarily a common null vector.
\item {\bf Projections}: Suppose $d$ is a recession direction with $D(d)\neq 0$. Let $V$ be a matrix whose columns are a basis for $\ker D(d)$ (block by block). We replace each matrix by its restriction to this kernel,
\be
F_0 \to V^T F_0 V,\qquad F_i\to V^T F_i V.
\ee
After this replacement, the direction $d$ drops out of the problem, since $V^T D(d) V = 0$. Thus, we can eliminate one variable $x_j$ with $d_j\neq 0$. The result is an SDP with smaller blocks and fewer variables. (Often, additional combinations of variables drop out after the projection, and we eliminate them at the same time, as described next.)
\item {\bf Flat directions}: Suppose $d$ does not change the objective and satisfies $D(d)=0$. Then the SDP is completely independent of the corresponding combination of the $x_i$, and we can eliminate one variable. Note that this is a choice of coordinates on the space of variables --- it does not mean that the corresponding expectation value vanishes.
\end{itemize}
A projection step does not weaken the resulting bounds. As explained above, every certificate $\Lambda$ for the original problem is supported on $\ker D(d)$, so it can be written as $\Lambda = V\Lambda' V^T$ with $\Lambda'\succeq 0$, and $\Lambda'$ is a certificate for the reduced problem. Conversely, every certificate $\Lambda'$ for the reduced problem gives a certificate $V \Lambda' V^T$ for the original problem. Thus, the reduced and original problems have exactly the same set of certificates, and hence imply the same bounds. After a projection, new recession directions can appear, so we iterate the above steps until none remain. The composition of the maps $V$ from each step gives a matrix $U$ such that the reduced SDP has matrices $U^T F_0 U, U^T F_i U$.

\subsubsection{Finding recession directions}

The main challenge is to find recession directions efficiently when the SDP has thousands of variables and blocks with hundreds of rows. We use two complementary methods.

The first method, which we call {\it propagation}, derives linear equations that any recession direction must satisfy. The key observation is that if a diagonal entry of a positive semidefinite matrix vanishes, then the corresponding row and column vanish. The diagonal entries $D(d)_{kk}$ are linear functions of $d$. If $D(d)_{kk}$ vanishes identically on the space of directions under consideration, then we can impose the linear equations $D(d)_{kj}=0$ for all $j$. More generally, if a positive linear combination $\sum_k w_k D(d)_{kk}$ (with $w_k>0$) vanishes identically, then each $D(d)_{kk}$ in the combination must vanish, since they are individually nonnegative. We find such combinations by solving a linear program in floating point arithmetic, and then recovering the weights $w_k$ exactly. The resulting linear equations can cause other diagonal entries to vanish, so we iterate this procedure until it stabilizes. In practice, many expectation values appear in positivity matrices in a very sparse way, and propagation dramatically reduces the space of candidate directions.

Let $d^a$ be a basis for the space of solutions of the equations obtained from propagation, and let $D^a=D(d^a)$. We first check whether some combination of the $D^a$ vanishes (a flat direction), and whether any of the $\pm D^a$ are individually positive semidefinite. If this fails, we use the second method: we search for a positive semidefinite combination by solving an auxiliary SDP,
\be
\label{eq:auxiliarysdp}
\textrm{maximize}\ \tau\quad \textrm{such that}\quad \sum_a \a_a D^a - \tau I \succeq 0,\quad \sum_a \a_a \Tr D^a = 1.
\ee
(Before solving (\ref{eq:auxiliarysdp}), we remove the common kernel of the $D^a$ so that a positive-definite combination is possible.) The auxiliary SDP is much smaller than the original problem, and we solve it using {\tt SDPB} at high precision ($2048$ bits, with a duality gap of $10^{-200}$). If the optimal value is positive, then $d=\sum_a\a_a d^a$ is a recession direction. We round the numerical solution $\a_a$ to nearby rational numbers with small denominators, and then verify exactly that $D(d)$ is positive semidefinite. Because the numerical solution is only used as a proposal, its accuracy does not affect the correctness of the result. If the optimal value is zero, then the dual solution $Y$ of (\ref{eq:auxiliarysdp}) gives additional linear equations $D(d) Y = 0$ that any recession direction must satisfy, which we feed back into propagation. Finally, if the optimal value is negative, then the dual solution (after rounding to an exact positive semidefinite rational matrix) is a certificate that no recession directions remain. Alternatively, the reduction is complete if the equations obtained from propagation have no nonzero solutions. We emphasize that a failure of the numerical solver, or a failure to round its output to an exact solution, is never interpreted as the absence of recession directions. Note also that the equations fed back into propagation are only valid if the space spanned by the $d^a$ is guaranteed to contain all recession directions, which is why we derive it from necessary conditions.

\subsubsection{Dependence on $\<\tr X^2\>$}

The matrices $F_0,F_i$ depend polynomially on the scan parameter $t=\<\tr X^2\>$, and we would like to avoid repeating the reduction for each value of $t$. Our strategy is to first complete the reduction at a rational reference point $t=t_*$, and then to promote each step to a statement valid on an interval of $t$. (We use $t_*=4/9$.)

A recession direction found at $t=t_*$ is not necessarily a recession direction at nearby values of $t$. However, we find that each one can be promoted to a family of recession directions $d(t)$ whose coefficients depend on $t$ in a simple way --- in the most complicated case we encountered, $d(t)=d_0+t d_1$ is an affine function of $t$. We guess such a family by examining recession directions at a few sample values of $t$, and then prove that it has the required properties: the matrix $D(d(t))=\sum_i d_i(t) F_i(t)$ is a polynomial in $t$ with rational matrix coefficients. We verify that $\ker D(d(t))$ contains a fixed subspace (spanned by the columns of a $t$-independent matrix $V$), and that the restriction of $D(d(t))$ to a complement of this subspace is positive-definite throughout an interval $t\in(t_1,t_2)$. To establish the latter, we expand the restriction in a basis of Bernstein polynomials on the interval. These are nonnegative on the interval, so it suffices to check that each coefficient matrix is positive semidefinite, and that they are not simultaneously degenerate, which again involves only exact tests on rational matrices. Because the retained subspace $V$ is independent of $t$, the reduced SDP has the same variables and block sizes throughout the interval, and its matrices $U^T F_0(t) U, U^T F_i(t) U$ remain polynomials in $t$.

Common kernels are treated similarly: the null vectors $v$ can depend on $t$, and we verify that they are annihilated by all the $F_i(t)$ and $F_0(t)$ as polynomials in $t$. The interval $(t_1,t_2)$ on which the complete chain of reductions is valid is determined by the first few steps. For the cases studied in this work, it is $0.356<\<\tr X^2\><0.944$, which contains the region of interest for the bounds in this work. Note that the reduction is guaranteed to be complete (i.e.\ no further recession directions exist) only at the reference point $t_*$. At other points in the interval, the reduced SDP is still equivalent to the original, but additional reductions might be possible.

\subsubsection{Exact arithmetic}

Facial reduction is delicate in floating point arithmetic, so we perform the reduction in rational arithmetic. We test for semidefiniteness of a matrix using an $LDL^T$ decomposition, which also yields a rational basis for its kernel. Linear systems are solved using {\tt sparseRREF}.

Exact facial reduction requires an exact SDP as input, and thus exact solutions of the linear relations in section~\ref{sec:settingup}. At high levels, this becomes a significant computation in its own right. For example, the SUSY and gauge equations at level 12 comprise 210872 equations with rank 75430 for 83192 unknowns, and solving them with {\tt sparseRREF} requires 225 primes (mostly 61-bit), each taking roughly an hour on 32 cores. We solved for different primes independently on different nodes, and reconstructed the rational solution in small batches of columns to keep memory usage bounded.

The exact linear algebra needed during facial reduction itself is also demanding, since it involves repeatedly row-reducing large systems whose solutions have very large numerators and denominators. To make this feasible, we made several improvements to {\tt sparseRREF}, including GPU acceleration, which we describe in appendix~\ref{app:sparserref}.

Finally, we solve the reduced SDP numerically with {\tt SDPB} at 768 bits of precision. For this purpose, we adapted {\tt SDPB} to handle general SDPs in SDPA format, in addition to the polynomial matrix programs for which it was originally designed. At level 13, we furthermore use a new GPU backend for {\tt SDPB}. We describe both developments in appendix~\ref{app:sdpb}. As a check, we lift the resulting certificate $\Lambda'$ to a certificate $U \Lambda' U^T$ for the original SDP, and verify that it satisfies the constraints of the original, unreduced problem. Thus, although the reduction is exact, our final bounds are numerical, in the same sense as other bounds computed with {\tt SDPB}.

\subsubsection{Results of facial reduction}

\begin{table}
\centering
\begin{tabular}{c|ccc|cccc}
\toprule
 & \multicolumn{3}{c|}{before} & \multicolumn{4}{c}{after} \\
level & variables & rows & largest & variables & rows & largest & blocks \\
\midrule
7 & 9 & 51 & 6 & 6 & 32 & 5 & 14 \\
8 & 50 & 139 & 13 & 6 & 32 & 5 & 14 \\
9 & 47 & 240 & 24 & 41 & 151 & 14 & 32 \\
10 & 442 & 542 & 29 & 41 & 151 & 14 & 32 \\
11 & 478 & 1606 & 128 & 387 & 625 & 60 & 45 \\
13 & 8243 & 10392 & 668 & 7277 & 4483 & 321 & 79 \\
\bottomrule
\end{tabular}
\caption{\label{tab:facialreductionsizes}Sizes of the bootstrap SDP before and after facial reduction. ``Variables'' is the number of variables $x_i$, ``rows'' is the total number of rows of all positivity blocks, ``largest'' is the number of rows of the largest block, and ``blocks'' is the number of nonempty blocks. At levels 11 and 13, the counts include a 3-row block associated with relaxation of double-trace terms. At levels 9 and 10, the ``before'' sizes are those obtained after first removing all $t$-independent recession directions. The reductions at levels 7 and 8 are valid for generic $\<\tr X^2\>$, and the reductions at levels 9, 10, and 13 are valid for $0.356<\<\tr X^2\><0.944$. The reduction at level 11 was performed at $\<\tr X^2\>=4/9$, and we checked that the same reduction applies at $\<\tr X^2\>=\frac{7}{18},\frac{10}{18},\frac{14}{18},\frac{16}{18}$. Note that the ``before'' sizes differ slightly from table~\ref{tab:chargeconjugationsizes}, because the SDPs in that table include some preliminary simplifications performed when the SDP is constructed, and use a slightly different counting of variables.}
\end{table}

The effect of facial reduction on the size of the bootstrap SDP is summarized in table~\ref{tab:facialreductionsizes}. At level 13, the SDP before reduction has 8243 variables and 101 positivity blocks with 10392 rows in total, the largest having 668 rows. The reduction proceeds as follows. We first apply four projections associated with particularly simple recession directions, each of which shifts a single high-level expectation value such as $\<\tr(XXXXXXXX)^{[1,1,\bar 1,\bar 1,1,1,\bar 1,\bar 1]}\>$. Together, these remove 88 rows. We then remove a 172-dimensional common kernel. Finally, we perform 33 further steps found using the methods described above, of which 20 are projections and 13 are eliminations of flat directions. A few of these steps are responsible for most of the reduction: three projections remove 1175, 927, and 2152 rows, respectively. The result is an SDP with 7277 variables and 79 blocks with 4483 rows in total, the largest having 321 rows. At the reference point $\<\tr X^2\>=4/9$, we have proved that no further recession directions, flat directions, or common kernels exist. Since the cost of an interior point iteration scales like the cube of the block sizes, and the reduced problem requires far fewer iterations at lower precision, facial reduction is what makes the level 13 computation feasible.

Facial reduction also sheds light on the observation of \cite{LinZheng1} that bootstrap bounds at levels 7 and 8 coincide. After facial reduction, the SDPs at levels 7 and 8 become {\it identical}: both reduce to an SDP with 6 variables and 14 blocks with 32 rows in total (the largest having 5 rows), starting from 9 variables and 51 rows at level 7, and 50 variables and 139 rows at level 8. The same is true at levels 9 and 10: both reduce to the same SDP with 41 variables and 32 blocks with 151 rows in total (the largest having 14 rows). In both cases, we have verified that the reduced SDPs agree exactly, as polynomials in $\<\tr X^2\>$, including all coefficient matrices and the objective. In other words, all of the additional variables and positivity conditions that appear at level 8 (level 10) relative to level 7 (level 9) are removed by facial reduction. However, this pattern does not continue to higher levels: some bounds at level 12 are slightly stronger than the corresponding bounds at level 11.

\subsection{Bootstrap bounds up to level 13}
\label{sec:boundslevel13}

Using the methods described in sections~\ref{sec:groupth}, \ref{sec:settingup}, and \ref{sec:facialreduction}, we have extended the infinite-$N$ BFSS bootstrap up to level 13. In this section, we explore the resulting bootstrap bounds on vacuum expectation values of the operators
\be
\tr X^2 &\equiv \frac 1 9 \tr X^I X_I = \frac{1}{18} \tr (XX)^{[1\bar 1]}, \nn\\
K &\equiv \frac 1 {18} \tr P^I P_I = -\frac{1}{36} \tr (\cP \cP)^{[1 \bar 1]}, \nn\\
\tr X^4 &\equiv \frac{1}{9^2} \tr X^I X_I X^J X_J = \frac{1}{18^2} \tr(XXXX)^{[1\bar 1 1 \bar 1]}.
\ee

At level 13, after solving the cyclicity and charge conjugation equations, the resulting expressions can contain double-traces built out of $\tr X^2$, $K$, and $\tr X^4$, several other double-traces involving level-6 operators, and triple-traces of $\tr X^2$. Their expectation values appear polynomially in matrices of norms. In order to avoid nonlinear terms in the resulting SDP, we deal with multi-trace terms by scanning over values of some subset of $\{\tr X^2, K, \tr X^4\}$, and using convex relaxation \cite{Kazakov:2021lel,LinZheng1} for the remaining multi-trace terms. Scanning potentially results in stronger bounds, but it is more computationally expensive because of the need to solve a separate SDP for each value. By contrast, convex relaxation avoids expensive scanning, but potentially yields weaker bounds. We explored a few different combinations of scanning and relaxation, described below.

\begin{figure}
\centering
\includegraphics[width=\textwidth]{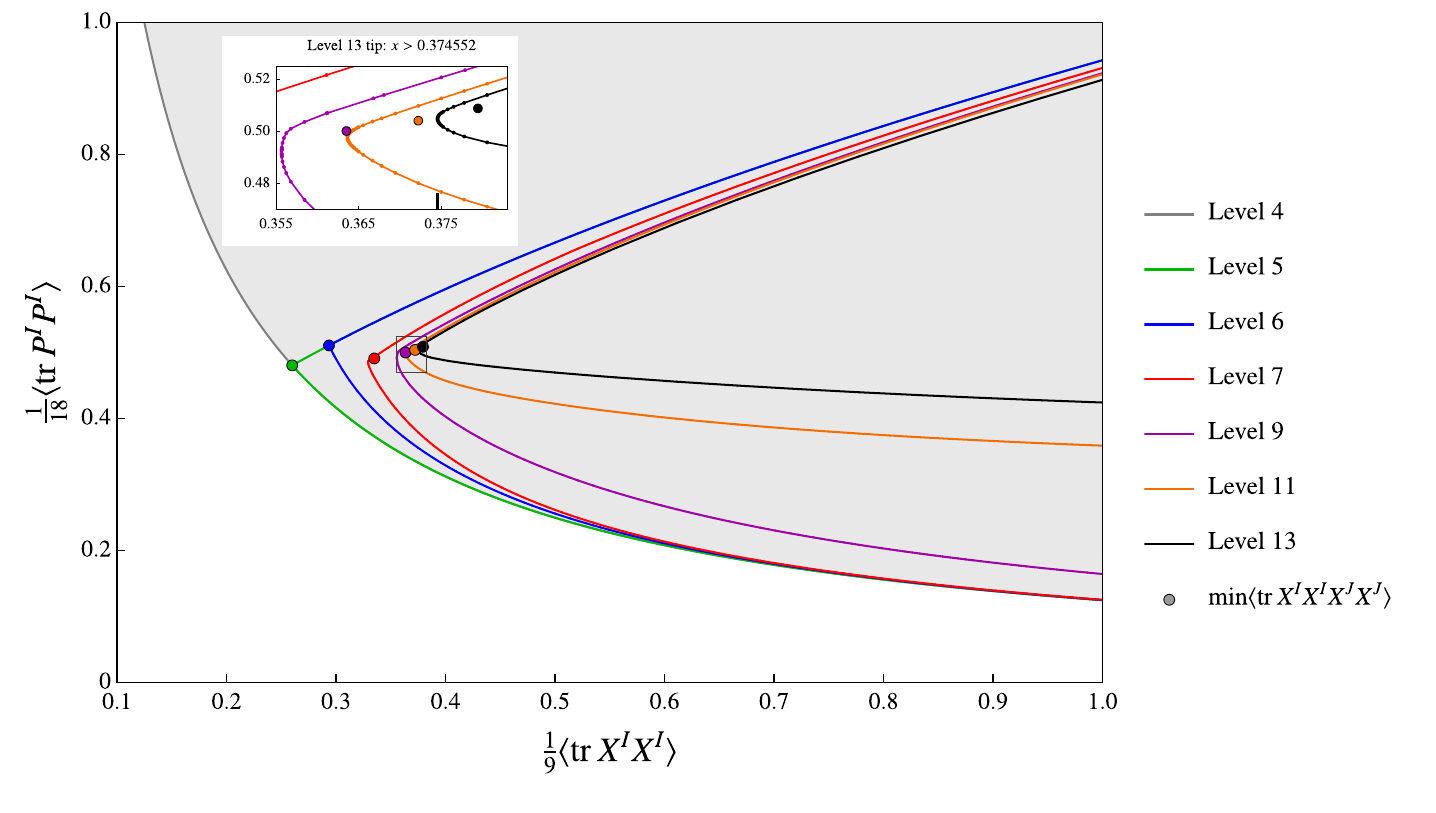}
\caption{\label{fig:trxsqscanlevel11}Allowed regions for $\<\tr X^2\>, \<K\>$ obtained from the BFSS bootstrap at levels $\ell=4,\dots,13$. Levels 8 and 10 give the same regions as levels 7 and 9 and are not shown separately; level 12 is not shown. The allowed regions at levels $4,\dots,9$ were computed in \cite{LinZheng1}. At level 4, the allowed region is the grey shaded region. At the higher levels, the allowed region is a peninsula to the right of the displayed curves; small dots mark the computed points. The inset enlarges the tips: the tip of the level 11 peninsula is close to $(0.3636,0.498)$, and that of level 13 close to $(0.3746,0.505)$. Large dots mark where $\<\tr X^4\>$ is smallest at each level; at levels 11 and 13 they come from runs that also impose a bound on fermion bilinears.}
\end{figure}

\begin{table}
\centering
\begin{tabular}{c|cc}
\toprule
level & $\<\tr X^2\>_{\rm min}$ & $K^*$ \\
\midrule
4 & none & none \\
5 & $0.2600105$ & $0.4807499$ \\
6 & $(0.2936147,\ 0.2936165]$ & $0.51087$ \\
7, 8 & $(0.3292516,\ 0.3292542]$ & $0.4855$ \\
9, 10 & $(0.3556662,\ 0.3556689]$ & $0.4921$ \\
11 & $(0.3636111,\ 0.3636389]$ & $0.4977$ \\
13 & $(0.3745520,\ 0.3745522]$ & $0.50485$ \\
\bottomrule
\end{tabular}
\caption{\label{tab:peninsulatips}Tips of the peninsulas in figure~\ref{fig:trxsqscanlevel11}. $\<\tr X^2\>_{\rm min}$ is the smallest allowed value of $\<\tr X^2\>$, given as an interval from the largest value found to be excluded to the smallest found to be allowed, and $K^*$ is the value of $\<K\>$ at the tip. Level 4 has no lower bound. Level 5 is exact: $\<\tr X^2\>_{\rm min}=9^{1/3}/8$ and $K^*=9^{-1/3}$. At level 13 the excluded end was found by sampling $\<K\>$ near $K^*$ only. $K^*$ is estimated from the computed points nearest the tip and is uncertain in its last digit.}
\end{table}

In figure~\ref{fig:trxsqscanlevel11}, we show the allowed region for $\<\tr X^2\>, \<K\>$, obtained by scanning over both $\<\tr X^2\>$ and $\<K\>$. Below level 11, no multi-traces involving $K$ appear, so it suffices to scan over $\<\tr X^2\>$ and compute upper and lower bounds on $\<K\>$. At levels 11 and 13, we instead fix both $\<\tr X^2\>$ and $\<K\>$, substitute the value of $\<K\>$ into multi-trace terms that contain it, and test feasibility of the resulting SDP, applying relaxation for the remaining multi-trace terms (those involving $\tr X^4$). We then locate each edge of the allowed region by bisecting in $\<K\>$.\footnote{At level 13, a few of the double-traces involving $K$ cannot be imposed directly in the facially reduced SDP, and we use relaxation for them as well.} The tips of the peninsulas are listed in table~\ref{tab:peninsulatips}. Just as the bounds for levels 7 and 8 were found to coincide in \cite{LinZheng1}, we find that the bounds for levels 9 and 10 coincide as well. As explained in section~\ref{sec:facialreduction}, this is because the SDPs at levels 7 and 8 (and at levels 9 and 10) become identical after facial reduction. The bound at level 11 is substantially stronger than the bound at levels 9/10, restricting $\<\tr X^2\>, \<K\>$ to lie in a thinner peninsula, and the bound at level 13 is stronger still: the level 13 peninsula lies inside the level 11 peninsula, and its tip moves from $\<\tr X^2\>\approx 0.3636$ to $\<\tr X^2\>\approx 0.3746$. However, we do not see the emergence of an island in the $(\<\tr X^2\>, \<K\>)$ plane at level 13.

Scanning over $\<K\>$ is important for the strength of these bounds, particularly for the lower edge of the peninsula. If we instead apply relaxation to the multi-traces involving $K$ and simply minimize $\<K\>$ at each value of $\<\tr X^2\>$, the resulting lower bound on $\<K\>$ is much weaker, and it appears to decay to zero at large $\<\tr X^2\>$. For example, at level 13 and $\<\tr X^2\>=1000/18\approx 55.6$, relaxation gives $\<K\>\geq 0.1309$, while scanning over $\<K\>$ gives $\<K\>>0.3240$; at $18\<\tr X^2\>=10^6$, relaxation gives only $\<K\>\geq 0.0199$, while scanning gives $\<K\>>0.3075$. The lower bounds obtained by scanning appear to approach nonzero constants at large $\<\tr X^2\>$ (table~\ref{tab:largextwo}). By contrast, the upper edge of the peninsula grows like $\sqrt{\<\tr X^2\>}$, so the peninsula remains open at large $\<\tr X^2\>$.

At levels 11 and 13, we can prove a lower bound on $\<K\>$ that holds for all values of $\<\tr X^2\>$. At fixed $\<K\>$, $\<\tr X^2\>$ appears in the facially reduced level 11 and level 13 SDPs polynomially, with degree at most two.\footnote{At level 13, the facial reduction is exact only for $0.356<\<\tr X^2\><0.944$, but the linear relations it imposes hold at every value of $\<\tr X^2\>$, so the reduced SDP is a relaxation of the level 13 problem at every $\<\tr X^2\>$.} We replace $\<\tr X^2\>$, $\<\tr X^2\>^2$, and the products of $\<\tr X^2\>$ with the other variables by new independent variables, and impose only positivity of the $2\times 2$ matrix with entries $1$, $\<\tr X^2\>$, $\<\tr X^2\>$, and $\<\tr X^2\>^2$. The resulting SDP is a relaxation of the original problem at every value of $\<\tr X^2\>$ simultaneously. After a further facial reduction, it has a dual certificate of infeasibility, verified in exact rational arithmetic, for every $\<K\>\leq 0.271167346$ at level 11 and for every $\<K\>\leq 0.304189411$ at level 13.\footnote{After this facial reduction, $\<K\>$ appears only in the constant term of the SDP, through a quadratic polynomial. (At level 13, this requires also leaving the products of $\<K\>$ with other variables free, a further relaxation.) The pairing of a fixed dual certificate with the SDP is then a convex quadratic function of $\<K\>$, so a single certificate, obtained at $\<K\>=0.2711673$, excludes the whole interval $0\leq\<K\>\leq 0.271167346$ at level 11; at level 13, a certificate obtained at $\<K\>=0.304165078$ excludes $0\leq\<K\>\leq 0.304189411$. Negative values are excluded because $\<\tr P^IP^I\>\geq 0$. At level 13, the certificate is verified by two independent programs.} Thus level 11 implies $\<K\>>0.271167346$, and level 13 implies $\<K\>>0.304189411$, for every value of $\<\tr X^2\>$. This bound is within $2\times 10^{-9}$ of the best bound of this form at level 11, since $\<K\>=0.271167348$ is allowed at $18\<\tr X^2\>=10^{20}$. At level 13, the bound lies $0.0024$ below the excluded value at $18\<\tr X^2\>=10^{20}$ in table~\ref{tab:largextwo}, and this relaxation cannot do much better: it is numerically allowed at $\<K\>=0.304203$. After the further facial reduction, the variable replacing $\<\tr X^2\>$ is a linear combination of other variables, and those replacing $\<\tr X^2\>^2$ and its products with other variables vanish or are left free, so the relaxation retains no information about $\<\tr X^2\>$.
\footnote{In the level 13 scan in table~\ref{tab:largextwo}, the excluded values decrease by only $5\times10^{-5}$ between $18\<\tr X^2\>=10^{10}$ and $10^{20}$. This suggests that the lower edge of the relaxation used in the scan approaches $0.3066$. At these large values of $\<\tr X^2\>$ only the exclusions carry over to the full level 13 problem, whose lower edge could be higher.}

\begin{table}
\centering
\begin{tabular}{c|cc}
\toprule
$18\<\tr X^2\>$ & level 11 & level 13 \\
\midrule
$10^2$ & $(0.296351700,\ 0.296351710]$ & $(0.3594,\ 0.3610]$ \\
$10^3$ & $(0.273900070,\ 0.273900079]$ & $(0.3240,\ 0.3246]$ \\
$10^4$ & $(0.271446454,\ 0.271446462]$ & $(0.31273,\ 0.31282]$ \\
$10^5$ & $(0.271196398,\ 0.271196407]$ & $(0.30893,\ 0.30899]$ \\
$10^6$ & $(0.271170489,\ 0.271170499]$ & $(0.30757,\ 0.30765]$ \\
$10^7$ & $(0.271167712,\ 0.271167719]$ & $(0.30709,\ 0.30715]$ \\
$10^8$ & $(0.271167391,\ 0.271167399]$ & $(0.30679,\ 0.30685]$ \\
$10^9$ & $(0.271167347,\ 0.271167354]$ & $(0.30668,\ 0.30674]$ \\
$10^{10}$ & $(0.271167347,\ 0.271167354]$ & $(0.30663,\ 0.30668]$ \\
$10^{20}$ & $(0.271167342,\ 0.271167348]$ & $(0.30658,\ 0.30663]$ \\
\bottomrule
\end{tabular}
\caption{\label{tab:largextwo}The lower edge of the allowed region for $\<K\>$ at large $\<\tr X^2\>$, at levels 11 and 13, obtained by scanning over $\<K\>$. Each entry is an interval from the largest value of $\<K\>$ found to be excluded to the smallest found to be allowed. Every excluded value has a dual certificate of infeasibility. At level 11, we verified that the facial reduction is exact at each listed value of $\<\tr X^2\>$, so both ends hold for the level 11 problem. At level 13, the facial reduction is exact only for $0.356<\<\tr X^2\><0.944$, and at the listed values the reduced SDP is a relaxation: the excluded ends are bounds for the level 13 problem, while the allowed ends are allowed only in this relaxation.}
\end{table}

\begin{figure}
\centering
\includegraphics[width=0.8\textwidth]{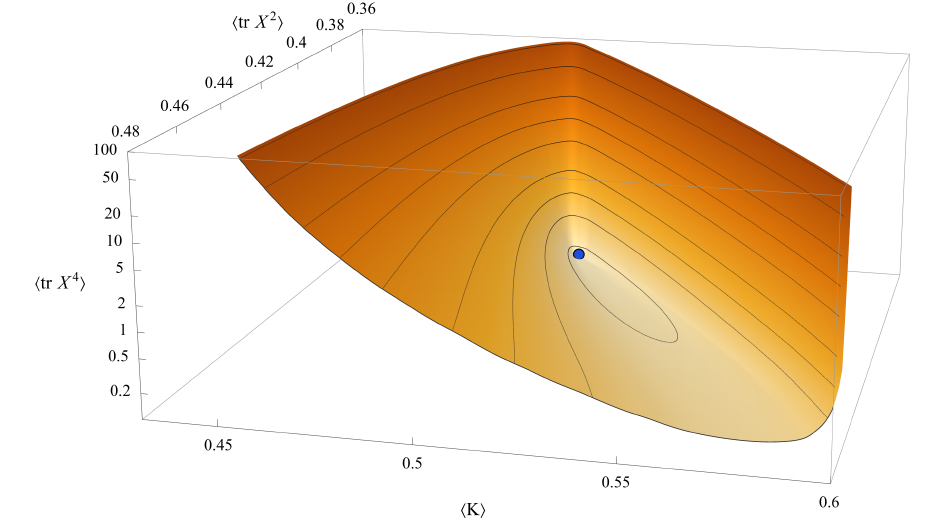}
\caption{\label{fig:trxsqtrpsqscanlevel11}The allowed region for $\<\tr X^2\>, \<K\>, \<\tr X^4\>$ obtained from the BFSS bootstrap at level $11$ (we have not performed the analogous scan at level 13). The allowed region is bounded below by the orange surface. Note that the vertical axis is logarithmic. The curves on the surface are contours of constant $\<\tr X^4\>$, at the values indicated on the vertical axis. The surface is an interpolation of lower bounds on $\<\tr X^4\>$ computed at 249 points in the $(\<\tr X^2\>,\<K\>)$ plane, together with the edges of the level 11 peninsula in figure~\ref{fig:trxsqscanlevel11}, where the lower bound diverges. (We have smoothed the interpolation slightly, mainly very close to the tip, where the valley is narrow and the computed points are sparse, and along the valley floor, where the bound is nearly constant.) We only show the part of the surface with $\<\tr X^4\>\leq 100$. The blue dot marks the smallest lower bound among the computed points, $\<\tr X^4\>\geq 0.1497$ at $(\<\tr X^2\>,\<K\>)=(0.3725,0.5041)$.}
\end{figure}

\begin{figure}
\centering
\includegraphics[width=0.6\textwidth]{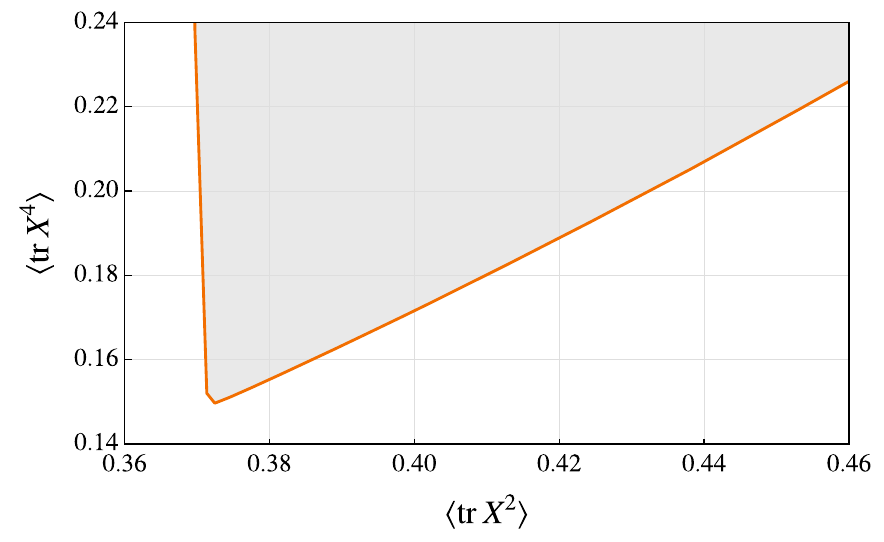}
\caption{\label{fig:trx2x4}A projection of the allowed region in figure~\ref{fig:trxsqtrpsqscanlevel11} to the $(\<\tr X^2\>,\<\tr X^4\>)$ plane.}
\end{figure}

The peninsulas in figure~\ref{fig:trxsqscanlevel11} are projections of higher-dimensional allowed regions, and it is interesting to ask what these regions look like in other directions. We have not performed a full scan over a third variable at level 13. Instead, we explore this question in two ways: with a 3-dimensional scan at level 11, and by minimizing individual expectation values at level 13.

In figure~\ref{fig:trxsqtrpsqscanlevel11}, we show a 3-dimensional allowed region for $\<\tr X^2\>, \<K\>, \<\tr X^4\>$ computed at level 11, obtained by scanning over $\<\tr X^2\>$ and $\<K\>$ and computing the lower bound on $\<\tr X^4\>$ at each point, applying relaxation for double-traces of $\tr X^4$. The peninsula has turned into a valley, with steep walls that grow in the $\<\tr X^4\>$ direction. Note that we do not find an upper bound on $\<\tr X^4\>$ at this level. The figure shows a view along the bottom of the valley, from the vantage point of large $\<\tr X^2\>$. One feature that is not easily visible in figure~\ref{fig:trxsqtrpsqscanlevel11} is that the lower bound on $\<\tr X^4\>$ increases slowly as a function of $\<\tr X^2\>$. We illustrate this in figure~\ref{fig:trx2x4}, which shows a projection of the valley to the $(\<\tr X^2\>,\<\tr X^4\>)$ plane.

Points very close to the tip of the level 11 peninsula correspond to very large values of $\<\tr X^4\>$, since the valley walls grow rapidly there. For example, at the point $(\<\tr X^2\>, \<K\>)=(0.364946, 0.500058)$, we find a lower bound $\<\tr X^4\>\geq 46561.4$. Consequently, we expect that the tip of a peninsula in figure~\ref{fig:trxsqscanlevel11} is a suboptimal estimate for the physical expectation values realized in the BFSS theory. Perhaps a better estimate is the minimum of the valley, where $\<\tr X^4\>$ is smallest. At level 11, this occurs near $(\<\tr X^2\>, \<K\>, \<\tr X^4\>)=(0.372,0.504,0.150)$.

At level 13, instead of mapping out the full valley, we locate its minimum directly. The large dots in figure~\ref{fig:trxsqscanlevel11} show the location of the minimum of $\<\tr X^4\>$ over the allowed region at each level. At levels 11 and 13, these minima were computed with the fermion bound of appendix~\ref{app:fermionbound} imposed; at lower levels, the fermion bound does not change the minimum.
Concretely, the operator inequality $\sum_{\a=1}^{16}\psi^\a\psi_\a\preceq 17\,\mathbf{1}$ implies
$\<\tr(\cO\psi^\a\psi_\a\cO^\dag)\>\leq 17\,\<\tr(\cO\cO^\dag)\>$
for any matrix-valued operator $\cO$, with $\a$ summed.
At level 13, the minimum occurs near $(\<\tr X^2\>, \<K\>, \<\tr X^4\>)=(0.379,0.509,0.155)$. Note that the minimum moves to larger $\<\tr X^2\>$ as the level increases, along with the tip of the peninsula. In appendix~\ref{app:minimacorrelators}, we list the locations of these minima, together with the analogous minima of the higher moments $x_6,x_8,x_{10}$ defined there, and the values of several other expectation values at each minimum. It is interesting that the minima of the different moments lie close to each other, and well inside the peninsula: at level 13, they all lie in the range $0.3795\leq\<\tr X^2\>\leq 0.3814$, $0.5089\leq \<K\>\leq 0.5103$, compared to $0.3722\leq\<\tr X^2\>\leq 0.3738$, $0.5042\leq \<K\>\leq 0.5054$ at level 11.

\subsection{Physical interpretation of the peninsula}

Why do we find a peninsula instead of an island in figure~\ref{fig:trxsqscanlevel11}? Since SU($N$) BFSS is expected to have a unique normalizable ground state~\cite{OpenAIMath:2026bfssunique}, one might expect the peninsula to close up at high enough level. In fact, at infinite $N$, this never occurs: the peninsula extends to arbitrarily large $x_2=\<\tr X^2\>$ at \emph{every} finite level. In this subsection, we present a physical account of this phenomenon, leaving a more rigorous treatment to appendix~\ref{app:fixedpeninsula}.

The explanation uses the physics of the Coulomb branch, usually discussed in the context of scattering. As we show explicitly in appendix~\ref{app:fixedpeninsula}, static D0-branes at arbitrary positions solve the planar supercharge equations of motion order by order at large separation. %
Thus the allowed region at infinite $N$ must include arbitrarily large values of $x_2$.
How large can we make $\<K\>$ at fixed $x_2$ by varying the distribution of D0-branes? Consider a point on the moduli space where the D0-branes split into clusters of sizes $N_a$ at positions $y_a\in\R^9$. 
Schematically,
\be
 X^I &\simeq
 \begin{pmatrix}
 y_1^I\mathbf{1}_{N_1} & Z_{12}^I & \cdots & Z_{1k}^I\\
 (Z_{12}^I)^\dagger & y_2^I\mathbf{1}_{N_2} & \cdots & Z_{2k}^I\\
 \vdots & \vdots & \ddots & \vdots\\
 (Z_{1k}^I)^\dagger & (Z_{2k}^I)^\dagger & \cdots &
 y_k^I\mathbf{1}_{N_k}
 \end{pmatrix},
\ee
where $Z_{ab}^I$ is a complex $N_a\times N_b$ matrix. The identity blocks are really shorthands for putting the ground state wavefunction of a lower-rank BFSS model, with $U(1)$ center of mass mode given by $y_i$.
At infinite $N$ we can take arbitrary fractions $p_a=N_a/N$, with $\sum_a p_a=1$ and $\sum_a p_a y_a=0$ where the latter constraint comes from working with the SU($N$) theory. We take the separations large, keeping the $p_a$ and the sizes of the individual bound states fixed. To leading order,
\be
 \<\tr X^2\> &\simeq \frac19\sum_a p_a |y_a|^2.
\ee
Let us expand the BFSS Lagrangian around this configuration. %
We can use gauge invariance to set
$(y_a-y_b)\cdot Z=0$. The quadratic Lagrangian for these
off-diagonal modes is
\be
 L_{ab} &= N\left[|\dot Z|^2-r_{ab}^2|Z|^2
 +\psi^\dagger\left(i\partial_t+
 (y_a^I-y_b^I)\G^I\right)\psi\right],
 \qquad r_{ab}=|y_a-y_b|.
\ee
Thus for each such pair of D0-branes we have 8 complex, or 16
real, bosonic oscillators of frequency $r_{ab}$. Each real
oscillator contributes half its zero-point energy, namely
$r_{ab}/4$, to the kinetic energy. The fermions cancel
the bosonic zero-point energy but do not contribute to $K$.
Recalling that the total kinetic energy is $T=9N^2 K$, we find
\be
\label{eq:shellosc}
 \<K\> &\simeq \frac{1}{9N^2}\sum_{a<b}
 N_aN_b\cdot 16\cdot\frac{r_{ab}}4
 =\frac29\,\<|Y-Y'|\>,
\ee
where $Y,Y'$ are independent draws from the distribution of D0-branes. By Cauchy--Schwarz,
\be
\<K\> &\simeq \frac29\,\<|Y-Y'|\>
 \leq \frac29\sqrt{2\<|Y|^2\>}
 \simeq \frac{2\sqrt{2}}3\sqrt{\<\tr X^2\>}.
\ee

\paragraph{Comparison with level 5.}
The above bound has some imprecision because we have made the approximation that the matrices are commuting which only holds asymptotically. Interestingly, we can obtain a precise version of this bound at level 5, without assuming that the matrices commute or that $x_2$ is large. Consider the operators $\psi_\a$ and $\chi_\a=\G^I_{\a\b}[X^I,\psi^\b]$ of levels $3/2$ and $5/2$. Their matrix of inner products is
\be
\label{eq:shellgram}
 \begin{pmatrix}
 \<\tr\psi^\a\psi_\a\> & \<\tr\psi^\a\chi_\a\>\\
 \<\tr\chi^{\a\dagger}\psi_\a\> & \<\tr\chi^{\a\dagger}\chi_\a\>
 \end{pmatrix}
 &=\begin{pmatrix}
 8&36\<K\>\\36\<K\>&144x_2
 \end{pmatrix}\succeq0.
\ee
The diagonal entries follow from the fermion anticommutation relations and the off-diagonal entries follow from supersymmetry. Taking the determinant gives 
\begin{align} \label{eq:k_lvl5}
    \<K\>\leq\frac{2\sqrt{2}}3\sqrt{x_2} =0.942809 \sqrt{x_2},
\end{align} which is the curve shown in Figure \ref{fig:trxsqscanlevel11}.

\paragraph{The upper edge.}
We would like to describe the upper edge of the peninsula more precisely.
According to (\ref{eq:shellosc}), we are led to a simple geometric
optimization problem:  Given a spherically symmetric distribution
of D0-branes in $\R^9$, how large can we make the mean distance
$\<|Y-Y'|\>$ between two independently chosen D0-branes, keeping
$\<|Y|^2\>=9x_2$ fixed? Intuitively, we should distribute all the
D0-branes uniformly on an $S^8$ of radius $3\sqrt{x_2}$.\footnote{Let
us give a proof. Let $P(\vec y)$ be the probability distribution
of D0-branes. By rotational invariance, the mean distance from
$\vec y$ to a random D0-brane depends only on $|\vec y|^2$,
$h(|\vec y|^2)=\int d^9y'\,P(\vec y')|\vec y-\vec y'|$.
The useful observation is that $h$ is concave. Indeed,
since $\nabla^2 r=8/r$ and $\nabla^2(1/r)=-6/r^3$,
we have $\nabla_y^4 h\leq 0$. By the divergence theorem,
$\nabla_y^2 h$ therefore decreases with the radius.
Applying the divergence theorem once more, we find
$h'(s)\propto\left\<\nabla_y^2 h(|\vec y|^2)\right\>_{|\vec y|\leq\sqrt{s}}$,
where the average is uniform over the ball. Thus $h'(s)$
also decreases. By Jensen's inequality,
$\<|Y-Y'|\>=\<h(|Y|^2)\>\leq h(9x_2)$.
In other words, we can distribute $Y$ uniformly on the
sphere of radius $3\sqrt{x_2}$ without decreasing the mean
distance. Repeating the argument for $Y'$, now taking
$P$ to be the uniform distribution on this sphere, puts
both points on the same sphere.}
Using the mean chord length on the unit $S^8$, we obtain the prediction
\be
\label{eq:shellchord}
 \frac{\<K\>_{\rm max}}{\sqrt{x_2}}
 &\sim \frac23\,
 \frac{\int_0^\pi \dd\theta\,(\sin^7\theta)\, 2\sin(\theta/2)}
      {\int_0^\pi \dd\theta\,(\sin^7\theta)}
 =\frac{3584}{3861}\simeq 0.92826.
\ee
At $x_2=1000/18$ our level 13 upper bound on $\<K\>/\sqrt{x_2}$ is $0.93898$, only $1.16\%$ above (\ref{eq:shellchord}). The level 5 bound was already quite close. The $0.41\%$ improvement from level 5 to level 13 closes about $26\%$ of the gap between (\ref{eq:k_lvl5}) and (\ref{eq:shellchord}).

Can we derive (\ref{eq:shellchord}) directly from the bootstrap?
At fixed $x_2$, the upper edge of the allowed region is the supremum
of $\<K\>$. Denote it by $\<K\>_{\max}^{(\ell)}$ for the level $\ell$
polynomial bootstrap and by $\<K\>_{\max,u}^{(\ell)}$ if we also include
the operator $u=(1+X^I X^I/(9x_2))^{-1}$.

\begin{samepage}
In appendix~\ref{app:fixedpeninsula} we construct solutions of the
polynomial bootstrap with $\<K\>/\sqrt{x_2}\to 3584/3861$ from below.
Thus
\begin{align}
 \liminf_{x_2\to\oo}\frac{\<K\>_{\max}^{(\ell)}}{\sqrt{x_2}}
 &\geq \frac{3584}{3861}\qquad\text{for each fixed $\ell\geq4$.}
 \label{eq:shellmaxpoly}
\end{align}
Already at level 13, a computer-assisted proof using only the
polynomial bootstrap gives
\be
 \limsup_{x_2\to\oo}
 \frac{\<K\>_{\max}^{(13)}}{\sqrt{x_2}}
 &\leq 0.931640854,
\ee
only $0.36\%$ above the prediction (\ref{eq:shellchord})
(see appendix~\ref{app:peninsula}).
With $u$ included, we can exclude any coefficient larger than
$3584/3861$ in the joint limit $\ell,x_2\to\oo$.
In appendix~\ref{app:shellupper} we show that
\begin{align}
 \limsup_{\ell,x_2\to\oo}\frac{\<K\>_{\max,u}^{(\ell)}}{\sqrt{x_2}}
 &\leq \frac{3584}{3861}.
 \label{eq:shellmaxinv}
\end{align}
Including $u$ can only shrink the allowed region. We do not know
whether every solution of the polynomial bootstrap admits this
extension. Nevertheless, based on the above results, we conjecture that the
asymptotic upper edge of the polynomial bootstrap converges
to $3584/3861$ as $\ell\to\oo$.
\end{samepage}

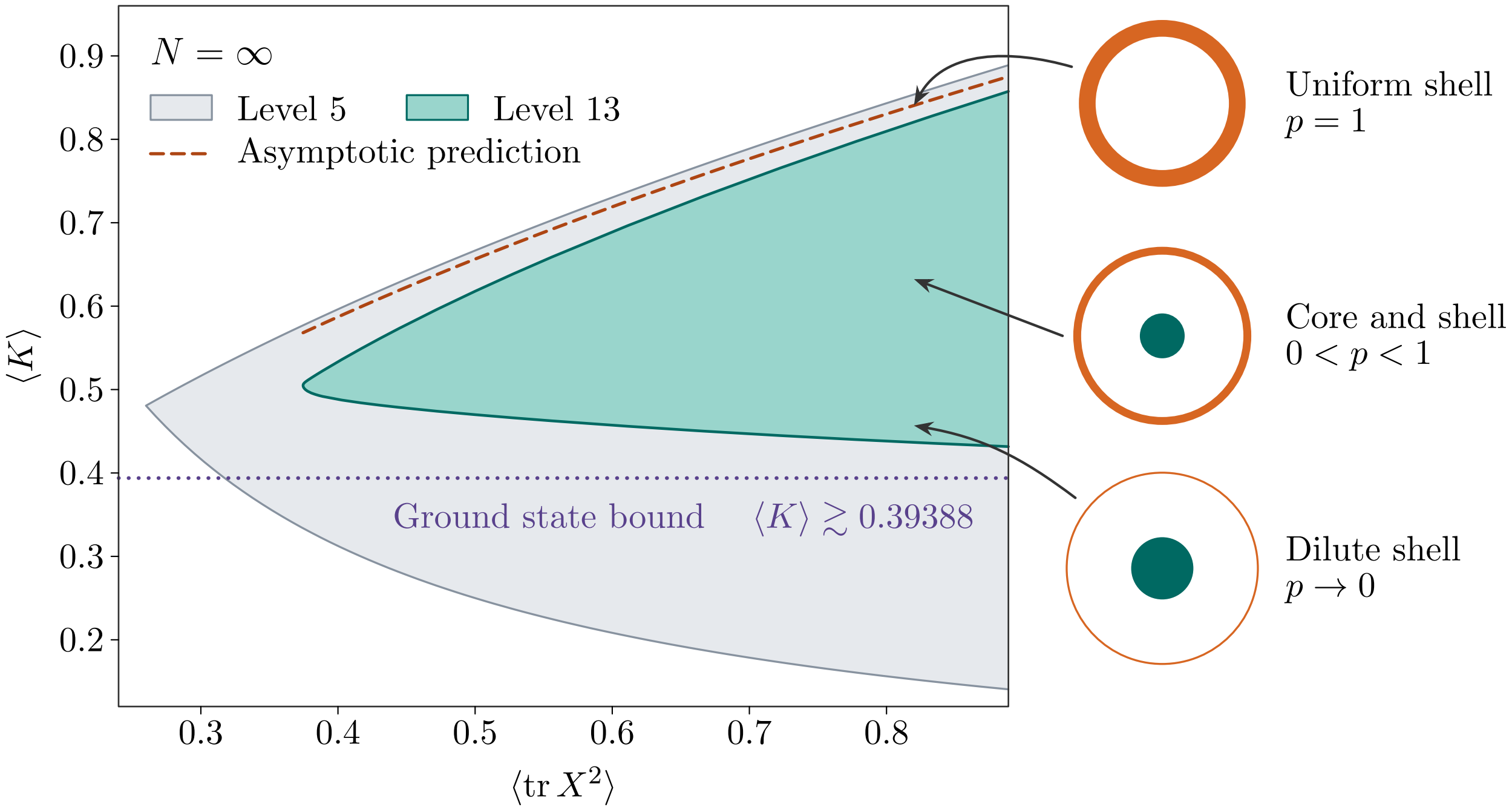
\begin{figure}[htbp]
\centering
\begingroup
\definecolor{penGray}{HTML}{E6E9ED}
\definecolor{penGrayLine}{HTML}{87929F}
\definecolor{penFill}{HTML}{99D5CC}
\definecolor{penLine}{HTML}{006962}
\definecolor{penShell}{HTML}{AD4513}
\definecolor{penDot}{HTML}{D76622}
\definecolor{penBound}{HTML}{59418C}
\begin{tikzpicture}[line join=round,line cap=round,font=\small,
  shellcurve/.style={penShell,line width=1pt,dash pattern=on 4pt off 2.5pt}]

\def\penX#1{9.728*((#1)-.24)/(8/9-.24)}
\def\penY#1{7.656*((#1)-.12)/.84}
\pgfmathsetmacro{\penTip}{9^(1/3)/8}
\path[fill=penGray,draw=penGrayLine,line width=.62pt]
  plot[domain=.888889:\penTip,samples=90] ({\penX{\x}},{\penY{1/(8*\x)}})
  -- plot[domain=\penTip:.888889,samples=90] ({\penX{\x}},{\penY{sqrt(8*\x/9)}});
\begin{scope}[xscale=.87671233,yscale=.78571429,shift={(1.368,2.088)}]
\path[fill=penFill] (0.93290,2.37884) --
(0.93347,2.38417) --
(0.93480,2.38982) --
(0.93575,2.39264) --
(0.93765,2.39705) --
(0.94050,2.40216) --
(0.94430,2.40745) --
(0.95380,2.41839) --
(0.96615,2.42977) --
(0.98800,2.44741) --
(1.03550,2.48238) --
(1.08300,2.51586) --
(1.13050,2.54866) --
(1.17800,2.58096) --
(1.41550,2.73707) --
(1.65300,2.88625) --
(1.89050,3.02990) --
(2.12800,3.16883) --
(2.60300,3.43465) --
(3.07800,3.68696) --
(3.55300,3.92796) --
(4.02800,4.15927) --
(4.97800,4.59754) --
(5.92800,5.00900) --
(6.87800,5.39851) --
(7.82800,5.76951) --
(8.77800,6.12462) --
(9.72800,6.46583) --
(9.72800,1.52638) --
(8.77800,1.57301) --
(7.82800,1.62400) --
(6.87800,1.68008) --
(5.92800,1.74161) --
(4.97800,1.80943) --
(4.02800,1.88509) --
(3.55300,1.92626) --
(3.07800,1.97056) --
(2.60300,2.01831) --
(2.12800,2.07206) --
(1.89050,2.10182) --
(1.65300,2.13489) --
(1.41550,2.17364) --
(1.17800,2.22370) --
(1.13050,2.23693) --
(1.08300,2.25267) --
(1.03550,2.27153) --
(0.98800,2.29762) --
(0.96615,2.31507) --
(0.95380,2.32769) --
(0.94430,2.34067) --
(0.94050,2.34713) --
(0.93765,2.35345) --
(0.93575,2.35869) --
(0.93480,2.36195) --
(0.93347,2.36833) --
(0.93290,2.37393) -- cycle;
\draw[penLine,line width=.85pt] (9.72800,1.52638) --
(8.77800,1.57301) --
(7.82800,1.62400) --
(6.87800,1.68008) --
(5.92800,1.74161) --
(4.97800,1.80943) --
(4.02800,1.88509) --
(3.55300,1.92626) --
(3.07800,1.97056) --
(2.60300,2.01831) --
(2.12800,2.07206) --
(1.89050,2.10182) --
(1.65300,2.13489) --
(1.41550,2.17364) --
(1.17800,2.22370) --
(1.13050,2.23693) --
(1.08300,2.25267) --
(1.03550,2.27153) --
(0.98800,2.29762) --
(0.96615,2.31507) --
(0.95380,2.32769) --
(0.94430,2.34067) --
(0.94050,2.34713) --
(0.93765,2.35345) --
(0.93575,2.35869) --
(0.93480,2.36195) --
(0.93347,2.36833) --
(0.93290,2.37393) --
(0.93290,2.37884) --
(0.93347,2.38417) --
(0.93480,2.38982) --
(0.93575,2.39264) --
(0.93765,2.39705) --
(0.94050,2.40216) --
(0.94430,2.40745) --
(0.95380,2.41839) --
(0.96615,2.42977) --
(0.98800,2.44741) --
(1.03550,2.48238) --
(1.08300,2.51586) --
(1.13050,2.54866) --
(1.17800,2.58096) --
(1.41550,2.73707) --
(1.65300,2.88625) --
(1.89050,3.02990) --
(2.12800,3.16883) --
(2.60300,3.43465) --
(3.07800,3.68696) --
(3.55300,3.92796) --
(4.02800,4.15927) --
(4.97800,4.59754) --
(5.92800,5.00900) --
(6.87800,5.39851) --
(7.82800,5.76951) --
(8.77800,6.12462) --
(9.72800,6.46583);
\draw[shellcurve] (0.93290,3.10998) --
(1.04284,3.16630) --
(1.15278,3.22214) --
(1.26272,3.27753) --
(1.37265,3.33246) --
(1.48259,3.38695) --
(1.59253,3.44102) --
(1.70247,3.49466) --
(1.81241,3.54790) --
(1.92235,3.60073) --
(2.03229,3.65317) --
(2.14223,3.70524) --
(2.25216,3.75692) --
(2.36210,3.80824) --
(2.47204,3.85920) --
(2.58198,3.90981) --
(2.69192,3.96008) --
(2.80186,4.01001) --
(2.91180,4.05960) --
(3.02174,4.10888) --
(3.13167,4.15783) --
(3.24161,4.20648) --
(3.35155,4.25481) --
(3.46149,4.30285) --
(3.57143,4.35059) --
(3.68137,4.39805) --
(3.79131,4.44522) --
(3.90125,4.49211) --
(4.01119,4.53872) --
(4.12112,4.58507) --
(4.23106,4.63115) --
(4.34100,4.67697) --
(4.45094,4.72254) --
(4.56088,4.76785) --
(4.67082,4.81292) --
(4.78076,4.85774) --
(4.89069,4.90232) --
(5.00063,4.94667) --
(5.11057,4.99079) --
(5.22051,5.03467) --
(5.33045,5.07833) --
(5.44039,5.12177) --
(5.55033,5.16500) --
(5.66027,5.20800) --
(5.77021,5.25080) --
(5.88014,5.29338) --
(5.99008,5.33576) --
(6.10002,5.37794) --
(6.20996,5.41992) --
(6.31990,5.46170) --
(6.42984,5.50328) --
(6.53978,5.54468) --
(6.64971,5.58588) --
(6.75965,5.62690) --
(6.86959,5.66774) --
(6.97953,5.70839) --
(7.08947,5.74887) --
(7.19941,5.78916) --
(7.30935,5.82929) --
(7.41929,5.86924) --
(7.52923,5.90902) --
(7.63916,5.94863) --
(7.74910,5.98808) --
(7.85904,6.02737) --
(7.96898,6.06649) --
(8.07892,6.10545) --
(8.18886,6.14425) --
(8.29880,6.18290) --
(8.40873,6.22140) --
(8.51867,6.25974) --
(8.62861,6.29793) --
(8.73855,6.33598) --
(8.84849,6.37388) --
(8.95843,6.41163) --
(9.06837,6.44924) --
(9.17831,6.48670) --
(9.28824,6.52403) --
(9.39818,6.56122) --
(9.50812,6.59827) --
(9.61806,6.63518) --
(9.72800,6.67196);
\end{scope}
\draw[penBound,line width=1.15pt,dash pattern=on 0pt off 3pt]
  (0,{\penY{.393879}}) -- (9.728,{\penY{.393879}});
\node[anchor=east,text=penBound] at (9.50,2.05)
  {Ground state bound \quad $\<K\>\gtrsim 0.39388$};
\draw[black!80,line width=.5pt] (0,0) rectangle (9.72800,7.65600);
\foreach \t in {0.3,0.4,0.5,0.6,0.7,0.8}
  \draw ({\penX{\t}},0) -- ++(0,-2.3pt) node[below,inner sep=2pt] {$\t$};
\foreach \t in {0.2,0.3,0.4,0.5,0.6,0.7,0.8,0.9}
  \draw (0,{\penY{\t}}) -- ++(-2.3pt,0) node[left,inner sep=2pt] {$\t$};

\node at (4.86,-.87) {$\<\tr X^2\>$};
\node[rotate=90] at (-1.04,3.83) {$\<K\>$};
\node[anchor=west,font=\normalsize] at (.20,7.16) {$N=\infty$};
\draw[draw=penGrayLine,fill=penGray,line width=.6pt] (.35,6.41) rectangle (1.02,6.68);
\node[anchor=west] at (1.15,6.54) {Level 5};
\draw[draw=penLine,fill=penFill,line width=.6pt] (3.15,6.41) rectangle (3.82,6.68);
\node[anchor=west] at (3.95,6.54) {Level 13};
\draw[shellcurve] (.35,6.04) -- (1.02,6.04);
\node[anchor=west] at (1.15,6.04) {Asymptotic prediction};

\begin{scope}[draw=black!80,line width=.8pt,
  -{Stealth[length=6pt,width=4.5pt]},preaction={draw=white,line width=2pt,-}]
  \draw (10.42,6.99) to[out=164,in=61] (8.69523,6.56749);
  \draw (10.32,4.05) -- (8.69523,4.67);
  \draw (10.46,2.28) to[out=143,in=-10] (8.69523,3.07);
\end{scope}

\foreach \height/\radius/\widthpt/\core/\titletext/\fraction in {
  6.59/.82/5.2/0/{Uniform shell}/{p=1},
  4.05/.93/2.45/.245/{Core and shell}/{0<p<1},
  1.51/1.045/.62/.34/{Dilute shell}/{p\to 0}}{
  \begin{scope}[shift={(11.41,\height)}]
    \draw[penDot,line width=\widthpt pt] (0,0) circle (\radius);
    \ifdim\core pt>0pt \fill[penLine] (0,0) circle (\core); \fi
    \node[anchor=west,inner sep=0pt] at (1.34,.22) {\titletext};
    \node[anchor=west,inner sep=0pt] at (1.34,-.22) {$\fraction$};
  \end{scope}
}
\end{tikzpicture}
\endgroup
\caption{The allowed regions at levels 5 (gray) and 13 (\textcolor[HTML]{006962}{teal}), the asymptotic prediction
(\ref{eq:shellchord}) (dashed) and the lower bound (\ref{eq:bosonicK})
on $\<K\>$ in the BFSS ground state (dotted). The shell thickness
represents the fraction $p$ of D0-branes on the shell.}
\label{fig:peninsulashells}
\end{figure}

\paragraph{The lower edge.}
How can we make $x_2$ arbitrarily large while keeping $\<K\>$ finite?
Imagine distributing a small fraction $p$ of the D0-branes uniformly
on a sphere of radius $R$, as illustrated in figure~\ref{fig:peninsulashells}.
We take the core at the origin to be the BFSS ground state of the
remaining $(1-p)N$ D0-branes. Since the total
kinetic energy in the planar ground state scales as $N^2\lambda^{1/3}$
and the 't Hooft coupling of the core is $(1-p)\lambda$, its contribution
to $\<K\>$ is 
\begin{align}
    \<K\>_{\rm core}=(1-p)^{7/3}\<K\>_{\rm gs},
\end{align}
where $\<K\>_{\rm gs}$ is the ground state value in the full-rank theory.
For $p\ll 1$, the dominant contribution to $\<K\>-\<K\>_{\rm core}$
comes from the off-diagonal oscillators connecting D0-branes in the
core to those on the sphere. For $x_2$ much larger than the contribution
from the core, we estimate from (\ref{eq:shellosc})
\be
 x_2\simeq \frac{pR^2}{9},\qquad
 \<K\>-\<K\>_{\rm core} \simeq \frac49 pR
 \simeq \frac43\sqrt{p x_2}.
\ee
In this picture, taking $p x_2\to 0$ as $x_2\to\oo$ makes the
additional kinetic energy arbitrarily small. This suggests
that the lower edge approaches a constant set by the kinetic energy
of the core. 

An interesting prediction of this ``thin shell'' Coulomb branch model is that the fourth moment should diverge near the lower edge of the peninsula (at least at large level).
We have
$\<\tr X^4\>\simeq pR^4/81\simeq x_2^2/p$, so keeping $p x_2$
bounded forces $\<\tr X^4\>$ to grow at least as fast as $x_2^3$.
Interestingly, already at level 7 the bootstrap implies this growth
whenever $\<K\>$ stays bounded as $x_2\to\oo$, see (\ref{eq:penfourth}).

Independently of this picture, we can obtain a simple lower bound
on $\<K\>$ in the supersymmetric BFSS ground state $\ket\Omega$ by considering the bosonic
BFSS model. Write $H=T+V+F$, where $T,V,F$ are the kinetic, quartic
and fermionic terms respectively. Using the virial theorem $\<-2T+4V+F\>=0$ and the
fact that the ground state has zero energy  $\<T+V+F\> =0 $, we have that $\<T\>=\<V\>$. (In our conventions the total kinetic energy $\ev{T} =9N^2\<K\>$.)
Let $E_{\rm bos}$ be the ground state energy of the bosonic
Hamiltonian $T+V$ (sometimes referred to as ``bosonic BFSS'' or the O(9) matrix quantum mechanics). By tracing out the fermionic Hilbert space, we can use the BFSS ground state as a variational
ansatz for the bosonic theory.\footnote{More precisely, we trace out
the fermions to obtain a bosonic density matrix with the same
expectation values of $T$ and $V$. The variational principle applies
equally well to mixed states. The density matrix may have support on
gauge non-singlets, but the ground state of the ungauged bosonic theory
is itself a gauge singlet by the usual positivity argument.} 
Then since $\bra{\Omega} H_\text{bosonic} \ket\Omega = \ev{T} + \ev{V} = 2 \ev{T} \ge E_{\rm bos} $, we immediately get a lower bound $\ev{T} \ge \frac12 E_{\rm bos} $ for the supersymmetric ground state. %

This bound can be improved somewhat by a simple argument: consider rescaling $X\to aX$, $P\to P/a$. This defines a 1-parameter family of variational wavefunctions that must all satisfy the bound:
\be
 E_{\rm bos} &\leq a^{-2}\<T\>+a^4\<V\>
 =9N^2(a^{-2}+a^4)\<K\>.
\ee
The most stringent requirement occurs at the minimum $a=2^{-1/6}$, giving
\be
 \label{eq:bosonicK}
 \<K\> &\geq \frac{2^{2/3}}{27}\frac{E_{\rm bos}}{N^2}
 \gtrsim 0.39388,
\ee
where in the last step we used the large $N$ bootstrap bound
$E_{\rm bos}/N^2\geq 6.69946$ of~\cite{Lin:2025srf}.
Interestingly, this is considerably stronger than the
unconditional bound $\<K\>>0.3041894$ obtained from
the level 13 BFSS bootstrap.

In the original polynomial bootstrap, $\<K\>/\sqrt{x_2}$ can approach (\ref{eq:shellchord}) from below at any fixed level. Varying the fraction of D0-branes on a distant sphere gives all smaller positive ratios as well. More precisely, theorem~\ref{thm:peninsula} of appendix~\ref{app:fixedpeninsula} implies the following result: %
\begin{samepage}
\begin{theorem*}
At infinite $N$, fix any finite bootstrap level $\ell\geq4$ and choose any $a,b$ such that $0<a<b<3584/3861$. Then there exists a finite $x_{2,*}>0$ such that for every $x_2\geq x_{2,*}$ the bootstrap allows the entire interval
\be
 a\sqrt{x_2}\leq \<K\>\leq b\sqrt{x_2}.\nn
\ee
\end{theorem*}
\end{samepage}
\noindent This implies that at any finite level $\ell \geq 4$ the allowed region is a ``peninsula.'' 
Note that the theorem does not bound the dependence of $x_{2,*}$ on level or $(a,b)$. Furthermore, the theorem only describes the existence of a subset of the allowed region --- it does not claim to describe the full allowed region.

\newpage
\section{Finite $N$ BFSS \label{finiteNbfss}}

We now turn to finite $N$. In contrast to infinite $N$, we find that the peninsula closes to an island for SU(2) and SU(3), and that the island shrinks rapidly as we increase the level. There is one new subtlety. The ground state wavefunction falls off only as a power of the separation between the D0-branes. As a result, expectation values of high powers of $X$ diverge, and the supercharge equations of motion can fail for operators that grow too fast. So some constraints in the bootstrap have to be dropped.

In section~\ref{sec:valid-equations} we discuss which ones, for matrix models with any number of supercharges. The answer depends on how fast the wavefunction falls off. For SU(2), supersymmetry leaves only two possibilities, a zero-energy state either has a power law tail with a known exponent, or it decays faster than any power. In the first case we know which equations hold. In the second case all of them hold, and we will find that the bootstrap then leads to a contradiction. A normalizable zero-energy state must therefore have a power law tail. BFSS allows such a tail, but the models with eight and four supercharges do not. In section~\ref{sec:bfss-finiteN} we bound correlators in the BFSS ground state for $N=2,3,4$, and in section~\ref{sec:less-susy} we count the zero-energy states of the SU(2) models.

\subsection{Setting up the bootstrap}
\label{sec:finiteN-setup}

The bootstrap problem at finite $N$ is set up as in section~\ref{sec:infiniteN}, with three differences. First, there is no large $N$ factorization, so we keep expectation values of products of traces as independent variables. The constraints are linear in these variables, and we do not need scanning or relaxation. Finite matrices obey trace relations that relate different products of traces (preserving the overall level). We express all correlators in a basis of $\SO(9)\times\SU(N)$ invariant polynomials in the components of $X,P,\psi$, so the trace relations hold automatically.

Second, we impose positivity of $\<\cO_i^\dagger \cO_j\>$ for all polynomials $\cO_i$ of level at most $\ell/2$ in the components, and not only for operators with one pair of color indices. There is one matrix for each irrep of $\SO(9)\times\SU(N)$. For $N\geq3$, charge conjugation splits the matrices of self-conjugate SU($N$) irreps into two blocks and identifies those of conjugate irreps, while for $N=2$ it is a gauge transformation.

Third, we impose the supercharge equations of motion for each ordering separately,
\begin{align}
    \<Q_\alpha \cO^\alpha\> = \<\cO^\alpha Q_\alpha \>=0,
\end{align}
and not only for the anticommutator as in section~\ref{sec:settingup}. We also impose $\<\cO H\>=0$. These equations only hold if $\cO^\alpha$ and $\cO$ do not grow too fast at large $X$, see section~\ref{sec:valid-equations}. Finally, we impose invariance of the state under gauge transformations and rotations.

We solve these constraints exactly or with at least 256 bits of precision, and then perform facial reduction as in section~\ref{sec:facialreduction}. We solve most of the SDPs with SDPA-DD~\cite{SDPA-GMP}. For SU(2) at levels 14 to 16 and SU(3) at level 11 we use a GPU version of {\tt SDPB} with 64 to 384 bits of precision. As at infinite $N$, our final bounds are numerical. Table~\ref{tab:finiteNsizes} shows the sizes of the resulting SDPs for $N=2,3,4$, before and after facial reduction.

\begin{table}[t]
\centering
\begin{tabular}{cc|ccc|cccc}
\toprule
 & & \multicolumn{3}{c|}{before} & \multicolumn{4}{c}{after} \\
$N$ & level & variables & rows & largest & variables & rows & largest & blocks \\
\midrule
2 & 9 & 11 & 291 & 19 & 6 & 136 & 9 & 51 \\
 & 10 & 16 & 696 & 32 & 11 & 543 & 22 & 97 \\
 & 11 & 16 & 1227 & 62 & 11 & 858 & 43 & 119 \\
 & 12 & 23 & 2848 & 74 & 18 & 2369 & 56 & 188 \\
 & 13 & 23 & 5021 & 189 & 18 & 3973 & 144 & 225 \\
 & 14 & 37 & 11221 & 220 & 32 & 9364 & 177 & 334 \\
 & 15 & 37 & 19806 & 570 & 32 & 16050 & 426 & 394 \\
 & 16 & 80 & 43123 & 688 & 59 & 32293 & 518 & 426 \\
\midrule
3 & 9 & 56 & 1149 & 37 & 39 & 324 & 11 & 116 \\
 & 10 & 278 & 3792 & 64 & 253 & 2722 & 45 & 258 \\
 & 11 & 278 & 8490 & 208 & 253 & 4499 & 101 & 324 \\
 & 12 & 1857 & 27235 & 299 & 1822 & 23380 & 262 & 579 \\
\midrule
4 & 9 & 117 & 2116 & 63 & 76 & 458 & 12 & 177 \\
 & 10 & 991 & 8197 & 110 & 281 & 1094 & 23 & 219 \\
 & 11 & 991 & 20792 & 441 & 404 & 4378 & 127 & 386 \\
\bottomrule
\end{tabular}
\caption{\label{tab:finiteNsizes}Sizes of the bootstrap SDP at finite $N$ before and after facial reduction, with the same notation as in table~\ref{tab:facialreductionsizes}. The blocks are split by charge conjugation. At finite $N$ the constraints are linear, so $\<\tr X^2\>$ and $\<K\>$ are included among the variables. For SU(2) at levels 14 and 15, we list the sizes with all equations, before dropping any of them.}
\end{table}

\paragraph{Number of independent correlators.}
After imposing the trace relations, the number of independent correlators grows polynomially with the level at fixed $N$ and large level. At infinite $N$, this growth is exponential.
To see the polynomial growth at finite $N$, we can explicitly write out all the operators in terms of components of $X,P,\psi$. At a fixed $N$, we can expand every letter as
\begin{equation*}
    X^{I} = \sum_{a=1}^{N^2-1} X_{a}^{I} T^{a}.
\end{equation*}
So $X$ and $P$ have $9(N^2-1)$ components each and $\psi$ has $16(N^2-1)$, and any product of traces is a polynomial in these. The (anti-)commutator of two components is a number, so exchanging two neighboring components only produces additional terms of lower level. We can therefore use the canonical (anti-)commutation relations to put the components in a canonical order. For example, we can move all the $X$'s to the left and all the $P$'s to the right of the $X$'s, with the $\psi$'s last, and then do the same for the lower-level terms. Every operator of level at most $\ell$ is then a linear combination of ordered monomials. In each monomial, a component of $X$ or $P$ appears to a power between $0$ and $\ell$, while a component of $\psi$ appears at most once, since its square is a number. The number of independent correlators up to level $\ell$ is therefore at most
\begin{equation*}
    2^{16(N^2-1)}\,(\ell+1)^{18(N^2-1)},
\end{equation*}
which is a polynomial in $\ell$ at fixed $N$. The trace relations hold automatically when operators are written in components, and the remaining constraints are linear, so they can only reduce this number. 

At infinite $N$, factorization leaves the single-trace correlators as the independent variables, and there are no trace relations. The order of the letters inside a trace now matters. For example, the traces built only from $X$'s are labeled by words in 9 letters, up to cyclic rotations and reversal, so there are at least $9^\ell/(2\ell)$ of them at level $\ell$. Supersymmetry does not change this, even for $\SO(9)$ singlets, whose number still grows at least as $3^\ell$ up to a power of $\ell$.\footnote{Let us give a proof. Let $\partial_I$ be the derivative of a trace under $X^I\to X^I+x^I\mathbf{1}$, which removes one $X^I$ at a time. Suppose that $\cO$, a combination of singlet traces of $\ell$ $X$'s, is fixed by supersymmetry, $\cO=\sum_\alpha Q_\alpha \cO^\alpha$ up to lower levels, where $Q_\alpha$ acts by (anti-)commutators. The gauge constraint does not affect the argument, since it is invariant under $Q_\alpha$ and under the shifts below, and every term in it contains a $P$ or two $\psi$'s. Then $Q_1\cdots Q_{16}\cO$ is a time derivative, since one supercharge appears twice and squares to $H$. Under $\psi\to\psi+\eta\mathbf{1}$ we have $Q_\alpha\to Q_\alpha+(\Gamma^I\eta)_\alpha\partial_I$, so the terms with $\eta_1\cdots\eta_{16}$ give, up to a sign,
\begin{equation*}
    \det(\Gamma^I\partial_I)\,\cO=(\partial^2)^8\cO=\frac{dW}{dt},
\end{equation*}
where $W$ has level $\ell-17$. Now shift $P^I\to P^I+p^I\mathbf{1}$. The left side does not change, while $d/dt\to d/dt+p\cdot\partial$. Since $W$ has fewer than $\ell/2-8$ $P$'s, matching powers of $p$ gives $(p\cdot\partial)^{\ell/2-8}(\partial^2)^8\cO=0$ for every $p$, and hence $(\partial^2)^{\ell/4+4}\cO=0$ when $\ell$ is a multiple of 4. This operator maps the singlet traces of $\ell$ $X$'s onto all singlet traces of $\ell/2-8$ $X$'s, because its transpose, which inserts pairs $X^IX^I$ in all positions, has no kernel. The number of independent singlets at level $\ell$ is therefore at least the number of singlet traces of $\ell/2-8$ $X$'s, which grows as $9^{\ell/2}=3^\ell$ up to a power of $\ell$.}  

\subsection{Power law tails and equations of motion}
\label{sec:valid-equations}

The supercharge equations of motion $\<Q_\alpha \cO^\alpha\>=\<\cO^\alpha Q_\alpha\>=0$ and the energy equation $\<\cO H\>=0$ need some care. Even if $\ket\Omega$ is normalizable, $\cO\ket\Omega$ may not be, and then these equations can fail. If we imposed them anyway, we could exclude a state that does exist (see~\cite{Berenstein:2022ygg} for a related issue on the half-line). We first explain this for a free particle, and then turn to the matrix models.

\subsubsection{Free particle}
\label{sec:point-particle}

Consider a free non-relativistic particle moving on a line $H = p^2/(2m)$. This is an $\mathcal{N}=1$ supersymmetric Hamiltonian with $H= Q^2, Q = \frac{p}{\sqrt{2m}}$. The spectrum has scattering states with $\inf \text{spec}( H)=0$. Suppose we want to rule out a normalizable zero-energy state using bootstrap. We will prove this by contradiction. Suppose that such a state exists; we could then consider the constraints
\begin{equation}
    \<Q \cO\> =  \<\cO Q \> =0. %
\end{equation}
The canonical commutation relation $[x,p] = i$ together with normalizability of the states implies $\<[x,p]\> = i$.
But this contradicts the supercharge equation of motion $\<[Q, x]\> = 0$.
Thus, even without using positivity, we have a contradiction. In the language of semidefinite programming, a problem is {\it strongly infeasible} if it remains infeasible when sufficiently small errors are allowed. This is the case here, since we still find a contradiction if we weaken the constraint to $\<Q \cO\> = \epsilon$ with small $\epsilon$.

The above proof implicitly assumed that $\cO \ket\Omega$ is a normalizable state; otherwise the inner product $\bra \Omega Q \cO \ket \Omega$ suffers from a $0 \times \infty$ ambiguity that could render it finite. For $\cO=x$ this is equivalent to assuming that $\<x^2\>$ is finite.

To prove that a normalizable state $\ket\Omega$ with $E=0$ does not exist, without assuming that $\<x^2\>$ is finite, let us introduce a new state
\begin{equation}
    \chi(x) =
\begin{cases}
  \psi(x), & \lvert x\rvert \le R, \\[4pt]
  \left(2 - \dfrac{\lvert x\rvert}{R}\right)\psi(x), & R \le \lvert x\rvert \le 2R, \\[4pt]
  0, & \lvert x\rvert \ge 2R.
\end{cases}
\end{equation}
Here $\psi(x) = \langle x|\Omega\rangle$. For this state $\ket\chi$ all the $\<x^n\>$ are finite at finite $R$. Hence %
\begin{equation}
   \frac{ |\langle \chi| [x,p] |\chi \rangle|}{\langle \chi|\chi \rangle} \leq  2\frac{  \int_{R \leq  |x| \leq 2R} |\psi|^2 d x}{  \int |\chi|^2 dx} \equiv  \epsilon_R,
\end{equation}
where we have defined the constant $\epsilon_R$. We have used the fact that by assumption $Q \ket{\Omega} = p \ket\Omega = 0$.
Now as we take $R \to \infty$, we must have $\epsilon_R \to 0$, since the state $\ket\Omega$ is normalizable. So there must exist a sufficiently large $R$ such that
\begin{equation}
    |\<[x,p] \>_{\chi}| \leq \epsilon_R < 1.
\end{equation}
Hence we again arrive at a contradiction, now without making any assumption about the normalizability of $\cO\ket\Omega$. More generally, for $\cO=x^n$ the same computation gives an error of order $R^{n-1}\epsilon_R$. As $R\to\infty$ this vanishes for every normalizable state if $n\le1$, but for $n>1$ it vanishes only if $\psi$ falls off fast enough.

\subsubsection{Matrix models}
\label{sec:cutoff}

Let us now repeat this argument for the matrix models obtained by dimensional reduction of supersymmetric Yang--Mills theory~\cite{Claudson:1985groundstates,deWit:1988wri}. They have $d=9$, $5$, $3$ or $2$ matrices $X^I$ and $2(d-1)=16$, $8$, $4$ or $2$ supercharges $Q_\alpha$, respectively. BFSS is the model with 16 supercharges. Suppose that $\ket\Omega$ is a normalizable state with $E=0$, and let $\Omega(X)=\langle X|\Omega\rangle$ be its wavefunction. As before, we cut off the wavefunction at large $|X|$, where $|X|^2=\sum_{I,a}(X^I_a)^2$. We use a smooth radial cutoff $\eta_R$ satisfying
\begin{equation}
\label{eq:cutoff-function}
    \eta_{R}(X) =
\begin{cases}
  1, & \lvert X\rvert \le R, \\[4pt]
 0\le\eta_R\le1,\quad |\nabla\eta_R|\le C/R , & R \le \lvert X\rvert \le 2R, \\[4pt]
  0, & \lvert X\rvert \ge 2R,
\end{cases}
\end{equation}
and define $\chi_R=\eta_R\Omega$. All polynomial operators have finite expectation values in $\chi_R$, and the norm of $\chi_R$ approaches that of $\Omega$ as $R\to\infty$. Since $\chi_R$ is a normalizable state, it satisfies positivity exactly. It also satisfies the gauge and rotation equations, since $\eta_R$ is invariant under both. The only equations it can violate are those that involve $Q_\alpha$ or $H$. For these we have
\begin{equation*}
Q_\alpha\chi_R=[Q_\alpha,\eta_R]\Omega,\qquad H\chi_R=[H,\eta_R]\Omega,
\end{equation*}
which vanish outside the shell $R\le|X|\le2R$.

How large is this violation? Consider an operator $\cO$ that grows at most as $|X|^g$. We can estimate $g$ by counting letters, each $X$ contributes $1$, while the fermions are bounded and contribute $0$. Each $P$ contributes $\frac12$, since at large $|X|$ the off-diagonal modes are oscillators with frequencies of order $|X|$, and their momenta are of order $|X|^{1/2}$. The commutator $[Q_\alpha,\eta_R]$ is proportional to $\nabla\eta_R$, which gives a factor of $1/R$. In $[H,\eta_R]=-\frac12\Delta\eta_R-\nabla\eta_R\cdot\nabla$ there are two such factors, since a radial derivative of $\Omega$ also gives $1/R$.\footnote{For SU(2) we derive these estimates in appendix~\ref{app:tail}, without assuming anything about the tail. For larger $N$, the estimate for the radial derivative holds if $\Omega$ has a power law tail.} Thus the errors in the supercharge equations and in the energy equation are at most of order
\begin{equation}
\label{eq:cutoff-errors}
    R^{g-1}p_R\quad\text{and}\quad R^{g-2}p_R,\qquad p_R=\int_{R\le|X|\le2R}|\Omega(X)|^2\,dX,
\end{equation}
respectively, where $p_R$ is the probability of finding the D0-branes in the shell.

What does this mean for the bootstrap? As discussed in section~\ref{sec:facialreduction}, a bound is certified by a positive semidefinite matrix $\Lambda$. In other words, it follows from positivity together with a finite number of equations. Let us apply such a certificate to $\chi_R$, using only equations whose error vanishes as $R\to\infty$. Then the bound holds for $\chi_R$ up to an error that vanishes in this limit, and hence for $\Omega$, even if some of the expectation values in the equations diverge. In the same way, if the SDP is strongly infeasible, then its dual certificate gives a contradiction for $\chi_R$ at large enough $R$, so the state $\ket\Omega$ does not exist. We therefore drop all equations whose error does not vanish.

Which equations survive depends on how fast $p_R$ falls off. Normalizability alone only implies that $p_R\to0$, and we can then impose the supercharge equations for $g\le1$ and the energy equation for $g\le2$. If $p_R\sim R^{-a}$, we can impose the supercharge equations for $g<1+a$ and the energy equation for $g<2+a$. If $p_R$ falls off faster than any power, then all the equations hold.

Note that we do not have to remove the divergent expectation values from the SDP. An upper bound on one of them would also apply to $\chi_R$, where it becomes arbitrarily large as $R\to\infty$, so no such bound can exist at any level. Instead, they give recession directions, which we remove by facial reduction as in section~\ref{sec:facialreduction}.

\subsubsection{Zero-energy states at large separation}
\label{sec:tail}

The zero-energy bound state of SU(2) BFSS is known to have a power law tail along the flat directions~\cite{Halpern:1997fv,Graf:1998bm,Polchinski:1999br,Frohlich:1999zf,Lin:2014wka}. Consider the SU(2) model with $d$ matrices $X^I$, and let us separate the two D0-branes by a large distance $r$. As in~\eqref{eq:shellosc}, the off-diagonal modes are then oscillators with frequencies proportional to $r$, and the fermions cancel their zero-point energy. What remains is the relative motion of the D0-branes, which is described by a free superparticle with position $x^I$ and $2(d-1)$ real fermions $\psi_\alpha$,
\begin{equation}
\label{eq:free-superparticle}
    Q_\alpha\simeq(\Gamma^I\psi)_\alpha\,p^I,\qquad H\simeq\frac12\,p^2.
\end{equation}
Its wavefunction $\varphi(x)$ takes values in the $2^{d-1}$ states of the fermions. At zero energy every component of $\varphi$ is a harmonic function, so a state of definite angular momentum behaves as a power of $r$,
\begin{equation}
\label{eq:tail}
    \varphi\sim\mathcal A\,r^{-\nu},\qquad p_R\sim|\mathcal A|^2R^{d-2\nu}.
\end{equation}
Normalizability requires $2\nu>d$.

Supersymmetry fixes the possible exponents~\cite{Frohlich:1999zf}. We need the solutions of $Q_\alpha\varphi=0$ that are invariant under rotations~\cite{Sethi:2000zf,Hasler:2002invariance} and under the exchange of the two D0-branes, $x\to-x$ and $\psi\to-\psi$, which is a gauge transformation. For BFSS, the 256 states of the fermions form the representations $\mathbf{44}\oplus\mathbf{84}\oplus\mathbf{128}$ of $\SO(9)$, and there is a single solution,
\begin{equation}
\label{eq:bfss-tail}
    \varphi\propto\ket{IJ}\,\partial_I\partial_J\frac1{r^7}\sim\frac1{r^9},
\end{equation}
where $\ket{IJ}$ are the states of the $\mathbf{44}$. For eight supercharges, the 16 states of the fermions contain a vector $\ket I$ of $\mathrm{Spin}(5)$, and the only solution that decays is $\varphi\propto\ket I\,\partial_Ir^{-3}$. It is odd under the exchange, so it is not allowed. For four supercharges, the only solutions are constants. For two supercharges there are no rotation singlets. If we label the states by their angular momentum $j$, there is a decaying solution only for $|j|=5/4,13/4,\ldots$, with $\nu=|j|+1/4$.

So far we have only kept the leading terms at large $r$. If the amplitude $\mathcal A$ vanishes, could the state fall off with some other power? In appendix~\ref{app:tail} we show that this does not happen. The reason is that the corrections to~\eqref{eq:free-superparticle} are suppressed by a factor of $r^{-3/2}$, so if $\mathcal A=0$ the supercharge equations improve any bound of the form $p_R\lesssim R^{-2b}$ to $p_R\lesssim R^{-2b-3}$. We can repeat this argument as many times as we like. We conclude that every normalizable zero-energy state of the SU(2) model either has one of the tails above, or decays faster than any power.

Table~\ref{tab:valid-equations} shows which equations we can impose in each case. The second possibility, $\mathcal A=0$, can be tested directly, since all polynomial operators then have finite expectation values and the state satisfies all the supercharge and energy equations. In section~\ref{sec:less-susy} we will find that the SDP with all these equations is infeasible for each of the four models. The levels at which this happens are shown in the last column. Thus a normalizable zero-energy state must have a power law tail. For BFSS this is the $1/r^9$ tail, while for eight and four supercharges no tail is allowed, and so there is no such state.

\begin{table}[t]
\centering
\begin{tabular}{llcccc}
\toprule
supercharges & allowed tail & $p_R$ & $Q_\alpha$ & $H$ & $\mathcal A=0$ excluded at \\
\midrule
16 & $r^{-9}$ & $R^{-9}$ & $g<10$ & $g<11$ & level 16 \\
8 & none & --- & all & all & level 6 \\
4 & none & --- & all & all & level 8 \\
2 & $r^{-3/2}$ for $|j|=5/4$ & $R^{-1}$ & $g<2$ & $g<3$ & level 12 \\
 & $r^{-7/2}$ for $|j|=13/4$ & $R^{-5}$ & $g<6$ & $g<7$ & \\
 & none for other $j$ & --- & all & all & \\
\bottomrule
\end{tabular}
\caption{\label{tab:valid-equations}Normalizable zero-energy states of the SU(2) models at large separation. The second column shows the power law tail allowed by supersymmetry, and the third column the resulting probability $p_R$ of finding the D0-branes at $R\le|X|\le2R$. In the next two columns, we show for which operators we can impose the supercharge equations and the energy equation, where an operator grows at most as $|X|^g$. A state without a power law tail satisfies all of these equations. The last column shows the level at which we find that this leads to a contradiction.}
\end{table}

\subsection{Bounds on the BFSS ground state}
\label{sec:bfss-finiteN}

As we saw in section~\ref{sec:tail}, the SU(2) ground state falls off at least as fast as $1/r^9$ at large separation. The same behavior is expected for larger $N$~\cite{Lin:2014wka}. We therefore impose the supercharge equations for $g<10$ and the energy equation for $g<11$. For SU(3) and SU(4) at the levels we study, and for SU(2) up to level 13, this includes all the equations.\footnote{The antiunitary symmetry $X\to-X$, $P\to P$, $\psi\to\psi$ fixes the correlators of odd level in terms of lower ones, so odd levels add no new equations. The only operators at these levels that do not satisfy the condition are then of the form $X^{10}\psi$, which have $g=10$ and first appear at level 12. Along the flat directions they reduce to a multiple of $r^{10}\psi^\alpha$, and their leading error vanishes because $\Gamma^I$ is traceless.} For SU(2) at levels 14 to 16, we need to drop some of them.\footnote{These equations can indeed fail. For example, consider $\cO^\alpha=|X|^{10}X^I_a(\Gamma^I\psi_a)^\alpha$, which has $g=11$ and first appears at level 16. For a state with a $1/r^9$ tail, $\<\cO^\alpha Q_\alpha\>_{\chi_R}$ grows linearly with $R$.} Since commutators of the $X$'s grow more slowly than our estimate of $g$ (see table~\ref{tab:su2-closing}), we may drop more equations than necessary, but this can only weaken the bounds. The same is true at level 16, where we also leave out some of the positivity conditions.

\subsubsection{SU(2)}

\begin{figure}
\centering
\includegraphics[width=0.9\textwidth]{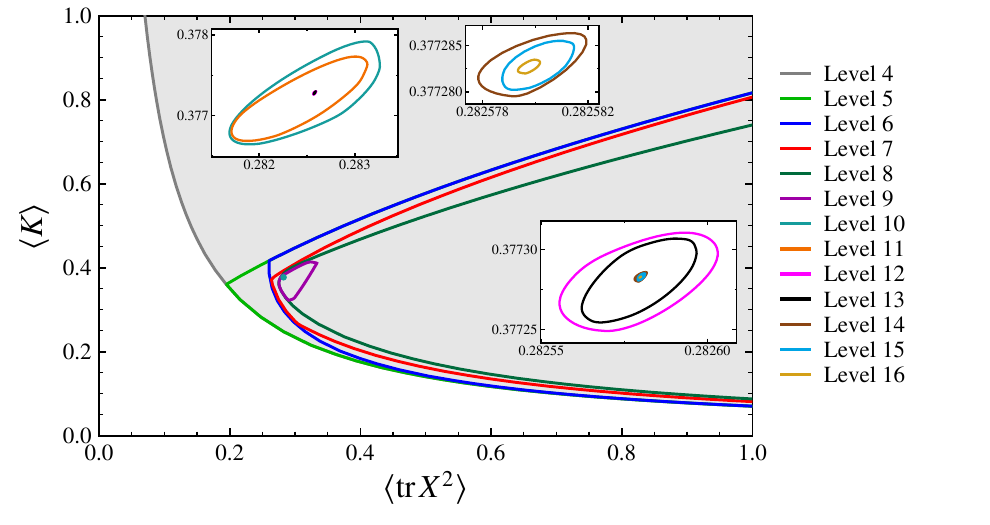}
\caption{Allowed regions for $\<\tr X^2\>,\<K\>$ obtained from the SU(2) BFSS bootstrap at levels $\ell=4,\ldots,16$. The peninsula first closes to an island at level 9.}
\label{fig:su2-kinetic}
\end{figure}

\begin{figure}[t]
\centering
\includegraphics[width=\textwidth]{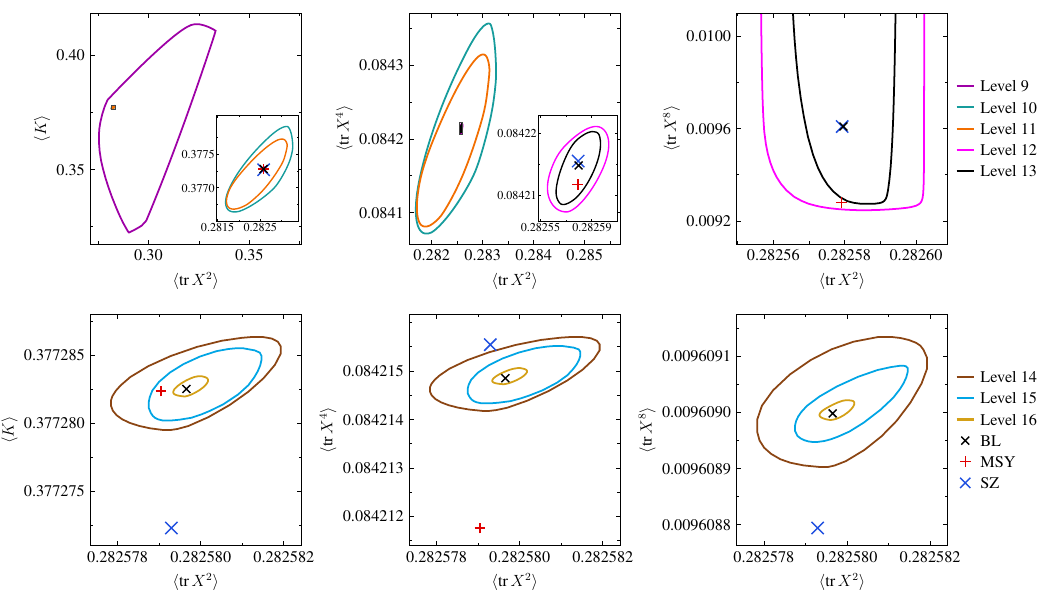}
\caption{Allowed regions for $\<\tr X^2\>,\<K\>, \<\tr X^4\>, \<\tr X^8\>$ obtained from the SU(2) BFSS bootstrap at levels $\ell=9,\ldots,16$. The crosses mark the variational results BL~\cite{Bajaj:2026sba}, MSY~\cite{Michel:2026uce} and SZ~\cite{Sanjurjo:2026axn}. The MSY value of $\<\tr X^8\>$, taken from their released data, lies below the range of the lower panel and is shown only in the upper one. The errors quoted by SZ are not drawn since they are larger than the islands at levels 14 to 16.}
\label{fig:su2-islands}
\end{figure}

We set $\lambda=g^2_{\rm YM}N=2g^2_{\rm YM}=1$. In figure~\ref{fig:su2-kinetic}, we show the allowed region for $\<\tr X^2\>,\<K\>$. The peninsula closes to an island at level 9 (both expectation values are bounded above and below). At infinite $N$ it stays open because static D0-branes at large separations solve the planar equations, see appendix~\ref{app:fixedpeninsula}. At finite $N$ this is no longer true. The positions and momenta of the D0-branes do not commute, so a state with zero momentum cannot have definite positions, and the supercharge equations exclude it just as for the free particle in section~\ref{sec:point-particle}. In the planar equations these commutators are suppressed by $1/N$, since the commutator of $X$ and $P$ comes mostly from the off-diagonal entries.

\paragraph{Higher moments and variational results.}
We can also bound the expectation values of the radial operators
\begin{equation}
    \tr(X^{2n}) = \tr \left[\frac{1}{9}\sum_{I=1}^{9} X^I X^I \right]^{n}. %
\label{eq:su2-radial-moments} 
\end{equation}
For SU(2), $X^IX^I$ is proportional to the identity matrix, so $\tr X^{2n}=(\tr X^2)^n$. The expectation values $\<\tr X^{2n}\>$ are therefore moments of the positive operator $\tr X^2$. For $n=1,2$ these are the operators of section~\ref{sec:boundslevel13}. For $n\geq3$ they differ from the moments $x_{2n}$ of appendix~\ref{app:minimacorrelators}, which contain traceless products of the $X$'s.

Figure~\ref{fig:su2-islands} shows the bounds on $\<\tr X^4\>$ and $\<\tr X^8\>$. We also use these islands to compare with the variational results of~\cite{Michel:2026uce, Bajaj:2026sba, Sanjurjo:2026axn}. Table~\ref{tab:su2-values} lists the bounds at level 16, where the island has a width of $8.3\times10^{-7}$ in $\<\tr X^2\>$ and $1.5\times10^{-6}$ in $\<K\>$. All of the values obtained from the wavefunction of~\cite{Bajaj:2026sba} lie inside these bounds. In~\cite{Michel:2026uce}, $\<K\>$ also lies inside the bounds, while $\<\tr X^2\>$, $\<\tr X^4\>$, $\<\tr X^6\>$ and $\<\tr X^8\>$ fall below them by relative amounts of $1.1\times10^{-6}$, $3.5\times10^{-5}$, $8.3\times10^{-4}$ and $3.4\times10^{-2}$. The better agreement of the higher moments in~\cite{Bajaj:2026sba} with our bounds
could be explained by the use of a power law ansatz  together with a variational functional
that gives greater weight to the tail of the wavefunction.
In~\cite{Michel:2026uce} the functional also gives greater weight to the tail, but the variational ansatz consists of polynomials
multiplied by Gaussian profiles and thus eventually decays faster than the power law,
while~\cite{Sanjurjo:2026axn} accounts for the power law tail separately
when computing the moments but minimizes the ordinary energy. %

\begin{table}[t]
\centering
\begin{tabular}{l|cc|ccc}
\toprule
 & \multicolumn{2}{c|}{level 16} & \multicolumn{3}{c}{variational} \\
 & lower bound & upper bound & BL & MSY & SZ \\
\midrule
$\<\tr X^2\>$ & 0.2825793396 & 0.2825801741 & 0.282579655 & 0.282579041 & 0.282579(21) \\
$\<K\>$ & 0.3772819869 & 0.3772834720 & 0.377282532 & 0.377282375 & 0.377272(44) \\
$\<\tr X^4\>$ & 0.0842147292 & 0.0842150607 & 0.084214852 & 0.084211760 & 0.084216(15) \\
$\<\tr X^6\>$ & 0.0266810288 & 0.0266810551 & 0.026681041 & 0.026658805 & 0.0266821(86) \\
$\<\tr X^8\>$ & 0.0096089867 & 0.0096090218 & 0.009608998 & 0.009280853 & 0.0096088(60) \\
$\<\mathcal O_6\>$ & 0.0102665754 & 0.0102666032 & 0.010266590 & --- & --- \\
$\<\mathcal O_8\>$ & 0.0164921187 & 0.0164922068 & 0.016492160 & --- & --- \\
$\<\mathcal O_{10}\>$ & 0.0108735120 & 0.0108735669 & 0.010873536 & --- & --- \\
\bottomrule
\end{tabular}
\caption{\label{tab:su2-values}Bounds for SU(2) BFSS at level 16, and the values obtained from the variational wavefunctions BL~\cite{Bajaj:2026sba}, MSY~\cite{Michel:2026uce} and SZ~\cite{Sanjurjo:2026axn}, all at $\lambda=1$. The bounds are rounded outward. The operators $\mathcal O_6$, $\mathcal O_8$ and $\mathcal O_{10}$ are defined in~\eqref{eq:su2-growth-observables}. Quoted errors in the last digits are given in parentheses. The MSY values are taken from their released data.}
\end{table}

With a $1/r^9$ tail, $\<\tr X^8\>$ is finite, while $\<\tr X^{10}\>$ diverges. Our bounds are consistent with this behavior. We find an upper bound on $\<\tr X^8\>$ at level 14, while $\<\tr X^{10}\>$ remains unbounded above. Its lower bound increases with the level, as shown in table~\ref{tab:trX10-lower}. In section~\ref{sec:less-susy} we argue that the tail is indeed present, so that $\<\tr X^{10}\>$ diverges, and that the ground state is unique. %
\begin{table}[t]
\centering
\begin{tabular}{l ccccc}
\toprule
Level & 10 & 11 & 12 & 13 & 14 \\
\midrule
$\<\operatorname{tr} X^{10} \> \geq$ & 0.00296852 & 0.00302837 & 0.00379231 & 0.00390684 & 0.00715938 \\
\bottomrule
\end{tabular}
\caption{Lower bounds on $\<\tr X^{10}\>$ obtained from the SU(2) BFSS bootstrap at levels 10--14. The value at level 14 uses all equations, before dropping any of them.}
\label{tab:trX10-lower}
\end{table}

\begin{figure}[t]
\centering
\includegraphics[width=\linewidth]{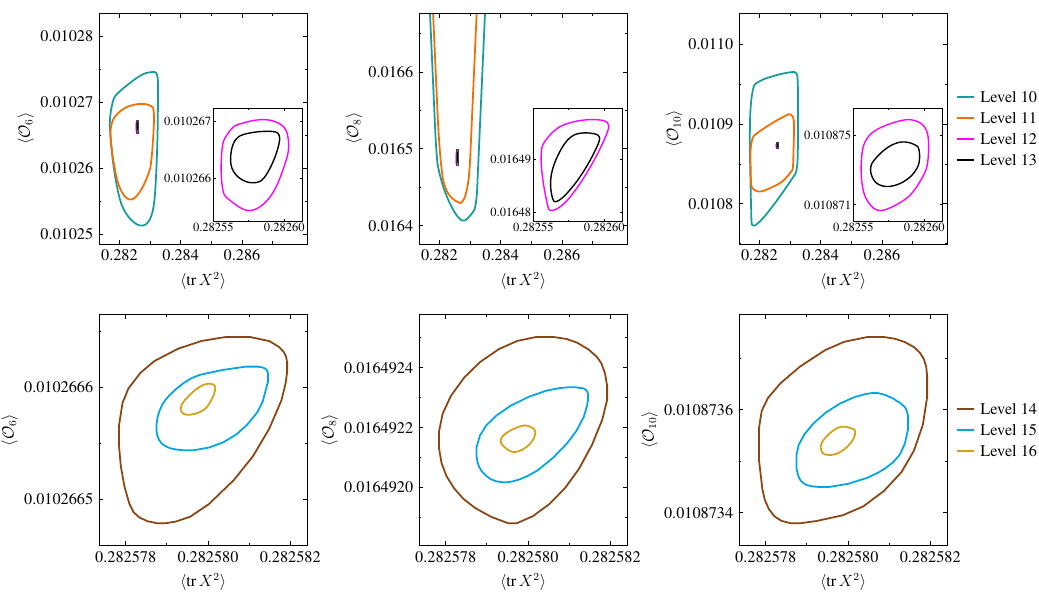}
\caption{Allowed regions for $\<\tr X^2\>$ and the commutator operators defined in~\eqref{eq:su2-growth-observables}, at levels $\ell=10,\ldots,16$. From left to right, the vertical axes are $\<\mathcal O_6\>$, $\<\mathcal O_8\>$ and $\<\mathcal O_{10}\>$. The regions first close at levels $9$ (not shown), $12$ and $10$, respectively.}
\label{fig:su2-growth-closing}
\end{figure}

\paragraph{Growth along the flat directions.}
The level at which an allowed region closes also depends on how the operator grows along the flat directions. To see this, consider the operators
\begin{align}
\mathcal O_6 &= \frac{1}{9^3}\sum_{I,J,K=1}^{9}\left|\tr\!\left(X^I[X^J,X^K]\right)\right|^2,\nonumber\\
\mathcal O_8 &= -\frac{1}{9^4}\sum_{I,J,K,L=1}^{9}\tr\!\left([X^I,X^J]^2X^KX^KX^LX^L\right),\nonumber\\
\mathcal O_{10} &= \frac{1}{9^5}\sum_{I,J,K,L,M=1}^{9}\tr\!\left([X^I,X^J]^2[X^K,X^L]^2X^MX^M\right).
\label{eq:su2-growth-observables}
\end{align}
Here $\tr=\frac12\operatorname{Tr}$, and $[X^I,X^J]^2$ means $[X^I,X^J][X^I,X^J]$. Each contracted pair of spatial indices carries a factor of $1/9$, as in~\eqref{eq:su2-radial-moments}. The subscripts give the operator levels, with each $X$ assigned level one.

As we saw in section~\ref{sec:tail}, the off-diagonal modes at large separation $r$ are oscillators with frequencies proportional to $r$. In their ground state they fluctuate by an amount of order $r^{-1/2}$, while the commuting parts of the $X$'s grow as $r$. We define $g(\cO)$ by averaging $\cO$ over these oscillator ground states at fixed $r$ and reading off the leading power $r^{g(\cO)}$. This is more precise than counting letters as in section~\ref{sec:cutoff}. A commutator needs at least one transverse fluctuation, so its square grows as $(r\,r^{-1/2})^2=r$. The trace $\tr(X^I[X^J,X^K])$ vanishes if two factors lie along the same commuting direction. Its leading term therefore contains two transverse fluctuations and grows as $r(r^{-1/2})^2=r^0$. These scalings give $g(\mathcal O_6)=0$, $g(\mathcal O_8)=5$ and $g(\mathcal O_{10})=4$.

In figure~\ref{fig:su2-growth-closing}, we show the allowed regions for these expectation values and $\<\tr X^2\>$. The regions for $\mathcal O_6$, $\mathcal O_8$ and $\mathcal O_{10}$ first close at levels $9$, $12$ and $10$, respectively. Thus the level-ten operator $\mathcal O_{10}$ closes before the level-eight operator $\mathcal O_8$, consistent with its slower growth. We collect these closing levels and those of the radial moments in table~\ref{tab:su2-closing}.

\begin{table}[t]
\centering\begin{tabular}{lccccccc}\toprule{}Observable $\cO$ & $\tr X^2$ & $\tr X^4$ & $\tr X^6$ & $\tr X^8$ & $\mathcal O_6$ & $\mathcal O_8$ & $\mathcal O_{10}$ \\\midrule{}Operator level $\ell(\cO)$ & 2 & 4 & 6 & 8 & 6 & 8 & 10 \\
Growth power $g(\cO)$ & 2 & 4 & 6 & 8 & 0 & 5 & 4 \\
First closing level $L_{\rm first}$ & 9 & 10 & 12 & 14 & 9 & 12 & 10 \\
\bottomrule
\end{tabular}
\caption{The first bootstrap level at which the allowed region for $\<\tr X^2\>,\<\cO\>$ closes. The operator level $\ell(\cO)$ counts the factors of $X$, and $g(\cO)$ is the power of $r$ after averaging over the transverse oscillators. The commutator operators are defined in~\eqref{eq:su2-growth-observables}.}
\label{tab:su2-closing}
\end{table}

The $1/r^9$ tail gives a radial probability measure proportional to $r^{-10}dr$. Hence a moment growing as $r^g$ is finite only for $g<9$. For the operators with $g(\cO)<9$ considered here, the observed closing levels agree with the rule
\begin{equation}
L_{\rm first}(\cO)=\max\left\{9,\,\ell(\cO),\,2\left\lceil\frac{g(\cO)+6}{2}\right\rceil\right\}.
\label{eq:su2-closing}
\end{equation}
Here $\ell(\cO)$ is the operator level, and the last term rounds $g(\cO)+6$ up to an even level. Taking the maximum ensures that closing occurs no earlier than level 9 or the level at which $\cO$ is included.

To justify this formula, consider a wavepacket of width $\sim R$, with the off-diagonal modes in their supersymmetric ground state. What remains is the kinetic energy of the relative motion, which is of order $1/R^2$. Since $H$ has level 4, this state violates the energy equations at level $L$ by at most $R^{L-4}R^{-2}=R^{L-6}$, and the supercharge equations by the same power. An operator that grows as $r^{g}$ can therefore only be bounded if $L\geq g+6$. 

At level $g+6$, the supercharge equation limits this growth. The supercharge equation with $\cO^\alpha=|X|^{g}X^I_a(\Gamma^I\psi_a)^\alpha$ first appears at this level, and at large separation it gives
\begin{equation*}
 (9-g)\langle r^{g}\rangle+\text{smaller terms}=0
\end{equation*}
So the expectation value $r^g$ cannot become large on its own, because the supercharge equation ties it to smaller terms.  Also, since $|X|^{g}$ is a polynomial only for even $g$, we have to round up to an even level.

\subsubsection{Higher $N$}
\begin{figure}[!h]
\centering
\includegraphics[width=0.85\textwidth]{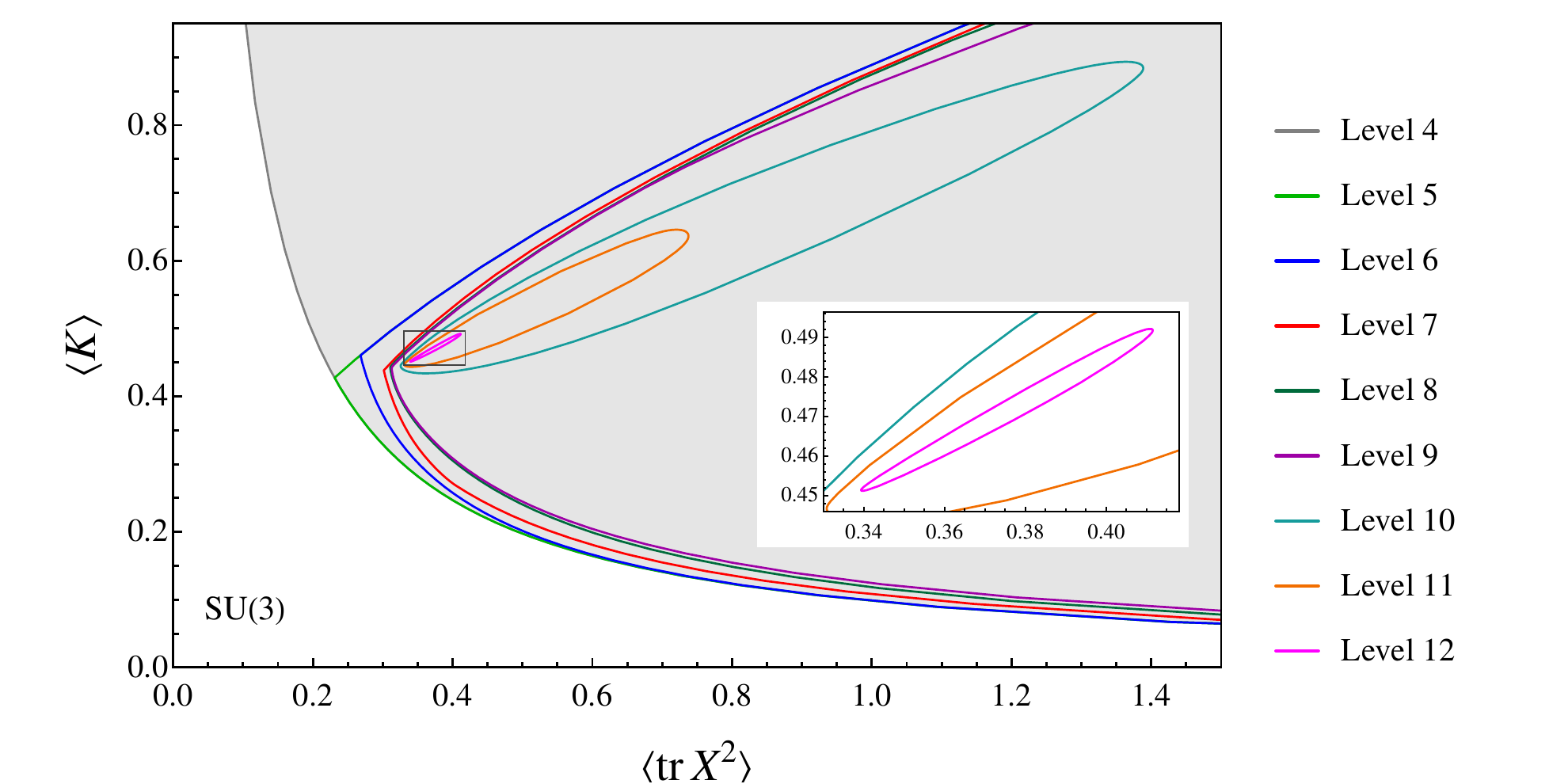}
\caption{\label{fig:su3-kinetic}Allowed regions for $\<\tr X^2\>,\<K\>$ obtained from the SU(3) BFSS bootstrap at levels $\ell=4,\dots,12$. The region first closes to an island at level 10. The inset enlarges the islands at levels 10 to 12; the level 12 island lies in $0.33934\leq\<\tr X^2\>\leq 0.41150$, $0.45117\leq\<K\>\leq 0.49215$.}
\end{figure}

\begin{figure}
\centering
\includegraphics[width=0.85\textwidth]{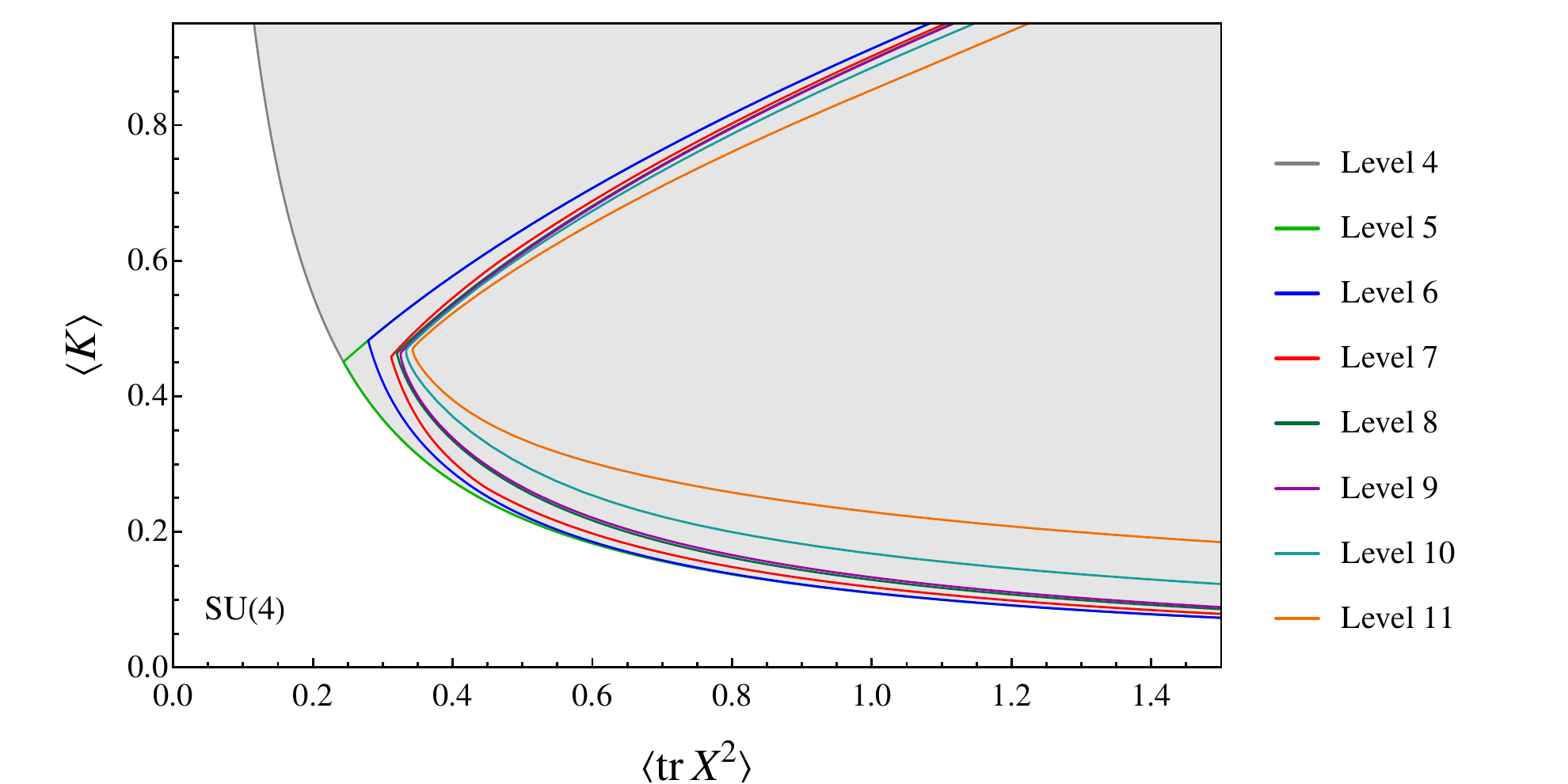}
\caption{\label{fig:su4-kinetic}Allowed regions for $\<\tr X^2\>,\<K\>$ obtained from the SU(4) BFSS bootstrap at levels $\ell=4,\dots,11$. At every level shown, $\<\tr X^2\>$ has no upper bound, so no island has formed by level 11. At level 11, the smallest allowed value is $\<\tr X^2\>=0.342955907$.}
\end{figure}

We now turn to SU(3) and SU(4), again setting $\lambda=g^2_{\rm YM}N=1$. For SU(3), the allowed region for $\<\tr X^2\>,\<K\>$ first closes to an island at level 10, and shrinks quickly by level 12 (see figure~\ref{fig:su3-kinetic}). At level 10 it extends over $0.32551\leq\<\tr X^2\>\leq1.38854$, in agreement with the island found in~\cite{Luo:2026zfg}. For SU(4), the region is still a peninsula at level 11, see figure~\ref{fig:su4-kinetic}, so we only have a lower bound on $\<\tr X^2\>$.

We can use these results to estimate the infinite-$N$ value. At fixed $\lambda$ we expect an expansion in $1/N^2$. Keeping only the first correction,
\begin{align}
    \<\tr X^2\>_N = \<\tr X^2\>_{\infty}+\frac{a_1}{N^2}, \label{eq:oneoverNsq}
\end{align}
the values at $N=2$ and $N=3$ determine both unknowns,
\begin{align}
    \<\tr X^2\>_{\infty} = \frac{9\<\tr X^2\>_{3}-4\<\tr X^2\>_{2}}{5},\qquad a_1=\frac{36}{5}\left(\<\tr X^2\>_{2}-\<\tr X^2\>_{3}\right).
\end{align}
Using the SU(2) island at level 16 and the SU(3) island at level 12, we find
\begin{align}
    0.3847\leq\<\tr X^2\>_{\infty}\leq 0.5147,\qquad -0.929\leq a_1\leq -0.408.
\end{align}
The same extrapolation for the kinetic energy gives $0.5102\leq\<K\>_\infty\leq 0.5841$. These ranges come almost entirely from the size of the SU(3) island. They are estimates and not rigorous bounds, since we neglected higher orders in $1/N^2$. For example, adding a term $a_2/N^4$ to (\ref{eq:oneoverNsq}) would shift $\<\tr X^2\>_\infty$ by $a_2/36$.

The extrapolated values are consistent with our other bounds. They lie inside the infinite-$N$ peninsula at level 13 in figure~\ref{fig:trxsqscanlevel11}, where $\<\tr X^2\>\geq 0.37455$. For $N=4$, (\ref{eq:oneoverNsq}) gives $0.3592\leq\<\tr X^2\>_{4}\leq 0.4567$, in agreement with the SU(4) lower bound $\<\tr X^2\>\geq 0.34295$ at level 11.

In section~\ref{sec:boundslevel13} we also estimated the infinite-$N$ values from the minima of the higher moments. At level 13 these lie at $0.3795\leq\<\tr X^2\>\leq0.3814$, $0.5089\leq\<K\>\leq0.5103$, close to the lower ends of the extrapolated ranges and slightly below the one for $\<\tr X^2\>$. The difference may come from higher orders in $1/N^2$, since a term with $a_2\approx-0.12$ would remove it, or from the level dependence of the minima, which were at $0.3722\leq\<\tr X^2\>\leq0.3738$ at level 11.

\subsection{Counting zero-energy states}
\label{sec:less-susy}

We now turn to the number of normalizable zero-energy states in the SU(2) models. For sixteen, eight and four supercharges, the bulk index contribution is $5/4$, $1/4$ and $1/4$, respectively, and the boundary contribution was argued to be $-1/4$ in each case~\cite{Sethi:1997redux}. This suggests that BFSS has one such state, while the models with eight and four supercharges have none.\footnote{The index counts the difference between bosonic and fermionic zero-energy states, so it does not determine their number by itself.} For two supercharges, the absence of a normalizable zero-energy state was proved in~\cite{Frohlich:1997groundstates}.

Section~\ref{sec:tail} suggests a simple way to count these states using the bootstrap. Suppose that the SDP with all the supercharge and energy equations is infeasible. Then no zero-energy state decays faster than any power, so every normalizable zero-energy state has a nonzero amplitude for one of the allowed power law tails. Two independent states $\ket{\Omega_1}$ and $\ket{\Omega_2}$ cannot share the same tail. If their amplitudes were $\mathcal A_1$ and $\mathcal A_2$, then $\mathcal A_2\ket{\Omega_1}-\mathcal A_1\ket{\Omega_2}$ would be a zero-energy state without a tail, which we have just excluded. Thus the number of normalizable zero-energy states is at most the number of tails that supersymmetry allows.

We now show that the SDP with all the equations is infeasible for each of the four models. For 16 supercharges there is only one allowed tail, so there is at most one zero-energy state. For eight and four supercharges there is no allowed tail~\cite{Frohlich:1999zf}, so there is no zero-energy state. For two supercharges, only the angular momentum sectors $|j|=5/4$ and $|j|=13/4$ allow a tail, and we discuss them separately.

\subsubsection{Sixteen supercharges}
\label{sec:sixteen-supercharges}

What happens if we naively impose all the equations for BFSS, including the ones that we dropped in section~\ref{sec:bfss-finiteN}? At level 16, we find that the SDP is infeasible.\footnote{The positivity conditions of level 14 are already enough. The contradiction comes from the supercharge equations with $g=11$.} Since $1/r^9$ is the only allowed tail, the SU(2) BFSS model has at most one normalizable zero-energy state. This state must have $\mathcal A\neq0$, so $\<\tr X^{10}\>$ diverges.

The uniqueness of the SU(2) ground state also follows from the index together with invariance under rotations~\cite{Sethi:1997redux,Sethi:2000zf}. For general $N$, it was recently proved that there is exactly one normalizable zero-energy state~\cite{OpenAIMath:2026bfssunique}. The argument above does not use the index. So far we have only established the infeasibility at level 16 numerically. An exact dual certificate would turn this argument into a proof.

\subsubsection{Eight supercharges}
\label{sec:eight-supercharges}

The model with eight supercharges (the $\mathcal N=8$ model) is obtained by reducing six-dimensional SU(2) SYM~\cite{Claudson:1985groundstates,Sethi:2000zf}. For each gauge generator, there are five bosonic variables $X_a^I$ and eight real fermions $\psi_{\alpha a}$, with $I=1,\ldots,5$, $a=1,2,3$ and $\alpha=1,\ldots,8$. We use the normalization
\begin{align*}
[X_a^I,P_b^J]&=i\delta_{ab}\delta^{IJ},\qquad
\{\psi_{\alpha a},\psi_{\beta b}\}=\delta_{\alpha\beta}\delta_{ab},\\
Q_\alpha&=(\Gamma^I\psi_a)_\alpha P_a^I
+\frac12\epsilon_{abc}(\Gamma^{IJ}\psi_a)_\alpha X_b^IX_c^J,
\qquad H=\frac18Q^\alpha Q_\alpha.
\end{align*}
Here $\Gamma^I$ are real symmetric matrices satisfying $\{\Gamma^I,\Gamma^J\}=2\delta^{IJ}$, and $\Gamma^{IJ}=\frac12[\Gamma^I,\Gamma^J]$, and repeated indices are summed. The model also has an SU(2)$_R$ symmetry that rotates the fermions and leaves the bosons fixed.

\begin{figure}[t]
\centering
\includegraphics[width=0.60\linewidth]{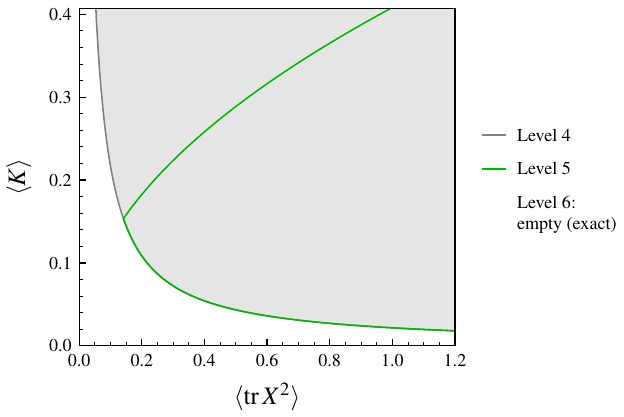}
\caption{Allowed regions for SU(2) SYM quantum mechanics with eight supercharges. The regions are open at levels 4 and 5 and empty at level 6, as follows from~\eqref{eq:eight-identity}. We use the same normalization as in the SU(2) BFSS plots, $\<\tr X^2\>=\<X_a^IX_a^I\>/36$ and $\<K\>=\<P_a^IP_a^I\>/72$.}
\label{fig:eight-exclusion}
\end{figure}

The continuous spectrum extends down to zero~\cite{deWit:1988xki}. Suppose that a normalizable state $\ket\Omega$ exists at $E=0$. Supersymmetry, gauge invariance and the $\mathrm{Spin}(5)$ singlet condition~\cite{Sethi:2000zf} imply
\begin{equation*}
Q_\alpha\ket\Omega=G_a\ket\Omega=J^{IJ}\ket\Omega=0.
\end{equation*}
We impose the following equations, without using positivity:
\begin{align*}
\<\cO^\alpha Q_\alpha\>&=\<Q_\alpha \cO^\alpha\>=0,\\
\<\cO_aG_a\>&=\<\cO_{IJ}J^{IJ}\>=0,
\end{align*}
where $\cO^\alpha$, $\cO_a$ and $\cO_{IJ}$ are polynomial operators with the indicated indices, and $\cO^\alpha$ contains at most one $X$ and no $P$. Let us define
\begin{equation*}
\begin{gathered}
A^\alpha=X_a^I(\Gamma^I\psi_a)^\alpha,\qquad
Z_a=\epsilon_{abc}\psi_b\psi_c,\qquad
B^{IJ}=\psi_a\Gamma^{IJ}\psi_a,\\
G_a=\epsilon_{abc}X_b^IP_c^I-\frac{i}{2}Z_a,\qquad
J^{IJ}=X_a^IP_a^J-X_a^JP_a^I-\frac{i}{4}B^{IJ}.
\end{gathered}
\end{equation*}
 Using the canonical relations, we find an operator $\cO^{\star\alpha}$, linear in $X$ and cubic in the fermions, such that\footnote{An explicit choice is
\begin{equation*}
\begin{aligned}
\cO^{\star\alpha}=\Bigl[X_a^I\Bigl(&72(\Gamma^I\psi_b)^\alpha(\psi_a\psi_b)
+130\psi^\alpha_b(\psi_a\Gamma^I\psi_b)\\
&-26(\Gamma^I\Gamma^J\psi_b)^\alpha(\psi_a\Gamma^J\psi_b)
-25(\Gamma^J\psi_a)^\alpha B^{IJ}\\
&+\frac72(\Gamma^I\Gamma^{JK}\psi_a)^\alpha B^{JK}\Bigr)\Bigr]_{\rm A}.
\end{aligned}
\end{equation*}
The subscript $\mathrm A$ means that we sum over the six orderings of the three fermions with the sign of each permutation and divide by six. This includes the fermions in $B^{IJ}$. Both spatial indices in $B^{IJ}J^{IJ}$ are summed over all ordered pairs, which fixes the coefficient $30$ in~\eqref{eq:eight-identity}.}
\begin{align}
156\,\mathrm{Im}\<A^\alpha Q_\alpha\>
+\mathrm{Im}\<\{\cO^{\star\alpha},Q_\alpha\}\>
&=2160\<1\>+360\,\mathrm{Im}\<Z_aG_a\>
\nonumber\\
&\quad-30\,\mathrm{Im}\<B^{IJ}J^{IJ}\>.
\label{eq:eight-identity}
\end{align}
Every term except $2160\<1\>$ vanishes by the supercharge, gauge and rotation equations. We therefore obtain $2160\<1\>=0$, contradicting $\<1\>=1$. The required operators are all present at level 6, where the allowed region becomes empty in figure~\ref{fig:eight-exclusion}.

Note that this argument only uses the normalizability of $\Omega$, since $A^\alpha$ and $\cO^{\star\alpha}$ contain one $X$ and no $P$, and hence have $g=1$. Explicitly, for the cutoff state $\chi_R$ the gauge and rotation terms in~\eqref{eq:eight-identity} vanish, and we obtain
\begin{equation}
2160\|\chi_R\|^2\le C\int_{R\le|X|\le2R}|\Omega(X)|^2\,d^{15}X\longrightarrow0,
\label{eq:eight-cutoff}
\end{equation}
where $C$ is independent of $R$. As $R\to\infty$, the right-hand side tends to zero because $\Omega$ is normalizable, while $\|\chi_R\|^2\to\|\Omega\|^2>0$. This is a contradiction, so there is no normalizable zero-energy state.

\subsubsection{Four supercharges}
\label{sec:four-supercharges}

The model with four supercharges (the $\mathcal N=4$ model) is obtained by reducing four-dimensional SU(2) SYM~\cite{Claudson:1985groundstates,Sethi:1997redux}. The supercharges and generators have the same form as in section~\ref{sec:eight-supercharges}, now with $I=1,2,3$, $\alpha=1,\ldots,4$ and $H=\frac14Q^\alpha Q_\alpha$.

\begin{figure}[t]
\centering
\includegraphics[width=0.60\linewidth]{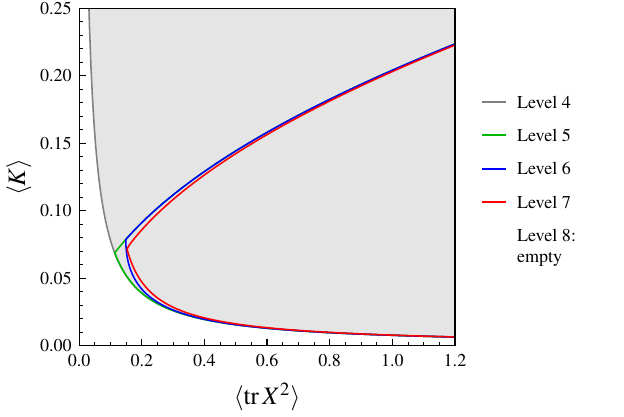}
\caption{Allowed regions for SU(2) SYM quantum mechanics with four supercharges. The regions are open at levels 4 to 7 and empty at level 8. We use the same normalization as in figure~\ref{fig:eight-exclusion}.}
\label{fig:four-exclusion}
\end{figure}

Suppose that a normalizable state $\ket\Omega$ with $E=0$ exists. It must be invariant under rotations~\cite{Hasler:2002invariance}, and by section~\ref{sec:tail} it decays faster than any power. We can therefore impose all the supercharge, energy, gauge and rotation equations, together with positivity of $M_{ij}=\<\cO_i^\dagger\cO_j\>$. At level 7 these conditions still have solutions, while at level 8 the SDP is strongly infeasible, see figure~\ref{fig:four-exclusion}.\footnote{Let $M_b$ denote the blocks of $M$. After imposing the linear equations and $\<1\>=1$, denote the remaining expectation values by $z$. We compute
\begin{equation}
\theta=\sup_{z,t}\bigl\{t:\ M_b(z)-tI\succeq0\ \text{for every block }b\bigr\}.
\label{eq:four-margin}
\end{equation}
This maximizes the smallest eigenvalue over all values of $z$, without bounding their size. We find $\theta\simeq-0.0697$ at level 8. Thus we still find a contradiction if we weaken positivity to $M\succeq-\epsilon I$ with $0<\epsilon<-\theta$.} Hence there is no normalizable zero-energy state.

As for eight supercharges, we can also reach this conclusion using only the equations that hold for any normalizable state, although this requires higher levels and the U(1) symmetry of the model. The four real fermions of each color can be arranged into two complex fermions $f_{sa}$, with $s=1,2$ and $a=1,2,3$. The fermion number $N_F$ of these six complex modes commutes with $H$, so we can project $\ket\Omega$ onto a sector of definite charge $q=(N_F-3)/2$. A $\mathrm{Spin}(3)$ singlet has even fermion number,\footnote{An odd number of spinors cannot combine with orbital angular momentum to give spin zero.} and reflection sends $q$ to $-q$, so it is enough to consider $|q|=1/2$ and $|q|=3/2$. We impose
\begin{equation*}
\<\cO^\alpha Q_\alpha\>
=\<Q_\alpha \cO^\alpha\>=0,
\end{equation*}
where $\cO^\alpha(X,\psi)$ contains at most one $X$ and no $P$, and
\begin{equation}
\frac12\<\{\cO,H\}\>
=\mathrm{Re}\<\cO H\>=0,
\qquad \cO^\dagger=\cO,
\label{eq:four-energy}
\end{equation}
where $\cO(X,\psi)$ contains at most two $X$'s and no $P$. Together with positivity, these equations are strongly infeasible at level 9 for $|q|=3/2$ and at level 12 for $|q|=1/2$.\footnote{We find $\theta\simeq-0.0480$ and $\theta\simeq-2.94\times10^{-6}$, respectively.}

\subsubsection{Two supercharges}
\label{sec:two-supercharges}

The model with two supercharges (the $\mathcal N=2$ model) is obtained by reducing three-dimensional SU(2) SYM. The supercharges and generators are as in section~\ref{sec:eight-supercharges}, with $I=1,2$, $\alpha=1,2$ and $H=\frac12Q^\alpha Q_\alpha$. Fr\"ohlich and Hoppe~\cite{Frohlich:1997groundstates} rigorously proved that this model has no normalizable state with $E=0$, without an additional decay assumption.\footnote{The separate argument for general SU($N$) by Hoppe and Yau~\cite{Hoppe:1997fr} is incomplete at configurations where the matrices commute, as noted in their paper. This does not affect the SU(2) theorem of~\cite{Frohlich:1997groundstates}.}

Suppose that such a state $\ket\Omega$ exists. Since $[H,J^{12}]=0$, it is enough to consider a nonzero projection onto definite angular momentum $j$. Pair the real fermions into $f_a=(\psi_{1a}+i\psi_{2a})/\sqrt2$, and let $N_F=\sum_a f_a^\dagger f_a$, which takes the values $0,1,2,3$. The rotation generator is\footnote{We choose $\Gamma^1=\sigma_1$ and $\Gamma^2=\sigma_3$, consistently with the definition of $f_a$.}
\begin{equation}
J^{12}=L^{12}+\frac12N_F-\frac34,
\qquad L^{12}=X_a^1P_a^2-X_a^2P_a^1.
\label{eq:two-angular-momentum}
\end{equation}
Here $N_F$ is not separately conserved, but since $L^{12}$ has integer eigenvalues, we have $j\in\frac12\mathbb Z+\frac14$, so there is no rotation singlet~\cite{Hasler:2002invariance}. For a normalizable zero-energy state, $\|J^{12}\Omega\|\le\frac92\|\Omega\|$~\cite{Hasler:2002invariance}, and reflection relates the two signs of $j$, leaving nine values $|j|=(2n+1)/4$, with $n=0,\ldots,8$. 

Only two of these sectors, $|j|=5/4$ and $|j|=13/4$, allow a power law tail (see table~\ref{tab:valid-equations}). A state in any of the other seven sectors decays faster than any power, so we can impose all the supercharge, energy and gauge equations. Together with positivity, they are feasible at level 10, infeasible at level 11, and strongly infeasible at level 12, even without fixing $j$, which excludes all seven sectors at once.

In the other two sectors we can only impose the equations with $g$ in the range of table~\ref{tab:valid-equations}, together with the gauge equations and $(J^{12}-j)\ket\Omega=0$, which hold exactly for $\chi_R$. For $|j|=13/4$ these are strongly infeasible already at level 6. For $|j|=5/4$ the tail falls off only as $r^{-3/2}$, so even $\<\tr X^2\>$ diverges. Interestingly, the bootstrap finds the same behavior: the lower bound on $\<\tr X^2\>$ grows from $0.23$ at level 8 to $0.78$ at level 11, and at level 12 there is no solution with a finite value of $\<\tr X^2\>$. If we allow $\<\tr X^2\>$ to diverge, however, we find no contradiction up to level 14.\footnote{In other words, the SDP is infeasible but not strongly infeasible. We find $\theta=0$ in~\eqref{eq:four-margin}, so there is no dual certificate that we could apply to $\chi_R$.} Thus our equations exclude every zero-energy state except one with $|j|=5/4$ and an $r^{-3/2}$ tail, and this last possibility is excluded by the theorem of~\cite{Frohlich:1997groundstates}.

We conclude that BFSS is the only one of these SU(2) models with a normalizable zero-energy state.

\section{Adjoint gaps}
\label{sec:adjoint}

\subsection{Vanishing adjoint gap at finite $N$}

At finite $N$ we expect the adjoint gap to vanish. Physically, we can separate the D0-branes by a large distance $R$ and give them SU($N$) angular momentum at an energy cost of order $1/R^2$~\cite{Maldacena:2018vsr}. Let us give a simple argument for this using the bootstrap.

Define the operator $r^2=\tr X^2$ and let $p(R)$ be the probability that $r>R$ in the ground state. Consider the adjoint operator
\be
    \cO^I=\frac{X^I}{r}\chi(r/R),
\ee
where $\chi(u)$ is a smooth function which vanishes for $u<1$ and is equal to one for $u>2$. This operator transforms in the vector representation of $\SO(9)$ and is odd under $\cC$. Since $Q_\a$ annihilates the ground state, we have
\be
    E_{\rm adjoint}\leq
    \frac{\sum_\a\<\tr[Q^\a,\cO^I]^\dagger[Q_\a,\cO^I]\>}
    {16\<\tr\cO^I\cO^I\>}
    \lesssim \frac{1}{R^2}\frac{p(R)}{p(2R)}.
\ee
To see the second inequality, note that $[Q_\a,\cO^I]=-i(\G^J\psi)_\a\cdot\frac{\partial\cO^I}{\partial X^J}$. Since the fermions are bounded, this commutator is $O(1/R)$ and is supported on $r>R$.
Meanwhile, $\tr\cO^I\cO^I=9\chi(r/R)^2$, so the denominator is bounded below by a constant times $p(2R)$. For any power law tail, the ratio $p(R)/p(2R)$ approaches a constant, so taking $R\to\oo$ gives $E_{\rm adjoint}=0$.

Why doesn't the same argument apply at infinite $N$? Large $N$ factorization implies
\be
    \<(r^2-\<r^2\>)^2\>=0 %
\ee
Thus for $R^2>\<r^2\>$ our trial state has zero norm! In this section we will be interested in the adjoint gap defined by taking the large $N$ limit of adjoint two-point functions. From the bulk point of view, we expect that by taking the planar limit we are probing the spectrum of strings in the D0-brane geometry, as opposed to the motion of the D0-branes along their moduli space. In particular, Maldacena and Milekhin~\cite{Maldacena:2018vsr} argued that the adjoint sector is described by a folded fundamental string, with both endpoints in the UV region of the geometry. In the next section we will study this string semiclassically at large $\SO(9)$ angular momentum.

\subsection{Large $N$ adjoint gap bootstrap}

Let $E_{\rm adjoint}(\rho,c)$ be the lowest energy above the ground state probed by SU($N$)-adjoint operators in the $\SO(9)$ irrep $\rho$ with charge conjugation $\cC$ eigenvalue $c$. We follow the approach of~\cite{Lin:2025srf,Cho:2025vws}, with a slight simplification due to supersymmetry.

Consider a bosonic adjoint operator $\cO$ with these quantum numbers. By the variational principle,
\be
    E_{\rm adjoint}(\rho,c)\leq
    \frac{\<\tr\cO^\dagger H\cO\>}
    {\<\tr\cO^\dagger\cO\>}
    =\frac{\sum_\a\<\tr[Q^\a,\cO]^\dagger[Q_\a,\cO]\>}
    {16\<\tr\cO^\dagger\cO\>}.
\ee
Here we used the fact that $Q_\a$ annihilates the ground state and that $H=\frac1{16}\sum_\a Q^\a Q_\a$. The latter identity holds even on gauge non-singlets, since the gauge transformation appearing in the supersymmetry algebra drops out upon summing over the spinor index~\cite{Maldacena:2018vsr}.

The advantage of writing the bound in this way is that $[Q_\a,\cO]$ is itself a simple operator. We can compute it by commuting $Q_\a$ through each of the letters making up $\cO$, just as we did in deriving the supercharge equations of motion in section~\ref{sec:settingup}. In particular, if $\cO$ has level $\ell$, then $[Q_\a,\cO]$ has level $\ell+1/2$. Thus both the numerator and denominator are ordinary ground state correlators appearing in our bootstrap.

As a simple example, taking $\cO=X^1$ and using $[Q_\a,X^1]=-i(\G^1\psi)_\a$, we obtain
\be
    E_{\rm adjoint}([1,0,0,0],-1)
    \leq \frac{\<\tr\psi^\a\psi_\a\>}{16\<\tr(X^1)^2\>}
    =\frac{1}{2x_2}.
\ee
We can improve this bound by considering an arbitrary linear combination $\cO=\sum_i v_i\cO_i$ of operators with the same quantum numbers. Assuming that $E_{\rm adjoint}(\rho,c)\geq\mu$ gives the additional positivity constraint
\be
    H-\mu M\succeq 0,\qquad
    H_{ij}=\frac1{16}\sum_\a\<\tr[Q^\a,\cO_i]^\dagger[Q_\a,\cO_j]\>,\qquad
    M_{ij}=\<\tr\cO_i^\dagger\cO_j\>.
\ee
Let us explain why imposing charge conjugation symmetry does
not affect our bounds on the adjoint gap. In a basis where
$\cC\cO_i=c_i\cO_i$, charge conjugating a solution sends
$H_{ij}\to c_i c_j H_{ij}$ and $M_{ij}\to c_i c_j M_{ij}$,
since $\mathsf C$ commutes with the supercharges. Thus,
averaging a solution with its charge conjugate simply sets
the off-diagonal blocks between opposite signs of $c$ to
zero, preserving the positivity of $H-\mu M$. As before,
this argument applies to the convex SDP at fixed
$\mathsf C$-even scan parameters.

For fixed $\mu$ the constraint $H-\mu M\succeq 0$ is of precisely the same form as the positivity constraints in the ground state bootstrap. We obtain an upper bound on the gap by bisecting in $\mu$.

Recall that $\cC$ reverses a word of length $k$ made entirely of $X$'s and multiplies it by $(-1)^k$. For $j\geq 1$, defining $Z=X^1+iX^2$, the operators $Z^j,\qquad [X^I X^I,Z^j]$
transform in the same $\SO(9)$ irrep $[j,0,0,0]$, but have $\cC$ eigenvalues $(-1)^j$ and $(-1)^{j+1}$, respectively. Here and below we implicitly subtract the trace of matrix valued operators. In particular, there are two distinct adjoint gaps for each of these $\SO(9)$ representations.

\begin{figure}[htbp]
\centering
\includegraphics[width=\linewidth]{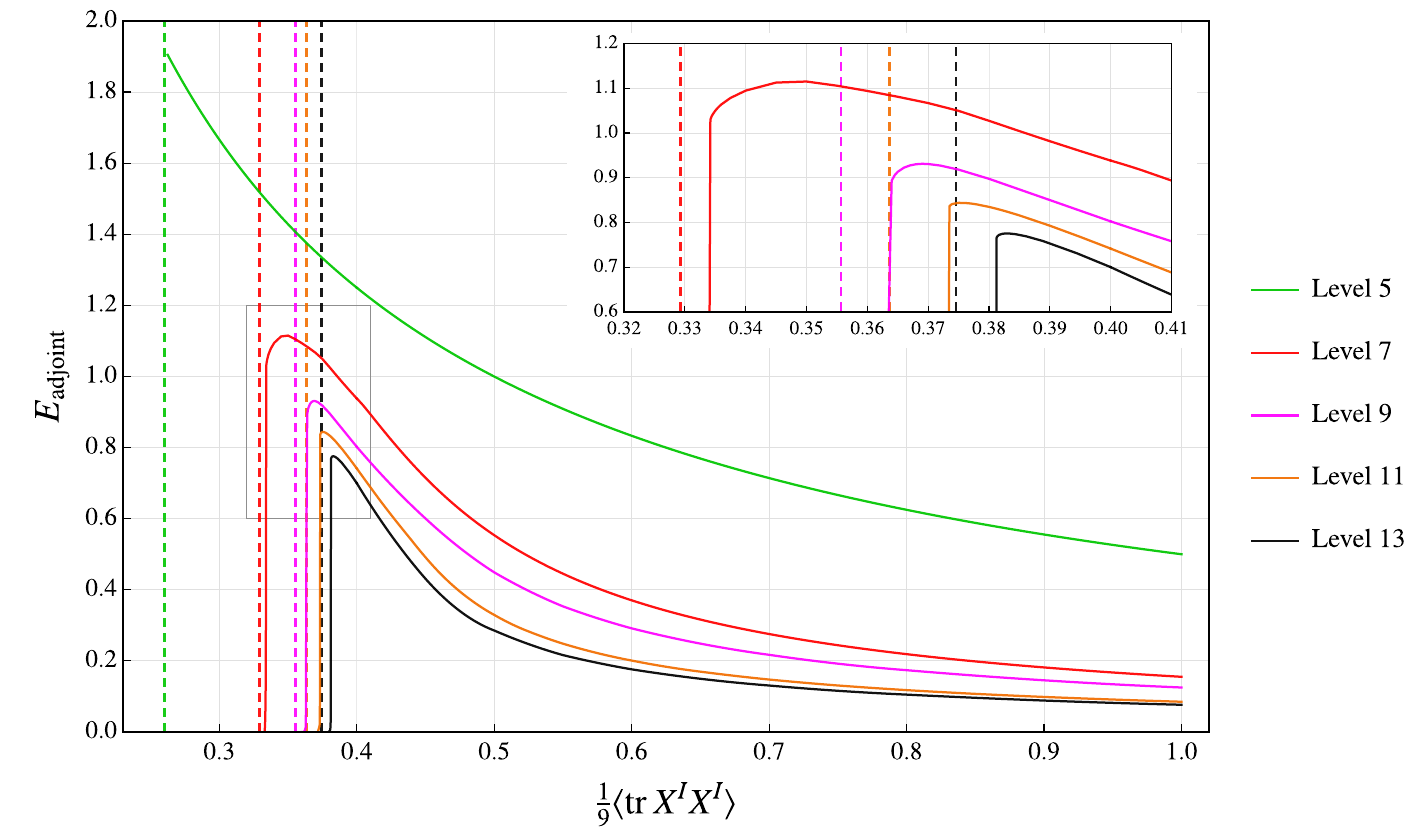}
\caption{\label{fig:adjointgapvector}Upper bounds on
$E_{\rm adjoint}([1,0,0,0],-1)$ as a function of $\<\tr X^2\>$
at levels 5 to 13. Dotted vertical lines mark the tips of the
peninsulas in figure~\ref{fig:trxsqscanlevel11}, and the inset
enlarges the region near the tips. The lines connecting the
points are to guide the eye.}
\end{figure}

In figure~\ref{fig:adjointgapvector} we bound the gap in the vector
representation with $c=-1$, which contains the elementary operator
$X^I$. At every level we apply relaxation to the multi-trace terms
containing $\<K\>$. At level 13 we also impose the fermion bound
of appendix~\ref{app:fermionbound}. The largest upper bound we find
at level 13 is approximately $0.7755$, at $x_2=0.38278$ and $0.38294$.\footnote{We
perform the bisection in $\mu$ to an accuracy of $10^{-6}$ at levels
5 to 9 and $10^{-4}$ at levels 11 and 13.}

\begin{figure}[htbp]
    \centering
    \includegraphics[width=\linewidth]{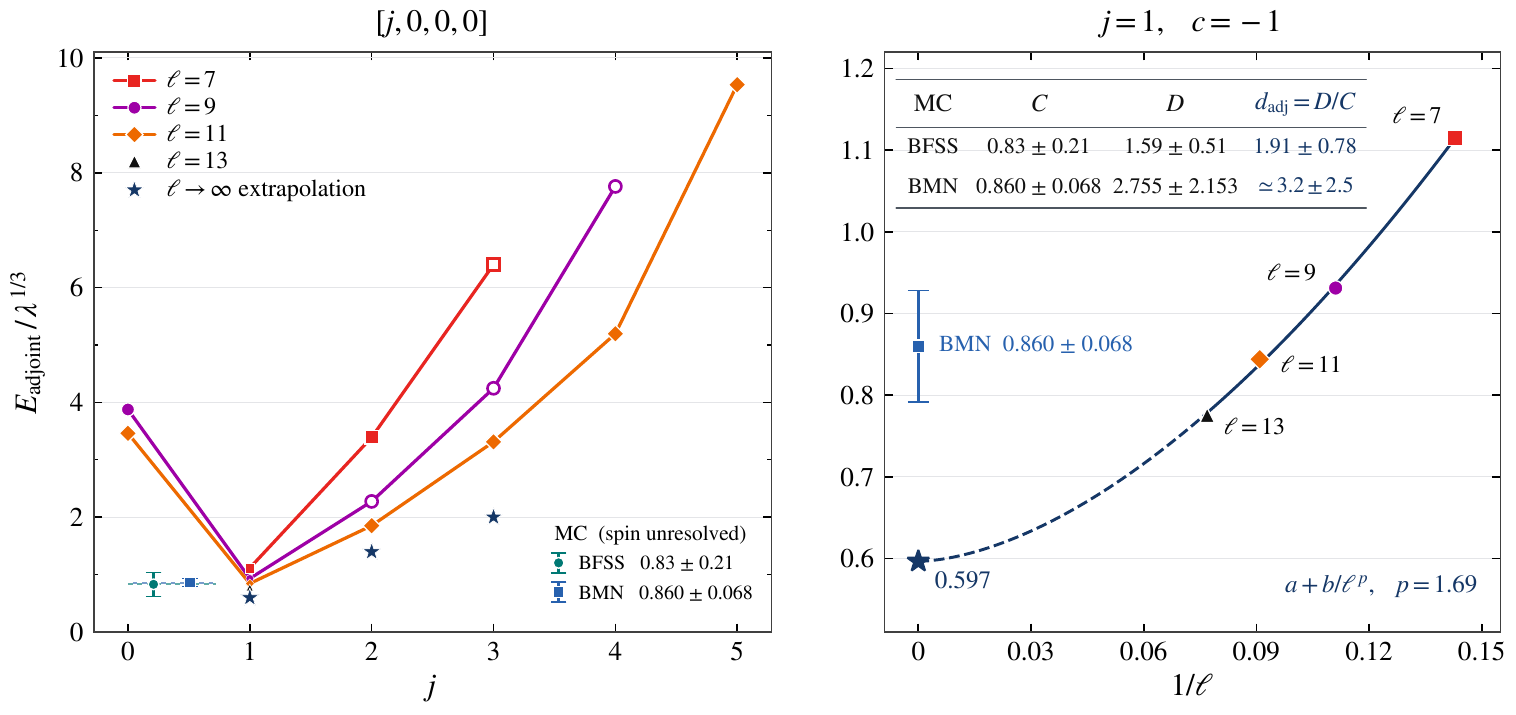}
    \caption{\textit{Left:} Estimated maxima over $x_2$ of the upper
    bounds on the adjoint gap in $[j,0,0,0]$. For the open symbols
    we use estimates from earlier scans. The horizontal positions
    of the Monte Carlo estimates are arbitrary since the
    simulations do not resolve $j$. \textit{Right:} Extrapolation
    of the same $j=1$, $c=-1$ points shown on the left.
    In both panels the stars are extrapolations to infinite level.}
    \label{fig:adjointGap}
\end{figure}

In figure~\ref{fig:adjointGap} we show bounds for the symmetric
traceless representations $[j,0,0,0]$. For $j=1$ we use the same
$c=-1$ bounds as in figure~\ref{fig:adjointgapvector}. For the other
values of $j$ we impose a common gap for both signs of $c$, thus
obtaining an upper bound on
\be
    \min_{c=\pm1} E_{\rm adjoint}([j,0,0,0],c).
\ee
Note that imposing a common gap is equivalent to imposing
the two positivity constraints for $c=\pm1$ simultaneously.
This can give a stronger bound than taking the minimum of
the two bounds obtained by bootstrapping each sector
separately, since the two constraints must be satisfied by
the same set of ground state correlators.

For each $j$ and $\ell$ we estimate the maximum of the upper bound
over $x_2$ by taking the largest value found in the scan. We start
at level 7 since the level 5 vector bound has no interior maximum.
For $j=1,2,3$ we fit these estimates to $a+b/\ell^p$, with $a,b,p$
free for each $j$. The extrapolations are approximately linear in
$j$, though for $j=2,3$ we have only three points to fit three
parameters.

It would be interesting to determine the $\SO(9)$ quantum
numbers of the lightest adjoint state. As pointed out in ~\cite{Maldacena:2018vsr}, both its energy
and its degeneracy are detectable (in principle) in the planar
thermodynamics. Assuming that a single energy level dominates
the difference between the ungauged and gauged energies at low
temperatures, we have
\be
    \frac{E_{\rm ungauged}-E_{\rm gauged}}{N^2}
    \simeq D e^{-C/T}, \qquad
    C=E_{\rm adjoint}, \qquad D=d_{\rm adj}C,
\ee
where $d_{\rm adj}$ is the degeneracy after factoring out the
SU($N$) adjoint multiplicity. We show the Monte Carlo estimates
of $C$ and $D$ from BFSS~\cite{Berkowitz:2018qhn} and from BMN
extrapolated to zero mass~\cite{Pateloudis:2022oos} in
figure~\ref{fig:adjointGap}.

The BFSS data give $d_{\rm adj}=1.91(78)$
~\cite{Berkowitz:2018qhn,Pateloudis:2022oos}, whereas a single
$\SO(9)$ vector would give $d_{\rm adj}=9$. The extrapolation
from BMN gives a considerably larger uncertainty in $d_{\rm adj}$
and is $< 3\sigma$ consistent with an $\SO(9)$ vector.\footnote{For
BMN we estimate the uncertainty in $d_{\rm adj}=D/C$ neglecting
correlations between $C$ and $D$.} One possibility is that there
are two nearly degenerate $\SO(9)$ singlets, one for each sign
of $c$. Of course, charge conjugation alone does not imply such
a degeneracy. It would be interesting to bootstrap the two
singlet gaps separately.

Although we do not have a rigorous argument, it seems somewhat
more likely to us that the adjoint ground state lies in the
vector irrep, since the vector contains words with only one
letter, whereas non-trivial singlets must contain at least
two letters.

\pagebreak
\section{Spinning string solutions}\label{sec:spinningstrings}
\newcommand{\rinf}{{r_{\infty}}}
\newcommand{\rtip}{{r_*}}
\renewcommand{\d}{\mathrm{d}}
\newcommand{\Lam}{{\lambda d_0}}
\renewcommand{\Lam}{{\lambda d_0}}

We organize the spinning string solutions by the $\mathrm{SO}(9)$
representations they carry. A tensor irrep is labeled by the row
lengths $\ell_1\geq\ell_2\geq\ell_3\geq\ell_4\geq0$ of its Young
diagram. In terms of these lengths, the Dynkin labels are
\be
\label{YoungRowsToDynkin}
 [a_1,a_2,a_3,a_4]
 =[\ell_1-\ell_2,\;\ell_2-\ell_3,\;\ell_3-\ell_4,\;2\ell_4].
\ee
To identify the irrep of a semiclassical solution, we consider 
the angular-momentum tensor $\mathcal J=(J_{ij})$.  An SO(9) rotation $R$ brings $\mathcal J$ to the form
\be
 \label{eq:spinblocks}
 R\mathcal J R^T
 =\operatorname{diag}(\ell_1\epsilon,\ell_2\epsilon,
                      \ell_3\epsilon,\ell_4\epsilon,0),
 \qquad
 \epsilon=\begin{pmatrix}0&1\\-1&0\end{pmatrix},
 \qquad
 \ell_1\geq\ell_2\geq\ell_3\geq\ell_4\geq0 .
\ee
So we see that in this coordinate system, the row lengths are just components of the angular momentum $\ell_1 = J_{12}$, etc.

We begin with a folded string rotating in the $12$-plane. It carries
a single large spin $\ell_1\simeq |J_{12}|$. We then study transverse
oscillations of this solution to find strings that also rotate in
other independent planes. This gives the leading energy cost of
adding shorter rows in the regime
$\ell_2+\ell_3+\ell_4\ll\ell_1$, with each occupied row taken large
enough to be treated classically.

\subsection{Single row solution}
We consider the string frame D0 black brane metric 
\begin{align}
\label{metric}
 \mathrm{d} s^2
 =
 -{r^{7/2}\over \sqrt{\lambda d_0}}\mathrm{d}t^2
 +{\sqrt{\lambda d_0}\over r^{7/2}}\mathrm{d}r^2
 +{\sqrt{\lambda d_0}\over r^{3/2}}\mathrm{d}\Omega_8^2 .
\end{align}
A string propagating on this background is governed by the Nambu-Goto action
\begin{align}
\label{NGaction}
        S_{\rm NG}
        =
        -{1\over 2\pi}
        \int d^2\sigma\,
        \sqrt{-\det h_{ab}},
\end{align}
We consider the following ansatz for the folded string. The string sits on the equator of the $S_8$, while rotating according to
\be
        t=\tau,\qquad r=\sigma,\qquad
        \theta={\pi\over2},\qquad
        \varphi=\Phi(\tau,r).
\ee
The induced metric is
\be
        h_{\tau\tau}
        =
        -{r^{7/2}\over\sqrt{\lambda d_0}}
        +{\sqrt{\lambda d_0}\over r^{3/2}}\dot\Phi^2,
        \qquad
        h_{\tau r}
        =
        {\sqrt{\lambda d_0}\over r^{3/2}}\dot\Phi\,\Phi',\\
        h_{rr}
        =
        {\sqrt{\lambda d_0}\over r^{7/2}}
        +{\sqrt{\lambda d_0}\over r^{3/2}}(\Phi')^2,
\ee
where $\dot\Phi = \partial_\tau \Phi$ and $\Phi' = \partial_r \Phi$. Thus
\be
\label{PhiRadicand}
        -\det h
        =
        1+r^2(\Phi')^2-{\lambda d_0\over r^5}\dot\Phi^2 .
\ee
Here we are only describing one side of the folded string, where the fold is at some $r_*$. The full action has an
 extra factor of two:
\be
\label{PhiReducedAction}
        S_\mathrm{NG}
        =
        -{1\over\pi}\int \dd \tau \,  \dd r\,
        \sqrt{1+r^2(\Phi')^2-{\lambda d_0\over r^5}\dot\Phi^2}.
\ee
The angular momentum current on the worldsheet is 
 $       j^a
        =
        {\partial{\cal L}_{\rm red}\over
        \partial(\partial_a\Phi)} .$
\begin{align}
\label{PiPhiGeneral}
        j^\tau
        &=
        {\lambda d_0\,\dot\Phi\over
        \pi r^5\sqrt{Q}},
        \qquad
        j^\sigma
        =
        -{r^2\Phi'\over \pi\sqrt{Q}} ,\\
    Q
        &=
        1+r^2(\Phi')^2-{\lambda d_0\over r^5}\dot\Phi^2. 
\end{align}
Varying the reduced action with respect to $\Phi$ gives
\be
\label{PhiPDE}
\partial_a j^a = 0
\ee
This is conservation of the target-space angular momentum current on the
worldsheet. One can check that there is a simple solution
\be
        \Phi(\tau,r)=\omega\tau.
\ee
The tip of the folded string extends from the UV region ($r=\infty$) to a constant radius $\rtip$, moving at the speed of light on the $S_8$. At this location, \eqref{PhiRadicand} vanishes:
\be
\label{tipCondition}
        \rtip^5=\lambda d_0\,\omega^2 .
\ee
One can check that no angular momentum leaks out from the tip.

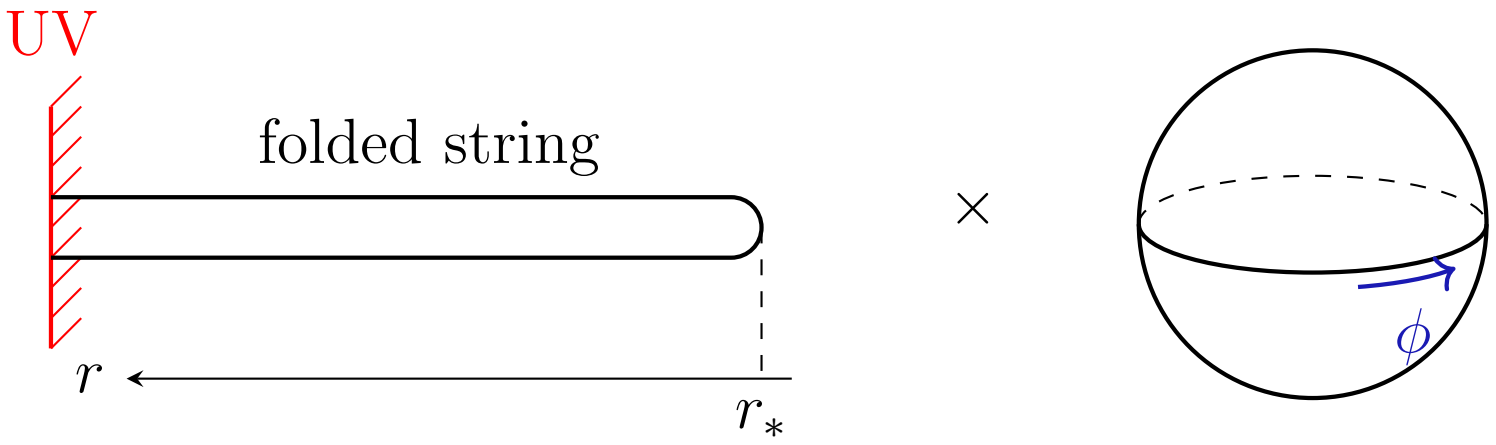
\begin{figure}
\[ \begin{tikzpicture}[baseline=(current bounding box.center)]
    \draw[thick, red] (-0.5, 0.8) -- (-0.5, -0.8);
    \foreach \y in {-0.8, -0.6, ..., 0.8}
        \draw[red] (-0.5, \y) -- (-0.3, \y+0.2);
    \node[red, above] at (-0.5, 1) {UV};
    \draw[thick] (-.5 ,0.2) -- (4,0.2) arc (90:-90:0.2) -- (-.5,-0.2);
    \node at (2,0.2) [above] {folded string};
    \draw[->, >=stealth] (4.4, -1.0) -- (0, -1.0) node[left] {$r$};
    \draw[dashed] (4.2, 0) -- (4.2, -1.0);
    \node[below] at (4.2, -1.0) {$r_*$};
    \end{tikzpicture}
\qquad   \times \qquad 
    \begin{tikzpicture}[baseline=(current bounding box.center)]
    \draw[thick] (7.2,0) circle (1.15);
    \draw[dashed] (6.05,0) arc[start angle=180, end angle=0, x radius=1.15, y radius=0.32];
    \draw[thick] (6.05,0) arc[start angle=180, end angle=360, x radius=1.15, y radius=0.32];
    \draw[->, darkblue, thick, yshift=-3pt] (7.50,-0.31) arc[start angle=285, end angle=325, x radius=1.15, y radius=0.32]
        node[midway, below=1pt] {$\phi$};
\end{tikzpicture}
\]
    \caption{Spinning string solution. The string is anchored in the UV region and extends into the bulk up to some distance $r_*$. It then rotates on the sphere.}
    \label{fig:spinningStringSol}
\end{figure}

\paragraph{Spacetime charges}
To compute the angular momentum density, we use the reduced action \eqref{PhiReducedAction}, which includes both sides of
the fold. Integrating the angular momentum density $j^\tau$ from
$\rtip$ to $\rinf$ gives
\be
\label{JPhiGeneral}
        J
        =
        {1\over\pi}\int_{\rtip}^{\rinf}\dd r\,
        {\lambda d_0\,\dot\Phi\over
        r^5
        \sqrt{Q(r)}}  =        
        {\operatorname{sgn}(\omega)\sqrt{\lambda d_0}\,\rtip^{5/2}\over\pi}
        \int_{\rtip}^{\rinf}
        {\dd  r\over r^5\sqrt{1-(\rtip/r)^5}},
\ee
where we have evaluated $J$ on the solution $\Phi=\omega\tau$.
In static gauge, the ADM energy of the string is just the Hamiltonian
\be
        E
       & =
        \omega{\partial L\over\partial\omega}-L
  =
        {1\over\pi}\int_{\rtip}^{\rinf}
        {\dd  r\over\sqrt{1-(\rtip/r)^5}}
        \label{Ertip}\\
 &= \frac{r_\infty}{\pi} \,
{}_2F_1\left(
-\frac{1}{5},\frac{1}{2};
\frac{4}{5};
\left(\frac{r_*}{r_\infty}\right)^5
\right)
-
r_*\,
\frac{\Gamma\left(\frac{4}{5}\right)}
{\sqrt{\pi} \Gamma\left(\frac{3}{10}\right)}.
\ee
We may view these formulas as giving $E$ and $J$ as functions of $\omega$, or equivalently as functions of $\rtip$ via the relation \eqref{tipCondition}.
In the large-$|J|$ limit, $\rtip/\rinf \ll 1$ limit.
Expanding \eqref{JPhiGeneral} gives
\be \label{j1expansion}
        |J|
        \simeq 
        {\sqrt{\lambda d_0}\over5\pi\rtip^{3/2}}
        B\left({4\over5},{1\over2}\right),
\ee
and for the energy \eqref{Ertip}, 
\begin{align} \label{e1}
        E(\rtip)
        &=
        { \rinf\over\pi}
        -
        {c_E\over\pi}\rtip
        +O\left({\rtip^5\over \rinf^4}\right),
        \qquad
        c_E
        =
        {\sqrt{\pi}\,\Gamma(4/5)\over\Gamma(3/10)} ,\\
         E - E_\infty &=
        -
        2.55388\, \lambda^{1/3}|J|^{-2/3}
        +\cdots . \label{e2}
\end{align}
Here $E_\infty=\rinf/\pi$ is the energy of the two static radial
segments extending from $r=0$ to the cutoff $\rinf$.
Let us comment that even though we can ``exactly'' solve the equations for finite $r_*/r_\infty$, we do not expect the solution to be reliable unless $J \gg 1$, since that is the regime where the tip of the string is well within the supergravity region.

\subsection{Comment on angular momentum barrier}
\label{sec:angularMomentumBarrier}

The solution above has the peculiar property that the string extends further into the bulk as $J$ increases,
\be
\label{rtipJ}
        \rtip
        =
        \left[
        {\sqrt{\lambda d_0}\over5\pi |J|}
        B\left({4\over5},{1\over2}\right)
        \right]^{2/3}
        +\cdots .
\ee
This seems to contradict the  concept of ``angular momentum barrier.'' To build some intuition, let us consider a massless particle on the background \eqref{metric}. The conserved energy and angular momentum are
\begin{align}
    E = \frac{r^{7/2}}{\sqrt{\lambda d_0}}\,\dot t,
    \qquad
    J = \frac{\sqrt{\lambda d_0}}{r^{3/2}}\,\dot\phi .
\end{align}
The radial equation of motion can then be written
\begin{align}
    E^2 = \dot{r}^2 +\frac{J^2 r^5 }{\lambda d_0}.
\end{align}
We see that the effective angular momentum barrier is $V \propto J^2 r^5$. This is in stark contrast to the angular momentum barrier in flat space $V \propto J^2/r^2$. Unlike in flat space or AdS, the centrifugal force in this background drives spinning particles to small radii. 

Now let us consider a toy model of the stretched string, which is a massless particle in a linear potential coming from the stretched string \cite{Bardeen:1975gx, Bars:1994qm, Maldacena:2005hi, Klebanov:2026vmk}. In this curved background the potential is still ``linear'': %
\begin{align}
    V(r_*) = \frac{2}{2\pi \alpha'} \int_{r_*} \dd r \sqrt{ - g_{rr} g_{tt}} = - \frac{r}{\pi \alpha'} + E_\infty
\end{align}
So in our conventions with $\alpha' = 1$, we have
\begin{align}
    E = \sqrt{\dot{r}^2 + \frac{J^2 r^5}{\lambda d_0}} - \frac{r}{\pi}
\end{align}
The stable minimum occurs at 
\begin{align}
    r_*^{3/2} \propto \frac{\sqrt{\lambda d_0}}{|J|}
\end{align}
which gives
\begin{align}
    E - E_\infty \propto -  (\lambda d_0)^{1/3} |J|^{-2/3}
\end{align}
This agrees with \eqref{e2} and \eqref{rtipJ}, up to a constant of proportionality. Here we have a made the crude approximation that all of the angular momentum of the string is localized on the tip, while the rest of the string is static, so it is not surprising that the constant is not reproduced.

\subsection{Transverse modes of the one-row solution}
\label{sec:transverseModes}

To find the leading energy cost of a short second row, we expand around
the one-row string at fixed $\ell_1$. We look for a transverse
oscillation that carries angular momentum in a second, independent
plane. Its frequency determines the leading change in energy per unit
of $\ell_2$.

Let $\phi$ be the angle of the string in the $12$-plane, measured from
the fixed $x^1$-axis. 
The one-row string rotates uniformly in this plane.
We orient the axes so that $\phi$ increases with time and denote its
angular velocity by $\omega_1>0$. To study fluctuations, we use the
angle $\psi=\phi-\omega_1 t$ measured in a frame rotating with the
one-row string. In this frame the unperturbed string sits at a constant
angle, which we choose to be $\psi=0$.

On $S^8$ the string can fluctuate away from the $12$-plane in
7 transverse directions, $y^3,\ldots,y^9$. These modes form a vector of the unbroken
$\SO(7)$. To describe angular momentum in the $34$, $56$ and $78$ planes we use $y_A=y^{2A-1}+i y^{2A}$,
$A=2,3,4$, and set $y^9=0$. To quadratic order in these transverse
fields, the sphere metric is
\be
\label{NearGreatCircleSphereMetric}
 \d\Omega_8^2
 =\sum_{A=2}^4 \d y_A\,\d\bar y_A
  +\left(1-\sum_{A=2}^4 |y_A|^2\right)\d\phi^2+\cdots .
\ee
Let $r_1^5=\Lam\omega_1^2$ be the one-row tip condition and define
\be
\label{FiniteUVariables}
        \tau=\omega_1t,
        \qquad
        r=r_1(1+u),
        \qquad
        C_1={\sqrt{\Lam}\over r_1^{3/2}},
        \qquad
        q_1(u)=1-(1+u)^{-5}.
\ee
Then the metric to this order is
\be
\label{FiniteUComovingMetric}
\begin{split}
        {\d s^2\over C_1}
        ={}&
        (1+u)^{-7/2}\d u^2
        -(1+u)^{7/2}\d\tau^2
\\
        &\quad
        +(1+u)^{-3/2}
        \left[
        \sum_A \d y_A\,\d\bar y_A
        +
        \left(1-\sum_A|y_A|^2\right)(\d\psi+\d\tau)^2
        \right].
\end{split}
\ee
Set $\psi$ constant. The off-diagonal induced metric component
$h_{\tau u}$ starts at quadratic order and its square drops out of the
quadratic action. Including both sheets gives the Lagrangian density%
\footnote{Turning on $y_A$ at fixed $J_{12}$ requires
adjusting $\omega_1$ at quadratic order in $y_A$.
The resulting correction to the quadratic action cancels
in the Legendre transform.}
\be
\label{QuadraticYAction}
        {\cal L} %
        =
        -{C_1\over\pi}\sqrt{q_1}
        +
        {C_1\over2\pi}\sum_A
        \left[
        {(1+u)^{-5}\over\sqrt{q_1}}
        \left(|\partial_\tau y_A|^2-|y_A|^2\right)
        -
        (1+u)^2\sqrt{q_1}\,|\partial_u y_A|^2
        \right].
\ee
For a mode $y_A(\tau,u)=\varepsilon_A F_\alpha(u)e^{i\alpha\tau}$,
the physical frequency is $\omega_A=\alpha\omega_1$. Its radial equation is
\be
\label{OuterEquationU}
        {\d\over \d u}
        \left[
        (1+u)^2\sqrt{q_1}\,F_\alpha'
        \right]
        +
        \mu{(1+u)^{-5}\over\sqrt{q_1}}\,F_\alpha
        =
        0,
        \qquad
        \mu=\alpha^2-1 .
\ee
To cover both sheets of the folded string we introduce the coordinate $z=\pm\sqrt{q_1(u)}$, taking opposite signs on the two sheets.
Since $u\simeq z^2/5$ near the fold, requiring $\d F/\d u$ to be
finite there would incorrectly exclude modes that are odd under
interchange of the two sheets. We impose smoothness in $z$ across the fold.%
\footnote{To check regularity at the fold, where the tip moves at
the speed of light, use conformal gauge. On the one-row solution
$x=r/r_1=1+u$ satisfies $\d x/\d\sigma=x^{7/2}z$, so $z=\sin(5\sigma/2)$.
The transverse fields enter the Virasoro constraints only at quadratic
order. For each $y_A$ the quadratic Polyakov action is proportional to
\begin{align}
 \int \d\tau\,\d\sigma\,x^{-3/2}
 \left(|\partial_\tau y_A|^2-|\partial_\sigma y_A|^2-|y_A|^2\right). \nonumber
\end{align}
At the fold $x=1$ and $\d z/\d\sigma=5/2$, so the fluctuation equation
is regular in $z$.}
In terms of $z$, \eqref{OuterEquationU} becomes the Gegenbauer equation
\be
\label{PhysicalEigenvalueProblem}
 (1-z^2)F''-{8\over5}zF'+{4\over25}(\alpha^2-1)F=0,
\ee
where primes denote $z$ derivatives. Both even and odd profiles are
allowed since $z=0$ is a regular point. At a finite cutoff we impose $F'=0$ at $z=\pm\sqrt{q_1(u_\infty)}$, with $u_\infty=\rinf/r_1-1$. At infinite cutoff the Neumann condition is $\lim_{z\to\pm1}(1-z^2)^{4/5}F'(z)=0$. The resulting normal modes, normalized at $z=1$, are
\be
\label{LargeCutoffAlphaTower}
 F_m(z)={C_m^{(3/10)}(z)\over C_m^{(3/10)}(1)},\qquad
 \alpha_m^2=1+{25\over4}m\left(m+{3\over5}\right),\qquad m=0,1,\ldots .
\ee
Each $m$ gives 7 oscillators of frequency
$\omega_m^\perp=\alpha_m\omega_1$. The profiles satisfy
\begin{align}
 \label{eq:transverseOrthogonality}
 \int_{-1}^1 \d z\,(1-z^2)^{-1/5}F_m(z)F_n(z)=0,\qquad m\ne n.
\end{align}
The kinetic term in \eqref{QuadraticYAction} gives the same measure on
each sheet, $w(u)|\d u|=\frac25(1-z^2)^{-1/5}|\d z|$, where
$w(u)=(1+u)^{-5}/\sqrt{q_1(u)}$.

To leading order the angular momenta mixing two rotation planes
are proportional to the overlap of their profiles in
\eqref{eq:transverseOrthogonality}. For instance, the motion in the $12$-plane
has constant profile $F_0=1$. Thus for any transverse mode $m\geq1$,
$J_{1a}=J_{2a}=0$ to linear order for $a=3,\ldots,9$.

Note that the seven $m=0$ modes are the Nambu--Goldstone modes associated
with the choice of rotation plane. The lowest mode
that can carry a second Cartan charge of $\SO(9)$ is odd under
interchange of the sheets,
\be
\label{AlphaStarLargeCutoff}
 \alpha_*=\alpha_1=\sqrt{11},\qquad F_1(z)=z,\qquad F_*(u)=\sqrt{q_1(u)},
\ee
where $F_*$ is the profile on the positive sheet. The tip stays in the $12$-plane since $F_1(0)=0$. The two sheets have opposite transverse displacements.

Recall from section~\ref{sec:adjoint} that we label adjoint states
by both the $\SO(9)$ irrep $\rho$ and the charge conjugation eigenvalue
$c=\pm1$.
In string theory charge conjugation combines worldsheet orientation reversal with inversion of the nine directions
transverse to the D0-branes~\cite{Bergman:2001rp}. Thus
\be
 \label{eq:stringChargeConjugation}
 \cC:\qquad \vec n(z)\to-\vec n(-z),
\ee
where $\vec n$ is the position of the string on the unit $S^8$.
For the one-row solution this simply amounts to a rotation by $\pi$
in the $12$-plane. We therefore expect the unexcited one-row string to have
$c=(-1)^{\ell_1}$. The lightest bulk excitation in the same irrep
$\rho=(\ell_1,0,0,0)$ with the opposite sign of $c$ is the first odd
radial mode (appendix~\ref{app:quantization}). %
The energy difference between these states with the same SO(9) irrep $\rho$ but with opposite $c$ is given by
\begin{align}
 E_{\rm adjoint}(\rho,-c)-E_{\rm adjoint}(\rho,c)
 &=\sqrt{30}\,\omega_1(\ell_1)+o(\omega_1),\qquad
 \ell_1\gg1. \nonumber
\end{align}

\subsection{The two-row solution}

Consider a representation with two macroscopic rows, $\ell_1\gg\ell_2\gg1$.
The one-row string rotates in the $12$-plane. We can give it a second
spin by exciting a nonconstant mode $F_m$ of \eqref{LargeCutoffAlphaTower}
that rotates in the $34$-plane.\footnote{At quadratic order the two
senses of rotation cost the same energy $\alpha_m\omega_1$ per quantum
but carry $J_{34}=\pm1$. Thus at fixed $J_{34}>0$ the energy is minimized
by exciting only the quanta with $J_{34}=1$.}
Along a family of stationary rotating strings,
$\d E=\omega_1\,\d J_{12}+\omega_2\,\d J_{34}$. At fixed $\ell_1$,
the energy cost of adding the second row is therefore, to leading
order in $\ell_2/\ell_1$,
\be
\label{eq:secondRowModeEnergy}
 \delta E=\omega_m^\perp\ell_2=\alpha_m\omega_1\ell_2,
 \qquad m=1,2,\ldots .
\ee
In appendix~\ref{app:quantization} we recover this result for a
fixed number of quanta, even for $\ell_2=1$. Table~\ref{tab:stringFrequencies}
lists the frequencies of all normalizable bulk modes.
Notice that at this order there are infinitely
many solutions carrying the same $\SO(9)$ quantum numbers, corresponding
to the different choices of $m$. Even specifying the charge conjugation
eigenvalue does not resolve this ambiguity. For example, all the odd
modes give $c=(-1)^{\ell_1}$.

In the context of the adjoint gap bootstrap of section~\ref{sec:adjoint},
we are interested in the lowest energy state in a given irrep. Since
the frequencies in \eqref{LargeCutoffAlphaTower} increase with $m$,
the lowest energy solution in this family corresponds to $m=1$.\footnote{We
have not proven that this solution minimizes the energy among all
possible string configurations carrying the same quantum numbers.}
We interpret the higher modes as excited states in the same irrep.

\begin{figure}[tbp]
 \centering
 \includegraphics[width=0.75\linewidth]{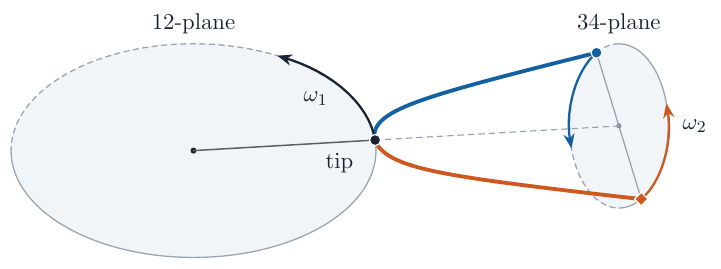}
 \caption{The two-row string at $\ell_2/\ell_1=0.05$, shown up to $r=2.5r_1$.
 The tip moves in a circle in the $12$-plane while the tangent at the tip
 rotates in the $34$-plane.}
 \label{fig:twoRowString}
\end{figure}

For $m=1$, writing $y=y^3+i y^4$, we have
\be
\label{PhysicalOuterMode}
 y_\pm(\tau,u)=\pm\varepsilon F_*(u)e^{i\alpha_*\tau}.
\ee
Since $F_*(\infty)=1$, $\varepsilon$ is the transverse amplitude at
the UV endpoint. Figure~\ref{fig:twoRowString} shows the motion.

By \eqref{eq:transverseOrthogonality}, the angular momentum components
mixing the $12$- and $34$-planes vanish to linear order. The two sheets contribute
equally to $J_{34}$, which involves $F_1^2$.
We orient the two rotation planes so that $J_{12}$ and
$J_{34}$ are positive and use $\ell_1\simeq J_{12}$ and
$\ell_2\simeq J_{34}$ at leading semiclassical order. 
To leading order in $\varepsilon$, the first row has the same length
as in the one-row solution \eqref{j1expansion}. To obtain the second row length,
we differentiate the quadratic Lagrangian with respect to the physical
angular velocity $\omega_2=\alpha_*\omega_1$ in the $34$-plane. Taking the UV cutoff to infinity gives
\begin{align}
 \label{CartanJ1}
 \ell_1
 &= {C_1\over\pi}\int_0^\infty \d u\,w(u) 
  = {C_1\over5\pi}
    B\!\left({4\over5},{1\over2}\right),\\
 \label{CartanJA}
 \ell_2
 &= {C_1\alpha_*\varepsilon^2\over\pi}
    \int_0^\infty \d u\,w(u)F_*^2(u)\,
  = {C_1\alpha_*\varepsilon^2\over5\pi}
    B\!\left({4\over5},{3\over2}\right).
\end{align}
In the above expression, we have dropped terms that vanish when $\varepsilon\to0$.
The extra factor $F_*^2=q_1$ in the second integral reduces
it to $5/13$ of the first. Thus the ratio of row lengths fixes the
amplitude:
\begin{align}
 \label{CartanRatio}
 {\ell_2\over\ell_1}
 &= {5\alpha_*\over13}\,\varepsilon^2+o(\varepsilon^2),\\
 \label{AmplitudeFromCharge}
 \varepsilon^2
 &= {13\over5\alpha_*}\,{\ell_2\over\ell_1}
    +o\!\left({\ell_2\over\ell_1}\right).
\end{align}
To evaluate \eqref{eq:secondRowModeEnergy} for $m=1$, we use the
one-row charge--frequency relation
\be
\label{OmegaOneOfJ}
 \omega_1(\ell_1)
 = {1\over\sqrt{\Lam}}
   \left[
     {\sqrt{\Lam}\over5\pi\ell_1}
     B\!\left({4\over5},{1\over2}\right)
   \right]^{5/3}.
\ee
Writing $E_0(\ell_1)$ for the one-row energy \eqref{e1}, we
obtain
\be
\label{FixedChargeEnergy}
 E(\ell_1,\ell_2)
 = E_0(\ell_1)
   +\sqrt{11}\,\omega_1(\ell_1)\ell_2
   +o\!\left(\omega_1(\ell_1)\ell_2\right).
\ee
For $d_0=240\pi^5$, the coefficients are
\be
 e_1={d_0^{1/3}\cE\over\pi}
     \left[{1\over5\pi}B\!\left({4\over5},{1\over2}\right)\right]^{2/3}
     \simeq2.55388,
 \qquad
 e_2={2\sqrt{11}\over3}e_1\simeq5.64684 .
\ee
Thus, for two macroscopic rows with $1\ll\ell_2\ll\ell_1$, the
classical energy through first order in $\ell_2/\ell_1$ is
\be
\label{LargeCutoffEnergyPureJ}
 {E(\ell_1,\ell_2)-E_\infty\over\lambda^{1/3}}
 =-{e_1\over\ell_1^{2/3}}
  +e_2{\ell_2\over\ell_1^{5/3}}+\cdots .
\ee

We can follow the same family of strings to comparable row lengths.
At infinite radial cutoff, the classical energy takes the scaling form
\be
\label{TwoRowBindingFunction}
 {E(\ell_1,\ell_2)-E_\infty\over\lambda^{1/3}}
 =-{e_1\over\ell_1^{2/3}}\,f(j),
 \qquad j={\ell_2\over\ell_1},\qquad 0\leq j\leq1 .
\ee
The one-row solution fixes $f(0)=1$, and
\eqref{LargeCutoffEnergyPureJ} fixes $f'(0)=-2\sqrt{11}/3$.
The expansion about the one-row solution, derived in
Appendix~\ref{app:twoRowPerturbation}, gives
\be
\label{TwoRowBindingSeries}
 f(j)=1-{2\sqrt{11}\over3}j+{9820\over2277}j^2
      -(7.163189\ldots)j^3+(10.744158\ldots)j^4+O(j^5).
\ee

\begin{figure}[tbp]
 \centering
 \includegraphics[width=0.60\linewidth]{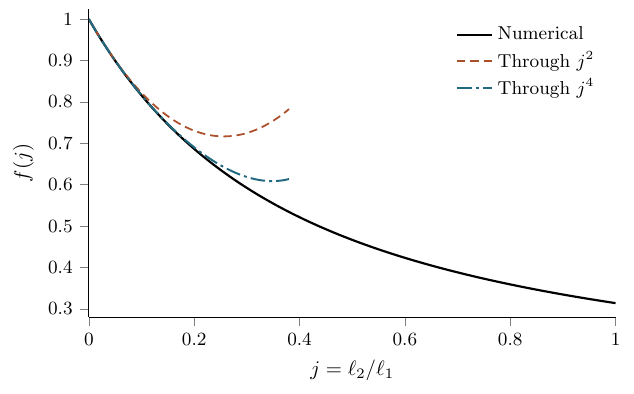}
 \caption{Classical binding energy of the two-row string at infinite
 radial cutoff, normalized to the one-row binding energy at the same
 $\ell_1$. The solid curve is the numerical solution. The dashed and
 dash-dotted curves are the small-$j$ expansion
 \eqref{TwoRowBindingSeries} through $j^2$ and $j^4$, respectively.}
 \label{fig:twoRowBinding}
\end{figure}

To compute $f(j)$ at finite $j$, we integrate the nonlinear string
equations from the turn to $r=\infty$. For each turning radius we
adjust $\omega_2/\omega_1$ to satisfy the Neumann condition on the
transverse profile at infinity. The two spins then give $j$.
Figure~\ref{fig:twoRowBinding} shows that the binding energy
$E_\infty-E$ decreases as the second row grows at fixed $\ell_1$.
At equal row lengths it is about $31\%$ of its one-row value.

In Appendix \ref{app:3rowString}, we discuss solutions with 3 or 4 rows all turned on, in the regime where the first row is much longer than the other rows.

\subsection{The solution near the tip}
\label{sec:rounded-fold}

In discussing the angular momentum barrier we modeled the tip as a
massless particle. A point particle can carry only one independent spin
since $J_{ij}=x_i p_j-x_j p_i$ has rank at most two, corresponding to a 1-row solution. For a 2-row solution, as illustrated in figure~\ref{fig:twoRowString}, the
tip still moves along the $12$-equator, but the tangent at the tip
rotates in the $34$-plane.

To follow the string smoothly through the tip, we work in conformal
gauge with $\tau=\omega_1 t$ and $\sigma=0$ at the tip. Let $\theta$ be
the signed angle from the $12$-equator, so that
$y=\sin\theta\,e^{i\omega_2 t}$. By symmetry
$r'(0)=\theta(0)=0$, where primes denote $\sigma$ derivatives. At the
tip $h_{\tau\tau}=g_{tt}/\omega_1^2+g_{\phi\phi}$ and
$h_{\sigma\sigma}=g_{\theta\theta}\theta'(0)^2$. Since
$g_{\theta\theta}=g_{\phi\phi}$ on the equator, the Virasoro constraint
$h_{\tau\tau}+h_{\sigma\sigma}=0$ and the metric \eqref{metric} give
\be
 \label{eq:localTipSpeed}
 \left({r_{\min}\over r_1}\right)^5
 ={1\over v_{\rm tip}^2}=1+\theta'(0)^2.
\ee
Here $v_{\rm tip}=\omega_1\sqrt{g_{\phi\phi}/(-g_{tt})}$ is the speed
measured by a static observer at $r_{\min}$.
We compare the two-row turning radius $r_{\min}$ to the one-row
radius $r_1$ at the same $\omega_1$.
For the one-row string the tip moves at the speed of light. As soon
as $\theta'(0)\ne0$, the tip moves more slowly and hence, at fixed
$\omega_1$, turns at a larger radius.

We can now compute this shift directly from the linearized mode.
Using $z=\sin(5\sigma/2)$ on the one-row solution, we have from
\eqref{AlphaStarLargeCutoff}
\be
 \theta(\sigma)=\varepsilon\sin(5\sigma/2)+O(\varepsilon^3),
 \qquad
 {r_{\min}\over r_1}
 =\left(1+\theta'(0)^2\right)^{1/5}
 =1+{5\over4}\varepsilon^2+O(\varepsilon^4).
\ee
To find the shape of the string near the tip, we expand $u$ in
$\sigma$. Since $u$ is even in both $\sigma$ and $\varepsilon$, we can
read off the leading coefficient of $\sigma^2$ from the one-row solution
$1+u=\cos^{-2/5}(5\sigma/2)$. Thus for $\sigma=O(\varepsilon)$,
\be
 u={5\over4}(\varepsilon^2+\sigma^2)+O(\varepsilon^4),
 \qquad
 \theta={5\over2}\varepsilon\sigma+O(\varepsilon^4).
\ee
Eliminating $\sigma$, we see that the string near the tip
is a parabola,
\be
 \label{eq:tipParabola}
 u=\frac54\varepsilon^2+\frac{\theta^2}{5\varepsilon^2}
 +O(\varepsilon^4).
\ee
In this region $\sqrt{-\det h}=h_{\sigma\sigma}=O(C_1\varepsilon^2)$.
Thus the contribution of this region to the Lagrangian is only
$O(C_1\varepsilon^3)$, which is why the linearized mode suffices
for the leading energy cost in \eqref{FixedChargeEnergy}.

So far we have held $\omega_1$ fixed. However, since we are
interested in the adjoint gap at fixed $\SO(9)$ irrep,
the natural question is how the solution changes as we increase
$\ell_2$ at fixed $\ell_1$.
Since $r_1\propto\omega_1^{2/5}
=(\partial E/\partial\ell_1)_{\ell_2}^{2/5}$,
\eqref{LargeCutoffEnergyPureJ} implies that $r_1$ decreases by a
fraction $\frac{2\sqrt{11}}3 j$ to leading order.
Combining this with \eqref{AmplitudeFromCharge} gives
\be
 \label{eq:twoRowTurningRadius}
 {r_{\min}(\ell_1,\ell_2)\over r_{\min}(\ell_1,0)}
 =1-{49\over12\sqrt{11}}j+O(j^2).
\ee
Thus at fixed $\ell_1$ the second spin drives the tip further into
the bulk. %

Can we understand this result using the toy model of
section~\ref{sec:angularMomentumBarrier}? Since the tip now moves
slower than light, let us model it as a massive particle with orbital
angular momentum $\ell_1$ and intrinsic spin $\ell_2$. To estimate its
mass, recall that a relativistically rotating string of tension $T$
obeys the Regge relation $m^2\sim T \ell_2$. At fixed
radius $r$, the energy including the two stretched segments is
\be
 E-E_\infty
 &=\sqrt{{\ell_1^2 r^5\over\Lam}+{m^2 r^{7/2}\over\sqrt{\Lam}}}
   -{r\over\pi}\nonumber\\
 &= {\ell_1 r^{5/2}\over\sqrt{\Lam}}-{r\over\pi}
    +{m^2\over 2\ell_1}r+\cdots .
\ee
Interestingly, the mass corrects the linear potential, reducing the outward pull of the stretched string.
Minimizing over $r$ gives
\be
 r_{\min}&\propto {\lambda^{1/3}\over\ell_1^{2/3}}
 \left(1-c_1{\ell_2\over\ell_1}+\cdots\right),\qquad
 E-E_\infty\propto -{\lambda^{1/3}\over\ell_1^{2/3}}
 \left(1-c_2{\ell_2\over\ell_1}+\cdots\right),
\ee
with $c_1,c_2>0$. Thus the toy model reproduces both the scaling and
the signs of the corrections to the turning radius in
\eqref{eq:twoRowTurningRadius} and the energy in \eqref{LargeCutoffEnergyPureJ}.

\paragraph{Quantization of the spinning string.}
So far we have treated the spinning string classically.
In appendix~\ref{app:quantization} we quantize the fluctuations around
the one-row solution. Interestingly, the quantization of the four spins
in the boundary quantum mechanics follows naturally from quantizing the
bulk string. The spins $\ell_i$ are either all integers or all
half-integers, depending on whether we excite an even or odd number of
fermions. We also obtain predictions for the adjoint gaps in fermionic
representations. For example, the lowest fermionic excitation transforms
in $(\ell_1,\frac12,\frac12,\frac12)$ and has energy
$E_0(\ell_1)+3\omega_1+o(\omega_1)$. More generally, we predict a
discrete tower of excited states in each of these representations.

\section{Discussion}

\paragraph{Convergence of the bootstrap:}
How does the level at which the peninsula first closes to an island scale with $N$? For SU(2) and SU(3) this happens at levels 9
and 10 respectively, whereas for SU(4) we still find a peninsula
at level 11. It would be interesting to understand the $N$ dependence
of this level from trace relations, or at least to bound the level at which the island first appears.

Of course, even at finite $N$ we should not expect to find islands
for all observables. For example, for SU(2) the probability of
finding the two D0-branes at a separation between $r$ and $r+\dd r$
falls off as $\dd r/r^{10}$~\cite{Bajaj:2026sba}. Thus $\<\tr X^8\>$
is finite, whereas $\<\tr X^{10}\>$ diverges.

At infinite $N$ the peninsula remains open at every finite level
(appendix~\ref{app:fixedpeninsula}). 
Does the tip of the peninsula
converge to the ground state values of $x_2$ and $\<K\>$ as
$\ell\to\oo$? We believe that for any finite $N$, at large level we will find a converging island; does that island at large $N$ then converge to the tip?

\paragraph{Identifying the BFSS ground state:}
Given that the planar bootstrap equations also admit solutions
describing separated D0-branes, what additional condition can we
impose to single out the BFSS bound state?
We have estimated $x_2$ and $\<K\>$ in two independent ways.
Minimizing various higher moments at level 13 gives
$x_2\simeq 0.38$ and $\<K\>\simeq 0.51$. These values are close
to the lower ends of the ranges we obtain by extrapolating the
SU(2) and SU(3) islands to infinite $N$, with $x_2$ slightly
below the extrapolated range. Finding an island for SU(4) would
allow us to estimate the size of the $1/N^4$ correction to
\eqref{eq:oneoverNsq}.

\paragraph{Positive-energy bound states:}
SU(2) BFSS has infinitely many normalizable states with $E>0$~\cite{OpenAIMath:2026bfsspositive, Sethi:private}.
It would be interesting to bootstrap their energies and compare with
the numerical results of~\cite{Bajaj:2026sba}. A simple place to start
is the $\SO(9)$ irrep $(3,3,0,0)$, since there are no scattering states in this irrep.

\paragraph{The adjoint spectrum and spinning strings:}
Can we rigorously determine the $\SO(9)$ quantum numbers and
charge conjugation eigenvalue of the lightest adjoint state?
So far we have only been able to bootstrap adjoint gaps at small
spin, whereas the classical string calculation requires large spin.
An interesting question is whether some large charge expansion could be developed that would allow one to analytically determine the adjoint gaps for large SO(9) irreps directly from the matrix model, without assuming holography.
A clear target is to consider single-row irreps; we can compare the energies at neighboring spins.
\eqref{OmegaOneOfJ} gives the semiclassical prediction
\begin{align}
 E_0(\ell_1)-E_0(\ell_1-1)
 &\simeq  1.70259\,\lambda^{1/3}\ell_1^{-5/3},
 \qquad \ell_1\gg1.
\end{align}
The unknown additive constant $E_\infty$ cancels in this difference.
One could also ask more questions involving more complicated irreps of SO(9). 
For example, starting with a single row of length $\ell_1$, how much more energy
does it cost to put a box in a second row than to add it to the first row?
Quantizing the string in appendix~\ref{app:quantization}, we find that
the first box in the second row excites the $m=1$ transverse mode
and costs $\sqrt{11}$ times as much at large $\ell_1$.
Testing these predictions would require converging upper bounds on the individual energies. More ambitiously, one could also try to find lower bounds for these adjoint gaps. %

Finally, it would be interesting to extend our methods to thermal~\cite{Cho:2024kxn}
and real-time correlators in BFSS~\cite{Luo:2026zfg} and to combine
the bootstrap with supersymmetric localization in the BMN model
as in~\cite{Matos:2026ttu}.

\section*{Acknowledgements}

We thank Minjae Cho, Petr Kravchuk, Mayur Sharma, Douglas Stanford, and George Zhou for useful discussions.

This material is based upon work supported by the U.S. Department of Energy, Office of Science, Office of High Energy Physics, under Award Number DE-SC0011632. This work used the Expanse cluster \cite{Strande:2021} at the San Diego Supercomputer Center (SDSC) through allocation PHY190023 from the Advanced Cyberinfrastructure Coordination Ecosystem: Services \& Support (ACCESS) program \cite{Boerner:2023}, which is supported by U.S.\ National Science Foundation grants \#2138259, \#2138286, \#2138307, \#2137603, and \#2138296. 
Z.Z.\ is supported by Simons Foundation grant~\#994308 for the Simons
Collaboration on Confinement and QCD Strings. This work also used the Symmetry cluster at the Perimeter Institute. Some of the computations presented here were conducted in the Resnick High Performance Computing Center, a facility supported by Resnick Sustainability Institute at the California Institute of Technology.

\section*{Human/AI Statement}

This project spanned about a year and a half, during which time AI tools became more and more capable. Most of the core components of this project were developed during the first 9 months, with minimal AI assistance. However, during the second 9 months, AI assistance played a much bigger role, and was indeed crucial for pushing certain results to completion.

The group theory construction of section~\ref{sec:groupth} was developed by humans. (We did, however, benefit from playing around with P. Kravchuk's vibe-coded revival\footnote{\url{https://gitlab.com/pkravchuk/lie_lib}} of the software package LiE \cite{LiE}.) The implementation of infinite-$N$ bootstrap bounds in Mathematica and Haskell, and their computation up to level 11, was developed almost entirely by humans --- with a small amount of assistance from Codex in writing small helper functions and boilerplate. The first version of {\tt SDPB} able to efficiently solve problems in {\tt SDPA} format was developed by humans, and used for the bounds up to level 11. These developments were fun and exciting to pursue ``by hand.'' They seem to have marked the end of an old way of doing science, which some of us will miss.

However, the developments needed to push the infinite-$N$ bootstrap to level 13 were very AI-driven. The improvements to {\tt sparseRREF} and {\tt SDPB} described in appendices~\ref{app:sparserref} and~\ref{app:sdpb}, the development and implementation of more sophisticated facial reduction algorithms, and the running of level 13 bounds on computing clusters were performed with the help of ChatGPT Astra 6.0, Astra 6.2, GPT-6.1 Sol, Claude Fable 5, Fable 5.1, Fable 5.2, and Opus 5.5. The charge conjugation symmetry described in section~\ref{sec:settingup}, which had not been used in previous bootstrap studies of BFSS, was pointed out to us by Fable 5, and the resulting simplifications --- solving the charge conjugation relations, restricting the SUSY and gauge equations to even levels, and block-diagonalizing the matrices of norms --- were implemented with heavy AI assistance. The fermion bound of appendix~\ref{app:fermionbound} was also proposed, proven, and implemented by AI agents during this phase of the project, while they were investigating the structure of the level 13 SDP.

Claude Fable 5.2 was used for assistance with parts of the draft, including the discussion of charge conjugation in section~\ref{sec:settingup}, the description of facial reduction in section~\ref{sec:facialreduction}, the review of the ABRR equation in section~\ref{sec:abrr}, and appendices~\ref{app:unfusing}, \ref{app:fermionbound}, \ref{app:sparserref}, and~\ref{app:sdpb}. In particular, the argument in section~\ref{sec:settingup} that SUSY and gauge equations only need to be solved at even levels, and the proofs in appendix~\ref{app:unfusing}, were written by Claude Fable 5.2 at our request, using our code and results as a reference. Claude Opus 5.5 drafted appendices~\ref{app:minimacorrelators} and~\ref{app:o2}, and the proof of the level 13 bound on $\<K\>$ for all values of $\<\tr X^2\>$ in section~\ref{sec:boundslevel13}, at our request and from our results. Claude Opus 5.6 and Astra 6.3 drafted much of  appendix~\ref{app:tail} at our request, including the extension of the tail argument to the models with fewer supercharges. Astra 6.3 provided the proofs in appendix~\ref{app:peninsula}, with some minor human improvement. Astra also performed the quantization of the spinning string solutions and was useful in working out the details of the multi-row solutions in appendix~\ref{app:morespinning}.

\newpage

\appendix

\section{Representation theory conventions}
\label{app:repth}

In this appendix, we describe the representation theory conventions for $B_n=\SO(2n+1)$ used in section~\ref{sec:groupth}.
Let $(E_{i,j})_{ab}=\de_{ia}\de_{jb} - \de_{ja} \de_{ib}$ be elementary skew-symmetric matrices. We choose our basis of Cartan generators of $B_n$ to be $H = (i E_{1,2}, i E_{3,4}, \dots, i E_{2n-1,2n})$. A weight vector $w$ with weight $\l=(\l_1,\dots,\l_n)$ is a simultaneous eigenvector of $H$:
\be
H w = \l w.
\ee
For a finite dimensional irrep $V_\l$ with highest weight $\l$, the components of $\l$ correspond to the lengths of the rows of the corresponding Young diagram. For example, the highest weight of the vector representation is $(1,0,\dots,0)$. The highest weight for a rank-2 antisymmetric tensor is $(1,1,0,\dots,0)$. The highest weight for the spinor representation is $(\tfrac 1 2,\dots,\tfrac 1 2)$.

\subsection{Vector representation}

Our basis of weight vectors for the vector representation is
\be
v_i &= e_{2i-1} - i e_{2i} \quad (i=1,\dots,n) \nn\\
v_{\bar\imath} &= e_{2i-1} + i e_{2i} \quad (i=1,\dots,n) \nn\\
v_0 &= e_0.
\ee
Their weights are 
\be
\wt(v_i) &= (0,\dots,0,1,0,\dots,0) \nn\\
\wt(v_{\bar \imath}) &= (0,\dots,0,-1,0,\dots,0) \nn\\
\wt(v_0) &= 0.
\ee
The conjugation map takes $\bar{v_i} = v_{\bar \imath}$ and $\bar{v_0}=v_0$.

\subsection{Spinor representation}

Let $S_d=2^{\lfloor d/2\rfloor}$ denote the dimension of the spinor representation in $d$ dimensions, let $\mathrm{I}_n$ be the $n\x n$ identity matrix, and let $\s^1,\s^2,\s^3$ be the Pauli matrices.
We define $d$-dimensional $\G$-matrices recursively via
\be
\G^{(1)}_1 &= I_{1} \nn\\
\G^{(d)}_i &= \begin{cases}
\sigma^1 \otimes \G^{(d-1)}_i & \textrm{$d$ even}, \\
\G^{(d-1)}_i & \textrm{$d$ odd}
\end{cases}
\nn\\
\G^{(d)}_d &= \begin{cases}
\sigma^2 \otimes I_{S_{d-2}} & \textrm{$d$ even}, \\
\sigma^3 \otimes I_{S_{d-2}} & \textrm{$d$ odd}.
\end{cases}
\ee
As usual, the spinor representation maps $iE_{ab} \mto \frac{i}{4} [\G_{a},\G_b]$.

We denote the basis vectors in these coordinates by $s_i$, where $i=1,\dots,S_d$.
With these conventions, the Cartan generators are diagonal, so each basis vector $s_i$ is a weight vector. For example, for the case $n=4$, the corresponding weights are
\be
\wt(s_1)&=(-\tfrac{1}{2},-\tfrac{1}{2},-\tfrac{1}{2},-\tfrac{1}{2})
\nn\\
\wt(s_2)&=(\tfrac{1}{2},\tfrac{1}{2},-\tfrac{1}{2},-\tfrac{1}{2})
\nn\\
\wt(s_3)&=(-\tfrac{1}{2},\tfrac{1}{2},\tfrac{1}{2},-\tfrac{1}{2})
\nn\\
\wt(s_4)&=(\tfrac{1}{2},-\tfrac{1}{2},\tfrac{1}{2},-\tfrac{1}{2})
\nn\\
\wt(s_5)&=(-\tfrac{1}{2},-\tfrac{1}{2},\tfrac{1}{2},\tfrac{1}{2})
\nn\\
\wt(s_6)&=(\tfrac{1}{2},\tfrac{1}{2},\tfrac{1}{2},\tfrac{1}{2})
\nn\\
\wt(s_7)&=(-\tfrac{1}{2},\tfrac{1}{2},-\tfrac{1}{2},\tfrac{1}{2})
\nn\\
\wt(s_8)&=(\tfrac{1}{2},-\tfrac{1}{2},-\tfrac{1}{2},\tfrac{1}{2})
\nn\\
\wt(s_9)&=(-\tfrac{1}{2},-\tfrac{1}{2},-\tfrac{1}{2},\tfrac{1}{2})
\nn\\
\wt(s_{10})&=(\tfrac{1}{2},\tfrac{1}{2},-\tfrac{1}{2},\tfrac{1}{2})
\nn\\
\wt(s_{11})&=(-\tfrac{1}{2},\tfrac{1}{2},\tfrac{1}{2},\tfrac{1}{2})
\nn\\
\wt(s_{12})&=(\tfrac{1}{2},-\tfrac{1}{2},\tfrac{1}{2},\tfrac{1}{2})
\nn\\
\wt(s_{13})&=(-\tfrac{1}{2},-\tfrac{1}{2},\tfrac{1}{2},-\tfrac{1}{2})
\nn\\
\wt(s_{14})&=(\tfrac{1}{2},\tfrac{1}{2},\tfrac{1}{2},-\tfrac{1}{2})
\nn\\
\wt(s_{15})&=(-\tfrac{1}{2},\tfrac{1}{2},-\tfrac{1}{2},-\tfrac{1}{2})
\nn\\
\wt(s_{16})&=(\tfrac{1}{2},-\tfrac{1}{2},-\tfrac{1}{2},-\tfrac{1}{2})
\ee

\section{Un-fusing and admissibility}
\label{app:unfusing}

In this appendix, we explain how to use the fusion operator, which is defined for generic $\l$, to manipulate comb channel blocks for finite-dimensional representations, where $\l$ is a dominant integral weight. The main subtlety arises when we ``un-fuse'' using the inverse fusion operator. Our goal is to prove the prescription stated in section~\ref{sec:groupth}: after un-fusing, we must discard all terms that do not correspond to admissible chains, and the coefficients of the remaining terms are obtained by evaluating the entries of the inverse fusion operator at the desired value of $\l$.

\subsection{Statement of the problem}

Let $W,V$ be finite-dimensional representations whose weight spaces are one-dimensional. (This is the case for the vector and spinor representations of $B_n$.) Fix a weight $\nu$ of $W\otimes V$, and let $t_a=w_a\otimes v_a$ be the basis of weight vectors for the weight space $(W\otimes V)[\nu]$, as in section~\ref{sec:abrr}. Because weight spaces are one-dimensional, the weights $\wt(v_a)$ are distinct for distinct $a$. We write $a\succ b$ if $\wt(v_a)-\wt(v_b)$ is a nonzero sum of positive roots. In this notation, unitriangularity of the fusion operator is the statement that $J_{ab}$ is nonzero only if $a\succeq b$, and $J_{aa}=1$. The same is true for the inverse fusion operator.

For generic $\l$, any intertwiner $\Phi:M_\l\to M_{\l-\nu}\otimes W\otimes V$ is determined by its expectation value $u=\<\Phi\>\in (W\otimes V)[\nu]$, and we can ``un-fuse'' it into a sum of compositions of intertwiners for $W$ and $V$:
\be
\label{eq:genericunfusing}
\Phi &= \Phi^u_\l = \sum_a c_a(\l) \Phi_\l^{w_a,v_a},\qquad c_a(\l) \equiv (J_{WV}(\l)^{-1} u)_a.
\ee
The $a$-th term in this sum is an intertwiner that factors through the intermediate Verma module $M_{\kappa_a}$, where
\be
\kappa_a &\equiv \l-\wt(v_a).
\ee

Now suppose that $\l=\l_0$ and $\mu_0=\l_0-\nu$ are dominant integral weights, and suppose that we are given an intertwiner between finite-dimensional representations
\be
\Phi: V_{\l_0} \to V_{\mu_0}\otimes W\otimes V.
\ee
We would like to un-fuse $\Phi$ into a sum of compositions of intertwiners for finite-dimensional representations. Naively, we might try to set $\l=\l_0$ in (\ref{eq:genericunfusing}). However, this cannot be correct as it stands. Firstly, the intermediate weight $\kappa_a$ may fail to be dominant, in which case there is no finite-dimensional representation $V_{\kappa_a}$ for the $a$-th term to factor through. Even if $\kappa_a$ is dominant, the required intertwiners between finite-dimensional representations might not exist. Finally, the coefficients $c_a(\l)$ may have poles at $\l=\l_0$.

Let us say that an index $a$ is {\it admissible} (at $\l_0$ and $\mu_0$) if $\kappa_a$ is dominant, and there exist nonzero $G$-homomorphisms $V_{\l_0}\to V_{\kappa_a}\otimes V$ and $V_{\kappa_a}\to V_{\mu_0}\otimes W$. When $W$ and $V$ are vector or spinor representations of $B_n$, this is equivalent to the statement that $\{\mu_0,\kappa_a,\l_0\}$ is (part of) an admissible path in the sense of section~\ref{sec:groupth}, by the tensor product rules (\ref{eq:peirirule}) and (\ref{eq:peirirulevector}). We will prove:

\vspace{0.3cm}
\noindent {\bf Claim:} Let $\Phi:V_{\l_0}\to V_{\mu_0}\otimes W\otimes V$ be an intertwiner between finite-dimensional representations, with expectation value $u=\<\Phi\>$, and let $c_a(\l) = (J_{WV}(\l)^{-1}u)_a$. Then
\begin{enumerate}
\item For every $a$ such that $\kappa_a$ is dominant, $c_a(\l)$ is regular at $\l=\l_0$.
\item If $\kappa_a$ is dominant but $a$ is not admissible, then $c_a(\l_0)=0$.
\item We have
\be
\label{eq:finiteunfusing}
\Phi &= \sum_{a\textrm{ admissible}} c_a(\l_0)\, [w_a,v_a],
\ee
where $[w_a,v_a]:V_{\l_0}\to V_{\mu_0}\otimes W\otimes V$ denotes the composition of intertwiners between finite-dimensional representations associated to $w_a$ and $v_a$, defined below.
\end{enumerate}
\vspace{0.3cm}

Thus, the correct prescription is to restrict the sum to admissible indices. For such indices, the coefficients do not have poles, and can be evaluated directly. Note that the claim says nothing about $c_a(\l)$ when $\kappa_a$ is not dominant: such a coefficient can have a pole at $\l=\l_0$, or it can be finite and nonzero. In either case, it must be discarded. We give an example in section~\ref{sec:unfusingexample}.

\subsection{Intertwiners for finite-dimensional representations}

We begin by collecting some facts about intertwiners between finite-dimensional representations. Let $\l_0,\mu_0$ be dominant integral weights, and let $U$ be a finite-dimensional representation. Just as in (\ref{eq:expectationvaluedef}), given an intertwiner $\Phi:V_{\l_0}\to V_{\mu_0}\otimes U$, we define its expectation value $\<\Phi\>=\<\mu_0|\Phi|\l_0\>\in U[\l_0-\mu_0]$ as the coefficient of the highest-weight vector $x_{\mu_0}\in V_{\mu_0}$ in $\Phi(x_{\l_0})$.

An intertwiner between finite-dimensional representations is still determined by its expectation value. To see this, note that $\Phi$ is determined by $z=\Phi(x_{\l_0})$, which is a highest-weight vector in $V_{\mu_0}\otimes U$. Let us expand $z=\sum_i y_i\otimes u_i$, where $u_i$ are linearly independent and $y_i\in V_{\mu_0}$ are weight vectors. Consider the terms for which the weight of $y_i$ is maximal. The condition $(e_\a\otimes 1+1\otimes e_\a)z=0$ implies that $e_\a y_i=0$ for these terms, for all positive roots $\a$, so that $y_i$ is proportional to $x_{\mu_0}$. Thus, if $\<\Phi\>$ vanishes, then $z$ vanishes. In other words, the map $\Phi\mto\<\Phi\>$ is injective. (However, unlike in the case of Verma modules with generic highest weight, it is not surjective in general.)

In particular, if the weight spaces of $U$ are one-dimensional, then the space of intertwiners $V_{\l_0}\to V_{\mu_0}\otimes U$ is at most one-dimensional. When it is nonzero, for each weight vector $w\in U[\l_0-\mu_0]$, there is a unique intertwiner
\be
\phi^w_{\l_0} : V_{\l_0}\to V_{\l_0-\wt(w)}\otimes U,\qquad \<\phi^w_{\l_0}\>=w.
\ee
This is the precise meaning of the ``reinterpretation'' of $\Phi^w_\l$ discussed in section~\ref{sec:groupth}. For an admissible index $a$, we define
\be
[w_a,v_a] &\equiv (\phi^{w_a}_{\kappa_a}\otimes 1)\phi^{v_a}_{\l_0} \ :\ V_{\l_0} \to V_{\mu_0}\otimes W\otimes V,
\ee
and we denote its expectation value by
\be
j_a &\equiv \<[w_a,v_a]\> \in (W\otimes V)[\nu].
\ee
We will need three properties of these objects:
\begin{itemize}
\item {\bf Basis}: The intertwiners $[w_a,v_a]$, where $a$ ranges over admissible indices, form a basis for the space of intertwiners $V_{\l_0}\to V_{\mu_0}\otimes W\otimes V$. This follows by decomposing $V_{\mu_0}\otimes W$ into irreducible representations $V_\kappa$: an intertwiner $V_{\l_0}\to V_{\mu_0}\otimes W\otimes V$ is a sum over $\kappa$ of compositions of intertwiners $V_{\l_0}\to V_\kappa\otimes V$ and $V_\kappa\to V_{\mu_0}\otimes W$, and both spaces of intertwiners are at most one-dimensional.
\item {\bf Triangularity}: We have $j_a=t_a+\sum_{b\succ a}(\cdots)t_b$. Indeed, $\phi^{v_a}_{\l_0}(x_{\l_0})$ is equal to $x_{\kappa_a}\otimes v_a$, plus terms where lowering operators act on $x_{\kappa_a}$ and the weight of the second tensor factor is raised. When we apply $\phi^{w_a}_{\kappa_a}$ to $e_{-\a_1}\cdots e_{-\a_k} x_{\kappa_a}$ and extract the coefficient of $x_{\mu_0}$, the lowering operators must act on $W$.
\item {\bf Casimir equation}: Let us define the following operator on $W\otimes V$, which is a polynomial in $\l$:
\be
\label{eq:chat}
\widehat{\mathrm{Cas}}(\l) &\equiv 1\otimes c(\l-H) - 2\cX,
\ee
where $c(\l)=\l\.(\l+2\rho)$ and $\cX=\sum_{\a>0}e_{-\a}\otimes e_\a$, as in section~\ref{sec:abrr}. In this notation, the ABRR equation reads $\widehat{\mathrm{Cas}}(\l)J_{WV}(\l) = J_{WV}(\l)(1\otimes c(\l-H))$. In other words, the columns of $J_{WV}(\l)$ are eigenvectors of $\widehat{\mathrm{Cas}}(\l)$ with eigenvalues $c(\kappa_a)$, and the rows of $J_{WV}(\l)^{-1}$ are left eigenvectors with the same eigenvalues. We claim that
\be
\label{eq:finitecasimir}
\widehat{\mathrm{Cas}}(\l_0)j_a &= c(\kappa_a)j_a.
\ee
The proof is identical to the derivation of the ABRR equation in section~\ref{sec:abrr}: we insert the Casimir between the two intertwiners in $\<\mu_0|(\phi^{w_a}_{\kappa_a}\otimes 1)\phi^{v_a}_{\l_0}|\l_0\>$. Acting on $V_{\kappa_a}$, it gives $c(\kappa_a)$. Alternatively, moving it to the left gives $\widehat{\mathrm{Cas}}(\l_0)j_a$. The latter computation only used the intertwining property and the facts that $\<\mu|$ is annihilated by lowering operators and $|\l\>$ is annihilated by raising operators, which also hold in finite-dimensional representations.
\end{itemize}

\subsection{Proof of the claim}

Let $\ell_a(\l)$ denote the $a$-th row of $J_{WV}(\l)^{-1}$, thought of as a linear functional on $(W\otimes V)[\nu]$, so that $c_a(\l)=\ell_a(\l)(u)$. By unitriangularity, $\ell_a(\l)(t_b)$ is nonzero only if $b\preceq a$, and $\ell_a(\l)(t_a)=1$. The remaining components are determined by the recursion relation for the inverse fusion operator from section~\ref{sec:abrr}, which reads
\be
\label{eq:rowrecursion}
\ell_a(\l)(t_b) &= -\frac{\ell_a(\l)(\cX t_b)}{\theta_\l(\wt(v_b))-\theta_\l(\wt(v_a))} = \frac{2\,\ell_a(\l)(\cX t_b)}{c(\kappa_b)-c(\kappa_a)}\qquad (b\prec a).
\ee
Here, we used $c(\l-\nu)=c(\l)-2\theta_\l(\nu)$. Note that the right-hand side only involves components $\ell_a(\l)(t_{b'})$ with $b\prec b'\preceq a$, since $\cX$ is strictly triangular. Thus, the only denominators that appear in the $a$-th row of $J_{WV}(\l)^{-1}$ are $c(\kappa_b)-c(\kappa_a)$ with $b\prec a$.

The key observation is that these denominators cannot vanish when $\kappa_a$ is dominant. Indeed, if $b\prec a$, then $\kappa_b=\kappa_a+\eta$, where $\eta=\wt(v_a)-\wt(v_b)$ is a nonzero sum of positive roots, and we have
\be
\label{eq:casimirmonotonic}
c(\kappa_a+\eta)-c(\kappa_a) &= 2(\kappa_a+\rho)\.\eta + \eta\.\eta > 0\qquad (\textrm{$\kappa_a$ dominant, $\eta$ a nonzero sum of positive roots}).
\ee
This is the familiar statement that the Casimir is strictly increasing along positive root directions inside the dominant Weyl chamber. Consequently, if $\kappa_a$ is dominant at $\l=\l_0$, then $\ell_a(\l)$ is regular at $\l=\l_0$. This proves part 1 of the claim. Furthermore, by continuity, $\ell_a(\l_0)$ is a left eigenvector of $\widehat{\mathrm{Cas}}(\l_0)$ with eigenvalue $c(\kappa_a)$.

Now let $\Phi:V_{\l_0}\to V_{\mu_0}\otimes W\otimes V$ be an intertwiner. By the basis property, we can write $\Phi=\sum_{b\textrm{ admissible}}\g_b[w_b,v_b]$ for some coefficients $\g_b$. Taking expectation values, we have $u=\sum_{b\textrm{ admissible}}\g_b j_b$. Suppose that $\kappa_a$ is dominant, and consider
\be
\label{eq:pairingwithrow}
c_a(\l_0) &= \ell_a(\l_0)(u) = \sum_{b\textrm{ admissible}}\g_b\, \ell_a(\l_0)(j_b).
\ee
We claim that $\ell_a(\l_0)(j_b)=\de_{ab}$. For $b=a$, this follows from triangularity: $\ell_a$ is supported on $t_{b'}$ with $b'\preceq a$, $j_a$ is supported on $t_{b'}$ with $b'\succeq a$, and both have unit coefficient at $b'=a$. For $b\neq a$, triangularity implies that $\ell_a(\l_0)(j_b)$ can be nonzero only if $b\prec a$. However, acting with $\widehat{\mathrm{Cas}}(\l_0)$ to the left and to the right using (\ref{eq:finitecasimir}), we find
\be
\p{c(\kappa_a)-c(\kappa_b)}\ell_a(\l_0)(j_b) &= 0,
\ee
and $c(\kappa_a)\neq c(\kappa_b)$ when $b\prec a$, by (\ref{eq:casimirmonotonic}). Plugging this into (\ref{eq:pairingwithrow}), we find $c_a(\l_0)=\g_a$ if $a$ is admissible, and $c_a(\l_0)=0$ if $\kappa_a$ is dominant but $a$ is not admissible. This proves parts 2 and 3 of the claim.

\subsection{Fusion for admissible chains}

The claim above applies to any intertwiner $\Phi$ between finite-dimensional representations, given its expectation value $u$. In applications, $\Phi$ is obtained by acting on the external legs of a comb channel block, and to compute $u$ we need the expectation values $j_a$ of compositions of intertwiners between finite-dimensional representations. We now show that these are given by evaluating the fusion operator at $\l=\l_0$, as claimed in section~\ref{sec:groupth}.

\vspace{0.3cm}
\noindent {\bf Claim:} Let $W,V$ be vector or spinor representations of $B_n$. If $a$ is admissible, then $J_{WV}(\l)t_a$ is regular at $\l=\l_0$, and
\be
\label{eq:fusionatdominant}
j_a &= J_{WV}(\l_0)t_a.
\ee
\vspace{0.3cm}

To prove this, recall that the $a$-th column of $J_{WV}(\l)$ is determined by the recursion (\ref{eq:abrrcomponents}), whose denominators are proportional to $c(\kappa_b)-c(\kappa_a)$ with $b\succ a$. Thus, we must show that these do not vanish at $\l=\l_0$. Let $\b=\wt(v_a)$ and $\b'=\wt(v_b)$, so that $\b'=\b+\eta$, where $\eta$ is a nonzero sum of positive roots, and
\be
\label{eq:columndenominator}
c(\kappa_b)-c(\kappa_a) &= -2(\l_0+\rho)\.\eta + \b'\.\b'-\b\.\b = -2(\kappa_a+\rho)\.\eta+\eta\.\eta.
\ee
Unlike (\ref{eq:casimirmonotonic}), this quantity can vanish for general representations, so we must use special properties of the vector and spinor representations. Recall that $\rho=(n-\tfrac 1 2,n-\tfrac 3 2,\dots,\tfrac 1 2)$, so that the components of $\l_0+\rho$ and $\kappa_a+\rho$ are positive and strictly decreasing, with consecutive components differing by at least 1.
\begin{itemize}
\item If $V$ is the spinor representation, then $\b\.\b=\b'\.\b'$, and $\eta$ has components in $\{0,\pm 1\}$. The condition that $\eta$ is a sum of positive roots means that its partial sums $\eta_1+\dots+\eta_k$ are nonnegative. Because the components of $\l_0+\rho$ are positive and strictly decreasing, this implies $(\l_0+\rho)\.\eta>0$, so (\ref{eq:columndenominator}) is nonzero.
\item If $V$ is the vector representation, then (in the notation of appendix~\ref{app:repth}, with $\e_i$ the weight of $v_i$) the possibilities are $\eta=\e_i-\e_j$ with $i<j$, $\eta=\e_i+\e_j$ with $i\neq j$, $\eta=2\e_i$, and $\eta=\e_i$. Writing $K=\kappa_a+\rho$, the quantity (\ref{eq:columndenominator}) is respectively $-2(K_i-K_j-1)$, $-2(K_i+K_j-1)$, $-4(K_i-1)$, and $-(2K_i-1)$. The second case never vanishes. The first case vanishes only if $j=i+1$ and $(\kappa_a)_i=(\kappa_a)_{i+1}$. This requires $(\b,\b')=(\e_{i+1},\e_i)$ or $(-\e_i,-\e_{i+1})$, and in both cases $\l_0=\kappa_a+\b$ is not dominant. The third case vanishes only if $i=n$, $(\kappa_a)_n=\tfrac 1 2$, and $\b=-\e_n$, so that again $\l_0$ is not dominant. Finally, the fourth case vanishes only if $i=n$ and $(\kappa_a)_n=0$, with either $\b=-\e_n$, in which case $\l_0$ is not dominant, or $\b=0$, in which case $(\l_0)_n=0$. The last possibility is precisely the case where a step with zero weight is not admissible.
\end{itemize}
Thus, $J_{WV}(\l)t_a$ is regular at $\l=\l_0$ when $a$ is admissible. By continuity, $J_{WV}(\l_0)t_a$ is an eigenvector of $\widehat{\mathrm{Cas}}(\l_0)$ with eigenvalue $c(\kappa_a)$, of the form $t_a+\sum_{b\succ a}(\cdots)t_b$. Because $c(\kappa_b)\neq c(\kappa_a)$ for $b\succ a$, such an eigenvector is unique. By triangularity and (\ref{eq:finitecasimir}), $j_a$ is another such eigenvector, which proves (\ref{eq:fusionatdominant}).

Let us summarize how these results are used in section~\ref{sec:groupth}. To swap indices in a comb channel block, we apply the claims above to the intertwiner $\Phi=(1\otimes P)[w,v]$, where $(w,v)$ is an admissible pair for $W\otimes V$. Its expectation value is $u=PJ_{WV}(\l_0)(w\otimes v)$, by (\ref{eq:fusionatdominant}). Un-fusing with $J_{VW}(\l)^{-1}$, we find that the coefficient of an admissible chain is given by the corresponding entry of the exchange operator $R_{VW}(\l)=J_{VW}(\l)^{-1}PJ_{WV}(\l)$, which is regular at $\l=\l_0$, and that all other terms should be discarded. Similarly, to act with a $\G$-matrix, we apply the first claim to $\Phi=(1\otimes \G)\phi^s_{\l_0}$, whose expectation value is $u=\G(s)$. Finally, to contract indices as in (\ref{eq:contraction}), we only need the expectation value (\ref{eq:fusionatdominant}). Note that when we apply these operations inside a longer chain $[u_1,\dots,u_k]$, the weight $\mu_0$ is the sum of the weights to the left of the sites in question, and $\l_0$ is the sum of the weights up to and including them. The remaining sites play no role, and the resulting chain is admissible if and only if the corresponding index $a$ is admissible in the sense defined above.

\subsection{An example}
\label{sec:unfusingexample}

To illustrate why inadmissible terms must be discarded, consider the simplest case $B_1=\SO(3)$, with $W=V=\Box$ the vector representation. We choose root vectors that act as $e_1 v_0=v_1$, $e_1v_{\bar 1}=v_0$, $e_{-1}v_1=v_0$, and $e_{-1}v_0=v_{\bar 1}$, consistent with the normalization of section~\ref{sec:abrr}. Consider the weight space $\nu=0$, with basis
\be
t_1=v_1\otimes v_{\bar 1},\qquad t_2=v_0\otimes v_0,\qquad t_3=v_{\bar 1}\otimes v_1,
\ee
so that $t_3\succ t_2\succ t_1$, and the intermediate weights are $\kappa_1=\l+1$, $\kappa_2=\l$, and $\kappa_3=\l-1$. We have $\cX t_1=t_2$, $\cX t_2=t_3$, and $\cX t_3=0$. Solving the ABRR equation as in section~\ref{sec:abrr}, we find
\be
J_{\Box\Box}(\l) &= \begin{pmatrix}
1 & 0 & 0 \\
-\frac{1}{\l+1} & 1 & 0 \\
\frac{1}{(\l+1)(2\l+1)} & -\frac{1}{\l} & 1
\end{pmatrix},
\qquad
J_{\Box\Box}(\l)^{-1} = \begin{pmatrix}
1 & 0 & 0 \\
\frac{1}{\l+1} & 1 & 0 \\
\frac{1}{\l(2\l+1)} & \frac{1}{\l} & 1
\end{pmatrix}.
\ee
Let us set $\l_0=\mu_0=0$. The only admissible index is $a=1$, corresponding to the path $\{0,1,0\}$. Indeed, the first column of $J_{\Box\Box}(\l)$ is regular at $\l=0$, and gives the expectation value
\be
j_1 &= J_{\Box\Box}(0)t_1 = v_1\otimes v_{\bar 1}-v_0\otimes v_0+v_{\bar 1}\otimes v_1,
\ee
which is the invariant tensor in $\Box\otimes\Box$, as expected. The index $a=2$ has a dominant intermediate weight $\kappa_2=0$, but it is not admissible, because the trivial representation does not appear in $V_0\otimes \Box$. The index $a=3$ has a non-dominant intermediate weight $\kappa_3=-1$.

Now let us un-fuse the invariant tensor itself, $u=j_1$. For generic $\l$, we find
\be
J_{\Box\Box}(\l)^{-1}j_1 &= \p{1,\ -\frac{\l}{\l+1},\ \frac{2\l-1}{2\l+1}}.
\ee
The first two components are regular at $\l=0$, and equal to $1$ and $0$, respectively, in agreement with parts 1--3 of the claim. However, the third component is equal to $-1$ at $\l=0$. If we did not discard it, we would incorrectly conclude that $[1,\bar 1]=[1,\bar 1]-[\bar 1,1]$, where $[\bar 1,1]$ is not an admissible chain. For generic $\l$, the second and third terms in the un-fusing formula (\ref{eq:genericunfusing}) are individually nonzero, but in the limit $\l\to 0$, the pole in the second column of $J_{\Box\Box}(\l)$ causes their expectation values to cancel:
\be
-\frac{\l}{\l+1}J_{\Box\Box}(\l)t_2+\frac{2\l-1}{2\l+1}J_{\Box\Box}(\l)t_3 &= -\frac{\l}{\l+1}t_2 +\p{\frac{1}{\l+1}+\frac{2\l-1}{2\l+1}}t_3\ \to\ 0.
\ee

\section{A bound on fermion bilinears}
\label{app:fermionbound}

In some of our computations (the minima of $\<\tr X^4\>$ at levels 11 and 13 shown in figure~\ref{fig:trxsqscanlevel11}, the results of appendix~\ref{app:minimacorrelators}, and the level 13 bounds on the adjoint gap in figure~\ref{fig:adjointgapvector}), we supplement the matrices of norms with an additional positivity condition that follows from the boundedness of the fermions. We describe it in this appendix. Let $\psi_\a$ ($\a=1,\dots,16$) be the real components of the fermion, normalized so that $\<\tr \psi_\a\psi_\b\>=\frac 1 2 \de_{\a\b}$. Each $\psi_\a$ is an $N\x N$ matrix of operators, so we can think of $\psi^\a\psi_\a$ (summed over $\a$, with matrix multiplication understood) as an operator on $\C^N\otimes \cH$, where $\cH$ is the Hilbert space of the theory. We claim that this operator is bounded:
\be
\label{eq:fermionoperatorbound}
\sum_{\a=1}^{16}\psi^\a\psi_\a &\preceq \kappa_N \equiv 17-\frac 9 N - \frac 8 {N^2}.
\ee
Note that the average eigenvalue of the left-hand side is $\<\tr\psi^\a\psi_\a\>=8$, so (\ref{eq:fermionoperatorbound}) is a nontrivial statement about how far the fermion bilinear can fluctuate. To prove (\ref{eq:fermionoperatorbound}), we write $\psi_\a=\sum_A \psi_\a^A T^A$, where $T^A$ are traceless Hermitian generators of SU($N$) with $\Tr(T^AT^B)=\de^{AB}$ and $[T^A,T^B]=if^{ABC}T^C$, and $\{\psi_\a^A,\psi_\b^B\}=\frac{1}{N}\de_{\a\b}\de^{AB}$. Splitting $\psi^{A\a}\psi^B_\a$ into its symmetric and antisymmetric parts in $A,B$, we find
\be
\sum_\a \psi^\a\psi_\a &= \frac{1}{2N}\p{16\,C_F - 2 \sum_A S^A\otimes T^A},\qquad S^A \equiv -\frac{iN}{2}f^{ABC}\psi^{B\a} \psi^C_\a,
\ee
where $C_F=\frac{N^2-1}{N}$ is the Casimir of the fundamental representation, and $S^A$ are the SU($N$) charges of the fermions. The operator $S\.T\equiv \sum_A S^A\otimes T^A$ is determined by Casimirs: on an irreducible component $V_{\mu+w}\subset V_\mu\otimes \C^N$, where $w$ is a weight of the fundamental, it equals $\frac 1 2 (c(\mu+w)-c(\mu)-C_F)$. By a theorem of Kostant \cite{Kostant1997}, the Fock space of a single adjoint Majorana fermion is a direct sum of copies of $V_\rho$, where $\rho$ is the Weyl vector of SU($N$). Thus, the fermionic Fock space of BFSS is a direct sum of copies of $V_\rho^{\otimes 16}$, whose irreducible components have highest weights $\mu\leq 16\rho$. The smallest eigenvalue of $S\.T$ occurs for $\mu=16\rho$ and $w$ the lowest weight of the fundamental, where it equals $-9(N-1)$. Plugging this in gives (\ref{eq:fermionoperatorbound}).

Now consider open-string operators $\cO_1,\cO_2$ as in (\ref{eq:contractedoperator}). Applying (\ref{eq:fermionoperatorbound}) to the vectors $\cO_i^\dag|\Omega\>$, we find that the matrix
\be
\label{eq:fermionboundmatrix}
\kappa\,\<\tr(\cO_{2a}\cO_1^{a\dag})\> - \<\tr(\cO_{2a}\,\psi^\a\psi_\a\,\cO_1^{a\dag})\>\quad\succeq\quad 0
\ee
is positive semidefinite, where $\kappa=\kappa_N$. Because $\kappa_N$ increases with $N$, we can use $\kappa=\kappa_\oo=17$ at any $N$, and in the large-$N$ limit. Note that (\ref{eq:fermionboundmatrix}) holds in any state --- its derivation does not use the Hamiltonian, supersymmetry, or gauge invariance --- and that the ordering matters: there is no analogous bound with $\psi^\a\psi_\a$ acting on the other side of $\cO_2\cO_1^\dag$. The insertion of $\psi^\a\psi_\a$ adds 3 to the level, so at level $\ell$ we can impose (\ref{eq:fermionboundmatrix}) for operators $\cO_1,\cO_2$ of level at most $(\ell-3)/2$. This adds one new positivity matrix for each $\SO(9)$ irrep (we do not split these matrices by charge conjugation). For example, at level 13, we obtain 28 new blocks with 769 rows in total, the largest having 77 rows --- a small addition to the SDP. We refer to (\ref{eq:fermionboundmatrix}) with $\kappa=17$ as the ``fermion bound.'' None of our other results impose the fermion bound.

\section{Correlators at the minima of higher moments}
\label{app:minimacorrelators}

In this appendix we list expectation values at the solutions of the bootstrap problems that minimize the moments $x_4$, $x_6$, $x_8$ and $x_{10}$ at each level, with the fermion bound of appendix~\ref{app:fermionbound}. Tables~\ref{tab:minx4}, \ref{tab:minx6}, \ref{tab:minx8} and \ref{tab:minx10} give the results. The moments are
\be
x_2 &= \frac{1}{9}\<\tr X^IX^I\>, \qquad\qquad\qquad\qquad
x_4 = \frac{1}{9^2}\<\tr X^IX^IX^JX^J\>,\nn\\
x_6 &= \frac{1}{9^3}\<\tr X^{\{IJ\}}X^IX^J\,X^KX^K\>, \qquad
x_8 = \frac{1}{9^4}\<\tr X^{\{IJ\}}X^IX^J\,X^{\{KL\}}X^KX^L\>,\nn\\
x_{10} &= \frac{1}{9^5}\<\tr X^{\{IJK\}}X^IX^JX^K\,X^{\{LM\}}X^LX^M\>,
\ee
where $X^{\{IJ\}}$ and $X^{\{IJK\}}$ are the symmetric traceless products
\be
X^{\{IJ\}} &= \frac12\left(X^IX^J+X^JX^I\right)-\frac19\,\delta^{IJ}X^LX^L,\nn\\
X^{\{IJK\}} &= X^{(I}X^JX^{K)}-\frac{1}{11}\left(\delta^{IJ}X^{(K}X^LX^{L)}+\delta^{JK}X^{(I}X^LX^{L)}+\delta^{KI}X^{(J}X^LX^{L)}\right),
\ee
and $X^{(I}X^JX^{K)}$ is the average over the six orderings of the three matrices. In terms of comb channel blocks, $x_{2k}=18^{-k}\<\tr(X^{2k})^{[w_1,\dots,w_{2k}]}\>$ with $[w_1,\dots,w_{2k}]$ equal to $[1,\bar 1]$, $[1,\bar 1,1,\bar 1]$, $[1,1,\bar 1,\bar 1,1,\bar 1]$, $[1,1,\bar 1,\bar 1,1,1,\bar 1,\bar 1]$ and $[1,1,1,\bar 1,\bar 1,\bar 1,1,1,\bar 1,\bar 1]$ for $k=1,\dots,5$. In the notation of the main text, $x_2=\<\tr X^2\>$ and $x_4=\<\tr X^4\>$. For the four-fermion operators we use the normalized combinations
\be
\hat A \equiv \frac{1}{16^2}\<\tr \psi^\b\psi_\b\psi^\a\psi_\a\>,\qquad
\hat B \equiv \frac{1}{16^2}\,\g^I_{\eta\epsilon}\g^I_{\b\a}\<\tr \psi^\eta\psi^\epsilon\psi^\b\psi^\a\>,
\ee
where $\psi_\a$ are real components with $\{\psi_\a,\psi_\b\}=\delta_{\a\b}$ and $\g^I$ are real symmetric gamma matrices, as in \cite{LinZheng1}. In terms of the two independent four-fermion expectation values of our SDP,
\be
16^2\hat A &= 128+\frac 8 5\<\tr(\psi\psi\psi\psi)^{[6,14,9,1]}\>+\frac 2 5\<\tr(\psi\psi\psi\psi)^{[6,16,11,1]}\>,\nn\\
16^2\hat B &= 2\<\tr(\psi\psi\psi\psi)^{[6,16,11,1]}\>.
\ee
The constant 128 comes from $\<\tr\psi_\a\psi_\b\>=\frac12\delta_{\a\b}$.

\begin{table}[htbp]
\centering
\footnotesize
\setlength{\tabcolsep}{3.5pt}
\begin{tabular}{c|ccccc}
\toprule
level & $x_2$ & $\frac19\<\tr P^IP^I\>$ & $x_4$ & $\hat A$ & $\hat B$ \\
\midrule
5 & 0.2600105 & 0.9614997 & $\mathbf{0.0676055}$ & -- & -- \\
6 & 0.2936151 & 1.021746 & $\mathbf{0.0862098}$ & 0.250000 & 0.750000 \\
7 & 0.3349347(2) & 0.982378(3) & $\mathbf{0.121790}$ & 0.270182 & 0.436865 \\
9 & 0.3635148(3) & 1.000367(6) & $\mathbf{0.142477}$ & 0.256113 & 0.347326 \\
11 & 0.37224(2) & 1.00842(4) & $\mathbf{0.149583}$ & 0.256688 & 0.336332 \\
13 & 0.379493(1) & 1.01780(1) & $\mathbf{0.155337}$ & 0.256760 & 0.328133 \\
\bottomrule
\end{tabular}
\caption{\label{tab:minx4}Expectation values at the minimum of $x_4$ at each level, with the fermion bound. The first two columns give the location of the minimum, with the uncertainty in the last digits in parentheses; where none is given, all digits shown are significant. At levels 5 to 9 the other entries are those of the minimum itself, which lies at the tip of the allowed region at levels 5 and 6. At levels 11 and 13 they are those of the computed point closest to the minimum, which differs from the quoted location by less than $2\times10^{-5}$ in $x_2$ and by at most $4\times10^{-5}$ in $\frac19\<\tr P^IP^I\>$. The minimized value is in bold. At level 13 the minimum of $x_4$ is approached only as $x_6$ grows without bound; the entries are those of the computed point, and the minimum itself is estimated to lie about $10^{-5}$ below the bold value. At level 5 the four-fermion operators do not enter the bootstrap problem. Entries other than the minimized value are those of the numerical optimal solution and need not be unique.}

\vspace{1.5em}
\begin{tabular}{c|cccccc}
\toprule
level & $x_2$ & $\frac19\<\tr P^IP^I\>$ & $x_4$ & $x_6$ & $\hat A$ & $\hat B$ \\
\midrule
7 & 0.3345167 & 0.982505(1) & 0.124321 & $\mathbf{0.0182990}$ & 0.273138 & 0.440679 \\
9 & 0.3642712(3) & 1.001714(5) & 0.143216 & $\mathbf{0.0282008}$ & 0.256197 & 0.345901 \\
11 & 0.373363(1) & 1.009822(6) & 0.150481 & $\mathbf{0.0313873}$ & 0.256723 & 0.335136 \\
13 & 0.381080(3) & 1.01990(2) & 0.156642 & $\mathbf{0.0340597}$ & 0.256815 & 0.326995 \\
\bottomrule
\end{tabular}
\caption{\label{tab:minx6}Expectation values at the minimum of $x_6$ at each level, with the fermion bound. The first two columns give the location of the minimum, with the uncertainty in the last digits in parentheses; where none is given, all digits shown are significant. The other entries are those of the computed point closest to the minimum, which differs from this location by at most $4\times10^{-6}$ in $x_2$ and $3\times10^{-5}$ in $\frac19\<\tr P^IP^I\>$. The minimized value is in bold; at levels 7, 9 and 13 it is certified to all digits shown. Entries other than the minimized value are those of the numerical optimal solution and need not be unique.}

\vspace{1.5em}
\begin{tabular}{c|ccccccc}
\toprule
level & $x_2$ & $\frac19\<\tr P^IP^I\>$ & $x_4$ & $x_6$ & $x_8$ & $\hat A$ & $\hat B$ \\
\midrule
9 & 0.3644182(3) & 1.002345(4) & 0.143311 & 0.0282289 & $\mathbf{0.00556754}$ & 0.256296 & 0.345618 \\
11 & 0.373511(1) & 1.010060(6) & 0.150580 & 0.0314319 & $\mathbf{0.00666349}$ & 0.256730 & 0.334924 \\
13 & 0.381302(6) & 1.02021(2) & 0.156821 & 0.0341366 & $\mathbf{0.00755036}$ & 0.256822 & 0.326814 \\
\bottomrule
\end{tabular}
\caption{\label{tab:minx8}As table~\ref{tab:minx6}, at the minimum of $x_8$.}

\vspace{1.5em}
\begin{tabular}{c|cccccccc}
\toprule
level & $x_2$ & $\frac19\<\tr P^IP^I\>$ & $x_4$ & $x_6$ & $x_8$ & $x_{10}$ & $\hat A$ & $\hat B$ \\
\midrule
11 & 0.37382(2) & 1.01076(4) & 0.150797 & 0.0315117 & 0.00669166 & $\mathbf{0.000972941}$ & 0.256760 & 0.334406 \\
13 & 0.381413(1) & 1.02050(1) & 0.156897 & 0.0341621 & 0.00755750 & $\mathbf{0.00117834}$ & 0.256832 & 0.326701 \\
\bottomrule
\end{tabular}
\caption{\label{tab:minx10}As table~\ref{tab:minx6}, at the minimum of $x_{10}$.}
\end{table}
\clearpage

\section{Zero-energy states at large separation}
\label{app:tail}

In this appendix we derive the behavior of zero-energy states along the flat directions that we used in section~\ref{sec:tail}. We consider the SU(2) model with $d=9,5,3$ or $2$ matrices $X^I$ and $2(d-1)$ supercharges. Let $\Omega$ be a normalizable gauge-invariant state with $Q_\alpha\Omega=0$, and hence $H\Omega=0$. For $d=9,5,3$ it is a rotation singlet~\cite{Sethi:2000zf,Hasler:2002invariance}, and for $d=2$ we take it to have angular momentum $j$. We will show that either
\begin{equation}
\label{eq:tail-probability}
    \int_{|X|>R}|\Omega|^2\,dX=\frac{|\mathcal A|^2}{(2\nu-d)\,R^{2\nu-d}}\left(1+O(R^{-3/2})\right),\qquad \mathcal A\neq0,
\end{equation}
where $r^{-\nu}$ is one of the tails in table~\ref{tab:valid-equations}, or this probability falls off faster than any power of $R$. The exponents were found in~\cite{Frohlich:1999zf} from a formal expansion of the wavefunction in powers of $r^{-3/2}$. Here we bound the corrections in terms of the state itself. This allows us to treat the case where the leading term vanishes.

We denote by $\|\cdot\|_R$ the norm restricted to $|X|\sim R$, and define $m_R=\|\Omega\|_R$, so that $p_R\sim m_R^2$. The width of the shell may change by a constant factor from one estimate to the next. We write $f\lesssim g$ if $f\leq Cg$ with a constant $C$ that does not depend on $R$.

\paragraph{Local estimates.}
We write the Hamiltonian as
\begin{equation}
    H=\frac12\left(-\Delta+|B|^2\right)+F(X),
\end{equation}
where $B$ stands for the $2\times2$ minors of the matrix $X^I_a$, which are the components of the commutators $[X^I,X^J]$, and the fermionic term $F(X)$ is linear in $X$. Let $W_m$ be a product of $m$ letters, each of which is a component of $P$ or $B$. Then
\begin{equation}
\label{eq:word-estimate}
    \|W_m\Omega\|_R\lesssim R^{m/2}\,m_R.
\end{equation}
We can show this by induction in $m$. Let $\zeta$ be a smooth function supported at $|X|\sim R$ with $|\nabla\zeta|\lesssim1/R$, and let $w=W_m\Omega$. Since $H\Omega=0$, integration by parts gives
\begin{equation}
    \|\nabla(\zeta w)\|^2+\|B\,\zeta w\|^2=2\,\mathrm{Re}\langle\zeta^2w,[H,W_m]\Omega\rangle+\|(\nabla\zeta)w\|^2-2\langle\zeta w,F\zeta w\rangle.
\end{equation}
The commutator with $H$ replaces one letter of $W_m$ by an $X$ times another letter, or gives a product with fewer letters. Since also $|F|\lesssim R$, the right-hand side is $\lesssim R^{m+1}m_R^2$, which proves~\eqref{eq:word-estimate} for $m+1$ letters. Thus each $P$ contributes $\frac12$ to the growth of an operator, and so does each commutator of two $X$'s, while every other $X$ contributes $1$.

\paragraph{The off-diagonal modes.}
Let $s$ be the largest singular value of $X$, and write
\begin{equation}
    X=s\,uv^T+Y,\qquad u^TY=0,\qquad Yv=0,
\end{equation}
where $u$ and $v$ are unit vectors in color space and in $\mathbb R^d$. The flat directions are at $Y=0$, where the D0-branes are separated by $x^I=s\,v^I$, and $Y$ contains the $2(d-1)$ off-diagonal modes. In these coordinates $|B|^2\geq s^2|Y|^2$, and the measure is
\begin{equation}
    dX=t^2\,ds\,du\,dv\,dY,\qquad t=s^{\frac{d+1}2}\sqrt{\det\left(1-YY^T/s^2\right)}.
\end{equation}
If $|Y|$ is of order $s$, then $|B|$ is of order $R^2$, and~\eqref{eq:word-estimate} shows that the wavefunction in this region is smaller than $m_R$ by an arbitrary power of $R$. Close to the flat directions, the off-diagonal modes are governed by
\begin{equation}
    h_s=\frac12\left(-\Delta_Y+s^2|Y|^2\right)+s\,F(uv^T).
\end{equation}
The oscillators have zero-point energy $(d-1)s$, and the lowest eigenvalue of $s\,F(uv^T)$ is $-(d-1)s$. The ground state energy of $h_s$ is therefore zero, and the first excited level has energy $s$.

Let $e$ be the component of $t\,\Omega$ orthogonal to the ground states of $h_s$. The energy of $\zeta\Omega$ is $\frac12\|(\nabla\zeta)\Omega\|^2\lesssim R^{-2}m_R^2$. The other terms in $H$ are nonnegative or of order $R^{-2}$, except for $F(Y)$. This term is odd in $Y$, so it has no matrix elements between ground states of $h_s$. Since $\|Y\Omega\|_R\lesssim R^{-1/2}m_R$ by~\eqref{eq:word-estimate}, we obtain
\begin{equation}
    \|\partial_s\Omega\|_R^2+R\,\|e\|_R^2\lesssim R^{-2}m_R^2+R^{-1/2}\,m_R\,\|e\|_R.
\end{equation}
Together with~\eqref{eq:word-estimate} this implies
\begin{equation}
\label{eq:gap-estimate}
    \|e\|_R\lesssim R^{-3/2}\,m_R,\qquad \|\partial_r\Omega\|_R\lesssim R^{-1}\,m_R,
\end{equation}
where $\partial_r$ is the radial derivative. The second estimate is the one we used for the energy equation in section~\ref{sec:cutoff}.

\paragraph{The exponents.}
The ground states of $h_s$ are Gaussians in $y=\sqrt s\,Y$ times the lowest state of the off-diagonal fermions. They still depend on $u$, $v$ and on the state of the diagonal fermions $\psi=u_a\psi_a$. Let $\Phi_i(u,v,y)$ be a basis of the ground states with the symmetries of $\Omega$. We multiply $\Omega$ by $w=s\sqrt{\det(1-yy^T/s^3)}$ to absorb the measure, and write
\begin{equation}
    w\,\Omega=\sum_ia_i(s)\,\Phi_i+e.
\end{equation}
The $a_i$ are the components of the wavefunction $\varphi$ of section~\ref{sec:tail}, multiplied by $s^{\frac{d-1}2}$. When we act with $Q_\alpha$ on $a_i\Phi_i$, the terms of order $\sqrt s$ vanish, because the off-diagonal modes are in their supersymmetric ground state. The projection of the remaining terms on the ground states is
\begin{equation}
\label{eq:projected-charge}
    T_\alpha\left(a_i'+\frac{k_i}s\,a_i\right)\Phi_i,\qquad T_\alpha=-i(\Gamma^Iv^I\psi)_\alpha,\qquad k_i=\nu_i-\frac{d-1}2,
\end{equation}
up to corrections of order $s^{-5/2}a_i$. The term $-\frac{d-1}2$ comes from the $s$-dependence of the Gaussian, and $\nu_i$ from the derivative with respect to $v$.

Finding the $\nu_i$ is a finite-dimensional problem, which was solved in~\cite{Frohlich:1999zf} for $d=9,5,3$. For $d=9$ there is one state $\Phi$, built from the $\mathbf{44}$ of $\SO(9)$, with $\nu=9$. For $d=5$ there are three states with $\nu=0$ and one with $\nu=4$, and for $d=3$ there are two states with $\nu=0$. Since $(u,v,Y)$ and $(-u,-v,Y)$ describe the same matrices $X$, the $\Phi_i$ must also be even under $(u,v)\to(-u,-v)$, which exchanges the two D0-branes. The state with $\nu=4$ for $d=5$ is odd, so we have to discard it. For $d=2$ the diagonal fermions have two states, with spin $m=\pm\frac14$. The state $\Phi$ with spin $m$ is even under the exchange if $j-3m$ is an even integer, and we find
\begin{equation}
\label{eq:two-exponents}
    \nu=\frac14-4mj.
\end{equation}
Thus there are decaying solutions with $\nu=|j|+\frac14$ for $|j|=\frac54,\frac{13}4,\ldots$, and growing ones with $\nu=\frac14-|j|$ for $|j|=\frac34,\frac{11}4,\ldots$. For the other values of $j$ there is no state $\Phi$.

\paragraph{The radial equation.}
It remains to include $e$. We take the inner product of $wQ_\alpha\Omega=0$ with $b(s)\,T^\alpha\Phi_i$, where $b$ is a smooth function supported in $R\leq s\leq2R$, and integrate by parts so that no derivative acts on $e$. The terms of order $\sqrt s$ again vanish, since $T_\alpha$ only acts on the diagonal fermions. Using~\eqref{eq:gap-estimate}, we find
\begin{equation}
\label{eq:radial-equation}
    \left(\int_R^{2R}\left|a'+\frac ks\,a\right|^2ds\right)^{1/2}\lesssim R^{-5/2}\,m_R.
\end{equation}
In each case all the allowed states have the same exponent, so we have dropped the index $i$. By the Cauchy--Schwarz inequality, $s^ka(s)$ can change by at most of order $R^{k-2}m_R$ between $s=R$ and $s=2R$.

Suppose we know that $m_R\lesssim R^{-b}$. Since $\Omega$ is normalizable, we can start with $b=0$. If $b<k-2$, then adding up the changes from a fixed radius up to $s$ gives $a=O(s^{-2-b})$. Together with~\eqref{eq:gap-estimate} this implies $m_R\lesssim R^{-b-3/2}$, so $b$ improves by $\frac32$. After a finite number of steps we have $b>k-2$.\footnote{If $b=k-2$ the sum gives an additional logarithm. We can avoid this by making $b$ slightly smaller.} The changes then decrease as we go to larger $s$, so the limit
\begin{equation}
\label{eq:amplitude}
    \mathcal A=\lim_{s\to\infty}s^ka(s)
\end{equation}
exists, and $a=\mathcal A\,s^{-k}+O(s^{-2-b})$. If $\mathcal A\neq0$, normalizability requires $2k>1$, which is the condition $2\nu>d$, and we obtain the power law tail~\eqref{eq:tail-probability}. If $\mathcal A=0$, then $a=O(s^{-2-b})$ and $b$ again improves by $\frac32$. Now we can repeat this step indefinitely, so $m_R$ falls off faster than any power of $R$. The same is true if there is no state $\Phi$, since then $w\,\Omega=e$.

If $m_R$ falls off faster than any power, then by~\eqref{eq:word-estimate} all polynomial operators have finite expectation values in $\Omega$, and the errors~\eqref{eq:cutoff-errors} vanish for every operator. Such a state therefore satisfies all the supercharge and energy equations. Finally, the amplitude~\eqref{eq:amplitude} is linear in $\Omega$. Given two independent zero-energy states of the BFSS model, we can therefore find a linear combination with $\mathcal A=0$, as we did in section~\ref{sec:less-susy}.\footnote{In the SDP we also use the discrete symmetries of the model. For a state that is not invariant under them, we use the average of its expectation values over the images of the state. This average satisfies the same equations and positivity conditions.}

\section{The model with two supercharges at infinite $N$}
\label{app:o2}

In this appendix, we apply the methods of section~\ref{sec:infiniteN} to the matrix quantum mechanics with two supercharges, obtained by dimensional reduction of three-dimensional $\cN=1$ super Yang--Mills theory. Its SU(2) version was studied in section~\ref{sec:two-supercharges}. Here we work at infinite $N$. The two bosonic matrices combine into one complex matrix, and the model has an $O(2)$ symmetry. We derive bounds on the analogs of $\<\tr X^2\>$ and $\<K\>$, and we follow the presentation of section~\ref{sec:boundslevel13}.

\subsection{Setup}

The model contains a complex $N\x N$ matrix $Z$, its conjugate momentum, and a complex fermion $\psi$, all in the adjoint representation of SU($N$). We write $\bar Z=Z^\dagger$, $\bar P=P^\dagger$, $\bar\psi=\psi^\dagger$, with
\be
[Z_{ij},\bar P_{kl}] = [\bar Z_{ij},P_{kl}] = i\,\de_{il}\de_{jk},\qquad \{\psi_{ij},\bar\psi_{kl}\}=\de_{il}\de_{jk},
\ee
and all other (anti)commutators vanishing. The supercharges are
\be
Q = i\Tr(\bar\psi P)-\Tr\p{\psi[Z,\bar Z]},\qquad \bar Q = -i\Tr(\psi \bar P)-\Tr\p{\bar\psi[Z,\bar Z]},
\ee
with $Q^2=\bar Q^2=0$ on gauge-invariant states, and the Hamiltonian is
\be
H=\frac 1 2\{Q,\bar Q\} = \frac 1 2 \Tr\p{P\bar P+[Z,\bar Z]^2+\psi[\bar Z,\psi]+\bar\psi[Z,\bar\psi]}.
\ee
We rescale $Z$, $P$ and $\psi$ by $1/\sqrt N$ and write $\tr=\frac 1 N\Tr$, so that expectation values of single traces are of order one at large $N$.

The model has a $U(1)$ symmetry under which $Z$ and $P$ have charge $1$, $\psi$ has charge $\frac12$, and the barred letters have the opposite charges. It also has a unitary symmetry $\cC$ that exchanges $Z\leftrightarrow\bar Z$, $P\leftrightarrow\bar P$ and $\psi\leftrightarrow\bar\psi$. Together, they generate $O(2)$. In addition, there is an anti-unitary time reversal symmetry, which acts as $Z\to Z$, $P\to -P$, $\psi\to\psi$. As for BFSS, we bootstrap a state that is annihilated by $Q$ and $\bar Q$ and invariant under these symmetries. We impose cyclicity, the supersymmetry Ward identities, gauge invariance, and the discrete symmetries, as in section~\ref{sec:settingup}. Only operators of charge zero have nonzero expectation values. The matrices of norms split into blocks labeled by the charge $q$ of the operators, of which we need only $q\geq 0$, and at $q=0$ further by the parity under $\cC$. We assign the letters the levels $\ell(Z)=\ell(\bar Z)=1$, $\ell(P)=\ell(\bar P)=2$ and $\ell(\psi)=\ell(\bar\psi)=3/2$, as for BFSS.

We study the expectation values
\be
x\equiv\<\tr Z\bar Z\>,\qquad y\equiv\<\tr P\bar P\>,
\ee
the analogs of $\<\tr X^2\>$ and $\<K\>$. Note that $y=\frac 1 N\sum_{i,j}\|\bar P_{ji}|\Omega\>\|^2\geq 0$.

At levels 11 and 13, multi-trace terms containing $\tr P\bar P$ appear. Examples at level 11 are $\<\tr P\bar P\>^2$ and $\<\tr P\bar P\>\,\<\tr Z^2\bar Z^2\>$. As for BFSS at these levels, we fix both $x$ and $y$, substitute their values into every multi-trace term containing $\tr Z\bar Z$ or $\tr P\bar P$, and apply relaxation to the remaining multi-trace terms, such as $\<\tr Z^2\bar Z^2\>^2$. We then locate each edge of the allowed region by bisecting in $y$. At levels 6, 7 and 9, no multi-trace term containing $\tr P\bar P$ appears, so it suffices to scan over $x$ and compute upper and lower bounds on $y$. At levels 4 and 5, the allowed regions can be found analytically.

We remove recession directions by exact facial reduction, as described in section~\ref{sec:facialreduction}. At level 13, after fixing $y$, the SDP has 2034 variables and 25 positivity blocks. Some of the reduction steps depend on $x$ and $y$, and we recompute them at each point. A typical reduction consists of 22 steps and leaves 1806 variables, with a largest block of 259 rows. We have not shown that no further recession directions exist at level 13, so the reduced SDP is equivalent to the original one, but it may not be minimal. We solve the reduced SDPs with {\tt SDPB} at 768 bits of precision, except at level 13, where we use a GPU implementation of the same primal-dual interior point method at the same precision; on test points it agrees with {\tt SDPB} to about 22 significant digits. At level 13, we check each result using the solution itself. For an allowed point, we verify that the matrices of norms at the numerical solution remain positive semidefinite after subtracting a small multiple of the identity. For an excluded point, we verify that the numerical dual solution is positive semidefinite, and that it rules out every solution with norm below $10^{50}$. As for BFSS, the resulting bounds are numerical, in the same sense as other bounds computed with {\tt SDPB}.

\subsection{Bounds up to level 13}

\begin{figure}
\centering
\includegraphics[width=\textwidth]{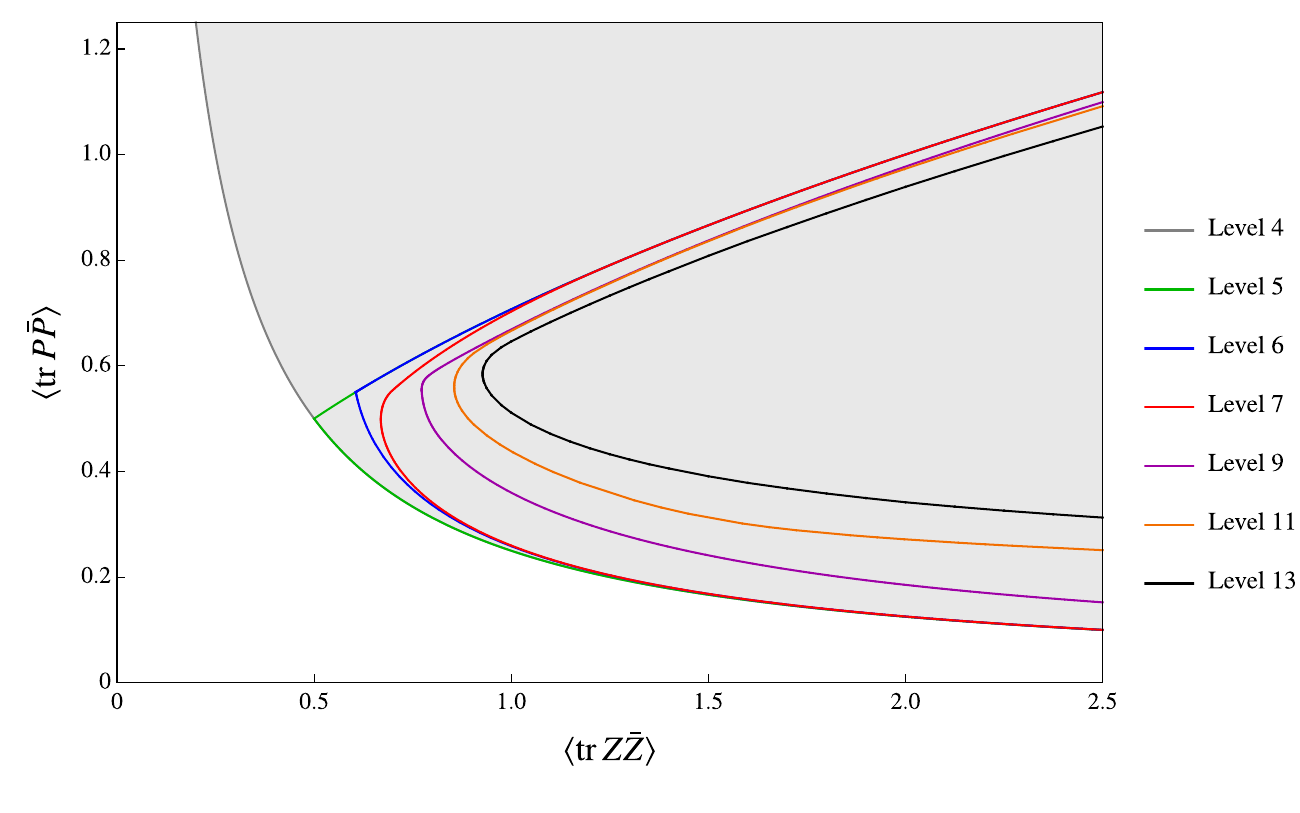}
\caption{\label{fig:o2peninsulas}Allowed regions for $x=\<\tr Z\bar Z\>$ and $y=\<\tr P\bar P\>$ in the model with two supercharges at infinite $N$, at levels $\ell=4,\dots,7,9,11,13$. Level 12 is not shown. At level 4, the allowed region is the grey shaded region $y\geq 1/(4x)$. At the higher levels, the allowed region is a peninsula to the right of the displayed curves. At levels 11 and 13, we fix both $x$ and $y$ (see text); small dots on these curves mark the computed points, and straight lines join them. The edges are located to within $10^{-6}$ in $y$ at level 11. At level 13, they are located to within $10^{-5}$ for $x\leq 0.95$, and to within $5\x 10^{-4}$ at larger $x$.}
\end{figure}

\begin{table}
\centering
\begin{tabular}{c|cc}
\toprule
level & $x_{\rm min}$ & $y$ at the tip \\
\midrule
4 & none & none \\
5 & $1/2$ & $1/2$ \\
6 & $\approx 0.6057$ & $0.5503$ \\
7 & $\approx 0.6694$ & $0.499$ \\
9 & $\approx 0.7730$ & $0.555$ \\
11 & $(0.8553188,\ 0.8553192]$ & $0.5602$ \\
13 & $(0.9276164,\ 0.9276263]$ & $0.5841$ \\
\bottomrule
\end{tabular}
\caption{\label{tab:o2tips}Tips of the peninsulas in figure~\ref{fig:o2peninsulas}. $x_{\rm min}$ is the smallest allowed value of $x$. Level 4 has no lower bound, and level 5 is exact. At levels 6, 7 and 9, $x_{\rm min}$ is the smallest value of $x$ at which we computed an allowed point; the tip lies slightly to its left. At levels 11 and 13, $x_{\rm min}$ is given as an interval from the largest value found to be excluded to the smallest found to be allowed. The excluded end was found by minimizing, over $y$, the amount by which positivity is violated, so it is less precise than the allowed end. The value of $y$ at the tip is uncertain in its last digit.}
\end{table}

In figure~\ref{fig:o2peninsulas}, we show the allowed region for $x$ and $y$. At level 4, positivity gives $y\geq 1/(4x)$, with no lower bound on $x$ and no upper bound on $y$. At level 5, the allowed region is $x\geq \frac12$, $1/(4x)\leq y\leq \sqrt{x/2}$, with its tip at $(x,y)=(\frac12,\frac12)$. At the higher levels, the allowed region is a peninsula that shrinks as the level increases, and each peninsula lies inside the one at the previous level. The tips are listed in table~\ref{tab:o2tips}. The tip moves steadily to larger $x$, from $x=\frac12$ at level 5 to $x\approx 0.928$ at level 13. The upper edge of each peninsula grows with $x$, so the peninsulas remain open at large $x$, as for BFSS.

As for BFSS, fixing $y$ is important for the strength of the bounds, particularly for the lower edge. If we instead apply relaxation to the multi-trace terms containing $\tr P\bar P$, the lower edge at level 11 lies below the one in figure~\ref{fig:o2peninsulas} by between $0.0028$ (at $x=0.8562$) and $0.033$ (at $x=2.5$). At level 13, it lies lower by $0.0016$ at $x=\frac{15}{16}$ and by $0.023$ at $x=\frac52$. The upper edges move by at most $9\times10^{-4}$ at level 11. At level 13 they move by up to $3.1\times10^{-3}$ within $10^{-3}$ of the tip, and by at most $1.3\times10^{-3}$ at larger $x$. Relaxation also moves the tip to slightly smaller $x$: at level 11 to $x\leq 0.85518$, the smallest $x$ we sampled, and at level 13 to $x\approx 0.92730$.

\subsection{A lower bound on $y$ for all $x$}

As for BFSS (section~\ref{sec:boundslevel13}), we can prove lower bounds on $y$ that hold for all values of $x$, at both levels 11 and 13. At fixed $y$, $x$ appears polynomially in the SDP, with degree at most two at level 11 and at most three at level 13. We replace the powers of $x$, and the products of $x$ with the other variables, by new independent variables, and impose only positivity of the Hankel matrix of $1,x,x^2$ (at level 11, of the $2\x 2$ matrix with entries $1,x,x,x^2$). The resulting SDP is a relaxation of the original problem at every value of $x$ simultaneously. We then apply facial reduction to this relaxation, which leaves positivity blocks with 66 rows in total at level 11 and 239 rows at level 13, and we find a dual certificate of infeasibility in exact rational arithmetic. Each bound below is verified in exact arithmetic by two independent programs. One of them works directly with the original SDP, to which the certificate is lifted through the facial reduction.

At level 11, after this facial reduction, $y$ appears only in the constant term of the SDP, through a quadratic polynomial. As for BFSS, a single certificate, obtained at $y=0.104715$, then excludes the whole interval $0\leq y\leq 0.104716206519192$. Thus level 11 implies
\be
y>0.104716206519192\qquad\textrm{for every value of } x.
\ee
At level 13, three of the remaining variables still multiply $y$. We replace each of these products by a new independent variable, which gives a further relaxation in which $y$ again appears only in the constant term, through a quadratic polynomial. A single certificate, obtained at $y=0.1284$, then excludes the whole interval $0\leq y\leq 0.128417886892542$. Thus level 13 implies
\be
y>0.128417886892542\qquad\textrm{for every value of } x.
\ee
Negative values of $y$ are excluded by positivity. Since the products of $y$ with other expectation values make the problem nonlinear in $y$, a certificate at one value of $y$ does not by itself exclude smaller values. Each excluded interval above is covered by its certificate.

These bounds are close to the best ones obtainable in this way. At level 11, numerically, $y=0.1048$ is excluded and $y=0.1052$ is allowed at $x=10^6$, so the best bound of this form lies below $0.1052$. At level 13, the relaxation used in the proof is itself numerically allowed at $y=0.128421875$, so the proof cannot be improved by more than about $4\x 10^{-6}$ without a stronger relaxation. At $x=10^6$, we find numerically that $y=0.1284$ is excluded and $y=0.15$ is allowed. The lower bound on $y$ for all $x$ thus increases from level 11 to level 13, by about $0.024$, while the lower edge of the peninsula at $x=\frac52$ increases by about $0.06$.

\clearpage

\section{Improvements to {\tt sparseRREF}}
\label{app:sparserref}

In this appendix, we describe improvements to the exact sparse linear solver {\tt sparseRREF} \cite{SparseRREF} that we made in the course of this work.\footnote{Our modified version is available at \url{https://github.com/Canonical111/SparseRREF}. Some of these improvements have been merged into the main {\tt sparseRREF} repository.} None of these changes affect the output of the solver --- they only affect its running time and memory usage.
\begin{itemize}
\item {\bf GPU acceleration}: Forward elimination (including pivot search), back substitution, and the solves for additional primes (which reuse the pivots found for the first prime) can run on a GPU, with the matrix kept in GPU memory throughout. The Chinese remainder theorem and rational reconstruction steps also run on the GPU, in parallel over the entries of the result. Every GPU code path computes exactly the same result as the corresponding CPU code path.
\item {\bf Compact storage of rational results}: The rational result is stored in a packed format, and the residues for each prime are discarded as soon as the corresponding entries have been reconstructed, instead of being held in memory until the end. Reconstruction is also accelerated by exploiting the fact that nearby entries of the result usually have closely related denominators.
\item {\bf Parallelism over the rationals and over primes}: Back substitution and sparse matrix products with rational coefficients are parallelized more aggressively than before, and when many primes are needed, the eliminations for different primes are run side by side.
\end{itemize}
As an example, for a representative system with $1.7\x 10^5$ equations in $9.6\x 10^4$ unknowns whose solution has $6.8\x 10^7$ nonzero rational entries, these changes reduce the solution time from 45 seconds to 14 seconds on the CPU and 4 seconds with a GPU, and reduce memory usage from 23 GB to 4.3 GB.

\section{Improvements to {\tt SDPB}}
\label{app:sdpb}

In this appendix, we describe improvements to the semidefinite program solver {\tt SDPB} \cite{Simmons-Duffin:2015qma,Landry:2019qug} that we used in this work. They are available in the public {\tt SDPB} repository, at the time of writing as the experimental branch {\tt gpu-sdpa} \cite{SDPBgpusdpa}.\footnote{\url{https://github.com/davidsd/sdpb}. See \url{https://github.com/davidsd/sdpb/blob/master/docs/Experimental.md} for an up-to-date description of the experimental branches, and how to build and use them.}

\subsection{Input in SDPA format}

{\tt SDPB} was originally designed for polynomial matrix programs, whose SDPs have a special structure that the solver exploits. The bootstrap SDPs in this work do not have this structure: they are general SDPs of the form (\ref{eq:sdpform}). To solve them, we adapted {\tt SDPB} to accept general SDPs in the standard SDPA sparse format, extended to allow a constant term in the objective.

This required more than a new input format. Internally, {\tt SDPB} encodes a polynomial matrix program as an SDP in ``dual'' form, where the positive semidefinite matrix is constrained by a large number of linear equations with a special structure, and its algorithms for computing search directions are organized around that structure \cite{Simmons-Duffin:2015qma}. For a general SDP of the form (\ref{eq:sdpform}), this encoding is inefficient: it would require one linear equation for each independent matrix element of the matrix in (\ref{eq:sdpform}). Instead, we treat (\ref{eq:sdpform}) directly, in ``primal'' form.

Let us briefly describe the resulting algorithm. We write the constraint (\ref{eq:sdpform}) as $X = F_0+\sum_i x_i F_i$ with $X\succeq 0$,\footnote{The SDPA format uses the opposite sign convention for the constant term: it describes the constraint $\sum_i x_i F_i^{\textrm{SDPA}} - F_0^{\textrm{SDPA}}\succeq 0$. Thus, the matrix $F_0$ of (\ref{eq:sdpform}) must be written to an SDPA-format file as $F_0^{\textrm{SDPA}}=-F_0$, with $F_i^{\textrm{SDPA}}=F_i$.} and let $Y\succeq 0$ be the matrix of Lagrange multipliers for this equation, which has the same block structure as $X$. As in \cite{Simmons-Duffin:2015qma}, we use a primal-dual interior point method: we apply Newton's method to the equations $X=F_0+\sum_i x_i F_i$, $\Tr(F_i Y)=c_i$ (where $c\.x$ is the objective), and $XY=\mu I$, while gradually decreasing $\mu$ to zero. Eliminating $dX$ and $dY$ from the linearized equations gives a linear system for the step $dx$,
\be
\sum_j S_{ij}\, dx_j &= r_i,
\qquad
S_{ij} = \Tr(F_i X^{-1} F_j Y),
\ee
where $r_i$ is built from the current residues, and $S$ is the Schur complement matrix. These are the equations of \cite{Simmons-Duffin:2015qma} with the free variables removed. The important difference is that the $F_i$ are general block-diagonal matrices, so that $S$ is a dense matrix, whose size is the number of variables $x_i$. It plays the role of the matrix $Q$ in \cite{Simmons-Duffin:2015qma}, and we treat it in the same way: it is stored as a dense matrix distributed over all cores, and inverted using a distributed Cholesky decomposition.

The most expensive step is forming $S$. We compute Cholesky decompositions $X=L_XL_X^T$ and $Y=L_YL_Y^T$ block by block, and form the matrices
\be
G_i &= L_X^{-1} F_i L_Y,
\ee
so that $S_{ij}=\Tr(G_i^T G_j)$. Arranging the entries of each $G_i$ into a column vector, and collecting these columns into a matrix $P$, we have simply $S=P^TP$. This is precisely the form of the matrix $Q$ in {\tt SDPB}, so we can reuse its machinery for this step, which computes the product using multimodular arithmetic and sums the contributions from different nodes. We also use multimodular arithmetic for the triangular matrix products that define $G_i$: we compute $L_X^{-1}$ explicitly, normalize the rows and columns of the matrices involved, convert their entries to integers, compute the products modulo a collection of primes using machine-precision BLAS routines, and reconstruct the results with the Chinese remainder theorem. To limit memory usage, the $G_i$ can be computed in batches, and the product $P^TP$ can be split into pieces. Other parts of {\tt SDPB}, including its distributed-memory parallelism, step-length computation, and checkpointing, are essentially unchanged.

\subsection{GPU backend}

The cost of an {\tt SDPB} iteration is dominated by dense linear algebra with multiprecision numbers: matrix products, Cholesky decompositions, and triangular solves. The GPU backend performs these operations on NVIDIA GPUs. Its development was inspired by {\tt SDPviBe} by Antoine Tilloy,\footnote{\url{https://github.com/AntoineTilloy/SDPviBe}} a re-implementation of the interior point method of {\tt SDPB} for GPUs, and it uses several ideas from that code. The main ingredients are:
\begin{itemize}
\item {\bf Multimodular arithmetic on tensor cores}: Since version 3.0, {\tt SDPB} has computed products of multiprecision matrices using modular arithmetic: one converts the entries to integers, reduces them modulo a collection of primes, computes the matrix product modulo each prime using highly optimized machine-precision linear algebra routines, and reconstructs the result using the Chinese remainder theorem. The GPU backend applies this idea in a form adapted to GPU hardware. It uses small (14-bit) primes, so that the products modulo each prime can be computed using 8-bit integer matrix multiplication, which runs extremely efficiently on the tensor cores of modern GPUs. The reconstruction step is itself implemented as an 8-bit integer matrix product.
\item {\bf Batched operations over blocks}: Positivity blocks of similar size are grouped together, and their Cholesky decompositions and triangular inverses are computed in batches, using fixed-point arithmetic after rescaling.
\item {\bf Step lengths from double-precision eigenvalues}: The step length computation uses eigenvalues computed in double precision, together with an error bound, resorting to multiprecision arithmetic only when necessary.
\item {\bf Multiple GPUs}: For polynomial matrix programs, the largest matrix that appears in each iteration (the Schur complement matrix) can be divided into tiles and distributed over several GPUs, on one or several nodes, when it does not fit in the memory of a single GPU.
\end{itemize}
The GPU backend supports precisions between 704 and 1216 bits. For a typical conformal bootstrap problem, a single GPU performs an iteration about 20 times faster than 5 CPU nodes (using 124 cores on each node).

The backend was first developed for polynomial matrix programs, and then extended to SDPA-format input. For general SDPs, the constraint matrices are stored on the GPU in sparse form (as lower triangles), and the Schur complement matrix is assembled block by block: each positivity block contributes a Gram matrix built from its transformed constraint matrices. The Cholesky decomposition of the Schur complement matrix and the computation of search directions then use the same multiprecision routines as above. Several GPUs on a single node can be used together, with the positivity blocks divided among them.

Our level 13 BFSS solves ran on the Symmetry cluster at the Perimeter Institute, which has 16 NVIDIA H200 GPUs with 141 GB of memory each. Each solve used one or two of these GPUs. (One level 13 point in figure~\ref{fig:adjointgapvector}, at $\<\tr X^2\>=0.45$, was computed on H200 GPUs at Caltech.)

\section{More on spinning strings}\label{app:morespinning}

\subsection{Perturbation theory}
\label{app:twoRowPerturbation}

We derive the expansion of adjoint gap for two row irreps \eqref{TwoRowBindingSeries} at infinite radial cutoff. 
Let $r_{\min}$ be the turning radius of the two-row string (which differs from the turning radius of the one-row solution $r_1$) and define
\be
 x={r\over r_1},\qquad A={r_{\min}\over r_1},\qquad
 z=\sqrt{1-\left({r_{\min}\over r}\right)^5},
 \qquad r_1^5=\Lam\,\omega_1^2 .
\ee
On either side of the fold, $z$ runs from $0$ at the turn to $1$ at
infinity. We work on the side with positive transverse displacement.
The two complex coordinates on the unit sphere are
$(\cos\theta\,e^{i\omega_1t},\sin\theta\,e^{i\omega_2t})$.
As in the main text, $\varepsilon=\sin\theta(1)$ is the transverse
amplitude at the UV endpoint.

Write $\alpha=\omega_2/\omega_1$ and $\mu=\alpha^2-1$. Substitution
in the Nambu--Goto action \eqref{NGaction} gives the stationary profile
by extremizing
\be
 \int \sqrt{Q}\,\sqrt{\d x^2+x^2\d\theta^2},\qquad
 Q=1-x^{-5}(1+\mu\sin^2\theta).
\ee
Choose a parameter $s$ along the string so that
$(\d x/\d s)^2+x^2(\d\theta/\d s)^2=Q$ and write
$K=A^5[(\d x/\d s)/z]^2$. With primes denoting $z$ derivatives, the
radial and angular equations become
\begin{align}
 (z^2K)'&=2z(1+\mu\sin^2\theta)+5z(1-z^2)K(\theta')^2 ,
 \label{eq:foldPerturbRadial}\\
 0&=(1-z^2)K\theta''
 +\left[{1\over2}(1-z^2)K'-{8\over5}zK\right]\theta'
 +{4\over25}\mu\sin\theta\cos\theta .
 \label{eq:foldPerturbAngular}
\end{align}
The angle is odd across the turn. At $z=1$ the Neumann condition is
$\lim_{z\to1}(1-z^2)^{4/5}\sqrt K\,\theta'=0$. On the one-row background $K=1$,
and the lowest odd mode \eqref{AlphaStarLargeCutoff} has profile $z$
and frequency $\alpha_*=\sqrt{11}$.

As we increase the amplitude $\varepsilon$ of this mode, both
the shape of the string and the ratio $\alpha=\omega_2/\omega_1$
of its two angular velocities change. Write
\be
 \theta=\varepsilon z+\varepsilon^3 g(z)+O(\varepsilon^5),
 \qquad
 \alpha^2=11+m\varepsilon^2+O(\varepsilon^4).
\ee
Our goal is to determine the first correction $g(z)$ to the
angular profile and the coefficient $m$ of the shift in $\alpha^2$.
The radial equation gives
$K=1+\varepsilon^2(5/2+15z^2/4)+O(\varepsilon^4)$.
Since $\d x/\d s\to1$ at infinity, $K(1)=A^5$. Thus
$A=1+5\varepsilon^2/4+O(\varepsilon^4)$, in agreement with the
turning radius found in section~\ref{sec:rounded-fold}.
Substituting these expansions into \eqref{eq:foldPerturbAngular}
and using $\sin\theta\cos\theta=\theta-\frac23\theta^3+\cdots$,
we find at order $\varepsilon^3$
\be
 L[g(z)]=\left({1\over4}-{4m\over25}\right)z+{649\over60}z^3,
 \qquad
 L=(1-z^2){\d^2\over\d z^2}-{8\over5}z{\d\over\d z}+{8\over5}.
\ee
Since the right-hand side is an odd cubic polynomial, we try
$g(z)=az+bz^3$. This satisfies the boundary conditions at the turn
and at infinity. Since $L[z]=0$ and $L[z^3]=6z-46z^3/5$, matching the
coefficients of $z$ and $z^3$ gives
\begin{align}
 6b=\frac14-\frac{4m}{25},\qquad
 -\frac{46}{5}b=\frac{649}{60}.\nonumber
\end{align}
Thus $b=-649/552$ and $m=1050/23$. Finally, $\sin\theta(1)=\varepsilon$
requires $g(1)=a+b=1/6$, giving
\be
 \sin\theta(z)=\varepsilon z+
 {247\over184}\varepsilon^3 z(1-z^2)+O(\varepsilon^5).
\ee

To express the frequency in terms of $j=\ell_2/\ell_1$, we take the
ratio of the two angular momenta. The common normalization, including
the factor of two from the fold, cancels in
\be
 j=\alpha\,{\int_0^1 \d z\,W(z)\sin^2\theta(z)
             \over\int_0^1 \d z\,W(z)\cos^2\theta(z)},
 \qquad W(z)={(1-z^2)^{-1/5}\over\sqrt{K(z)}} .
\ee
At leading order this is \eqref{CartanRatio},
$j=(5\sqrt{11}/13)\varepsilon^2+O(\varepsilon^4)$. Together with
the frequency shift it gives
$\alpha=\sqrt{11}+(1365/253)j+O(j^2)$.
The first law $\d E=\omega_1\d\ell_1+\omega_2\d\ell_2$ now determines
the energy. Taking the ratio of the two partial derivatives of
\eqref{TwoRowBindingFunction} gives
\be
 {f'(j)\over f(j)}=-{2\over3}{\alpha(j)\over1+j\alpha(j)},
 \qquad f(0)=1 .
\ee
In particular,
$f''(0)/2=5\alpha(0)^2/9-\alpha'(0)/3=9820/2277$.

At each higher order we integrate \eqref{eq:foldPerturbRadial} and
solve \eqref{eq:foldPerturbAngular} with the same operator $L$.
The frequency correction is fixed by the existence of a regular odd
solution. The charge integrals reduce to moments
$\int_0^1 \d z\,z^{2k}(1-z^2)^{-1/5}
 =B(k+1/2,4/5)/2$.
Eliminating $\varepsilon^2$ in favor of $j$ through the next two orders
gives
\be
 \alpha(j)=\sqrt{11}+{1365\over253}j
 +{47298615\sqrt{11}\over32388554}j^2
 -{9171828120\over94234497863}j^3+O(j^4).
\ee
Integrating the first law yields the cubic and quartic terms in
\eqref{TwoRowBindingSeries}.

\subsection[Representations with three or four rows]{Representations with three or four rows}
\label{app:3rowString}
A representation with three rows requires three independent spins.
In addition to the rotation in the $12$-plane, consider transverse
oscillations in the $34$- and $56$-planes,
\begin{align}
 y^3+iy^4 &= a F_m(z)e^{i\alpha_m\tau}, \nonumber\\
 y^5+iy^6 &= b F_n(z)e^{i\alpha_n\tau}, \nonumber
\end{align}
where $m,n\geq1$. The profiles and frequencies are given in
\eqref{LargeCutoffAlphaTower}. Why do we need to take $m\ne n$?

Suppose first that $m=n$. Although both $J_{34}$ and $J_{56}$
are nonzero, the transverse motion lies entirely in the plane
spanned by $a\vec e_3+b\vec e_5$ and $a\vec e_4+b\vec e_6$.
Thus by an $\SO(9)$ rotation we can set $b=0$, and we have
only one additional spin. More generally, a single transverse
mode always oscillates in the plane spanned by the coefficients
of $\cos(\alpha_m\tau)$ and $\sin(\alpha_m\tau)$.
For $m\ne n$ the profiles $F_0,F_m,F_n$ are mutually orthogonal
by \eqref{eq:transverseOrthogonality}. Thus to leading order the angular
momentum tensor already has the block diagonal form \eqref{eq:spinblocks},
with $\ell_2=J_{34}$ and $\ell_3=J_{56}$.

Similarly, we can obtain a fourth row by exciting a third
distinct transverse mode in the $78$-plane. Since the quadratic
Lagrangian is a sum over transverse polarizations,
for $k \le 4$ macroscopic rows we therefore find to leading
order in the row ratios,
\be
\label{energyJn}
 E_{m_2,\ldots,m_k}=E_0(\ell_1)
 +\omega_1(\ell_1)\sum_{i=2}^k\alpha_{m_i}\ell_i,
\ee
with the restriction that $\sum_{i=2}^k\ell_i\ll\ell_1$.
Since the frequencies in \eqref{LargeCutoffAlphaTower} increase with $m$, the least costly assignment pairs the longest lower row with the lowest nonconstant mode and proceeds in order. Thus $m_i=i-1$, and to first order in the row ratios the lower rows contribute
\begin{align}
 \delta E=\omega_1(\ell_1)
 \left(\sqrt{11}\,\ell_2+\sqrt{67/2}\,\ell_3+\sqrt{137/2}\,\ell_4\right), \nonumber
\end{align}
with absent rows set to zero. Restricting all transverse profiles to be odd would select $m=1,3,5$ and give the coefficients $\sqrt{11},\sqrt{137/2},\sqrt{176}$. The two assignments first differ for three rows.

What is the charge conjugation quantum number of these solutions?
By \eqref{eq:stringChargeConjugation}, each excitation of a transverse
mode $m$ contributes a factor of $(-1)^{m+1}$ to $c$ since
$F_m(-z)=(-1)^mF_m(z)$. Thus the assignment $m_i=i-1$ gives
$c=(-1)^{\ell_1+\ell_3}$, while restricting to odd modes gives
$c=(-1)^{\ell_1}$. In particular, for positive even $\ell_3$,
the two assignments have the same charge conjugation quantum
number but different energies.

\subsection{Quantization around the one-row solution}
\label{app:quantization}

We now quantize the spinning string semiclassically around the one-row
solution $\phi=\omega_1t+\phi_0$ with $J_{12}\gg1$. We expand the
Green--Schwarz action to quadratic order. Its bosonic part is the
Nambu--Goto action \eqref{NGaction}. In the variables of
section~\ref{sec:transverseModes} the action has an overall factor
$C_1\propto J_{12}$ by \eqref{CartanJ1}, so for fixed occupation
numbers the transverse fluctuations are of order $J_{12}^{-1/2}$.
After solving the Virasoro constraints and fixing kappa symmetry,
we obtain eight physical bosonic and eight physical fermionic modes,
each giving rise to a tower of oscillators.\footnote{We consider
normalizable bulk modes, keeping the UV ends of the string in the
same state. Large $J_{12}$ makes the geometry weakly curved near the
tip but does not rule out additional states localized in the UV.}

\noindent\textbf{Oscillator spectrum.}
Of the eight bosonic modes, one is radial and seven are transverse.
Restoring
$y^9$ and substituting $y^a=q(t)F_m(z)$ in the transverse action
\eqref{QuadraticYAction} of section~\ref{sec:transverseModes} gives a quadratic Lagrangian 
$L \propto\dot q^2-(\omega_1\alpha_m)^2q^2$. By
\eqref{eq:transverseOrthogonality} the modes decouple, giving independent
harmonic oscillators of frequency $\alpha_{a,m}=\omega_1\alpha_m$
for $a=3,\ldots,9$. We report the radial and fermionic frequencies
in table~\ref{tab:stringFrequencies} below.
\begin{center}
\begin{minipage}{\linewidth}
\captionsetup{type=table}
\centering
\renewcommand{\arraystretch}{1.35}
\begin{tabular}{lccc}
\toprule
Fluctuation & $\mathrm{Spin}(7)$ & $\alpha_{a,m}/\omega_1$ & $m$ \\
\midrule
Radial boson & $\mathbf{1}$ & $\sqrt{\frac{15}{2}+\frac{25}{4}m(m+\frac{13}{5})}$ & $0,1,\ldots$ \\
Transverse bosons & $\mathbf{7}$ & $\sqrt{1+\frac{25}{4}m(m+\frac35)}$ & $0,1,\ldots$ \\
Fermions & $\mathbf{8}$ & $3+\frac52m$ & $0,1,\ldots$ \\
\bottomrule
\end{tabular}
\caption{One-row frequencies $\alpha_{a,m}/\omega_1$ for mode $m$ and polarization $a$.}
\label{tab:stringFrequencies}
\end{minipage}
\end{center}

\noindent The seven $m=0$ transverse modes are the Goldstone modes
associated with the classical string's choice of rotation plane. For
example, an infinitesimal rotation in the $13$-plane gives
$\delta y^3=\varepsilon\cos(\omega_1t+\phi_0)$ everywhere along the
string. This explains both the constant profile $F_0=1$ and the
frequency $\omega_1$. The tilt costs no energy since it simply rotates
the entire solution.
(Upon quantization the tilts generate descendants within the same
multiplet.)

\noindent\textbf{From oscillators to representations.}
In a given mode, $n$ transverse bosons transform in $\mathrm{Sym}^n\mathbf7$
of $\mathrm{Spin}(7)$ and $p$ fermions in $\wedge^p\mathbf8$. We take the
tensor product over modes and decompose it into irreps. Each highest
weight $(\ell_2,\ell_3,\ell_4)$ gives a $\mathrm{Spin}(9)$ highest weight
$(\ell_1,\ell_2,\ell_3,\ell_4)$ with $\ell_1=J_{12}$. Indeed, only the
lowering operators of $\mathrm{Spin}(7)$ preserve $J_{12}$.

Quantizing each normal mode gives occupation numbers
$N_{a,m}=0,1,\ldots$ for bosons and $N_{a,m}=0,1$ for fermions.
Restricting to highest-weight states, we leave the seven $m=0$
transverse modes unoccupied. For fixed occupation numbers and large
$\ell_1$ we obtain
\begin{align}
\label{eq:quantizedString}
 E-E_0(\ell_1)
 &=\sum_{a,m}\alpha_{a,m}N_{a,m}+o(\omega_1),
\end{align}
where $\omega_1$ is given by \eqref{OmegaOneOfJ}.
Here $E_0$ is the energy of the unexcited one-row string.
Its leading large-spin behavior is given by \eqref{e2}.

\begin{center}
\renewcommand{\arraystretch}{1.35}
\begin{tabular}{lcc}
\toprule
Excitations & $\mathrm{Spin}(9)$ highest weight & $(E-E_0)/\omega_1$ at leading order \\
\midrule
One radial boson, $m=0$ & $(\ell_1,0,0,0)$ & $\sqrt{15/2}$ \\
One fermion, $m=0$ & $(\ell_1,\frac12,\frac12,\frac12)$ & $3$ \\
One transverse boson, $m=1$ & $(\ell_1,1,0,0)$ & $\sqrt{11}$ \\
Two $m=0$ fermions in the $\mathbf{21}$ & $(\ell_1,1,1,0)$ & $6$ \\
Two fermions in the $\mathbf{35}$, $m=0,1$ & $(\ell_1,1,1,1)$ & $17/2$ \\
\bottomrule
\end{tabular}
\end{center}

The momentum conjugate to $\phi_0$ is the total $J_{12}$, so the wavefunction
 $\Psi(\phi_0) \propto e^{iJ_{12}\phi_0}$. %
The other three spins come from the polarizations of the oscillators.
The radial boson is neutral under $(J_{34},J_{56},J_{78})$. The seven
transverse bosons have weights $(0,0,0)$ and the permutations of
$(\pm1,0,0)$. The eight fermions have weights
$(\pm\frac12,\pm\frac12,\pm\frac12)$ with independent signs.
Thus the four spins are all integers for even $F$ and all half-integers
for odd $F$, just as in section~\ref{sec:groupth}.

Let us recover the two-row result \eqref{eq:secondRowModeEnergy}.
Exciting $\ell_2$ transverse bosons with $J_{34}=1$ in
the same mode $m\geq1$ gives the highest weight
$(\ell_1,\ell_2,0,0)$ and costs $\alpha_m\omega_1\ell_2$.
Thus the quantization of $\ell_2$ follows directly from
the quantization of the string oscillators, and the energy
formula holds even for $\ell_2=1$.

Interestingly, for $(\ell_1,1,1,0)$ it is cheaper to excite two fermions
than two bosons. Two transverse bosons in the same mode transform in
$\mathrm{Sym}^2\mathbf7=\mathbf1\oplus\mathbf{27}$, so to obtain the
$\mathbf{21}$ we need two distinct modes, as in section~\ref{app:3rowString}.
Two fermions in the same mode transform in
$\wedge^2\mathbf8=\mathbf7\oplus\mathbf{21}$. Thus we can put both in
$m=0$ and pay $6\omega_1$ instead of $(\sqrt{11}+\sqrt{67/2})\omega_1$.

To get a fourth row, take two fermions each of weight
$(\frac12,\frac12,\frac12)$. The Pauli principle now requires distinct
modes. Taking $m=0$ and $m=1$ gives the highest weight $(1,1,1)$ of
the $\mathbf{35}$ in $\mathbf8\otimes\mathbf8$ and costs
$(3+\frac{11}{2})\omega_1$.

\noindent \textbf{Radial boson.}
The remaining boson allows the tip of the string to fluctuate radially.
We choose $\tau=\omega_1 t$ as worldsheet time and a spatial
coordinate $s$ in which the angular momentum density is constant,
$\Pi_\phi=C_1/(2\pi)$.
In the coordinates of section~\ref{sec:transverseModes} we have
$\d s=x^{-3/2}\d\sigma$ on the one-row solution.
Set $h=\log(r/r_1)$ and $p=\Pi_h/\Pi_\phi$. With the transverse
fields set to zero, the momentum constraint
$\Pi_h\partial_s h+\Pi_\phi\partial_s\phi=0$ fixes
$\partial_s\phi=-p\,\partial_s h$. Substituting this into the other
Virasoro constraint gives
\begin{align}
 \frac{E}{\omega_1}
 &=\int \d s\,\Pi_\phi
 \sqrt{(1+p^2)\big(e^{5h}+e^{2h}(\partial_s h)^2\big)}. 
\end{align}
We expand at fixed $\ell_1$ about the one-row solution $p=0$,
$\partial_s h=x^4z$. Writing $\eta=\delta h$, we integrate the mixed
term $\eta\,\partial_s\eta$ by parts and eliminate $p$ to obtain
\be
 S^{(2)}_\eta&=\frac{C_1}{4\pi}\int \d\tau\,\d\sigma\,x^{-13/2}
 \left[(\partial_\tau\eta)^2-(\partial_\sigma\eta)^2-\frac{15}{2}\eta^2\right].
\ee
We again obtain a Gegenbauer equation. At infinite cutoff we keep
the solutions regular at both endpoints $z=\pm1$, giving the profiles
$C_m^{(13/10)}(z)$. The constant mode $m=0$ describes oscillations
of the tip at frequency $\sqrt{15/2}\,\omega_1$
in the original one-row irrep.

These radial oscillations explain the splitting between the two
charge conjugation sectors discussed in section~\ref{sec:transverseModes}.
Since inversion leaves $r$ unchanged, the action of $\cC$ in
\eqref{eq:stringChargeConjugation} reduces to $\eta(z)\to\eta(-z)$.
In the constant mode the two sheets oscillate in phase, so exciting
it leaves $c$ unchanged. In the $m=1$
mode the profile is proportional to $z$ and the two sheets oscillate
in opposite directions. Exciting this mode once reverses the sign of
$c$ and costs $\sqrt{30}\,\omega_1$.

This is the lightest bulk excitation in the same one-row irrep
with the opposite sign of $c$. A single transverse boson or fermion
cannot give the required $\mathrm{Spin}(7)$ singlet. With the tilts
unoccupied, table~\ref{tab:stringFrequencies} shows that two or more
quanta cost at least $2\sqrt{15/2}\,\omega_1=\sqrt{30}\,\omega_1$
at this order. Equality requires two $m=0$ radial quanta, which
leave $c$ unchanged.

\noindent\textbf{Fermionic modes.}
Write $w=x^{-5/2}=\cos(5\sigma/2)$ and $f=\sqrt{C_1}\,x^{7/4}$.
In an orthonormal frame the pullbacks of the gamma matrices are
$\rho_\tau=f(\Gamma_{\hat t}+w\Gamma_{\hat\phi})$ and $\rho_\sigma=fz\Gamma_{\hat r}$.
For the D0 background~\cite{Itzhaki:1998dd} the quadratic Green--Schwarz
operator from eq.~(2.3) of~\cite{Wulff:2013kga} is
\begin{align}
 &(\eta^{ij}\rho_i-\epsilon^{ij}\rho_i\Gamma_{11})D_j,\qquad
 D_j=\partial_j+\Omega_j+\frac18\mathcal S\rho_j,\qquad \epsilon^{\tau\sigma}=1,
 \nonumber\\
 &\Omega_\tau=\frac{7}{8w}\Gamma_{\hat t}\Gamma_{\hat r}
 -\frac38\Gamma_{\hat\phi}\Gamma_{\hat r},\qquad \Omega_\sigma=0,\qquad
 \mathcal S=\frac7{fw}\Gamma_{\hat t}\Gamma_{\hat r}\Gamma_{11}.
\end{align}
Here $\Omega$ is the spin connection and $\mathcal S$ comes from the RR
two-form, $e^\Phi |F_{\hat t\hat r}|=7/(fw)$.
We fix kappa symmetry by imposing the light-cone gauge condition
$(\Gamma_{\hat t}-\Gamma_{\hat\phi})\Theta=0$, which eliminates half
of the 32 real components of $\Theta$. Since
$\{\Gamma_{\hat t}-\Gamma_{\hat\phi},\rho_\tau\pm\rho_\sigma\}=-2f(1+w)$,
this gauge is regular at the fold. Using
\begin{align}
 (\rho_\tau\pm\rho_\sigma)\Gamma_{\hat t}\Gamma_{\hat r}(\rho_\tau\mp\rho_\sigma)
 &=2f(\rho_\tau\Gamma_{\hat r}\pm fz) \nonumber
\end{align}
and rescaling $\chi=\sqrt{f(1+w)}\,\Theta$ to absorb the spin connection gives
\be
 \left(\partial_\tau+\Gamma_{11}\partial_\sigma
 -M\Gamma_{\hat r}\Gamma_{11}\right)\chi&=0,\qquad M=\frac7{4w}.
\ee
The 16 real components give eight two-component Majorana fermions.
For a mode of frequency $\alpha$ we can choose a basis in which
$(\partial_\sigma+M)g=\alpha h$ and $(-\partial_\sigma+M)h=\alpha g$.
Setting $v=\pi/4+5\sigma/4$ and $b=7/10$, we find
\be
 \left[-\partial_v^2+\frac{b(b+1)}{\sin^2v}
 +\frac{b(b-1)}{\cos^2v}\right]g&=\frac{16\alpha^2}{25}g .
\ee
At $\alpha=0$ the two solutions $g\propto(\tan v)^{-b}$ and
$h\propto(\tan v)^b$ each fail to be normalizable at one end.
For $\alpha>0$, normalizability of \emph{both} components selects
$g\sim v^{b+1}$ at $v=0$ and $g\sim(\pi/2-v)^b$ at $v=\pi/2$.
Factoring out $(\sin v)^{b+1}(\cos v)^b$, we are left with a Jacobi polynomial
$P_m^{(b+1/2,b-1/2)}(\cos 2v)$. Matching the coefficient of
$(\cos 2v)^m$ in the Jacobi equation gives
\begin{align}
 \frac{16\alpha^2}{25}&=(2m+2b+1)^2
 \qquad\Longrightarrow\qquad \alpha=3+\frac52 m, \nonumber
\end{align}
where we used $b=7/10$ and $\alpha>0$. This gives the last row in table~\ref{tab:stringFrequencies}.

Recall that the supercharges do not commute with $H$ on gauge non-singlets~\cite{Maldacena:2018vsr}.
Since they carry $J_{12}=\pm1/2$, a degenerate superpartner would have
frequency $\omega_1/2$ in the rotating frame. The D0 Killing spinors give
precisely this mode, but its norm diverges at the UV ends.%
\footnote{On the solution $D_i\epsilon=0$ gives
$\epsilon=x^{7/8}e^{-\tau\Gamma_{\hat\phi}\Gamma_{\hat r}/2}\epsilon_0$
with $\Gamma_{\hat t}\Gamma_{11}\epsilon_0=\epsilon_0$.
Restoring the kappa gauge gives
$\delta\Theta=(1-z\Gamma_{\hat r}/(1+w))(1-\Gamma_{\hat t}\Gamma_{\hat\phi})\epsilon/2$.
After rescaling, the two profiles are proportional to
$w^{-7/10}\cos v$ and $w^{-7/10}\sin v$.}
The two arms approach the same boundary point with opposite orientations
and hence impose opposite supersymmetry projections. For the Wilson line
below, the endpoints are antipodal, so the two signs cancel.

\subsection{Comment on the Maldacena--Wilson line}
\label{app:spinningWilsonLine}
Maldacena and Milekhin \cite{Maldacena:2018vsr}  introduced the supersymmetric Hamiltonian
\begin{align} \label{susyH}
    H_{\rm susy}=H-\mathrm{Tr}(X^1G),
\end{align} where $C$ generates SU($N$) color
rotations. In the adjoint sector this
corresponds to a Wilson line coupled to $A_t+X^1$, the so-called Maldacena Wilson line \cite{Maldacena:1998im}. It preserves eight
supercharges and the $SO(8)$ that rotates $X^2,\ldots,X^9$. 
This Hamiltonian gives rise to a boundary condition for the string, where the two
UV ends of the string are pinned at opposite poles of the $S^8$, along $+X^1$ and $-X^1$. 
We should subtract the energy of a static string with these boundary conditions when comparing the bulk energy with the Hamiltonian in \eqref{susyH}. We denote the energy above the minimal energy
by $\Delta E$ and take $\rinf$ to infinity.
With this subtraction $\Delta E\geq0$. %
\begin{figure}[!htb]
\centering
\begin{tikzpicture}[font=\small,>=stealth,
    line cap=round,line join=round]
    \colorlet{mode}{blue!62!black}

    \draw[red!65!black,thick] (6.95,-.35)--(6.95,.35);
    \foreach \h in {-.30,-.15,0,.15,.30}
        \draw[red!65!black,thin] (6.95,\h)--++(.12,.09);

    \draw[black!55,thin,dashed] (.8,0)--(5.42,0);
    \draw[line width=1.1pt] (0,0)--(.8,0)
        (5.42,0)--(6.95,0);

    \draw[mode,line width=1.1pt] (.8,0)
        .. controls (1.06,0) and (1.21,-.22) .. (1.55,-.22)
        .. controls (1.99,-.22) and (2.16,.61) .. (2.61,.61)
        .. controls (3.16,.61) and (3.34,-.35) .. (3.86,-.35)
        .. controls (4.24,-.35) and (4.44,.086) .. (4.82,.086)
        .. controls (5.09,.086) and (5.1,0) .. (5.42,0);

    \draw[<->,thin] (2.61,0)--(2.61,.61);
    \node[above] at (2.61,.65) {$r y_2(t,r)$};

    \fill (0,0) circle (1.2pt) node[below=2pt] {$0$};
    \draw[->,thin] (5.65,-.28)--(6.55,-.28)
        node[midway,below] {$r$};
\end{tikzpicture}
\caption{An angular fluctuation of the straight string.
The dashed line is the unperturbed string.
To linear order, the transverse displacement is $r y_2(t,r)$.}
\label{fig:WilsonString}
\end{figure}
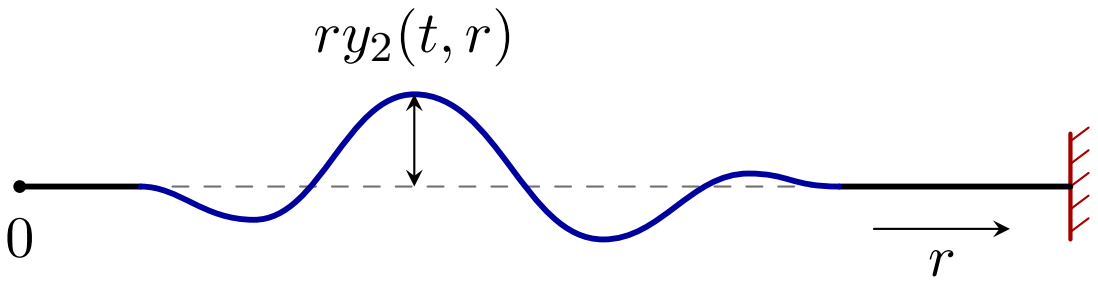

Now we would like to know whether giving the string finite $SO(8)$ angular momentum has a finite energy gap $\Delta E >0$.
The eight angular fluctuations of a straight radial string transform as a vector
of $SO(8)$. Figure~\ref{fig:WilsonString} shows a fluctuation in the
$X^2$ direction. For a mode $y(r)e^{-i\omega t}$ with $\omega\geq 0$,
the quadratic string equation is
\be
 { \d\over\d r}\!\left(r^2{\d y\over\d r}\right)
 +{\Lam\,\omega^2\over r^5}y=0,\qquad y(\infty)=0 .
\ee
In the coordinate $\xi=2\sqrt{\Lam}/(5r^{5/2})$ the deep throat
extends to $\xi=\infty$. Writing $y=\xi^{-3/10}\chi$ gives
$-\chi''-21\chi/(100\xi^2)=\omega^2\chi$, with derivatives taken in
$\xi$. The potential tends to zero, so a transverse vector wave packet
can have arbitrarily small positive energy. In the quadratic theory we
can consider a state with an excitation in each of $k$ distinct soft radial modes and
project their polarizations onto any irrep in the $k$-fold tensor
product of the vector. Thus in the leading semiclassical approximation
the adjoint spectrum has a continuum starting from zero in every irrep of the preserved $SO(8)$. Furthermore, we expect that quantizing the string does not lead to a discrete spectrum.

This is an argument in the planar IIA regime \cite{Itzhaki:1998dd}, before the string enters the M-theory region.

\newpage
\section{The peninsula at infinite \texorpdfstring{$N$}{N}}
\label{app:peninsula}
\begingroup
\clubpenalty=10000
\widowpenalty=10000
\displaywidowpenalty=10000

In this appendix we explain two features of figure~\ref{fig:trxsqscanlevel11}. We show that the asymptotic upper edge of the peninsula is close to the prediction (\ref{eq:shellchord}) and that the peninsula persists at every finite level. It is important here to distinguish taking the level $\ell$ large from going far out along the peninsula. We use the notation of appendix~\ref{app:minimacorrelators},
\be
 x_2=\<\tr X^2\>=\frac19\<\tr X^I X^I\>,\qquad
 \<K\>=\frac1{18}\<\tr P^I P^I\>,\qquad x_4=\<\tr X^4\>.
\ee

For the polynomial bootstrap with exact large-$N$ factorization, let
$\<K\>_{\max}^{(\ell)}(x_2)$ be the supremum of $\<K\>$ at fixed $x_2$
and level $\ell$. We define the asymptotic upper edge by
\begin{align}
 U&=\inf_{\ell\geq4}\limsup_{x_2\to\oo}
 \frac{\<K\>_{\max}^{(\ell)}(x_2)}{\sqrt{x_2}}.
 \label{eq:asymptoticUpperEdge}
\end{align}
At level 13 we obtain the rigorous upper bound $U\leq 0.931640854$ using a
computer-assisted sum-of-squares certificate.%
\footnote{The AI-generated proof is in chapter~2 (theorem~A) of
\href{https://github.com/davidsd/bfss-bootstrap/blob/main/infinite-n/upper-edge/upper-edge.pdf}{\emph{The large-radius upper edge of planar BFSS}}
in the accompanying GitHub repository. It establishes the upper bound on the upper edge $U$.}
The coefficients of potentially unbounded moments cancel before
we take $x_2\to\oo$, so we need no uniform bounds on higher position
moments. The lower bound on $U$ follows from theorem~\ref{thm:peninsula},
which we prove below in appendix~\ref{app:fixedpeninsula}.
Combining the two bounds, we obtain
\begin{align}
 \frac{3584}{3861}\leq U\leq 0.931640854,
 \label{eq:asymptoticUpperEdgeBounds}
\end{align}
leaving a relative gap of about $0.36\%$.

\subsection{An upper bound from fermionic operators}
\label{app:shellupper}

The level 5 bound (\ref{eq:k_lvl5}) has a simple interpretation on the Coulomb branch. It amounts to replacing the mean distance between two D0-branes by the rms distance. Can we recover the mean distance directly from positivity? We will see that we can, without any assumption about the state that the off-diagonal modes are in.%

Let $R=3\sqrt{x_2}$ and $S=X^I X^I/R^2$, so $\<\tr S\>=1$. We enlarge the bootstrap of section~\ref{sec:settingup} by one Hermitian operator $u=(1+S)^{-1}$.
The entries of $u$ commute with those of $X^I$ and $\psi_\a$. We use large-$N$ factorization, including for the new operators. We can assign $u$ any fixed positive level. We don't need to know how $Q_\a$ acts on $u$.

\begin{proposition}\label{prop:shellupper}
For every $\e>0$ there exist a finite level $L$ and a threshold $x_{2,*}>0$ such that the enlarged bootstrap implies
\be
 \<K\>\leq\left(\frac{3584}{3861}+\e\right)\sqrt{x_2}\qquad\text{for all }\ell\geq L\text{ and }x_2\geq x_{2,*}.\label{eq:shellupper}
\ee
\end{proposition}

For a solution of the polynomial bootstrap, the existence of this extension is an extra assumption. We give a sufficient condition involving only polynomial moments below. In particular (\ref{eq:shellupper}) is not a bound on the level 13 curve in figure~\ref{fig:trxsqscanlevel11}.

\begin{proof}
If the claim fails for some $\e>0$, then for each positive integer $n$ we can find a counterexample with $\ell\geq n$ and $x_2\geq n$. Consider such a sequence.

Consider the inner product obtained by adding the two possible orderings of a norm,
\be
 (U,V)_+ &= \<\tr U^\dag V\>+\<\tr VU^\dag\>.\nn
\ee
For words containing one fermion, cyclicity and the fermion anticommutation relations give
\be
 (a\psi_\a b,d\psi_\b e)_+
 &=\de_{\a\b}\<\tr a^\dag d\>\<\tr e b^\dag\>, \label{eq:twoends}
\ee
where $a,b,d,e$ are words in the $X$'s and $u$. Thus the two ends of the fermion see two independent copies of the $X$'s. Since both terms defining $(\ ,\ )_+$ are positive, we can write
\be
 \<\tr U^\dag V\>&=\frac12(U,(1+B)V)_+,\qquad -1\leq B=B^\dag\leq 1.\nn
\ee
Here we quotient by the null space of the sum. By cyclicity, left and right multiplication by any Hermitian polynomial in the $X$'s and $u$ are symmetric in \emph{both} inner products. Whenever these multiplication operators are bounded, they commute with $B$.

For a spinor of operators we average $(\ ,\ )_+$ over its 16 components and let $B$ act on each component separately. Write $D_v=\G^I[v^I,\,\cdot\,]$. The off-diagonal entry of (\ref{eq:shellgram}) gives
\be
 (\psi,B D_{X/R}\psi)_+
 =\frac{2\cdot36}{16R}\<K\>=\frac32\frac{\<K\>}{\sqrt{x_2}},
 \label{eq:shellpair}
\ee
since $(\psi,D_{X/R}\psi)_+=0$ by (\ref{eq:twoends}). We also have
\be
 \sum_{I<J}\left\|\left[\frac{X^I}{R},\frac{X^J}{R}\right]\right\|_2^2
 &=\frac{18\<K\>}{R^4}=O(R^{-3}),\qquad
 \|a\|_2^2=\<\tr a^\dag a\>.\label{eq:shellcomm}
\ee
Indeed, writing the energy as $T+V+F$ for the kinetic, quartic and fermion terms, the zero energy and virial equations give $T+V+F=-2T+4V+F=0$. Thus $V=T=9\<K\>$ per $N^2$, and we used (\ref{eq:k_lvl5}).

Suppose first that multiplication by each $X^I/R$ is uniformly bounded in the $2$-norm. Pass to a subsequence attaining the limsup of $\<K\>/\sqrt{x_2}$ on which all moments of the rescaled $X$'s and all pairings of words $a\psi_\a b$ converge, where $a,b$ are now words in $X^I/R$. By (\ref{eq:shellcomm}) the $X^I/R$ commute in the limit, since we can multiply a commutator on either side by any fixed word at bounded cost in the $2$-norm. By the spectral theorem they have a joint distribution, say that of $Y$. By (\ref{eq:twoends}) the completion of the span of $a\psi_\a b$ in the sum norm consists of square integrable spinors in two independent variables $Y,Y'$ of this law. Indeed the polynomials are dense since the support is compact. The operator $D_{X/R}$ becomes multiplication by $\G^I(Y^I-Y^{\prime I})$ on the external spinor index. By the Clifford algebra its absolute value is $|Y-Y'|$ times the identity. Since $B$ is a contraction commuting with this operator, we obtain
\be
 \frac32\limsup\frac{\<K\>}{\sqrt{x_2}}
 &\leq (\psi,|D_{X/R}|\psi)_+
 =\<|Y-Y'|\>\leq\frac{1792}{1287}.\label{eq:shelldistance}
\ee
In the middle expression we are working in the limiting space, where $\|\psi\|_+^2=1$. The last inequality is precisely the optimization leading to (\ref{eq:shellchord}), with $\<|Y|^2\>\leq1$.

In general we apply the same argument at fixed $m$ to the bounded matrices $v_m^I$ in lemma~\ref{lem:shellcut} below. Their limiting second moment is at most one and they commute in the limit. The error in (\ref{eq:shellpair}) is at most $2/\sqrt{2m}$. Sending $m\to\oo$ gives $\limsup\<K\>/\sqrt{x_2}\leq3584/3861$, contradicting our choice of sequence.
\end{proof}

\begin{lemma}\label{lem:shellcut}
For each integer $m\geq1$ set
\be
 v_m^I=\frac{X^I}{R}-\frac{1}{2R}\big\{X^I,(1-u)^m\big\}.\nn
\ee
At fixed $m$ the $v_m^I$ are bounded, $\sum_I\|v_m^I\|_2^2\leq1$, and their commutators tend to zero in $2$-norm. Moreover
\be
 \left|(\psi,B(D_{X/R}-D_{v_m})\psi)_+\right|\leq\frac{2}{\sqrt{2m}}.\nn
\ee
\end{lemma}
\begin{proof}
The useful observation is that the following $10\times10$ matrix of matrices is a projection,
\be
 T=(1,X^1/R,\ldots,X^9/R)^t,\qquad \Pi=TuT^\dag,\qquad
 \Pi^2=\Pi=\Pi^\dag .\nn
\ee
Thus each entry is a contraction and $0\leq u=\Pi_{00}\leq1$. These statements follow from positivity of squares since both $\Pi$ and $1-\Pi$ are their own squares. For $g_m=\sum_{j=0}^{m-1}(1-u)^j$ we have $u g_m=1-(1-u)^m$, so $2v_m^I=\Pi_{I0}g_m+g_m\Pi_{0I}$ is bounded. The second moment bound follows by symmetrizing $X^I[1-(1-u)^m]/R$ and using $0\leq1-(1-u)^m\leq1$.

For any word $A$ in the $X$'s and $u$, using $[A,u]=-u[A,S]u$ gives
\be
 [A,\Pi]&=(1-\Pi)[A,T]uT^\dag+Tu[A,T^\dag](1-\Pi),\nn\\
 \sum_{b,d}\|[A,\Pi_{bd}]\|_2^2&\leq2\sum_I\|[A,X^I/R]\|_2^2.\nn
\ee
The two terms are orthogonal in the trace inner product and $(Tu)^\dag Tu=u\leq1$. Applying the inequality first with $A=X^I/R$ and then with $A=\Pi_{bd}$ proves the commutator assertion by (\ref{eq:shellcomm}).

We have no uniform estimate on the second moment in the tail. Fortunately the pairing in (\ref{eq:shellpair}) only involves one power of $X$. Put $\mathcal J^I=\psi^\a\G^I_{\a\b}\psi^\b$. Cycling a fermion and using $\Tr_{16}\G^I=0$ gives
\be
 (\psi,B D_v\psi)_+&=-\tfrac14\<\tr v^I \mathcal J^I\>,\qquad
 \left|\<\tr b^\dag d^I \mathcal J^I\>\right|
 \leq8\|b\|_2\left(\sum_I\|d^I\|_2^2\right)^{1/2}.\label{eq:shelltail}
\ee
For the inequality apply Cauchy--Schwarz to $(b\psi,B\G^I d^I\psi)_+$ and use (\ref{eq:twoends}). Now $Su=1-u$ gives
\be
 2m\<\tr(1-u)^{2m}\>\leq\sum_{j=1}^{2m}\<\tr(1-u)^j\>
 =\<\tr S[1-(1-u)^{2m}]\>\leq1.\nn
\ee
Taking $b=(1-u)^m$, $d^I=X^I/R$ in (\ref{eq:shelltail}) and using the adjoint for the other ordering proves the estimate. All the inequalities at fixed $m$ involve only finitely many tests.
\end{proof}

\paragraph{Using only polynomials.}
Consider a sequence of solutions of the original polynomial bootstrap with $\ell,x_2\to\oo$. We obtain the same asymptotic bound along this sequence if there are real polynomials $q_\ell$ with
\be
 q_\ell(-1)=1,\qquad \deg q_\ell=o(\ell),\qquad
 \<\tr q_\ell(S)^{2n}\>\to0\quad\hbox{for each fixed $n\geq1$}.\nn
\ee
Take $e=q_\ell(S)$ and $u=(1-e)/(1+S)$, which is a polynomial. All fixed products below eventually fit within the level cutoff. By cyclicity, for $j\geq1$,
\be
 \<\tr\Tr_{10}\Pi^j\>=\<\tr(1-e)^j\>.\nn
\ee
Thus fixed products of entries of $\Pi$ and $e$ are bounded in $2$-norm and tend to zero in this norm if they contain an $e$. This follows by trace Cauchy--Schwarz, inserting matrix units to select entries.\footnote{For truncated moments, pad a product of Hermitian factors by identities to length $2^k$ and normalize each factor to have $2^k$-th moment at most one. Among words of this length of maximal absolute trace choose one with the longest cyclic run of equal factors. Cut the word in half at one end of the run. By Cauchy--Schwarz both halves reflected against themselves are again maximizers. One has a longer run unless a constant word already maximizes. This proves the product bound, by rescaling and taking a limit for zero norms. Matrix units are linear combinations of Hermitian matrices.} In particular $\Pi^2-\Pi$ vanishes in $2$-norm, so $\Pi$ is a projection in the limit.

The formula for $[A,\Pi]$ now has two extra terms,
\be
 TeAuT^\dag-TuAeT^\dag.\nn
\ee
Pair each entry with any fixed word in $\Pi_{bd}$. For $A=X^I/R$ the original terms vanish in the limit by (\ref{eq:shellcomm}), and in the extra terms $AuT^\dag$ and $TuA$ are a row and a column of $\Pi$. Thus there is at most one bare $X^J/R$ multiplying a product containing $e$, and the pairing again tends to zero. Repeating with $A=\Pi_{bd}$ proves commutativity in the limit. Finally $Su=1-u-e$ gives $S[1-(1-u)^m]=\sum_{j=1}^m(1-u)^j-e g_m$. The last term vanishes in the limit. Replacing $m$ by $2m$ gives $\limsup\<\tr(1-u)^{2m}\>\leq1/(2m)$ as before. Multiplying instead by $1-(1-u)^m$ gives the second moment bound on $v_m$. The argument above then gives $\limsup\<K\>/\sqrt{x_2}\leq3584/3861$.

\subsection{Existence of a peninsula at any fixed level}
\label{app:fixedpeninsula}

The Coulomb branch calculation (\ref{eq:shellosc}) suggests how to vary $\<K\>$ at fixed $x_2$. To leading order, $9x_2$ is the mean squared radius of the diagonal positions, whereas $\<K\>$ is proportional to the mean distance between two positions. We can change this distance at fixed mean squared radius by varying the fraction of positions on a distant sphere and keeping the rest near the origin.

We carry out this construction for the polynomial bootstrap of section~\ref{sec:settingup}, with or without (\ref{eq:fermionboundmatrix}). We construct the moments directly, without assuming a family of normalizable zero-energy states.

\begin{theorem}\label{thm:peninsula}
For each fixed finite $\ell\geq4$ there exist $0<\e_\ell<1/2$ and $x_{2,\ell}>(3861/1792)^{1/\e_\ell}$ such that for $x_2\geq x_{2,\ell}$ every point in the interval
\be
x_2^{1/2-\e_\ell}\ \leq\ \<K\>\ \leq\ \frac{3584}{3861}\sqrt{x_2}-x_2^{1/2-\e_\ell}
\label{eq:pentail}
\ee
is allowed. Moreover, at the left endpoint one can arrange that
\be
\frac{\<K\>^2 x_4}{x_2^3}\longrightarrow\frac{16}{9}.\label{eq:penthin}
\ee
\end{theorem}

The left endpoint of (\ref{eq:pentail}) gives an \emph{upper} bound on the infimum of $\<K\>$. Thus the infimum divided by $\sqrt{x_2}$ tends to zero. The infimum itself could approach a constant, as table~\ref{tab:largextwo} suggests. Section~\ref{sec:boundslevel13} gives the lower bounds $\<K\>>0.271167346$ at level 11 and $\<K\>>0.304189411$ at level 13. The restriction on $x_{2,\ell}$ ensures that the interval is nonempty. The proof gives no numerical threshold or exponent and leaves open both the limit $\ell\to\oo$ at fixed $x_2$ and the existence of a separate bounded component.

We first fix the distribution of the diagonal positions and write them as $y_a/s^2$. Large separation means $s\to0^+$ at fixed distinct $y_a$.

\begin{lemma}\label{lem:penformal}
Let $Y,Y'$ be independent draws from a rotationally invariant probability distribution $\rho$ on $\mathbb R^9$ with bounded, compactly supported density, positive on an open set. The planar BFSS bootstrap has a factorizing solution in formal Laurent series in $s$ with
\begin{equation}\label{eq:penmom}
\begin{aligned}
9s^4 x_2&=\<|Y|^2\>+O(s^3),\\
18s^2\<K\>&=4\<|Y-Y'|\>+O(s^3),\\
81s^8 x_4&=\<|Y|^4\>+O(s^3).
\end{aligned}
\end{equation}
Here $\operatorname{tr}=\operatorname{Tr}/N$, $9x_2=\<\operatorname{tr}X^I X^I\>$, $81x_4=\<\operatorname{tr}X^I X^I X^J X^J\>$ and $18K=\operatorname{tr}P^I P^I$. For any finite set of matrix polynomials $O_i$,
\[
M_{ij}=\<\operatorname{tr}(O_i^\dagger O_j)\>,\qquad M\succeq0,
\]
where the sign of a nonzero series is the sign of its leading coefficient. For a finite mixture of such distributions, the coefficients of the moments can be chosen polynomial in the mixing probabilities.
\end{lemma}

\begin{proof}
Draw the $y_a$ independently from $\rho$. At fixed distinct $y_a$, put the off-diagonal oscillators in their ground state. This gives the leading moments in (\ref{eq:penmom}). We correct the ground state order by order so that the supercharge equations reduce to equations for the diagonal variables. We show that these hold at rest, then average over positions. The last step is to prove positivity when the leading norm vanishes.

\subsubsection*{1. The free theory on the Coulomb branch}
Write $D_t=\partial_t-i[A_0,\,\cdot\,]$, $P^I=D_tX^I$ and $B^{IJ}=[X^I,X^J]$. The BFSS action is
\[
S=N\int dt\,\operatorname{Tr}\left[
\tfrac12 P^I P^I+\tfrac14 B^{IJ}B^{IJ}
+\tfrac i2\psi D_t\psi+\tfrac12\psi\Gamma^I[X^I,\psi]\right].
\]
Expand about $X^I_{aa}=y_a^I/s^2$. On the $ab$ entry, commuting with the background multiplies by $d_I=(y_a^I-y_b^I)/s^2$. Combining the off-diagonal fields into $A_\mu=(A_0,X^I)$ gives, to linear order,
\begin{equation}\label{eq:pen-fields}
F_{0I}=\dot X^I+i d_I A_0=P^I,\qquad
F_{IJ}=-i(d_I X^J-d_J X^I)=-iB^{IJ}.
\end{equation}
The quadratic action is therefore that of free ten-dimensional super Yang--Mills,
\[
S_2=N\int dt\,\operatorname{Tr}\left[-\tfrac14 F_{\mu\nu}F^{\mu\nu}
+\tfrac i2\psi\Gamma^\mu\partial_\mu\psi\right],\qquad
\Gamma^\mu\partial_\mu=\partial_t-i\Gamma^I d_I .
\]
Varying $A_0$ gives Gauss's law. Antisymmetrizing $d_I B^{JK}$ gives the Bianchi identity. Thus
\[
d_I P^I=0,\qquad d_I B^{JK}+d_J B^{KI}+d_K B^{IJ}=0.
\]
Choose axes so that $d=z e_9$. Gauss's law gives $P^9=0$. Since $z\ne0$, the gauge variation $\delta X^9_{ab}=-iz\Lambda_{ab}$ allows us to set $X^9_{ab}=0$. Bianchi gives $B^{ij}=0$ for $i,j\leq8$. This leaves eight complex oscillators of frequency $|z|$ with $B^{9i}=zX^i$.

For the fermions write $\psi=\psi_{ab}$ and $\psi^\dagger=\psi_{ba}$. Combining the two entries gives
\[
L_{\rm F}=N\psi^\dagger(i\partial_t+z\Gamma^9)\psi,\qquad
\{\psi_\alpha,\psi_\beta^\dagger\}=\delta_{\alpha\beta}/N.
\]
Since $(\Gamma^9)^2=1$ and $\Gamma^1$ interchanges its eigenspaces, $-z\Gamma^9$ has eight eigenvalues of each sign. Filling the eight negative levels cancels the bosonic zero-point energy $8|z|$. The vacuum is also gauge neutral. Under $\psi_{ab}\mapsto e^{-i\lambda}\psi_{ab}$ the charge counts occupied levels up to a constant. Exchanging $a,b$ sends the occupation number $n$ to $16-n$ and reverses the charge, fixing it to $n-8$. The bosonic Gaussian is invariant.

\paragraph{The moments.}
The energy cancels but the momentum fluctuations remain. Applying $-i\partial_x/N$ to the Gaussian $\exp(-N|z|x^2/2)$ for each real mode $x$ gives
\begin{equation}\label{eq:pen-norm}
P^i|0\rangle=i|z|X^i|0\rangle,\qquad
\<P^{i\dagger}P^j\>=\frac{|z|}{2N}\delta^{ij}.
\end{equation}
Each of the $N(N-1)$ ordered pairs contributes eight transverse directions. Since $s^2|z|=|y_a-y_b|$, the leading kinetic moment is
\[
18s^2\<K\>=\frac{N(N-1)}N\frac{8}{2N}\<|Y-Y'|\>\longrightarrow4\<|Y-Y'|\>.
\]
At fixed $N,y$ the Gaussian has width of order $s$. Thus $s^2X$ has diagonal entries $y_a$ and off-diagonal entries of order $h=s^3$. Its second and fourth moments give the other two equations in (\ref{eq:penmom}).

\subsubsection*{2. Correcting the oscillator ground state}
Let $|0;y\rangle$ be the oscillator vacuum at fixed $y$. A general state in this sector is $f(y)|0;y\rangle$, where $f$ is a smooth wavefunction of the diagonal positions with values in the Hilbert space of the diagonal fermions $\theta$. Interactions can excite the oscillators. Following the large-separation expansion of Lin and Yin~\cite{Lin:2014wka}, we construct a unitary $U=1+O(h)$ such that $Us^2HU^\dagger$ preserves the vacuum sector. The corresponding states of the original system are $U^\dagger(f(y)|0;y\rangle)$.

Write $\pi=-ih\nabla_y/N$ for the scaled diagonal momenta and $H_{\rm fast}(y)$ for the oscillator Hamiltonian of part 1 in units of $s^2H$. Then
\[
s^2H=\tfrac N2|\pi|^2+H_{\rm fast}(y)+O(h).
\]
The diagonal spectrum is continuous. What matters here is the energy difference between oscillator states at the same $y$ and $\pi$. The diagonal kinetic energy cancels in this difference, and every excitation costs at least $\min_{a<b}|y_a-y_b|>0$.

\paragraph{Dependence on the positions.}
The cancellation holds at leading order because a momentum acting on the oscillator state itself brings an extra power of $h$,
\[
\pi_a(f|0;y\rangle)=(\pi_a f)|0;y\rangle-\frac{ih}{N}f\nabla_{y_a}|0;y\rangle .
\]
To take this derivative we need a common gauge at nearby positions. Fix a unit vector $e_{ab}$ along the separation at a reference point. Nearby, $r=e_{ab}\cdot(y_a-y_b)$ stays nonzero. A gauge parameter $\Lambda_{ab}=O(h^j)$ gives
\[
\delta(s^2X)_{ab,\parallel}=-ir\Lambda_{ab}+O(h^{j+1}),
\]
since the off-diagonal entries of $s^2X$ are $O(h)$. Division by $ir$ removes the longitudinal fluctuation at each order. The transverse modes and occupied fermion levels now admit smooth local real orthonormal bases. Derivatives of these bases and of the gauge rotation on open indices carry the same $h/N$.

To keep the momenta Hermitian in the flat measure, absorb the coordinate Jacobian $J$ by $\Psi\mapsto\sqrt J\,\Psi$. An original matrix translation $v\cdot\nabla$ preserves the measure, so $\operatorname{div}(Jv)=0$. Conjugating by $\sqrt J$ therefore gives the symmetric ordering $v\cdot\nabla+\tfrac12\operatorname{div}v$.

\paragraph{Solving for $U$.}
Suppose the first remaining transition from the vacuum to an oscillator state $n$ of energy $E_n$ is $h^j V_{n0}$. Conjugation by $e^{h^jG_j}$ changes its coefficient to
\[
V_{n0}+[G_j,H_{\rm fast}]_{n0}=V_{n0}-E_n(G_j)_{n0}.
\]
The commutator with the diagonal kinetic term contributes only at the next order since $[\pi,F(y)]=-ih\nabla_y F/N$. Thus $(G_j)_{n0}=V_{n0}/E_n$ cancels the transition.

To implement this for all $n$, put creation operators to the left. Only pure creation terms can excite the vacuum. For each such term $V$ of excitation energy $E$, include $E^{-1}V-(E^{-1}V)^\dagger$ in $G_j$. This cancels the reverse transition as well, preserves time reversal and makes $G_j$ anti-Hermitian. Iterating gives $U=\cdots e^{h^2G_2}e^{hG_1}$. Only finitely many factors affect each order.

\paragraph{The supercharges.}
On singlets $Q_\alpha^2=H$ for each $\alpha$~\cite{LinZheng1}, so $[H,Q_\alpha]=0$. If $UsQ_\alpha U^\dagger$ first connected the vacuum to $n$ at order $h^j$ with coefficient $A_{n0}$, the same matrix element of the transformed commutator would give $E_n A_{n0}=0$. Since $E_n>0$, the transition vanishes, as does its adjoint. Thus every supercharge preserves the corrected vacuum sector.

For any operator $O$ define
\[
O_{\rm eff}=\langle0;y|U O U^\dagger|0;y\rangle,\qquad Q_{\rm eff}=(sQ_\alpha)_{\rm eff}.
\]
In general $(AB)_{\rm eff}$ can differ from $A_{\rm eff}B_{\rm eff}$ because $B$ can excite an oscillator and $A$ can remove it. When either factor is a supercharge only the vacuum contributes between them. Hence
\begin{equation}\label{eq:pen-ward}
([sQ_\alpha,O\})_{\rm eff}=[Q_{\rm eff},O_{\rm eff}\}.
\end{equation}
Here the bracket is a commutator for bosonic $O$ and an anticommutator for fermionic $O$.

\subsubsection*{3. Why the static configuration solves the planar equations}
For a normalized trace $O$, order the diagonal bosons in $O_{\rm eff}$ symmetrically and the fermions antisymmetrically. Set $\pi=\theta=0$ and define
\[
\<O\>=\lim_{N\to\infty}\<O_{\rm eff}(y,0,0)\>_\rho
\]
order by order in $s$, with the average specified in part 4. Setting the diagonal momenta to zero leaves the oscillator fluctuations in $(P^I P^I)_{\rm eff}$ intact.

We must take the bracket in (\ref{eq:pen-ward}) \emph{before} setting $\pi=\theta=0$. The term with no contractions cancels in the bracket. We now show that only a single contraction survives at large $N$.

Count each independent index sum as an average $N^{-1}\sum_a$. A normalized trace is of order one, while $Q_{\rm eff}$ carries an extra $N^2$ from $N\operatorname{Tr}$ in place of $\operatorname{Tr}/N$. Conjugation by $U$ preserves this counting. In a commutator with $G_j$ the first contraction joins two traces, removing one sum and contributing $1/N$. This cancels the $N^2$ of $G_j$. Each further oscillator contraction adds at most one sum per $1/N$, and energy denominators add none.

For matching components, $[y_a,\pi_b]=ih\delta_{ab}/N$ and $\{\theta_a,\theta_b\}=\delta_{ab}/N$. The first diagonal contraction identifies two labels. Its $N$ dependence is therefore
\[
\frac{1}{N^2}\sum_{a,b}\frac{\delta_{ab}}{N}=\frac{1}{N^2},
\]
which cancels the $N^2$ of $Q_{\rm eff}$. Each additional contraction costs $1/N$ without adding a sum. The surviving term is the graded Poisson bracket.

\paragraph{Evaluation at rest.}
For bosonic $O$ the bracket is odd in $\theta$ and vanishes at $\theta=0$. For fermionic $O$ both effective operators are odd, since $U$ preserves fermion parity and the vacuum has definite parity. Write their linear terms as
\begin{equation}\label{eq:pen-static}
Q_{\rm eff}=c_Q(y,\pi)\cdot\theta+\mathcal O(\theta^3),\qquad
O_{\rm eff}=c_O(y,\pi)\cdot\theta+\mathcal O(\theta^3).
\end{equation}
A single contraction can remove all fermions only by pairing these two terms. With $i$ denoting a diagonal label and a spinor component together, $\{\theta_i,\theta_j\}=\delta_{ij}/N$ gives at planar order
\[
\{Q_{\rm eff},O_{\rm eff}\}\big|_{\theta=0}=\frac1N c_Q(y,\pi)\cdot c_O(y,\pi).
\]
Hermiticity makes $c_Q$ real in our ordering. Time reversal fixes $y,\theta$ and reverses $\pi,Q_\alpha$, so $c_Q(y,-\pi)^*=-c_Q(y,\pi)$. Thus $c_Q(y,0)=0$. All sixteen supercharge equations hold before averaging over positions.

\subsubsection*{4. Averaging and factorization}
At each order a term with $m$ distinct labels occurs $N(N-1)\cdots(N-m+1)$ times with the same average. The preceding counting gives a coefficient of order at most $N^{-m}$ in a normalized trace, hence a finite planar limit. The SU($N$) trace subtraction costs $1/N^2$ without splitting a loop, and one-letter traces vanish by symmetry.

A contraction between two normalized traces costs $1/N^2$. Even without a contraction, sharing a label removes an independent sum. Thus only terms involving disjoint sets of positions survive. Independent averaging gives
\[
\<O_1O_2\>=\<O_1\>\<O_2\> .
\]

\paragraph{Nearly coincident positions.}
The energy denominators in $U$ can produce nonintegrable powers of $|y_a-y_b|^{-1}$. To preserve the pointwise equations and factorization we need a linear average that agrees with ordinary integration on bounded measurable functions and multiplies on disjoint sets of positions. Part 5 will use positivity of ordinary integrals only for the leading norms.

First integrate the angles at fixed distinct radii $r_a=|y_a|$. This is finite since $|y_a-y_b|\geq|r_a-r_b|$. For one radius, extend a basis of the bounded measurable functions to a basis of all real functions and assign integral zero to the added basis vectors. Apply this linear rule separately to real and imaginary parts.

Integrate one radius at a time, averaging over all orders to preserve symmetry. Values at coincident radii drop out. For fixed distinct remaining radii only finitely many values of the first radius are excluded, each of probability zero. Repeating the argument removes the other coincidences. Disjoint averages multiply because a uniform random order induces independent uniform orders on disjoint sets.

For $\rho=\sum_i p_i\rho_i$, fix the extension for each $\rho_i$ and take their weighted sum for each radius. Each term with $m$ positions then carries a product of $m$ mixing probabilities, proving the polynomial dependence.

\subsubsection*{5. Positivity}
The extended average need not be positive on arbitrary functions. We show that the sign of every nonzero squared norm is fixed by an ordinary integral in the free theory.

Take a linear combination $O$ of the $O_i$ in the lemma with Laurent series coefficients. Write it in terms of $s^2X,sP,sB,\psi$ and factor out the lowest power of $s$, so that $O=s^j(O_0+O(s))$. The coefficient of $s^{2j}$ in $\<\operatorname{tr}O^\dagger O\>$ is the free squared norm of $O_0$. It is an ordinary average of bounded squared amplitudes. Indeed, $y$ has compact support, the oscillator amplitudes of $sP,sB$ are proportional to $\sqrt{|y_a-y_b|}$, and the fermion projectors have norm one.

If this coefficient is positive we are done. If it vanishes we must find the relations responsible for the zero and use their exact BFSS counterparts to determine the sign at higher orders.

\paragraph{Zero norms for one off-diagonal entry.}
Which linear combinations of $P^I,B^{IJ}$ and $\psi$ have zero norm for all separations? We allow polynomial coefficients in the positions. With $d=z e_9$ the frequency is $|z|$ whereas $B^{9i}=zX^i$. Thus (\ref{eq:pen-norm}) gives
\begin{equation*}
(v_iP^i+w_{9i}B^{9i})|0\rangle=(i|z|v_i+zw_{9i})X^i|0\rangle .
\end{equation*}
The transverse one-particle states are independent, so a zero norm requires
\begin{equation*}
w_{9i}=-iv_i\quad(z>0),\qquad w_{9i}=iv_i\quad(z<0).
\end{equation*}
Each polynomial identity extends to all $z$, so $v_i=w_{9i}=0$.

Likewise, removing a fermion from any occupied level gives a distinct state. The coefficient of $\psi$ must therefore have zero projection onto the occupied eigenspace of $-z\Gamma^9$. The two signs of $z$ select complementary eigenspaces. Polynomiality again forces both projections to vanish.

This leaves $P^9$ and $B^{ij}$, precisely the components set to zero by Gauss's law and Bianchi. To use these relations inside matrix products we need polynomial coefficients in any axes. For $v_IP^I+\tfrac12 w_{IJ}B^{IJ}$ with $w_{IJ}=-w_{JI}$, the conditions are
\[
d_Iv_J=d_Jv_I,\qquad d_Iw_{IJ}=0.
\]
For $I\ne J$, the first identity implies that $d_I$ divides $v_I$, and the quotients agree. Thus $v_IP^I$ is a polynomial multiple of $d_IP^I$. For the second identity take each homogeneous part of $w$ of degree $m$ in $d$ and write $\partial_K=\partial/\partial d_K$. Differentiation gives $d_I\partial_Kw_{IJ}=-w_{KJ}$. Using $d_K\partial_Kw_{IJ}=m w_{IJ}$, we obtain
\[
(m+2)w_{IJ}B^{IJ}=\partial_Kw_{IJ}\left(d_KB^{IJ}+d_IB^{JK}+d_JB^{KI}\right).
\]
This expresses the magnetic term as a polynomial combination of Bianchi identities.

\paragraph{Zero norms of products.}
For example, $P_{ab}B_{bc}$ can create two excitations, one on $ab$ and one on $bc$. A single oscillator cannot cancel this amplitude. At fixed $y_b$ the two separations can vary independently.

In general let $m$ be the largest number of oscillator factors in a word of $O_0$. To produce $m$ excitations every factor must create one. In the planar norm they pair with their adjoints in reverse order, since a crossed pairing loses two index sums. Thus for each ordered set of excitations we add the amplitudes of the contributing words and take the absolute square.

If the norm is zero, each such amplitude vanishes almost everywhere. By continuity it vanishes for all distinct positions in a ball where the density is positive. Fix the first position in the ball and vary the $m$ successive differences independently near zero. For each difference choose a basis of the polynomial combinations after imposing Gauss's law and Bianchi. By the preceding argument their creation amplitudes are linearly independent. Products of these amplitudes are independent as well, by fixing all but one difference in turn.

Multiplication by a difference at a given factor is a commutator with the diagonal position there. We can therefore remove all words with $m$ factors using Gauss's law, Bianchi and commutativity of the diagonal positions. Repeat for fewer factors. At $m=0$ the remaining polynomial in the positions vanishes on a ball and hence identically.

\paragraph{Why interactions preserve positivity.}
Let $V$ denote the word to the right of a Gauss-law insertion. Write $\equiv$ for equality inside every planar pairing. The three free relations are the leading terms of the exact identities
\begin{equation}\label{eq:pen-exact}
\begin{gathered}
{}[s^2X^I,s^2X^J]=h\,sB^{IJ},\qquad [X^I,B^{JK}]+\mathrm{cyclic}=0,\\
-i[s^2X^I,sP^I]V\equiv h\big(\psi^\alpha\psi_\alpha V+\<\operatorname{tr}V\>\mathbf1\big).
\end{gathered}
\end{equation}
The first two follow from the definition of $B$ and the Jacobi identity. For the last, commute the gauge generator $C=-i[X^I,P^I]-\psi^\alpha\psi_\alpha-\mathbf1$ through $V$ until it annihilates the singlet. The two free indices of $V$ give
\[
[C_{ab},V_{bd}]=\delta_{ad}\operatorname{tr}V-V_{ad}.
\]
The $-V$ term cancels the identity in $C$, and the trace factorizes by part 4.

Whenever the free norm vanishes, use (\ref{eq:pen-exact}) to replace the relations in $O_0$. This preserves all pairings and raises $j$ by at least one. It respects the level cutoff since $B$ has level two and the polynomial reductions preserve degree. If the first nonzero coefficient of the squared norm were negative at order $s^k$, the free norm would have to vanish whenever $2j\leq k$. After finitely many replacements $2j>k$, so there could be no term at order $s^k$. This proves $M\succeq0$. The argument also allows infinitesimal changes in the mixing probabilities whenever the leading density stays positive on a ball.

\paragraph{The bound in (\ref{eq:fermionboundmatrix}).}
In the free theory write $\psi_\alpha=T_\alpha+T_\alpha^\dagger$, with $T_\alpha$ the creation part. At fixed $y_a$, the matrix $[T_\alpha^\dagger T_\beta]$ is the average over $y_b$ of a rank-eight orthogonal projector. Its spin trace is eight and its operator norm is at most one. For any vector $v$, taking the trace and bounding the norm of the row $(T_1,\ldots,T_{16})$ give, respectively,
\[
\langle T^\alpha v,T_\alpha v\rangle=8\|v\|^2,\qquad
\langle T^{\alpha\dagger}v,T_\alpha^\dagger v\rangle\leq\|v\|^2.
\]
Thus $\langle\psi^\alpha v,\psi_\alpha v\rangle\leq(\sqrt8+1)^2\|v\|^2$ by the triangle inequality. Since $(\sqrt8+1)^2<17$, the leading bound can be saturated only if $\|v\|=0$. The identities (\ref{eq:pen-exact}) hold also with the insertion in (\ref{eq:fermionboundmatrix}), so the same replacements prove the bound at every order.
\end{proof}

\begin{proof}[Proof of theorem~\ref{thm:peninsula}]
First consider a distribution with mass $1-p$ at the origin and mass $p$ spread uniformly over the unit sphere. Both radial moments in (\ref{eq:penmom}) are $p$. With probability $2p(1-p)$ the distance is one, and with probability $p^2$ it is a chord of mean length $1792/1287$ by (\ref{eq:shellchord}). Thus the limiting ratios would be
\be
\frac{\<K\>}{\sqrt{x_2}}\ \longrightarrow\ b(p)\equiv\frac23\sqrt p\left(2(1-p)+\frac{1792}{1287}p\right),
\qquad \frac{x_4}{x_2^2}\ \longrightarrow\ \frac1p .\label{eq:penmix}
\ee
The function $b$ in (\ref{eq:penmix}) increases from zero to $3584/3861$, with $b'(p)>0$ for $0<p<1$. Also $b(p)^2/p\to16/9$ as $p\to0$.

\paragraph{Fixing $x_2$ and $\<K\>$.}
Fix $0<\delta<1792/3861$. We first show that for all sufficiently large $x_2$ and every $0<p<1$ with $\delta\leq b(p)\leq3584/3861-\delta$, we can achieve
\be
\<K\>=b(p)\sqrt{x_2},\qquad
\left|p\,x_4/x_2^2-1\right|<\delta .\label{eq:penuniform}
\ee
To apply lemma~\ref{lem:penformal}, replace the two radii by uniform distributions on $[\eta,2\eta]$ and $[1,1+\eta]$. Let $w$ be the weight of the outer shell. We adjust $w$ to recover the desired ratio $b(p)$ and the scale $s$ to recover $x_2$.

Write $x_2=1/(9t^4)$ and $s=tv$. First take $t$ positive infinitesimal in the real closed field of real Puiseux series and allow $p$ to be any series in the stated range. Its constant term $p(0)$ lies in a compact subinterval of $(0,1)$. By (\ref{eq:penmom}) the leading equations for $v,w$ are
\be
\<|Y|^2\>_w=v^4,\qquad
\frac{2\<|Y-Y'|\>_w}{3\sqrt{\<|Y|^2\>_w}}=b(p(0)).\nn
\ee
As $\eta\to0$ the left side of the second equation tends to $b(w)$ together with its first derivative, uniformly on compact subintervals. Indeed, the radial moments are linear in $w$ and the mean distance is quadratic. Since $b'>0$, for small fixed $\eta$ there is a simple root near $p(0)$. The first equation then fixes $v>0$. By continuity the strict inequality in (\ref{eq:penuniform}) holds at leading order.

The Jacobian in $v,w$ is invertible. At each subsequent order the same two linear equations determine the next coefficients of $v,w$ in powers of $t^{1/n}$, where $n$ clears the denominators of the exponents in $p$. This substitution is valid by the polynomial dependence in the lemma. Positivity uses only the leading distribution.

\paragraph{From formal series to real moments.}
At fixed level, feasibility is a finite system of real polynomial equations and inequalities, using real and imaginary parts of moments and principal minors. Thus the claim for \emph{every} $p$ in the stated range is a first-order statement over a real closed field. Quantifier elimination reduces it to finitely many sign tests in $t,\delta$. For fixed $\delta$ the signs at positive infinitesimal $t$ agree with those at all sufficiently small real $t>0$. This proves (\ref{eq:penuniform}) without assuming convergence of the series.

Finally we let $\delta$ decrease with $t$. Divide each nonzero test polynomial by its largest common power of $t$. At $t=0$ its first nonzero term is proportional to $\delta^j$ for some $j\geq0$, while the remaining $t$-dependent terms are uniformly $O(t)$ near the origin. Choose $0<\e_\ell<1/2$ with $4\e_\ell j<1$ for every such $j$. Then $\delta=x_2^{-\e_\ell}=(9t^4)^{\e_\ell}$ gives the same signs as taking $t\to0$ first and then $\delta\to0$. Varying $b(p)$ over the indicated interval gives (\ref{eq:pentail}) for sufficiently large $x_2$. At the left endpoint $b(p)=\delta$, so (\ref{eq:penuniform}) and $b(p)^2/p\to16/9$ give (\ref{eq:penthin}).
\end{proof}

\paragraph{The fourth moment near the lower edge.}
There is a converse to (\ref{eq:penthin}). Already at level 7, along any sequence of allowed points with $x_2\to\oo$,
\be
 \liminf\frac{\<K\>^2}{x_2}
 \left(\frac{x_4}{x_2^2}+\frac{11}{9}\right)\geq\frac{16}{9}.
 \label{eq:penfourth}
\ee
In particular if $\<K\>$ stays bounded, $x_4$ must grow at least as fast as $x_2^3$. We can say more in the region we have proved to be allowed. Fix $\ell\geq7$ and take any sequence in (\ref{eq:pentail}) with $\<K\>/\sqrt{x_2}\to0$. Then at fixed $x_2,\<K\>$ along this sequence,
\be
 \inf x_4\ \sim\ \frac{16}{9}\frac{x_2^3}{\<K\>^2}.\nn
\ee
Indeed (\ref{eq:penfourth}) gives the lower bound. For the upper bound take $b(p)=\<K\>/\sqrt{x_2}$ in (\ref{eq:penuniform}) with $\delta=x_2^{-\e_\ell}$ and use $b(p)^2/p\to16/9$. Thus the small fraction of D0-branes on a distant shell gives precisely the least possible fourth moment to leading order.

To prove (\ref{eq:penfourth}), use the ordinary inner product $(U,V)=\<\tr U^\dag V\>$, now \emph{summing} over all free indices. Consider the bosonic force
\be
 D_I=[X^I,\,\cdot\,],\qquad F_{IJ}=-i[X^I,X^J],\qquad A_J=D_I F_{IJ}.\nn
\ee
Cycling $P^J$ through the double commutator gives
\be
 2\,\mathrm{Re}(P,A)
 &=\sum_J\<\tr(P^J A_J-A_JP^J)\>
 =-2\sum_{I\ne J}\left(\<\tr (X^I)^2\>-\<\tr X^I\>^2\right)=-16R^2.\nn
\ee
Thus $64R^4\leq18\<K\>\|A\|^2$. The point is that SUSY lets us bound the norm of the force by norms of fermionic operators.

Write $\G^{IJ}=[\G^I,\G^J]/2$ and let $\de_\a$ be the graded commutator with $Q_\a$. We use the conventions of Lin and Zheng~\cite{LinZheng1},
\be
 \de_\a X^I=-i(\G^I\psi)_\a,\qquad
 \de_\a\psi_\b=\G^I_{\a\b}P^I+\tfrac12\G^{IJ}_{\a\b} F_{IJ}.\nn
\ee
Define
\be
 V_I=D_I\psi,\quad W=\G^I V_I,\quad T=D_I V_I,\quad
 B_J=\G^{IJ} V_I,\quad C_J=\G^I[F_{IJ},\psi].\nn
\ee
Since $\de F_{IJ}=\G^I V_J-\G^J V_I$ and $[D_I,D_J]=i[F_{IJ},\,\cdot\,]$, we have
\be
 \sum_\a\de_\a B_J^\a=16 A_J-16i \mathcal J^J,\qquad
 \de A_J=D_J W-\G^J T+2i C_J,\nn
\ee
where $\mathcal J^J$ is the bilinear in (\ref{eq:shelltail}). In the first equation we used $\sum_I\G^I\G^{IJ}=8\G^J$. Applying the supercharge equations of motion to $\tr B_J^\a A_J$ gives
\be
 16\|A\|^2&=(B,\de A)-16i(\mathcal J,A)
 =8(W,T)+O(R\sqrt{\<K\>}).\label{eq:penforce}
\ee
Indeed $\G^J B_J=-8W$ and $D_J B_J=-i\G^{IJ}[F_{IJ},\psi]/2$. Thus after moving $D_J$ onto $B_J$, the error terms pair a row of the form $[X^I,\psi]$ with one of the form $[F_{IJ},\psi]$. This is also true for $(\mathcal J,A)$. Moving $D_I$ onto $\mathcal J^J$ and cycling a fermion gives
\be
 (\mathcal J,A)=\big\<\tr (V_I)^\a\G^J_{\a\b}[F_{IJ},\psi^\b]\big\>,\nn
\ee
where the contact vanishes since $\Tr_{16}\G^J=0$. By (\ref{eq:twoends}) and (\ref{eq:shellcomm}) the two types of rows have norms $O(R)$ and $O(\sqrt{\<K\>})$, respectively.

Finally, $W$ is anti-Hermitian and $T$ is Hermitian componentwise, so their squared norms are half the corresponding ones in (\ref{eq:twoends}). In particular
\be
 \|W\|^2=16R^2,\qquad
 \|T\|^2=16R^4\left(\frac{x_4}{x_2^2}+\frac{11}{9}\right).\nn
\ee
For the second equality the two ends give $S\otimes1+1\otimes S-2X^I\otimes X^I/R^2$ for $T/R^2$. Squaring this tensor gives $2x_4/x_2^2+2+4/9$ using $\<\tr X^I X^J\>=\de^{IJ}R^2/9$. Cauchy--Schwarz in (\ref{eq:penforce}) now gives
\be
 64R^4\leq18\<K\>\left(8R^3\sqrt{\frac{x_4}{x_2^2}+\frac{11}{9}}
 +O(R\sqrt{\<K\>})\right).\nn
\ee
Dividing by $R^4$, the error goes to zero by (\ref{eq:k_lvl5}), proving (\ref{eq:penfourth}). The heaviest row we used was $T$, of level $7/2$.

\endgroup

\bibliographystyle{utphys2}
 {\small
\bibliography{ref.bib}
}

\end{document}